%% file: main.tex
\documentclass[contnum, oneside]{umemoria}

\makeatletter
\g@addto@macro\titlepage{\pagenumbering{Alph}}
\g@addto@macro\endtitlepage{\pagenumbering{gobble}}
\makeatother

\author{Joaquín Medina Dueñas}
\title{Spin-orbit torque in two-dimensional materials}
\auspicio{}
\date{2026}
\supervisor{Dr. José H. García \\ Prof. Stephan Roche \\ Prof. Sergio O. Valenzuela}
\tutor{Prof. Jordi Sort Viñas}
\carrera{Magíster en Ciencias, Mención Física}

\usepackage{bm}
\usepackage{lipsum}
\usepackage[utf8]{inputenc}
\usepackage[T1]{fontenc}
\usepackage{xcolor}
\usepackage{cellspace, multirow}
\usepackage[font={small, singlespacing}, margin={1.2em, 2.2em}, indention=2em, labelfont=sc]{caption}
\usepackage{setspace}
\usepackage{pdfpages}

\usepackage{enumitem}
\usepackage{xurl}
\usepackage{hyperref}  
\newcommand*{\doi}[1]{\href{https://doi.org/\detokenize{#1}}{doi: #1}}

\usepackage[numbers, sort&compress]{natbib}
\usepackage{bbold}

\begin{document}

\includepdf[pages=-]{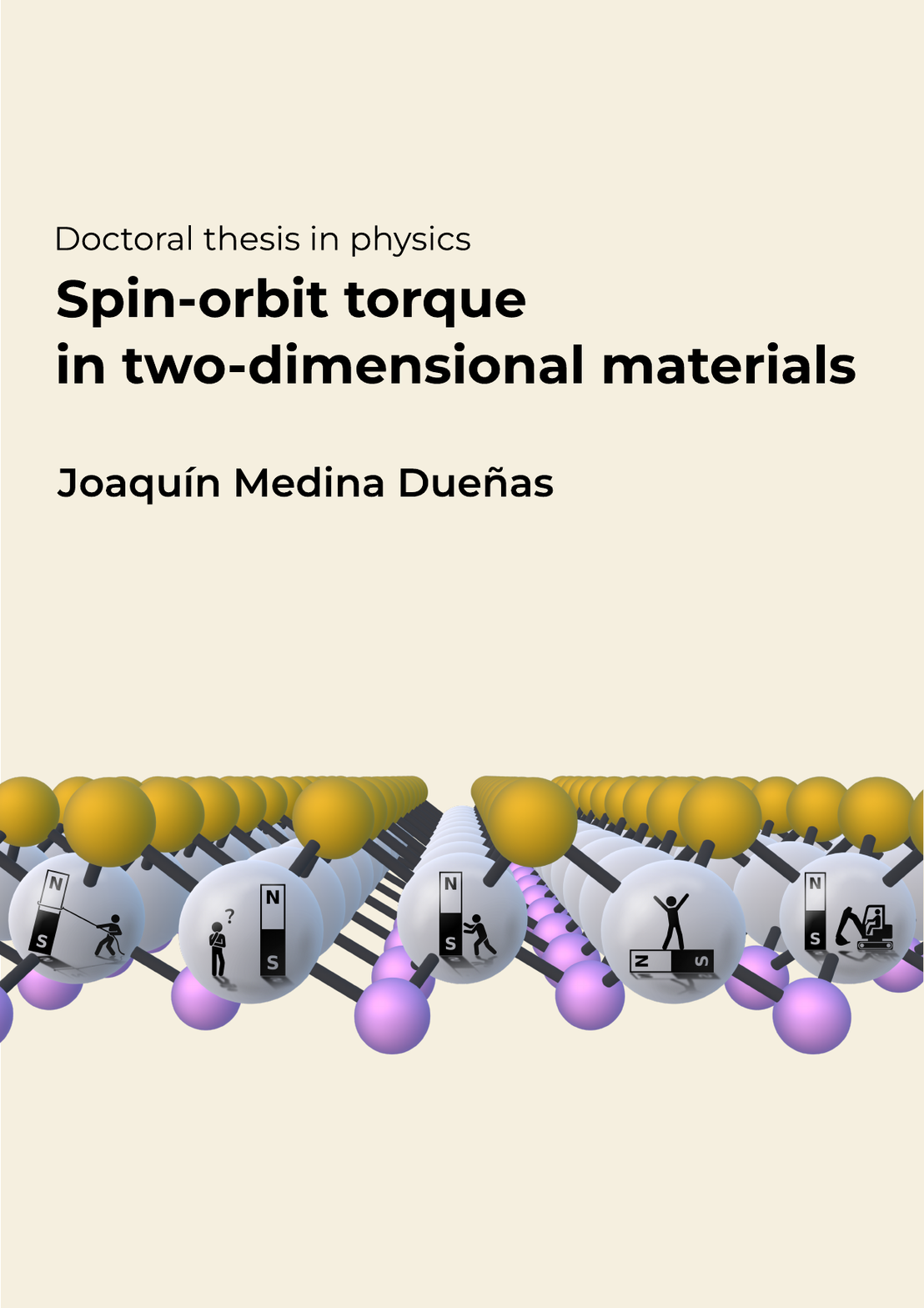}

\frontmatter
\input{cover_page.tex}

\input{dedicatoria.tex}

\clearpage
\vspace*{\fill}
Esta tesis fue financiada por el Ministerio de Ciencias, Innovación y Universidades, del Estado de España, bajo la beca FPI PRE2021-097031.
\clearpage

\input{abstract.tex}

\tableofcontents
\clearpage
\pagenumbering{roman}

\input{agradecimientos.tex}
\input{preface.tex}
\input{abbreviations.tex}
\newpage
\
\newpage
\mainmatter
\input{chap1.tex}
\input{chap2.tex}
\input{chap3.tex}
\input{chap4.tex}
\input{chap5.tex}
\input{chap6.tex}

\clearpage
\input{app.tex}

\clearpage
\addcontentsline{toc}{chapter}{Bibliography}
\bibliographystyle{unsrtnat}
{\small \bibliography{bib}}

\end{document}

%% file: cover_page.tex
\begin{titlepage}

\vspace*{5ex}
{\large Tesi per optar al grau de {\it doctor en física}}

{\Huge\bf Spin-orbit torque in two-dimensional \\ materials}

\vspace{3ex}
{\Large\bf Joaquín Medina Dueñas}

\vspace{5ex}
{\large Facultat de Ciències, Universitat Autònoma de Barcelona}

{\large Institut Català de Nanociència i Nanotecnologia}

\vspace{5ex}
\begin{minipage}[t]{0.19\textwidth}
{{\large\scshape Supervisors}:}
\end{minipage}
\begin{minipage}[t]{0.5\textwidth}
{\large Dr. José H. García \\ 
Prof. Stephan Roche \\ 
Prof. Sergio O. Valenzuela}
\end{minipage}
\hfill

\begin{minipage}[t]{0.19\textwidth}
{{\large \scshape Tutor}:}
\end{minipage}
\begin{minipage}[t]{0.5\textwidth}
{\large Prof. Jordi Sort Viñas}
\end{minipage}
\hfill

\vspace{10ex} \hfill
{Cerdanyola del Vallès, 2026}

\vfill
\begin{minipage}{0.5\textwidth}
    \centering
    \includegraphics[height=2.2cm]{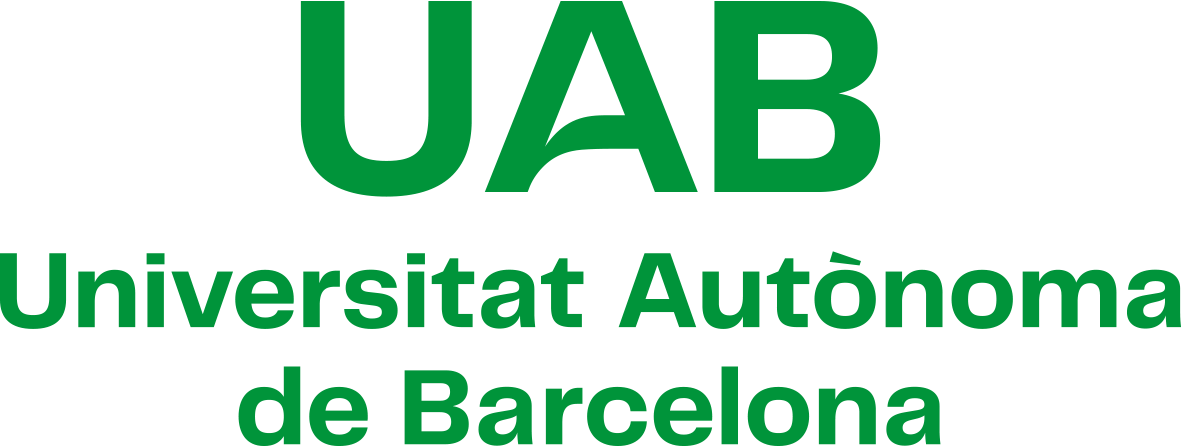}
\end{minipage}
\hfill
\begin{minipage}{0.5\textwidth}
    \centering
    \includegraphics[height=2.2cm]{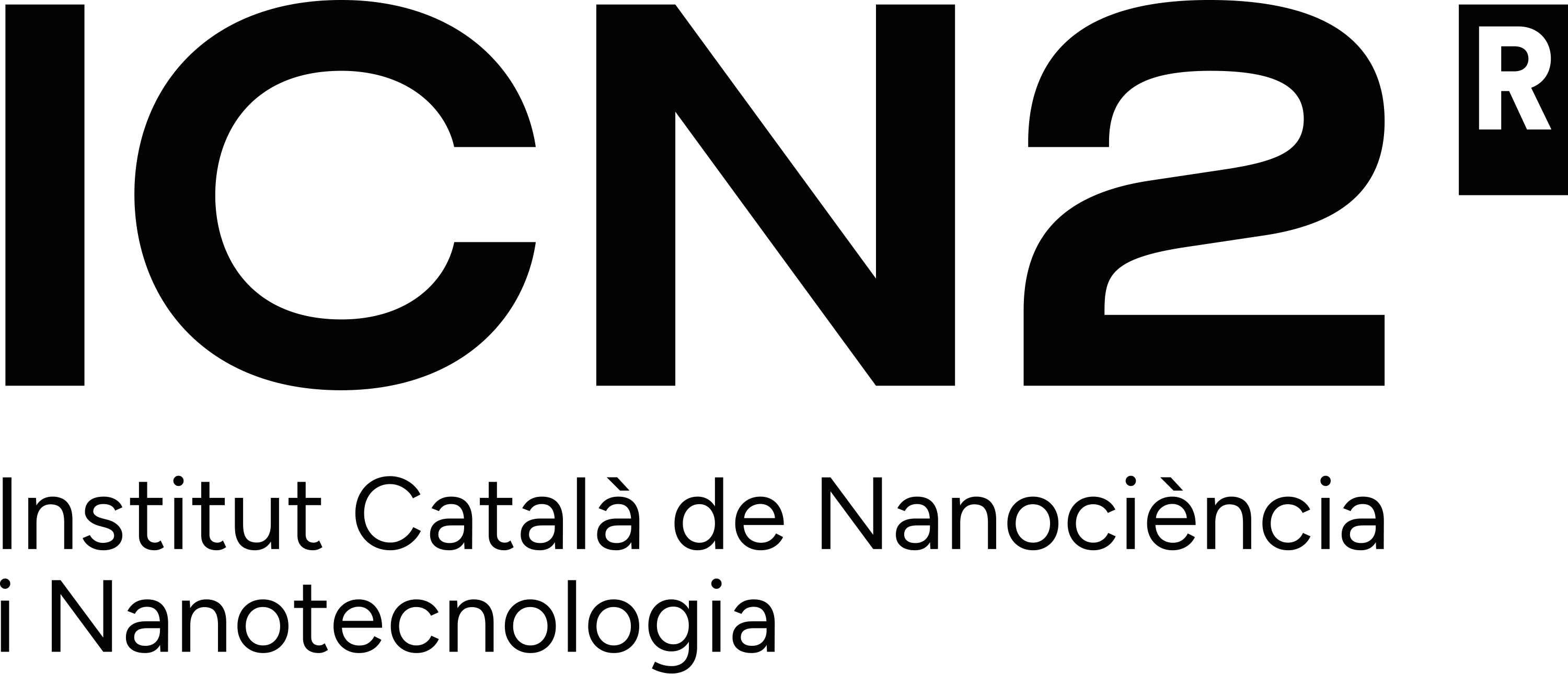}
\end{minipage}


\end{titlepage}

%% file: dedicatoria.tex
\begin{dedicatoria} 
\begin{minipage}{0.5\textwidth}
\raggedleft

Machines and other improvements must serve to ease the work of all and not to enable a few to grow rich at the expense of millions\\ \vspace{0.5cm}
---Vladimir Ilyich Ulyanov, Lenin

\vspace{4cm}
Que las máquinas y otros perfeccionamientos faciliten el trabajo de todos y no sirvan para enriquecer a unos cuantos a costa de millones y millones de hombres del pueblo\\ \vspace{0.5cm}
---Vladímir Ilich Uliánov, Lenin

\end{minipage}
\end{dedicatoria}

%% file: abstract.tex
\chapter*{Abstract}

The field of spintronics uses the electron's spin degree of freedom to manipulate and/or store information, either on its own or assisting conventional electronics. 
A central topic for non-volatile magnetic memory technologies is the electrical control of a magnetic state. The spin-orbit torque (SOT) mechanism accomplishes this purpose by harnessing spin-orbit coupling within an electrically conductive material to generate a current-driven spin source (spin current or spin density), which exerts torque on a magnetic state coupled to it, thereby driving the magnetisation's dynamics. SOT-based magnetic memories promise lower power consumption and a faster writing speed; however, a longstanding challenge is efficiently switching a perpendicular magnetisation, which in conventional setups requires an applied magnetic field. Two-dimensional materials and van der Waals heterostructures offer remarkable possibilities for the SOT mechanism, as spin-orbit, magnetic and symmetry properties of the materials are highly tunable.

This thesis is devoted to the theoretical understanding of the SOT mechanism in two-dimensional systems; both in terms of its microscopic origin, as well as to quantify the SOT performance and propose systems for realising field-free perpendicular magnetisation switching. 

The microscopic mechanisms originating spin-charge interconversion and SOT in graphene-based systems are analysed. An unprecedented spin-charge interconversion efficiency of 100\% via the Rashba-Edelstein effect is predicted, enabled by the interplay between the spin and pseudospin degrees of freedom. Additionally, the coupled spin-pseudospin dynamics accounts for a novel SOT mechanism particular to graphene, characterised by sharp peaks at band inversions. By these means, a finite torque is generated within topological gaps, where a connection between the topological invariant and the SOT response is analytically demonstrated.

Low-symmetry systems are studied with the aim of realising field-free perpendicular magnetisation switching. Two of such systems are considered in this thesis, based on transition metal dichalcogenides (TMDs). The magnetic Janus TMDs CrSTe and CrSeTe, corresponding to reduced-symmetry variations of the room-temperature ferromagnet CrTe\textsubscript{2}, comprise all the necessary characteristics for field-free magnetisation switching on their own. These systems are studied from first principles to obtain their structural, electronic and magnetic properties; from which their SOT response is computed, yielding a competitive switching current amongst van der Waals systems. Bilayer systems composed of a low-symmetry non-magnetic TMD and a high-symmetry ferromagnet are also studied. Here, a crucial role of orbital angular momentum and spin-orbit coupling within the ferromagnet are revealed, which enable a robust field-free switching mechanism.

Overall, in proximitised graphene novel SOT mechanisms are revealed, enabled by the Dirac nature of the system. Additionally, low-symmetry TMD-based systems, including magnetic Janus TMD monolayers and non-magnetic TMD/ferromagnet bilayers, are predicted to realise efficient field-free perpendicular magnetisation switching.

%% file: agradecimientos.tex
\section*{Agradecimientos}
\addcontentsline{toc}{section}{\textit{Agradecimientos}}

Y así llegamos al final de este camino de >4 años que en el que se dio vuelta mi vida por completo. Se me confunde el proceso de la tesis con todo lo demás, y siento ganas de agradecer al mundo entero y a la vida misma.

Empezemos por lo laboral: A mis supervisores José, Stephan y Sergio. En especial a José, por potenciar mi rol para pasar de ser un estudiante a un investigador con autoridad. Debo mencionar también a Luis y Juan. Luis, porque siempre estuviste disponible para tener discusiones y resolver dudas; tu aporte a esta tesis fue prácticamente de un supervisor. Y Juan, gracias por tu valiosísima ayuda, sobre todo en los tiempos de redacción y finalización de la tesis, ya que tu experiencia y visión sobre el tema guiaron este proceso. 

Quiero agradecer a todxs mis amigxs y compañerxs que conocí en el trabajo, con quienes crecimos juntxs atravesando un proceso similar. Gracias a Pedro, Jorge,  Patri, Sara y Jaime, que han estado conmigo prácticamente todo este proceso, y su amistad creció hacia todos los ámbitos de la vida. Mención especial para mi marido Jorge por ser el Baldiri de mi Reixac, y mención especial para mi Patrona.
Gracias a Fede, Chema y Pedro (se repite), quienes ya estaban aquí y me recibieron con brazos abiertos, y su amistad perdura ya habiendo marchado.
Agradezco también la amistad de otrxs compañerxs que se han ido incorporando con el paso del tiempo, Cata, Gaby, Fred, Santiago, Dorye, Mireia, Sara P., Miquel, Aina, Eduardo. 

Agradezco a lxs amigxs que conocí en este lado del mundo por fuera del trabajo, que han sido sustrato para echar raíces. A Ot i Pau, us agraeixo per obrir-me les portes quan tan sols portava una setmana aquí, i per la vostra amistat des de llavors. A Mónica por tu alegría y energía, y a Cristian que vivimos extrañándote, aguyje. Gràcies a Sam, Irena, Marta, Eva i Sami, per fer-me sentir a casa a Sabadell.

Cruzamos el charco. Agradezco a mi familia; José, Claudia y Goyo; que me apoyan en todo, que me hacen sentir que siempre tengo donde volver, y que les hago sentir que siempre tienen donde visitar. A la familia extendida también, con primxs, tíxs, abuelxs, amigxs y todo, por ser un lugar donde volver y por hacerme sentir su cariño a la distancia. Agradezco a mis amigxs de Chile, porque mientras pasa el tiempo la buena onda y el cariño perduran: Nico, Josemi y Javier; Jamo, Gerd, Canta, Aguayo, Almendra y Nuco; Gabo; Consu. Y a Felipe, que terminaste cruzando el charco también, y puta que ha sido bacán tenerte cerca.

Más allá del desfile de nombres, si llegaste a cruzar una sonrisa conmigo en cualquier momento, siéntete aludidx por estos agradecimientos.

Filo con la tesis, es solo una excusa para acordarme a todxs ustedes, les dedico la tesis y sobre todo la celebración.

\cleardoublepage

%% file: preface.tex
\section*{Prefacio}
\addcontentsline{toc}{section}{\textit{Prefacio}}

El contenido de esta tesis ---y de la física o ciencia en general--- puede parecer muy específico y cargado de jerga técnica, generando una percepción en que la física impone una barrera infranqueable que separa a quienes la entienden de quienes no. Quiero contribuir a desmontar esta idea. Vamos a comenzar tendiendo puentes para conectar el pequeño mundo interior de esta tesis con la sociedad fuera de ella. 
En este prefacio comenzaremos desde conceptos físicos básicos ---que probablemente conozcamos de la educación escolar, o de medios de comunicación científica como noticias, videos o libros divulgativos--- para explicar de una manera accesible al público general de qué trata esta tesis, titulada \textit{torque de espín-órbita en materiales bidimensionales}.

Escribo esta sección pensando en mis seres queridos que no tienen una formación específica en física, en estudiantes jóvenes que deseen saber más sobre un tema de investigación activo, y en cualquier persona curiosa que desee saber un poco sobre la investigación científica y por qué dedicamos recursos públicos a desarrollarla.

\subsubsection*{Información binaria y memorias magnéticas}

Los computadores manejan la información en formato binario. Es decir codifican toda la información que requieren; como por ejemplo números, texto, imágenes, etc. en secuencias de ceros y unos, las que luego son leídas, procesadas y escritas. 
Cada dígito, o cada unidad que representa un estado binario cero/uno, se conoce como un bit. Un byte es un conjunto de 8 bits, y por ende, una capacidad de 1 MB (un megabyte) corresponde a 8 millones de bits. Para hacernos una idea, estos 8 millones de bits son capaces de representar un libro de 500 páginas aproximadamente. Los ceros y unos del lenguaje binario no son literalmente el número cero y el número uno, si no que denotan cualquier par de estados diferentes; 
por ejemplo, letra A y letra B, color blanco y color negro (como en un código de barras, o un código QR), agujero o no agujero (como en las tarjetas perforadas de los computadores antiguos), luz encendida o luz apagada (similar a las memorias Flash, que utilizan transistores encendidos/apagados), o incluso peras y manzanas ---podríamos escribir un libro de 500 páginas en 8 millones de peras y manzanas!

Una alternativa comúnmente utilizada para representar la información binaria es la grabación magnética. En ella se utilizan secuencias de imanes de tamaño microscópico (una millonésima parte de un metro) e incluso menor para representar la información ---como en los discos duros, o las cintas de casetes y VHS, entre otros. ¿Cómo es que los imanes representan estados binarios? Los imanes contienen un polo norte y un polo sur, de manera que al aproximar una brújula esta se alinea de sur a norte. Representemos al imán entonces como una flecha que apunta de sur a norte.  Si revertimos la magnetización del imán entonces la flecha tendrá la dirección contraria. En un principio la flecha puede apuntar en cualquier dirección, sin embargo, típicamente la magnetización solo es estable en la dirección vertical. Así pues, los estados binarios corresponden a una flecha hacia arriba o hacia abajo ---cero o uno--- permitiendo codificar información en una secuencia de imanes. Para controlar la dirección de la magnetización se aplica un campo magnético externo que fuerza a la magnetización a alinearse a él, así rotando la magnetización sin la necesidad de rotar mecánicamente el imán.

\subsubsection*{Los electrones y el espín}

Los átomos son la unidad fundamental de la materia, ya que no pueden ser reducidos a unidades más simples mediante reacciones químicas. Aún así, los átomos tienen una estrucura interna. El núcleo atómico contiene más del 99.9\% de la masa del átomo, sin embargo ocupa menos del 0.1\% de su volumen. Está compuesto por protones, de carga eléctrica positiva, y neutrones, sin carga eléctrica. En torno al núcleo habitan los electrones, de carga eléctrica negativa. Acorde a la mecánica cuántica, el comportamiento de los electrones se asemeja más al de las ondas que al de las partículas sólidas, y su movimiento en torno al núcleo puede ser ilustrado de manera similar al movimiento de la superficie del agua en un vaso.

¿Qué es la carga eléctrica? La mejor respuesta que tenemos es que la carga eléctrica simplemente existe; es una propiedad intrínseca de algunas partículas subatómicas, como los electrones y protones. \textit{Los opuestos se atraen} dice el refrán, y sí, es cierto para las cargas eléctricas. Justamente por este motivo los electrones se mantienen en movimiento en torno a un núcleo atómico en vez de extenderse por todo el espacio.

Un átomo aislado contiene la misma cantidad de protones en su núcleo que de electrones en torno a él, de manera de tener una carga eléctrica total igual a cero. Los átomos interactúan entre ellos formando enlaces químicos, en los que un subgrupo de electrones son compartidos entre los núcleos involucrados. 
Los sólidos cristalinos están formados por una estructura ordenada de átomos que se extiende periódicamente por el espacio, unidos mediante enlaces químicos. 
Los electrones de un cristal no están confinados al entorno de un núcleo atómico, si no que pueden propagarse como ondas a través del material. Si bien en equilibrio existe la misma cantidad de ondas propagándose en todas las direcciones; al conectar el cristal a una fuente de voltaje ---como una batería o un enchufe de pared doméstico--- se generan más ondas que viajan desde el polo negativo al polo positivo de la fuente. Esto genera un flujo neto de electrones en esta dirección, formando una corriente eléctrica. 

Los electrones, además de la carga eléctrica intrínseca, también tienen un magnetismo intrínseco que se denomina espín. Así, los electrones también se comportan como pequeños imanes subatómicos. El espín puede tomar dos valores, positivo o negativo a lo largo de una dirección determinada por el material, similar a los bits magneticos ---flecha hacia arriba o flecha hacia abajo. En materiales no magnéticos existen la misma cantidad de electrones con espín positivo y negativo, por lo tanto no se genera una magnetización neta. En cambio, en los imanes permanentes existen más electrones con espín positivo que negativo, generando una magnetización. También, existen materiales que presentan una correlación entre el movimiento de los electrones y su espín; de modo que un electrón que gira en sentido horario tiene un espín negativo, mientras que para el movimiento en sentido contrario el espín es contrario. Esto se conoce como acoplamiento espín-órbita. De esta forma, al generar un flujo de electrones en una determinada dirección, mediante una corriente eléctrica, también se genera un espín neto debido a esta correlación.

\subsubsection{¿Qué es el torque de espín-órbita?}

La grabación magnética de información binaria ha sido ampliamente utilizada en el desarrollo de las tecnologías digitales. Actualmente su principal uso es en discos duros para almacenar datos, en ordenadores, teléfonos celulares, o como almacenamientos externos. Estos están compuestos por discos rígidos recubiertos de un material magnético seccionado en cuadrículas, donde cada elemento de la cuadrícula representa un bit de información. Los discos son rotados mecánicamente para ser leídos o escritos por los respectivos cabezales de lectura o escritura, como si de un tocadiscos se tratase. Recientemente se han desarrollado las memorias RAM magnéticas. Estas memorias estan diseñadas no para almacenar la información a largo plazo, si no para utilizarla activamente. Para esta función la rotación del disco necesaria para la lectura y escritura es demasiado lenta. Ahora requerimos que cada bit, no solo contenga un estado magnético arriba/abajo, si no que también posea de forma intrínseca mecanismos de lectura y escritura. 

El torque de espín-órbita es una tecnología en vías de desarrollo para escribir un bit magnético a partir de una corriente eléctrica y el espín generado por ella. Para esto, en primer lugar se requiere un material que sea conductor eléctrico con acoplamiento de espín-órbita. De esta forma, podremos generar un espín neto a partir de una corriente eléctrica. 
También, se debe tener un material magnético en contacto con el material que transporta la corriente eléctrica, de modo que el imán y el espín interactúen. Ahora es cuando entra el concepto de torque. El torque simplemente se refiere a la fuerza que hace que un objecto gire, como al tirar de una puerta o apretar un tornillo. Aquí, el espín ejerce torque sobre la magnetización del bit para rotarla hacia una dirección paralela al espín.
De esta forma, podemos controlar la dirección del bit magnético simplemente aplicando una corriente eléctrica. El mecanismo de torque de espín-órbita permitiría potencialmente reducir el consumo energético y mejorar la velocidad de las memorias RAM magnéticas.

Esta tesis se dedica a estudiar el mecanismo de torque de espín-órbita en materiales bidimensionales. ¿Y por qué materiales bidimensionales? Estos son materiales que solo se extienden en un plano, con un grosor de tan solo unos cuántos átomos, como la hoja más delgada que te puedas imaginar. Fueron descubiertos en 2004 ---descubrimiento del grafeno, que ganó el premio Nobel posteriormente en 2010--- y desde entonces han atraído gran interés debido a que sus propiedades pueden ser modificadas formando dispositivos estructurados por capas de diferentes materiales, como si estuvieras creando el sandwich que más te apetece. Así, se pueden optimizar las propiedades eléctricas, magneticas y de espín de los dispositivos para mejorar el rendimiento del torque de espín-órbita, contribuyendo al desarrollo de esta tecnología.

\begin{figure}[h!]
    \centering
    \includegraphics[width=\textwidth]{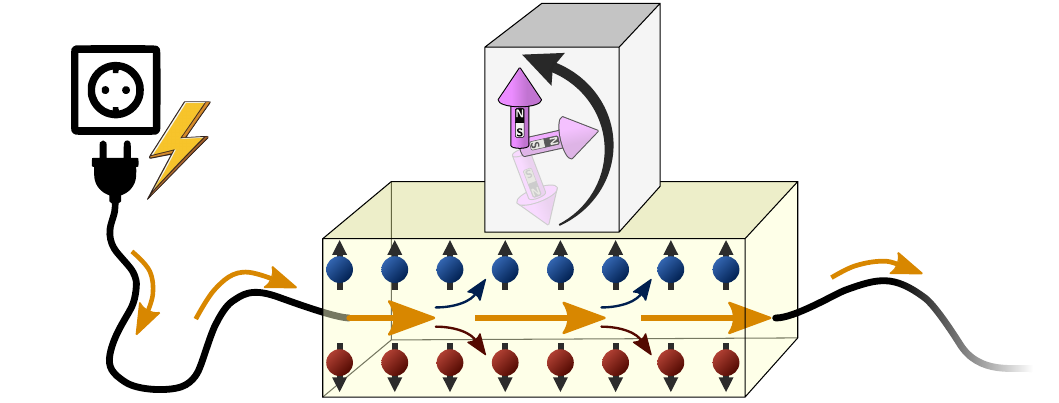}
\end{figure}

%% file: abbreviations.tex
\clearpage
\chapter*{List of abbreviations}
\addcontentsline{toc}{section}{List of abbreviations}

\begingroup
\renewcommand{\arraystretch}{1.3}

\begin{table}[h!]
\centering
\begin{tabular}{rl}
    GMR & giant magnetoresistance \\ 
    SOT & spin-orbit torque \\
    MR & magnetoresistance \\
    SOC & spin-orbit coupling \\
    HDD & hard disk drive \\
    AMR & anisotropic magnetoresistance \\
    OAM & orbital angular momentum \\
    MTJ & magnetic tunnel junction \\
    TMR & tunnelling magnetoresistance \\
    MRAM & magnetic random access memory \\
    RAM & random access memory \\
    STT & spin transfer torque \\
    DL & damping-like \\
    PMA & perpendicular magnetic anisotropy \\
    SCI & spin-charge interconversion \\
    SHE & spin Hall effect \\
    REE & Rashba-Edesltein effect \\
    FL & field-like \\
    TMD & transition metal dichalcogenide \\
    2D & two-dimensional \\
    LLG & Landau-Lifschitz-Gilbert \\
    KPM & kernel polynomial method \\
    2DEG & two-dimensional electron gas \\
    QAHE & quantum anomalous Hall effect \\
    DFT & density functional theory
\end{tabular}
\label{tab:abbreviations}
\end{table}

\endgroup

\vfill

%% file: chap1.tex
\chapter{Introduction}

The giant magnetoresistance (GMR) effect, discovered in 1988 \cite{baibich_giant_1988, binasch_enhanced_1989, nobel_advanced_2007}, opened the path towards high-density information storage in nanomagnetic devices. There, it was found that ferromagnet/metal multilayers suffer a substantial change in resistance according to the relative orientation of the magnets; as explained by the spin-dependent resistance within the magnetic layers and at their interfaces, yielding an overall low and high resistance for the neighbouring magnetic layers parallel and antiparallel, respectively. These high and low resistance configurations may be used to represent binary states, which are read by applying a current through the device. Such understanding set the foundations for the idea of harnessing the electron's spin ---the electron's intrinsic angular momentum degree of freedom--- to read, write, transfer, and/or manipulate information. This idea shapes the field of {\itshape spintronics} \cite{wolf_spintronics_2006, bhatti_spintronics_2017, worledge_spin-transfer_2024}.

To understand the principles behind modern spintronics, it is useful to provide some insight on the basic mechanism behind the GMR. 
Any electronic state, from atomic orbitals in atoms to Bloch waves in crystals, allows for two possible spin configurations. These are commonly referred to as \textit{spin up} and \textit{spin down}, where the spin polarisation of the electron is along the positive or negative direction of a given axis. In a non-magnetic material both spin states are indistinct. Therefore, a flow of electrons, i.e. a charge current, occurs equally through both the spin-up and spin-down channels, generating no net spin flow. On the contrary, in a ferromagnetic material the spin channels are energetically split. The spin states antiparallel to the magnetisation are energetically favourable, and therefore more populated than the parallel ones ---this difference in population is what generates the magnetisation in the first place. The spin channels are thus known as spin majority and spin minority, respectively. For transport, there is an imbalance in the conduction states available in each channel, resulting in a spin-polarised electric current. The spin polarisation of the current depends on the details of the material. In most standard materials, such as Co, the current is polarised along the spin minority direction.
Let's return to the magnetic sandwich: a ferromagnet, a non-magnet, and another ferromagnet; all conducting, and a current traversing it. If both ferromagnets are magnetised parallel to one another, both favour a current with the same spin polarisation, and therefore the current can freely flow between both layers, yielding a low resistance state. On the other hand, in the anti-parallel configuration the spin polarisation of the current is opposite between both ferromagnets. Now, only a small portion of the current passing through the first magnetic layer can enter the second one, yielding a large overall resistance. We here see how these two binary states in the magnetic sandwich emerge as a consequence of the spin-polarised current generated by a ferromagnet, which may be easily read by standard electronic techniques. This showcases the spirit of spintronics: harnessing spin sources for information processing, which can integrate and improve functionalities of standard electronics.

Throughout this introduction we will traverse the rise of spintronics for magnetic memory usages, from hard disk drives to non-volatile memories. It is in this latter context that spin-orbit torque emerges as a relevant mechanism to control a magnetic state. We will then explore in more detail the field of spin-orbit torque (SOT), understanding its physical origin as well as the state-of-the-art of the field and the main challenges  and objectives faced.

\section{Magnetoresistance and the rise of spintronics}

The electrical resistance of a conducting system typically varies when interacting with an external magnetic field or when modifying its magnetic properties. This phenomenon is referred to as the magnetoresistance (MR) effect. There are many mechanisms that can couple electronic transport to magnetism, from electrodynamic Lorentz force to quantum relativistic effects such as spin-orbit coupling (SOC), generating different consequences in the resistance. We may therefore understand the MR as a family of effects, classified according to the physical mechanism involved.

\begin{figure}[b!]
    \centering
    \includegraphics[width=\textwidth]{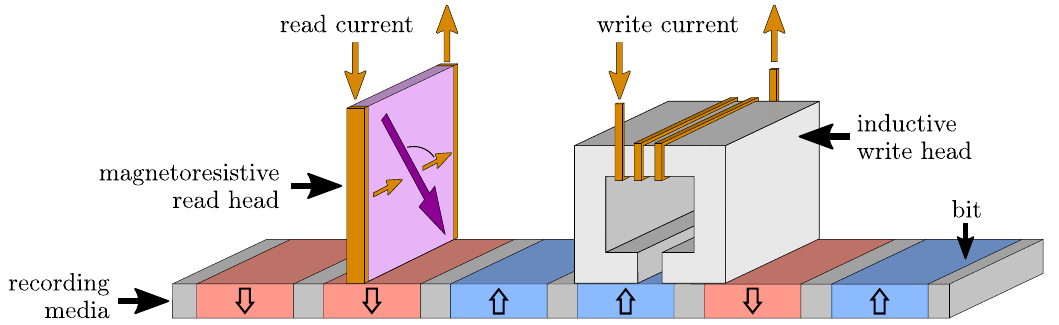}
    \caption{Scheme for HDD magnetic storage; showing the bits written on the magnetic recording media, and the inductive write head and magnetoresistive read head hovering over the media.}
    \label{fig:HDDscheme}
\end{figure}

The link between electrical resistance and magnetisation impulsed the development of MR-based devices for magnetic sensors \cite{fullerton_spintronics_2016}. We are particularly interested in its use ase read-head sensor in hard disk drive (HDD) magnetic storage, as illustrated in Fig. \ref{fig:HDDscheme}. Consider a thin film magnetic media separated into an ordered sequence of regions of up or down magnetisation, of course, all aligned along the media's magnetic easy axis. Each of these regions constitutes a magnetic bit representing binary information. The writing process requires applying a magnetic field focused on the desired bit strong enough to reverse the magnetisation, for which an inductive write head is used. The bits are then read by a magnetic sensor, the read head, which detects the stray magnetic field generated by the bits on the media's surface. Both these devices are mechanically hovered over the media along the bit tracks. Early read heads used electromagnetic induction to generate a current in a coil as the sensor moves along the bit track. Later, the understanding of spin transport properties in solids allowed to improve the read-head sensitivity to read smaller bits,  thereby reducing the device size to the nanoscale by the successive implementation of MR-based read heads.

\begin{figure}[b!]
    \centering
    \includegraphics[width=\textwidth]{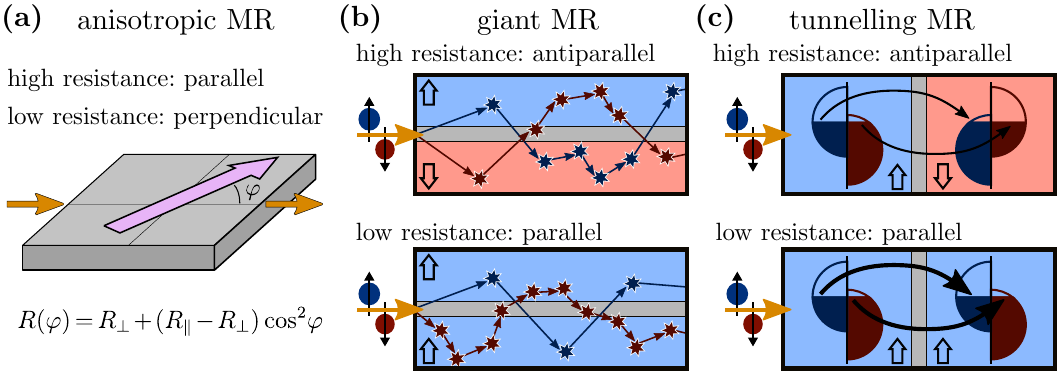}
    \caption{Depiction of MR effects. (a) Anisotropic MR: The resistance is a function of the angle between the applied current (gold arrow) and the magnetisation (pink arrow). (b) Giant MR: Depiction of the electron's spin-dependent trajectories and scattering. In the antiparallel configuration both spin channels encounter high resistance, while in the parallel configuration one spin channel encounters low resistance. (c) Tunnelling MR: Depiction of the spin-polarised density of states in each media and transmission through the spacer, dependent on the spin polarisation of the magnetic layers. The parallel and antiparallel configurations yield good and poor matching of the spin polarisations, therefore low and high resistance respectively. In panels (b) and (c) the ferromagnetic media are shaded in blue or red according to the magnetisation direction, and the spacer is shaded in gray. The injected flow of electrons (yellow arrow) includes both spin up (dark blue) and spin down (dark red) electrons.}
    \label{fig:AMR-GMR-TMR}
\end{figure}

The MR effect dates back to the mid-nineteenth century, long before the development of spintronic technologies and even the concept spin, with research on the conducting properties of ferromagnetic materials Fe and Ni \cite{thomson_XIX_1857}. It was found that the resistance of a metallic ferromagnet varies according to the relative direction between the current and the magnetisation, with the maximum and minimum resistances occurring in the parallel and perpendicular configurations respectively, as illustrated in Fig. \ref{fig:AMR-GMR-TMR}-(a). This effect is now known as the anisotropic MR (AMR). Though the crystal structure is isotropic, typically of cubic symmetry, SOC ---which couples the electron's spin and orbital angular momentum (OAM) degrees of freedom--- generates an anisotropic mixing of the atomic orbitals, resulting in an anisotropic scattering rate for electrons moving parallel or perpendicular to the spin polarisation \cite{thomas_on_1969}. While the contacts may be set to vary the current direction, it is more convenient to rotate the magnetisation by applying an external magnetic field. Upon rotating the magnetisation the resistance takes the form $R(\varphi) = R_\perp + (R_\parallel - R_\perp) \,\text{cos}^2\varphi$, with $\varphi$ the angle between the current and the magnetisation. 
The effect is quantified by the ratio between the resistance variation and a reference value, which we choose as the minimum value. In conventional transition metal ferromagnets the resistance minimum and maximum are in the perpendicular and parallel configurations respectively, yielding the AMR ratio $(R_\parallel - R_\perp) / R_\perp \times 100\%$.

In bulk transition metal ferromagnets the AMR ratio is typically of a few percent, while an appreciable resistance change is already observed within the $10 \,\text{Oe}$ field range. These characteristics motivated the development of AMR-based magnetic sensors \cite{thompson_thin_1975, bajorek_an_1975}. An AMR read head consists of a thin conductive magnetic material, for which permalloy (Ni\textsubscript{0.8}Fe\textsubscript{0.2}) is the material of choice \cite{berger_magnetoresistance_1968}, patterned into a resistance and connected to a current, such that the magnetic field is detected by the resistance change it generates in the MR element. Note that, because of the $\text{cos}^2\varphi$ dependence of the AMR effect, the AMR cannot directly detect the up or down orientation of the bit, but it detects the transition between oppositely oriented bits. The enhanced sensitivity of the AMR read head, as compared to its inductive predecessor, allowed to read smaller bits, reducing the bit size to the $\sim 100 \,\text{nm}$ scale. The physical limitations of the AMR read head were reached as the thickness of the MR element became comparable to the electron mean free path, thus entering the thin film regime, where surface scattering becomes dominant over the AMR bulk scattering mechanism \cite{kateb_thickness-dependent_2017}. 

The GMR effect is characteristic of layered magnetic structures, where the resistance variation is generated by the relative magnetisation direction between the different layers \cite{hartmann_magnetic_2000}. It is mainly explained by spin dependent scattering both within the magnetic layers and at the non-magnet/magnet interfaces, where spin down transmission is favoured, while the spin up electrons suffer stronger scattering, as depicted in Fig. \ref{fig:AMR-GMR-TMR}-(b). Each magnetic layer transmits a preferred spin state according to its magnetisation direction, lowering the resistance when all layers align. Early experiments were performed applying an in-plane current in magnetic multilayers, consisting of a sequence of thin ferromagnetic layers intercalated with non-ferromagnetic metallic spacers, where the magnetic layers are coupled antiferromagnetically \cite{baibich_giant_1988,binasch_enhanced_1989,parkin_giant_1991}. The resistance is highest at zero field, in the antiparallel configuration, and is reduced by applying an external magnetic field which forces the layers to align, until saturating to the parallel configuration. The GMR is quantified by the ratio $(R_\text{AP} - R_\text{P}) / R_\text{P} \times 100\%$, with $R_\text{P}$ and $R_\text{AP}$ the resistance in the parallel and antiparallel configurations. The MR in these multilayer systems is in general found to increase with the number of layers; however, this comes at the expense of requiring a higher magnetic field to overcome the antiferromagnetic interaction. At room temperature simple trilayer systems exhibit a GMR ratio no larger than a few percent with a saturation field of the order of $\sim 100 \,\text{Oe}$, while in larger multilayer devices the GMR ratio can scale up to 65\%, but saturates at $\sim 10 \,\text{kOe}$ \cite{binasch_enhanced_1989, parkin_giant_1991}.

The low sensitivity of antiferromagnetically-coupled magnetic multilayers to small magnetic fields hindered the technological impact of the GMR effect. This problem was greatly overcome by introducing the spin valve: a decoupled magnetic sandwich, consisting of a fixed magnetic layer on one side and a free magnetic layer on the other side, separated by a non-magnetic metal \cite{dieny_giant_1994, monsma_spin-valve_1998}. The magnetic layers are of high and low coercivity respectively, with the non-magnetic spacer designed to minimise the exchange interaction between them. The fixed layer is commonly pinned by an adjacent bulk or synthetic antiferromagnet. The free layer, on the other hand, remains a soft ferromagnet of a simple single or double (ferromagnetically coupled) layer structure. The key feature of the spin valve is the decoupling between the fixed and free magnetic layers, allowing for the system to respond to smaller fields. The saturation magnetic field was decreased below $20 \,\text{Oe}$, while still exhibiting an MR of 1--10\% at room temperature \cite{dieny_magnetotransport_1991,dieny_giant_1994, swagten_enhanced_1996}. Additionally, the decoupled structure allowed to orient the magnetic easy axes perpendicular to one another, enabling a linear response to small magnetic fields, as opposed to the quadratic response in the collinear configuration, thereby increasing the device sensibility. With this, the GMR effect was able to operate within the field intensity required for HDD read heads, of only a few Oe \cite{djamal_development_2012}. 

The ever-decreasing system size eventually reached the limits of the in-plane current spin valve \cite{fullerton_spintronics_2016}. As the lateral dimensions approached $\sim\! 100 \,\text{nm}$ MR-insensitive damaged regions at the sensor edges generated during patterning could occupy a larger part of the sensor and reduce the MR signal \cite{katine_patterning_2003}. Also, the additional layers, such as magnetic shields to reduce the intervention from stray magnetic fields, or insulating layers to electrically isolate the spin valve, could no longer be accommodated along with the spin valve itself within the required device thickness, of about only $50 \,\text{nm}$. These limitations could in principle be overcome by using a perpendicular current geometry, where the magnetic layers are contacted by the leads \cite{gijs_perpendicular_1997,monsma_spin-valve_1998}. In this geometry the current shunting through the damaged edge regions is reduced, while the extra insulating top and bottom layers are no longer required as the magnetic shields serve as contacts. However, the implementation of a perpendicular-current spin valve proved to be very challenging due to the small resistance occurring in a nanometre-length metallic device, amongst other aspects.

A magnetic tunnel junction (MTJ) is geometrically similar to the perpendicular current spin valve, with the difference that the spacer between the fixed and free magnetic layers is now an insulator or a semiconductor, which generates a tunnelling barrier for transport through the device \cite{jiang_tunneling_2023,zhang_theory_2026}. The MR here observed is called the tunnelling MR (TMR), where, also similar to the GMR, the low and high resistance states occur in the parallel and antiparallel configurations respectively, as shown in Fig. \ref{fig:AMR-GMR-TMR}-(c). Early understanding of this phenomena only considered the amount of spin up and spin down states at the Fermi surface on both sides of the tunnelling barrier, based on which the amount of spin-conserving tunnelling transitions were counted \cite{julliere_tunnelling_1975,slonczewski_conductance_1989}. By these means, in the parallel configuration both Fermi surfaces have the same spin polarisation, resulting in a large amount of transmission channels through the barrier; whereas in the antiparallel configuration the Fermi surfaces present opposite spin polarisation, yielding fewer transitions. This approach, however, fails to consider quantum coherence effects occurring throughout the tunnelling process. It was later shown that the interface plays a fundamental role, as a commensurate interface preserves the wave coherence parallel to the plane, while a sharp and homogeneous interface reduces incoherent scattering. These considerations promote the role of wave function matching between the magnetic layers, increasing the TMR ratio \cite{mavropoulos_complex_2000, mathon_theory_2001}.

The TMR was actually first realised before the GMR, in 1975 \cite{julliere_tunnelling_1975}; however it was not observed at room temperature until two decades later, thanks to the use of amorphous aluminium oxide tunnelling barriers with sharp interfaces \cite{miyazaki_giant_1995,moodera_large_1995}. Subsequently, the adoption of the crystalline MgO barrier along with the choice of highly commensurate CoFe/MgO and CoFeB/MgO interfaces improved the TMR ratio from $\sim$10\% to over 200\%, making it readily available for technological prospects, decades after its first observation \cite{djayaprawira_230_2005}. TMR read heads have scaled down to $\sim 35 \,\text{nm}$ in all directions, where the MgO tunnelling barriers can be as thin as $0.8 \,\text{nm}$ \cite{fullerton_spintronics_2016,jiang_tunneling_2023}.

The storage density has increased in four orders of magnitude since the first implemented AMR read head in 1991 \cite{fullerton_spintronics_2016}. In turn, the bit size has shrunken from roughly $900 \times 900 \,\text{nm}^2$ down to $15 \times 60 \,\text{nm}^2$, requiring at each step a deeper understanding of nanoscale physics, spin transport in solids, and magnetism. At that time, only 1\% of the total data was digitally stored, whereas now ---well, I don't think I need to explain to you just how fundamental it is for modern society. Overall, the rise of magnetic HDDs showcases the immense impact magnetic and spintronic technologies have had to shape current technology and even society ---whether this is a good thing, I leave it to the reader.

\section{Magnetic random access memory: an overview}

While in HDDs spintronic technologies are merely used as a reading tool for magnetic bits which are recorded by induction fields; the advances in MR-based magnetic sensors allow for a much more ambitious proposal. The MTJ, as well as the spin valve, marks a conceptual difference with respect to an AMR-based device, as the fixed reference layer makes the device sensitive to the up-down state of the free magnetisation. Furthermore, in an MTJ both the high and low resistance states are stable at zero-field, as opposed to the antiferromagnetically coupled multilayer setup. These characteristics envision the possibility of using the MTJ as a magnetic bit itself, which contains an inherent reading mechanism by the TMR effect. These MTJ bits constitute the building block for a magnetic random access memory (MRAM).
\cite{wolf_spintronics_2006, bhatti_spintronics_2017, worledge_spin-transfer_2024, zhu_magnetoresistive_2008}

\begin{figure}[b!]
    \centering
    \includegraphics[width=\textwidth]{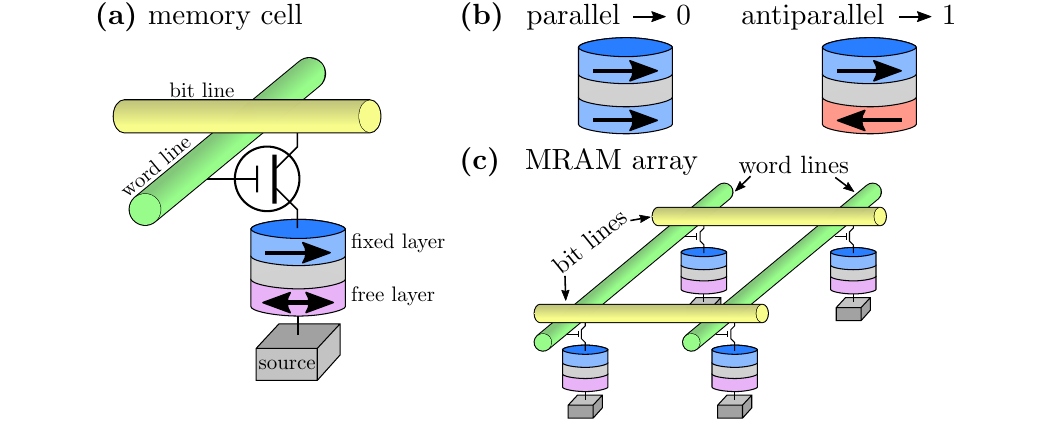}
    \caption{Scheme of an MRAM. (a) The memory cell, composed of the MTJ, transistor, and the bit, word and source lines. (b) Information storage, where the parallel and antiparallel MTJ configurations represent binary information. (c) Scheme of the MRAM, composed of an array of memory cells.}
    \label{fig:MRAMscheme}
\end{figure}

A random access memory (RAM) is a memory unit used for operation purposes, rather than long-term storage, as it is characterised by rapid access to all bits of information due to its non-sequential ordering. The basic memory cell therefore not only contains a bit storing information, but also reading and writing mechanisms attached to it. The appeal of MTJs to this purpose is evident at this point, as the reading and storing mechanisms are deeply intertwined by the TMR effect. An MRAM is composed of memory cells, with each cell containing an MTJ and an access transistor, arranged on an $x$-$y$ grid formed by conducting wires ---called the word and bit lines--- which allow to select the memory cell at the desired intersection, along with a source line which may run along any direction. A scheme of an MRAM is depicted in Fig. \ref{fig:MRAMscheme}. Information is stored in the magnetisation direction of the free layer of the MTJ, where the binary states are represented as the parallel and antiparallel configurations with respect to the fixed magnetic layer. While the fixed layer is intended to remain fixed ---redundancy intended--- during operation, the free layer must be free enough as to be switched during the writing process, but not so free as to be unstable, thus ensuring information storage. Inherent to the structure of the magnetic bit, the TMR is used as the reading mechanism. Mastering of the MTJ fabrication solved the tasks on how to efficiently read and store information, where spin physics play an active role. On the other hand, the writing mechanism remains of central interest to MRAM-related research and development, and constitutes the main defining characteristic for the different types of MRAM.


\subsection{Field-based writing}
\label{sec:field-based-writing}

The first developed MRAMs made use of spin-transport phenomena to store and read information in the MTJ, while the writing mechanism remounted to an applied Oersted magnetic field \cite{tehrani_magnetoresistive_2003,zhu_magnetoresistive_2008}. The basic principle is as follows: Consider an MTJ with an in-plane easy axis, mounted on a conducting wire which transports current within the layer's plane, and perpendicular to the easy axis. The current generates a magnetic field which wraps around the wire, known as the Oersted field, and thereby applies a magnetic field on the MTJ along the easy axis direction. The current magnitude is such that the Oersted field overcomes the coercivity of the free layer, but not that of the fixed layer. By these means, applying a current through the adjacent wire acts as the writing mechanism, where the direction of the current controls the final state of the free layer.

\begin{figure}[t!]
    \centering
    \includegraphics[width=\textwidth]{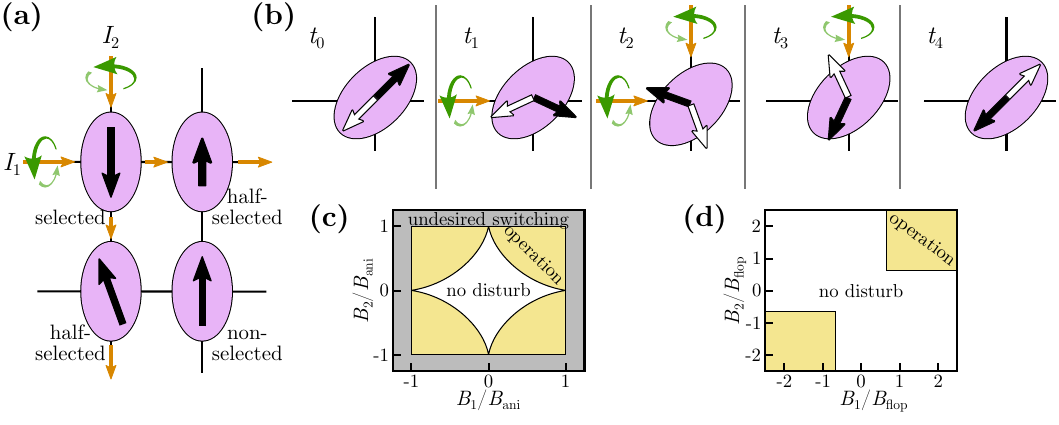}
    \caption{Field-based switching mechanisms. (a) Astroid switching of free single-layer. The selected bit is reversed to the down configuration. The half-selected bit down wire $I_2$ tilts from up direction, while the one down $I_1$ looses stability. The non-selected bit remains in the equilibrium up configuration. (b) Toggle switching of free antiferromagnetic bilayer, showing 5 representative stages of the switching dynamics. In panels (a) and (b) the applied current and their respective Oersted field are shown by gold and green arrows, respectively. The free layer is shown in pink ellipses, with the magnetic easy axis along the ellipse major axis. (c, d) Threshold switching curves as a function of the Oersted field and operation window for astroid and toggle designs, respectively.}
    \label{fig:astroid-toggle}
\end{figure}

In an MRAM array the memory cells are arranged on a grid, as shown in Fig. \ref{fig:MRAMscheme}-(c). The Oersted field generated by a current therefore affects not one, but all the MTJs down the wire. To selectively write on the target MTJ the main writing current is reduced so the Oersted field is smaller than the coercivity, while an auxiliary current is applied through the perpendicular wire such that only the sum of both fields switches the magnetisation, thereby selecting the MTJ at the intersection, as shown in Fig. \ref{fig:astroid-toggle}-(a). The MTJs down the wires ---in principle--- remain in their initial up or down configuration; however their state is perturbed from equilibrium. This design is known as the \textit{astroid} design, due to the shape of the threshold switching fields, shown in Fig. \ref{fig:astroid-toggle}-(c). Here, the points inside the white astroid do not achieve any switching, and the points within the outer gray region switch all the bits down the wire, as calculated from the Stoner-Wohlfarth model. The operation window, where only the desired bit is switched, corresponds to the remaining yellow area between the astroid and the square. Real devices, however, present a large switching field variation from one bit to another, reducing the operation window and generating a large writing error due to the half-selected bits down the wires, impeding a reliable implementation of this design.

An improved field-based switching MRAM design was implemented by replacing the free magnetic layer by an antiferromagnetically coupled bilayer, while setting the in-plane easy axis to the diagonal $\hat{\bm{x}} + \hat{\bm{y}}$ direction, in what is known as the \textit{toggle} design \cite{durlam_toggle_2007, zhu_magnetoresistive_2008}. In this design, the TMR effect is determined by the orientation of the layer closest to the tunnelling barrier, and therefore switching is obtained by a 180$^{\circ}$ rotation of the bilayer. To rotate an antiferromagnetically coupled bilayer one may apply a magnetic field perpendicular to the magnetisations, tilting the magnetisations from the fully antiparallel to a scissor shaped configuration centred about the field direction, and then rotate the external field. This is implemented in the MRAM by dephasing the $x$ and $y$ current pulses, such that the applied field transitions from $-\hat{\bm{y}}$ (current along $+\hat{\bm{x}}$), to $-\hat{\bm{x}} - \hat{\bm{y}}$ (current along both $\hat{\bm{x}}$ and $-\hat{\bm{y}}$), and finally to $-\hat{\bm{x}}$ (current along $-\hat{\bm{y}}$). The switching process is illustrated in Fig. \ref{fig:astroid-toggle}-(b). In the stable configurations the magnetisations have opposite orientations along the easy axis. During the switching process, when both currents are on, the bilayer transitions to the magnetisation flop configuration, where the scissor shape is aligned with the easy axis, such that both magnetisations have a finite component of the same sign along the easy axis, as shown in the central panel of Fig. \ref{fig:astroid-toggle}-(b) \cite{worledge_spin_2004}. The flop transition now ensures the stability of the half-selected bits as they remain in the antiferromagnetic configuration, improving the operation window, as shown in Fig. \ref{fig:astroid-toggle}-(d). These characteristics allowed to develop the first commercially available MRAM based on the toggle design, of 4 Mb capacity \cite{engel_a-4-Mb_2005}. However, the design is severely limited by its scaling properties; as the dipole field of the magnetic layers, and therefore their antiferromagnetic coupling, increases upon reducing the MTJ cross section ---granted the volume is preserved to maintain thermal stability--- requiring ever increasing switching currents \cite{kim_reduction_2006, zhu_magnetoresistive_2008}.

\subsection{The spin transfer torque mechanism}
\label{sec:STTmechanism}

The TMR effect, as well as the GMR effect, can be intuitively understood in terms of the transmission of electrons into a ferromagnet, where the electrons suffer stronger scattering insofar the direction of their magnetic moments differs from that of the magnetisation. 
Along with the modification of the electric resistance due to the magnetisation, conservation laws require that the loss of angular momentum of the propagating electrons be absorbed by the magnetic media, thereby also modifying the magnetisation.
The electric current applied through the MTJ therefore transfers angular momentum from one magnetic layer to the other, generating an electrically driven method to control the magnetisations. This effect, where a spin-polarised current injected into a ferromagnet exerts a torque on its magnetisation, is the spin transfer torque (STT) mechanism. 
\cite{worledge_spin-transfer_2024, apalkov_spin-transfer_2013}

\begin{figure}[t!]
    \centering
    \includegraphics[width=\textwidth]{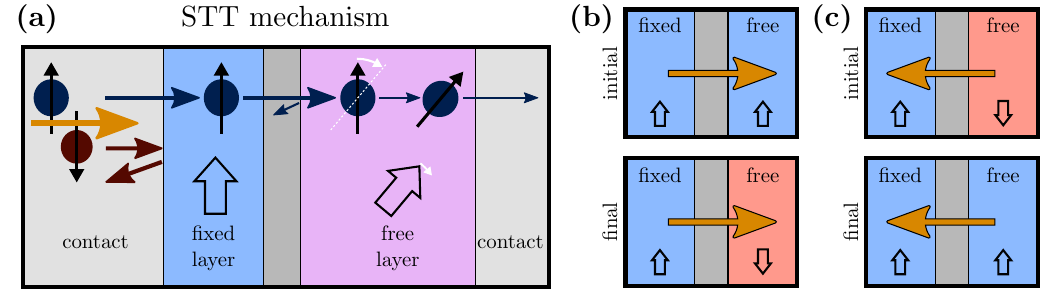}
    \caption{The STT mechanism. (a) Depiction of the STT mechanism in a perpendicular-current spin valve, or MTJ. The first magnetic layer (fixed) spin polarises the incident flow of electrons. The second magnetic layer (free) absorbs the spin magnetic moment perpendicular to its magnetisation, rotating along with the spin polarisation of the current, represented in white arrows ---the spin magnetic moment is antiparallel to the spin polarisation. (b, c) An electron flow applied from fixed to free (from free to fixed) magnetic layers switches the MTJ to the antiparallel (parallel) configuration.}
    \label{fig:STTscheme}
\end{figure}

The essence of the STT mechanism is as follows. We consider an MTJ or a perpendicular-current spin valve, where the electrons pass sequentially through the two magnetic layers, with respective magnetisation directions $\hat{\bm{m}}_1$ and $\hat{\bm{m}}_2$. The electron flow ---anti-parallel to the corresponding electric current--- emerging from the first layer is spin polarised along $\hat{\bm{m}}_1$, and is then injected to the second layer, which polarises the electron flow along $\hat{\bm{m}}_2$. By conservation of angular momentum, the variation in the spin of the conducting electrons must have been transferred to the magnetic state. The magnetisation $\hat{\bm{m}}_2$ is ultimately driven to a position aligned antiparallel to the injected spin. This process is illustrated in Fig. \ref{fig:STTscheme}-(a). The resulting dynamics resembles that of the magnetic damping, in the sense that it stabilises the magnetisation along a given direction. This form of torque is therefore commonly labelled \textit{damping-like} (DL) torque.

In a proper MTJ one of the magnetic layers is fixed, while the other is relatively free. Considering an initial parallel state, applying an electron flow from the fixed to the free layer spin polarises the electron flow along $\hat{\bm{m}}_\text{fixed}$, and therefore the STT mechanism switches the MTJ to the antiparallel state, as shown in Fig. \ref{fig:STTscheme}-(b). To switch the system to the parallel state the current is reversed, such that the electrons first traverse the free layer and then impact on the fixed layer. The electron flow reflected on the fixed layer is polarised along $-\hat{\bm{m}}_\text{fixed}$, and the MTJ is switched to the parallel state, which is shown in Fig. \ref{fig:STTscheme}-(c). The free layer also exerts a torque on the fixed layer via the initially transmitted current ---as it also does for the opposite current direction by means of the reflected current--- however, the fixed layer is pinned and its direction and remains unaffected.

The STT mechanism dates back to 1988 ---long before the need for a scalable MRAM writing method--- when it was theoretically predicted that applying a voltage through an MTJ would induce a dissipative coupling between the magnetic layers \cite{slonczewski_conductance_1989}. The effect, however, received limited attention due to the small current density through the tunnelling barrier, and the prevalence of the equilibrium exchange coupling. Later on, STT was predicted and demonstrated to excite magnetic multilayers with metallic spacers, thanks to the larger current density involved \cite{slonczewski_current-driven_1996, berger_emission_1996, tsoi_excitation_1998, myers_current-induced_1999,katine_current-driven_2000}. It was in this context that it gained interest as an electrical method to control the magnetisation. 
However, the competition between the STT response and the precession about the Oersted magnetic field winding about the current supposed a limiting factor in terms of the device dimensions; where the STT mechanism was predicted to dominate only for small cross sections, of diameter $\sim 100 \,\text{nm}$ or smaller \cite{slonczewski_current-driven_1996, computer_slonczewski_2017}. 
With such dimensional constraints along with the low resistance of the device, the perpendicular current spin valve resulted unfeasible for technological applications.
Advances in the MTJ fabrication allowed to reach the relatively high current density within a nanoscale cross section, as required for STT switching ($\sim 10^7 \,\text{A/cm}^2$); while maintaining an acceptable reliability in terms of the dielectric breakdown and degradation of the tunnel barrier nanoscale cross section. 
With this, electrical control of the MTJ by the STT mechanism was demonstrated, opening the path for STT-MRAM technologies \cite{huai_observation_2004, fuchs_spin-transfer_2004, hosomi_a-novel_2005, nakayama_spin_2008, worledge_switching_2010}.

The reading and writing operations in an STT-MRAM both occur by applying a current in the desired memory cell, selected by exciting the appropriate word and bit lines in the crossed $x$-$y$ grid, and primarily differ in the magnitude of the current. For a small current the STT is small and the bit remains in its initial state, which is read by the TMR; while for large current the STT destabilises the initial configuration and switches the magnetisation. While initial advances in the field were based on in-plane magnetic anisotropy systems, a perpendicular magnetic anisotropy (PMA) offers important advantages for efficient switching and device scaling. 
A PMA MTJ presents an out-of-plane easy axis anisotropy, which determines the stability both against thermal fluctuations and for STT driving; whereas in an in-plane MTJ the STT driving must overcome both the in-plane easy axis anisotropy (which determines thermal stability), as well as an easy plane anisotropy, which is commonly orders of magnitude larger. Thus, for the same bit stability, PMA switching requires a smaller current \cite{sun_spin-current_2000}.
Furthermore, the use of PMA MTJs yields larger packing densities and smaller writing error \cite{worledge_spin-transfer_2024}.
A PMA MTJ based on the highly commensurate CoFeB/MgO interface ---the MTJ materials of choice--- was stabilised by reducing the magnetic layers' thickness to $\sim 1 \,\text{nm}$, where the interfacial perpendicular magnetic anisotropy dominates over the easy plane magnetic shape anisotropy \cite{ikeda_a-perpendicular-anisotropy_2010, dieny_perpendicular_2017}. STT switching was also demonstrated in the system, with a writing current density of $1$--$4\!\times\! 10^{6} \,\text{A}/\text{cm}^2$ \cite{ikeda_a-perpendicular-anisotropy_2010, worledge_spin_2011}. Additionally, a proof of concept MRAM array based on the PMA CoFeB/MgO MTJ was demonstrated, exhibiting reliable writing and reading performance \cite{worledge_switching_2010}, clearing the path towards technological applications. 

Developments on the STT mechanism progressed from fundamental research to commercial technology manufacturing \cite{worledge_spin-transfer_2024,apalkov_spin-transfer_2013,choe_recent_2023}. The first STT MRAM product became available in 2017, as a stand alone memory \cite{chandler_everspin_2016, slaughter_technology_2016, aggarwal_demonstration_2019}; while it is being adopted as an embedded non-volatile memory since 2019 \cite{lee_embedded_2018, song_demonstration_2018}. In the latter application STT MRAM has and most likely will continue to generate the most impact, as the memory non-volatility is many times a determining factor, with MRAM outperforming the standard electronic-based Flash memory in many aspects, most importantly, power consumption. 
One of the main limiting factors for STT MRAM is endurance, an issue which is directly traced back to the STT physics. The STT mechanism in an MTJ relies on applying a tunnelling current through an insulating barrier, where the current must be large enough to overcome the bit's stabilisation mechanisms. As a result, the MTJ degrades through operation cycles, eventually leading to the breakdown of the tunnelling barrier.
While on the technological front STT continues to progress and redefine the state of the art, research efforts are anticipating the limitations of the STT mechanism and developing alternatives. Amongst these alternatives, the SOT mechanism is particularly attractive as it allows the writing current to bypass the tunnelling barrier.

\section{The spin-orbit torque mechanism}

Driving the magnetisation by a current-driven spin source has proven to be an effective writing method for MRAMs. The question now lies on how to efficiently generate the driving spin. In the STT mechanism the equilibrium spin imbalance within a ferromagnet is harnessed to spin-polarise a traversing current ---granted, of course, the ferromagnet is conducting--- thereby generating an electrically driven spin source. Alternatively, in a non-magnetic material without inversion symmetry, SOC ---the coupling between the electron's spin and OAM--- generates a momentum-dependent splitting of the spin components, both in terms of the energy splitting and the quantisation axis direction. While in equilibrium there are the same amount of right and left moving states, and therefore there is no spin imbalance, an applied current breaks the balance and generates a current-driven spin source. The SOT mechanism harnesses the non-equilibrium spin source generated from SOC to control a magnetic state \cite{manchon_current-induced_2019,gambardella_current-induced_2011, oboril_evaluation_2015, shao_roadmap_2021}. 

\begin{figure}[t!]
    \centering
    \includegraphics[width=\textwidth]{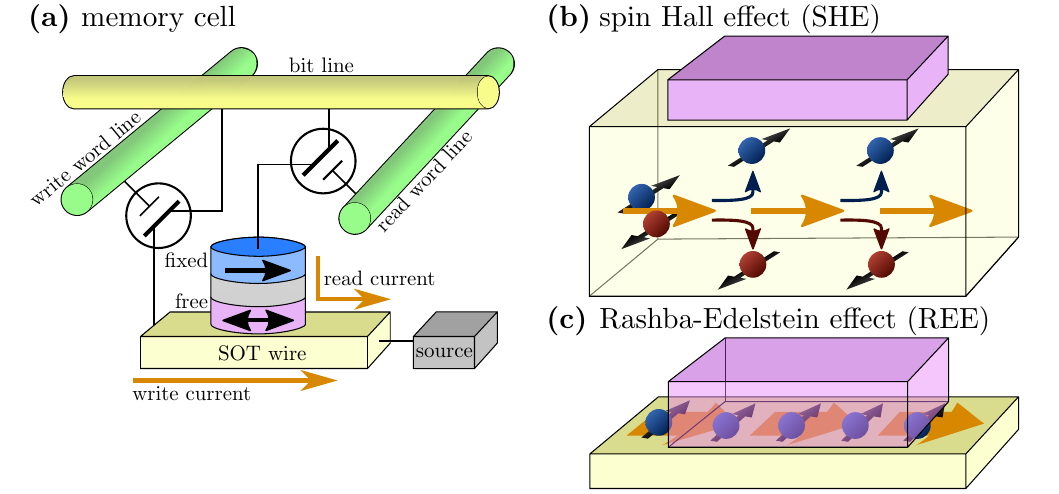}
    \caption{The SOT mechanism. (a) The memory cell, with the MTJ's free magnetic layer interfaced with the SOT wire with strong SOC. The read and write currents are decoupled, requiring an additional word line and transistor. The write current is parallel to the SOT-wire/free-layer interface. (b) Depiction of the SHE, generating a pure spin current perpendicular to the applied electric current, with spin polarisation perpendicular to the movement plane. The spin current is injected to the free magnetic layer (c) Depiction of the REE, where an in-plane spin density perpendicular to the applied electric current is generated at the interface of the strong SOC wire.}
    \label{fig:SOT-SCI}
\end{figure}

Finally, we have arrived to the main topic of this thesis. 
The topic has received widespread attention and holds major prospects for the next generation of MRAM technologies; offering potential advantages with respect to the state-of-the-art STT MRAM, regarding power consumption, operation speed, and device durability. A scheme of an SOT MRAM memory cell is depicted in Fig. \ref{fig:SOT-SCI}-(a). Other prospects include nano-oscillators, and neuromorphic computing, to name a few. 
The field, however, remains in development and more research is required to achieve efficient magnetisation control and embody next-generation technologies; where challenges remain concerning the writing current efficiency, the cell-size scaling and the efficient control of PMA states.
In this chapter we will overview the basic SOT physics, advances regarding the materials choice and understanding of the microscopic mechanisms involved, and some current limitations which are yet to be resolved.


\subsection{Microscopic mechanisms for SOT}

The SOT mechanism requires coupling between a magnetic state and itinerant electrons with strong SOC. This is usually achieved in a bilayer structure composed of a ferromagnet and a conducting material with strong SOC in charge of generating the electrically driven spin source, with heavy metals as the most common alternative. Coupling to the magnetisation is thus achieved at the interface. Spin-charge interconversion (SCI) lies at the core of the SOT mechanism. It refers to the mechanisms by which a spin current or a spin density is generated from a driving electric current or potential difference ---as well as the reciprocal processes generating charge from a driving spin \cite{nan_emerging_2021}.

A first understanding of the SOT mechanism in conventional heavy metal/ferromagnet bilayers may be developed in terms of two basic SCI frameworks. In the spin Hall effect (SHE) a spin current is generated within the heavy metal, which propagates transverse to the applied electric current, with a spin polarisation perpendicular to the plane defined by the two currents \cite{sinova_spin_2015}. Therefore, an out-of-plane spin current is injected from the heavy metal to the ferromagnet, with an in-plane spin polarisation perpendicular to the driving current, as illustrated in Fig. \ref{fig:SOT-SCI}-(b). Similar to the STT mechanism, the absorption of a spin current by the ferromagnet generates a DL torque on the magnetisation, which drives it to align antiparallel to the current's spin polarisation. 

We note a few important differences of the SHE torque with respect to the STT. First, the SHE generates a \textit{pure} spin current, with no charge flow. Indeed, since the SOC material is time-reversal symmetric, the trajectory of a spin up electron curbed towards the positive out-of-plane direction must be accompanied by the time-reversal symmetric spin down trajectory curbed in the opposite direction. Another difference, closely related, is the direction of the current. While in the STT mechanism the spin propagation is parallel to the charge propagation, in the SHE they are perpendicular, and therefore the electric current is not required to enter the ferromagnet. These differences ultimately remount to the fact that the STT mechanism transfers spin angular momentum from one ferromagnet to another, whereas the SOT mechanism transfers angular momentum from the lattice to the magnetisation. These characteristics, in principle, lead to better efficiency of the SHE torque, as the pure spin current does not cause Joule heating in the ferromagnet, and also the driving electric current meets a lower resistance path as it does not need to penetrate a series of interfaces.

While the SHE originates within the bulk of the heavy metal, a different SCI mechanism emerges at the interface, the Rashba-Edelstein effect (REE) \cite{edelstein_spin_1990}. The lack of mirror symmetry with respect to the interface plane, along with SOC, generates helical spin-momentum locking, where the electrons have an in-plane spin polarisation perpendicular to their momentum. By these means, an applied electric current within the interface plane generates an in-plane spin density perpendicular to the current. The interfacial spin density couples to the magnetisation via exchange coupling, and exerts a conservative torque driving the magnetisation to precess about the spin density. This torque is known as \textit{field-like} (FL), due to the similar precessional motion with respect to coupling to an applied field.

The interplay between the different SCI mechanisms is actually more complex, and the frontier between them many times becomes blurry. Indeed, the REE interfacial spin density may diffuse towards the ferromagnet generating a spin current and a DL torque; whereas the SHE spin current meets an impedance change at the interface which generates a spin accumulation and a FL torque \cite{haney_current_2013,amin_spin_2016}. Therefore, the form of the torque cannot be used to determine its physical origin. To this purpose, one of the most accepted approaches is to analyse the dependence of the torques with respect to the layers' thickness \cite{amin_spin_2016}. Beneath this approach, however, lies the assumption that the thickness only modifies the relative relevance of interfacial and bulk phenomena, but does not change the physical system. This assumption may break down in the thin film limit, where the two-dimensional physics of thin films is many times fundamentally different to that of the bulk or the interface. 

An understanding of SCI beyond the standard REE and SHE framework can be achieved by simultaneously considering magnetisation and SOC on equal footing. 
The magnetisation thus takes an active role in determining spin-momentum locking and the conceptual separation between an active SCI material and a passive magnetisation can no longer be made. This approach is best suited for describing ferromagnetic layers with SOC, such as magnetic semiconductors \cite{chernyshov_evidence_2009, kurebayashi_an_2014, yoshimi_current-driven_2018}, as well as two-dimensional systems \cite{manchon_theory_2008, manchon_theory_2009}.
By these means, a different physical origin for the DL torque was found, which does not require the injection of a spin current, but is generated within the magnetic media itself \cite{kurebayashi_an_2014}. This DL torque emerges from a current-induced spin-momentum locking, which is absent in equilibrium and is enabled by the interplay between the magnetisation and SOC. This torque was first linked to the Berry curvature; however, its connection to Berry physics has not been clarified.
Furthermore, in systems with reduced symmetry the interplay between magnetisation and SOC generates a torque physically different than either FL or DL components, which takes the form of a current-induced magnetic anisotropy \cite{johansen_current_2019}. While this torque contribution has been shown to enable efficient control of a perpendicular magnetisation, the microscopic mechanisms at its origin have not been elucidated. Additional torque contributions of higher order with respect to the magnetisation-SOC interplay can also emerge, which have so far not been found to be decisive for the magnetisation dynamics \cite{ortiz-pauyac_angular_2013, li_intraband_2015, safranski_spin-orbit_2018, hibino_giant_2021}.

\subsection{SOT for a perpendicular magnetisation: symmetry constraints}
\label{sec:SOT_PMA_symmetry}

Control of a perpendicular magnetisation by the SOT mechanism is one of the main challenges faced. Indeed, both the SHE and the REE generate in-plane spin sources, where the FL and DL torques favour a magnetic configuration within the plane and perpendicular to the applied current. Such limitation ultimately responds to symmetry constrains of the materials and devices, where systems with a high in-plane symmetry group can only generate an in-plane spin at the interface \cite{ciccarelli_room-temperature_2016}.

\begin{figure}[b!]
    \centering
    \includegraphics[width=\textwidth]{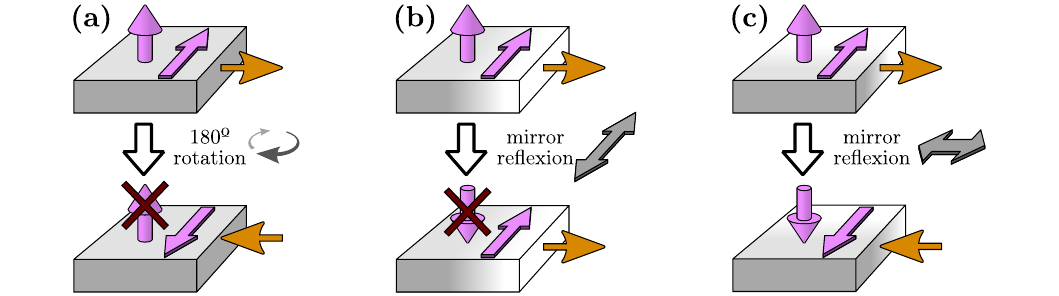}
    \caption{Symmetry constrains for SOT. (a) In a rotationally symmetric system a current-induced out-of-plane spin is forbidden, as the current is reverted, whereas the spin is not. (b) For a current applied parallel to the mirror plane, the out-of-plane spin is also forbidden, as the spin is reverted while the current is not. (c) A current-induced out-of-plane spin is permitted by symmetries if the current is applied perpendicular to the mirror plane. In all cases, the in-plane spin component perpendicular to the current is permitted.}
    \label{fig:SOTsymmetry}
\end{figure}

Let's develop a simple argument to understand the subjacent symmetry constrain, which is illustrated in Fig. \ref{fig:SOTsymmetry}-(a). Consider an isotropic material within the $x$-$y$ plane. We apply a current along some in-plane direction, let's say $\hat{\bm{x}}$, and observe the generated spin source $\bm{s} = s_x \hat{\bm{x}} + s_y \hat{\bm{y}} + s_z \hat{\bm{z}}$. Now, we walk around the room to the diametrically opposite point of the table where the experiment takes place. The system is exactly the same ---it is independent of our walk--- but our perspective has changed. All arrows that pointed left to right now point right to left; all arrows that pointed forward now point backwards, and the arrows that pointed up or down remain in the same up or down orientation. From our new perspective the current points along $-\hat{\bm{x}}$, while the spin source is $\bm{s} = -s_x \hat{\bm{x}} - s_y \hat{\bm{y}} + s_z \hat{\bm{z}}$. A subtle point here is that, because the material is isotropic, the coordinate system from our initial position is equivalent to that from the new position ---which is why I did not bother on labelling the new coordinates differently. Now, we revert the current, upon which the electrically generated spin must revert as well. The resulting current is along $\hat{\bm{x}}$, while the resulting spin is $\bm{s} = s_x \hat{\bm{x}} + s_y \hat{\bm{y}} - s_z \hat{\bm{z}}$. The system we observe now must be exactly the same as the system we initially had. The in-plane spin checks out, while the out-of-plane spin has flipped sign. We conclude that the system is forbidden to generate an electrically driven out-of-plane spin source ($s_z=0$).

Conventional heavy metal/ferromagnet bilayers are constrained by the high symmetry of the heavy metal's cubic crystal structure. To achieve SOT switching of a perpendicular magnetisation the system's symmetries must be lowered, for which an external magnetic field parallel to the current is applied; in what is known as \textit{field-assisted} switching \cite{liu_current-induced_2012, lee_threshold_2013}. Here, the applied field does not generate preference for an out-of-plane orientation, but it tilts the magnetisation equilibrium position from the out-of-plane axis. In the tilted position, the interplay between the in-plane DL torque and the applied field is different for the up and down magnetisation directions, allowing for PMA switching. Without the need of an external magnetic field, a similar result may be achieved by coupling the PMA of the free magnetic layer with an additional magnetic layer with in-plane orientation \cite{fukami_magnetization_2016, garello_manufacturable_2019}. Alternatively, a canted magnetic anisotropy is also switched by the conventional SOT mechanism in high-symmetry SCI materials \cite{you_switching_2015, liu_current-induced_2019}. These approaches ultimately rely on additional external or internal in-plane magnetic fields which break the perpendicular orientation of the free magnetisation. 

Achieving \textit{field-free} switching of a \textit{perpendicular} magnetisation is a key challenge for SOT development. For this, SCI of low-symmetry which allows for an electrically driven out-of-plane spin source is required. The symmetry may be broken at the mesoscopic scale in devices composed of conventional high symmetry materials; for instance, by designing a wedge-shaped geometry \cite{yu_switching_2014, cui_field-free_2019} and/or by composition gradients \cite{cao_deterministic_2020, zeng_field-free_2023}.  Alternatively, systems with an intrinsically broken symmetry on the microscopic level also serve this purpose; where SCI in materials and interfaces of low crystal or magnetic symmetry have been harnessed for field-free PMA switching. In particular, we focus on interfaces with a low crystal symmetry.

Consider an interface with no rotational symmetry with respect to the perpendicular axis, and only one mirror plane perpendicular to the interface ---this symmetry point group is called $C_\text{s}$. If the applied current is parallel to the mirror plane, then by reflecting the system with respect to the mirror the crystal is the same and the current is the same. The spin, on the other hand, is an axial vector, meaning that the components parallel to the mirror plane flip sign, while the perpendicular component remains unchanged. The current remains unaffected by the symmetry operation, but the out-of-plane spin has flipped sign: an electrically driven out-of-plane spin source is forbidden, as shown in Fig. \ref{fig:SOTsymmetry}-(b). However, if the current is perpendicular to the mirror plane, as in Fig. \ref{fig:SOTsymmetry}-(c), then in the reflected system both the current direction and the out-of-plane spin have flipped signs. We have finally found a system that admits for an electrically driven out-of-plane spin source. The spin then directly competes with the PMA in order to switch the magnetisation direction, with no need for an external magnetic field.
Along these lines, the use of van der Waals materials as the active SCI layer stands as an interesting path, where a number of $C_\text{s}$ symmetry materials have been found, such as WTe\textsubscript{2} \cite{macneill_control_2016}, MoTe\textsubscript{2} \cite{safeer_large_2019}, and TaIrTe\textsubscript{4} \cite{liu_raman_2018} ---we will discuss this topic with more detail in section \ref{sec:SOT2Dmat}.


\subsection{Advances in SOT: a device perspective}

The SOT mechanism is expected to propel the next generation of MRAM technologies \cite{shao_roadmap_2021,worledge_spin-transfer_2024}. For this, information is still stored in the parallel/antiparallel configuration of the MTJ, and read by the TMR effect ---just as for STT MRAM. However, the writing process is modified, as the driving spin source is now generated from SCI mechanisms in a material with strong SOC. The MRAM memory cell must be redesigned to interface the free magnetic layer with a conducting wire composed of the active SCI material. This leads to a three-terminal design, decoupling the read and write current paths, as shown in Fig. \ref{fig:SOT-SCI}-(a). The three terminal design offers various advantages. 
Because the writing current does not traverse the MTJ, but rather runs parallel to the layer's plane through the SCI wire, the electrical stress on the tunnelling barrier is reduced improving the device endurance, while the power consumption may be reduced due the lower resistance through the current path.
The SOT mechanism also offers a faster writing speed, as the driving spin source is not restricted to be collinear with the magnetic easy axis, and can therefore disturb the magnetisation from its equilibrium position faster. Decoupling the read and write mechanism also reduces the read disturb error, where a bit is accidentally flipped during the reading process. On the down side, the packing density is limited in the three terminal geometry, not only because of the additional SCI wire, but also because additional circuitry is required to select the read or write path within each memory cell.

The first SOT MRAM devices were based on an in-plane magnetic state perpendicular to the write current, using heavy metals as the active SCI material \cite{seo_spin-hall_2015, seo_high_2016}. This design, however, only served as a proof of concept, as it requires a larger writing current than an STT device, with the same operation speed, and with the impossibility of perpendicular storage. Some key challenges for the development of SOT MRAM devices are achieving field-free PMA switching, reducing the writing current, achieving high speed operation (sub-nanosecond), and increasing the memory density. Technological developments are restricted to the use of heavy metals as SCI materials due to large-scale fabrication requirements. Therefore, the electrically driven spin source is constrained by symmetries to lie in the in-plane direction, and the writing current remains limited by the heavy metal SCI efficiency. High-speed MRAM operation can be achieved by canting the in-plane magnetisation with respect to the spin source, where the perpendicular storage and areal density objectives remain unsolved \cite{honjo_first_2019}. Field-free PMA switching is achieved by including the magnetic field parallel to the current within the device architecture adding an extra in-plane magnetic layer; where however, scaling may result complicated due to the in-plane magnetic layer and the associated stray fields \cite{garello_manufacturable_2019}. Also, the switching current remains too high in the aforementioned approaches, signalling the need for materials with better SCI efficiency. An alternative approach based on a hybrid SOT-STT mechanism has been developed, achieving high speed field-free PMA switching without any required in-plane magnetic state and with writing currents similar to those of STT devices; which however compromises essential SOT MRAM advantages as a write current is still applied through the MTJ \cite{cai_sub-ns_2021}. Altogether, the present day status of SOT MRAM development reveals that achieving field-free PMA switching at low writing currents remains elusive. In this context, research on novel SCI materials and/or mechanisms which can yield low-symmetry SCI with high efficiency may play a crucial role.

\subsection{Two-dimensional materials for SOT}
\label{sec:SOT2Dmat}

Thin films and interfaces have been crucial for the development of spintronics, allowing to tailor the magnetic and electronic properties of materials, as well as the interaction between multiple magnetic layers. In this context, two-dimensional (2D) materials and van der Waals heterostructures naturally raise high expectations for novel spintronic phenomena and functionalities.
\cite{sierra_van_2021, zhao_novel_2025, ahn_2d_2020}

Graphene ---the poster boy of 2D materials--- was first isolated as a one-atom-thick layer extracted from bulk graphite, in 2004 \cite{novoselov_electric_2004}. Of course, layered materials were not invented at this point ---the previous existence of a graphite rock from which layers of graphene were extracted serves as proof--- nor was then the 2D limit of materials first explored \cite{brodie_xiii_1859}. Nevertheless, the isolation of graphene revealed fundamentally different properties with respect to its 3D counterpart (graphite), propelling intensive research in graphene and other 2D materials. A few decades after the foundational stone, the catalogue of 2D materials is vast and diverse \cite{zhang_2d_2024, ren_the_2026}. It spans the full range of electric transport properties: from conductors to insulators; as well as the full range of magnetic properties including different types of ferromagnetic and antiferromagnetic phases.

Van der Waals heterostructures are formed by vertical stacking of 2D materials \cite{geim_van_2013}. The layers are individually stable due to strong covalent bonding within the plane, while the stack is held together by relatively weak inter-layer van der Waals interactions. This provides a wide flexibility for the heterostructure design, allowing to interface materials with large lattice mismatch, and modify stacking parameters such as the stacking order and angle. Additionally, because 2D materials lack a 3D bulk, the entire material is subject to the interaction with the adjacent layer. While the emergence of new functionalities at an interface is omnipresent in physics, the concept reaches new heights in van der Waals heterostructures as the properties of the entire material are modified, in what is known as proximity effects \cite{zutic_proximitized_2019, sierra_van_2021}. Proximity effects allow to tailor a material's SOC and magnetic properties, and even induce them in materials which do not present any of such properties on their own; thereby realising heterostructures with new functionalities. Graphene is particularly relevant in this context. SOC in bare graphene is negligible, which makes it ideal for spin transport \cite{tombros_electronic_2007, zomer_long-distance_2012}; while SOC can be induced by proximity effects allowing to use graphene as an electrically driven spin source \cite{sierra_van_2021}.
Materials that are commonly used to this purpose are semiconducting transition metal dichalcogenides (TMDs) \cite{ghiasi_large_2017, benitez_strongly_2017, zihlmann_large_2018, safeer_room-temperature_2019, ghiasi_charge-to-spin_2019, benitez_tunable_2020, herling_gate_2020, ingla-ayns_electrical_2021} as well as 3D topological insulators \cite{lee_proximity_2015, khokhriakov_tailoring_2018, song_spin_2018}; where the gapped nature of these materials preserves graphene's Dirac dispersion at the Fermi level, and dotes it with SOC due to the inter-layer coupling.
Proximity-induced magnetism has also been shown in graphene and TMDs when interfaced with insulating or semiconducting ferromagnets \cite{leutenantsmeyer_proximity_2016, tang_approaching_2017, wu_large_2020, karpiak_magnetic_2019, yang_a-seamless_2024, zhao_enhanced_2017, norden_giant_2019, zhong_layer-resolved_2020}, where the ferromagnet does not disturb the dispersion of the non-magnetic layer due o its insulating character, and only dotes it with a finite spin splitting along its quantisation axis.

The strong SOC observed in many van der Waals materials has attracted much interest for SOT developments \cite{ahn_2d_2020, zhao_novel_2025, liu_two-dimensional_2020, hidding_spin-orbit_2020, galceran_control_2021}. Research has been focused on two families of materials, 3D topological insulators (such as Bi\textsubscript{2}Se\textsubscript{3} and similar) \cite{fan_spintronics_2016, han_room-temperature_2017, wang_room_2017} and TMDs \cite{hidding_spin-orbit_2020, husain_emergence_2020}. Here, SCI efficiency via the SHE larger than that of bulk heavy metals has been observed, which may reduce the SOT writing current \cite{fan_magnetization_2014,shi_all-electric_2019, xu_high_2020}. 
Furthermore, a variety of 2D materials with strong SOC and low in-plane symmetries are known; which, as explained in section \ref{sec:SOT_PMA_symmetry}, lift the symmetry constraints on the out-of-plane torques and enable field-free PMA switching \cite{liu_two-dimensional_2020}.
TMDs such as WTe\textsubscript{2} and MoTe\textsubscript{2}, as well as the closely related TaIrTe\textsubscript{4} ---they are all type II Weyl semimetals in their bulk forms, with point group $C_s$ in interfacial setups--- have been used as an active SCI material to achieve field-free PMA switching. Here, both the bulk low-symmetry SHE and the interfacial low-symmetry spin density ---with out-of-plane spin polarisation--- have been proposed as the driving mechanism \cite{macneill_control_2016, macneill_thickness_2017, li_spin-momentum_2018, wei_field-free_2023, liu_field-free_2023,zhang_room_2023, bainsla_large_2024,pandey_tunable_2025}; while alternatively, an orbital origin of the SCI has also been proposed \cite{ye_orbit-transfer_2022, pan_room-temperature_2023}. 
Many more materials of the 2D family are known to present low crystal symmetry as well; however they have not yet been intensively explored for SCI and SOT (see Table 2 in Ref. \cite{liu_two-dimensional_2020}).


The use of 2D materials for the SOT mechanism is not constrained to only SCI, but also offers prospects on the magnetic side. 
The efficiency of spin injection across the interface between the SCI material and the ferromagnet may be improved by using van der Waals ferromagnets due to their atomically smooth interface, as shown in heterostructures composed of 2D ferromagnets with bulk heavy metals and topological insulators \cite{ostwal_efficient_2020, alghamdi_highly_2019, li_room-temperature_2023, lohmann_highly_2023}. By these means, the SCI efficiency is effectively increased and the writing current is reduced. Subsequently, field-free PMA switching in fully van der Waals heterostructures was demonstrated using 2D ferromagnets with PMA such as Fe\textsubscript{3}GeTe\textsubscript{2} and Fe\textsubscript{3}GaTe\textsubscript{2} interfaced with WTe\textsubscript{2} and TaIrTe\textsubscript{4} \cite{shin_spin-orbit_2022, kao_deterministic_2022, kajale_field-free_2024, zhang_robust_2024, pandey_tunable_2025}. Furthermore, the high symmetry of conventional transition metal ferromagnets strongly quenches the OAM and hinders the relevance of SOC, a limitation which is overcome in many 2D ferromagnets. By these means, SCI may take place within the magnetic layer in order to exert torque on its own magnetisation \cite{zhang_gigantic_2020,martin_strong_2022,deng_room-temperature_2024}. The possibility of a single-layer SOT device operating by a self-switching mechanism was proposed in a magnetic Janus TMD, where the top and bottom chalcogen atoms are different, thereby reducing the system's symmetry \cite{smaili_janus_2021}. Finally, in the orbital torque mechanism, where OAM is injected to the ferromagnet, SOC within the ferromagnet is required for the OAM to interact with the magnetisation by means of orbital-to-spin conversion, thereby also rendering favourable prospects for van der Waals ferromagnets with strong SOC \cite{go_orbitronics_2021, jo_spintronics_2024, cysne_orbitronics_2025}.

The twist angle between the layers serves as an additional control parameter in van der Waals heterostructures. The proximity-induced SOC and magnetic interactions has been predicted to depend on the relative twist angle, not only in magnitude but also in character. In bilayers of graphene and TMDs, low-symmetry SCI by the collinear REE was demonstrated; where the spin density has a finite component in the direction parallel to the driving current, enabled by the reduced symmetry upon a twist angle \cite{lee_charge-to-spin_2022, yang_twist-angle_2024}. Additionally, the stacking order has been demonstrated to modify the inter-layer magnetic exchange interaction in bilayers of twisted van der Waals ferromagnets \cite{xu_coexisting_2021}.  Several theoretical proposals predict the control of SOC and magnetism in heterostructures as a function of stacking order, twisting and strain \cite{zollner_proximity_2019, naimer_twist-angle_2021,zollner_engineering_2022, faria-junior_first-principles_2022, he_nonrelativistic_2023, wojciechowska_twist_2025, jafari_exchange_2026}. These possibilities have not yet been intensively explored for SOT, but potentially offer mechanisms to enhance the torque efficiency and control its symmetries.

\section{Objectives and outline of this thesis}

The scope of this thesis is to deepen the understanding of the physical mechanisms that give rise to spin-orbit torque in two-dimensional systems. The thesis is organised as follows: 
In Chapter \ref{sec:fundamentals} we introduce the theoretical basis required to develop our work, including theoretical concepts and examples. We develop on the description of a magnetic state and its dynamics under non-equilibrium driving; as well as on the methods to model the electronic and spin-related properties of solids both in equilibrium and non-equilibrium conditions. These two subjects are connected by the spin-orbit torque mechanism, coupling the magnetisation dynamics with the electronic and spin transport properties of solids.
Chapters \ref{sec:graphene}, \ref{sec:CrXTe} and \ref{sec:orbSOT} present the main results of this thesis. 
In Chapter \ref{sec:graphene} we study the spin-charge interconversion and spin-orbit torque mechanisms occurring in graphene-based systems with proximity-induced spin-orbit coupling and magnetism, where we focus on understanding the unique characteristics of graphene's Dirac electrons and the physics emerging from the interplay between the spin and pseudospin degrees of freedom. We show that the interplay between spin and pseudospin enables an optimal regime for spin-charge interconversion via the Rashba-Edelstein effect, of 100\% efficiency, while also reinstating a finite spin Hall effect robust to disorder. Additionally, we show that the coupled spin-pseudospin dynamics under a driving electric field account for a spin-orbit torque mechanism particular to graphene, which relates to the band topology of the system.
In Chapter \ref{sec:CrXTe} we study the spin-orbit torque response of monolayers of the magnetic transition metal dichalcogenides CrSTe and CrSeTe, which correspond to low-symmetry Janus forms of the room-temperature van der Waals ferromagnet CrTe\textsubscript{2}. These materials exhibit an out-of-plane magnetisation, are metallic, have strong spin-orbit coupling, and present a low-symmetry crystal structure, thereby comprising the necessary ingredients for field-free switching of an out-of-plane magnetic state, all within one material at the monolayer thickness.
In Chapter \ref{sec:orbSOT} we study the role of orbital angular momentum for the generation of spin-orbit torque in low-symmetry interfaces. We consider a bilayer model consisting of a low-symmetry transition metal dichalcogenide interfaced with a highly symmetric ferromagnet. We conclude on the emergence of low-symmetry torques beyond those present in the isolated layers, enabled by inter-layer orbital hybridisation at the interface. Spin-orbit coupling within the ferromagnet plays a crucial role to bridge the interaction between the orbital angular momentum and the magnetisation, realising orbitally-driven interfacial spin-orbit torques.
Finally, Chapter \ref{sec:conclusions} presents the conclusions of the thesis.

\subsection{List of publications}
The publications (co-)developed by the author of this thesis which contain original work presented in the thesis is listed:

\begin{itemize}[leftmargin=4.8em]
\item [Ref. \cite{medina-duenas_emerging_2024}]
\textbf{Joaquín Medina~Dueñas}, José~H. García, and Stephan Roche.
Emerging spin-orbit torques in low-dimensional {Dirac} materials.
\emph{Physical Review Letters}, 132\penalty0 (26), 2024.
\doi{10.1103/physrevlett.132.266301}.

\item [Ref. \cite{medina-duenas_topologically_2024}]
\textbf{Joaquín~Medina Dueñas}, José~H. García, and Stephan Roche.
Topologically driven spin-orbit torque in {Dirac} matter, 2024.
URL \url{https://arxiv.org/abs/2408.16359}.

\item [Ref. \cite{vojacek_field-free_2024}]
Libor Vojáček, \textbf{Joaquín Medina~Dueñas}, Jing Li, Fatima Ibrahim, Aurélien
  Manchon, Stephan Roche, Mairbek Chshiev, and José~H. García.
Field-free spin--orbit torque switching in {Janus} {Chromium}
  dichalcogenides.
\emph{Nano Letters}, 24\penalty0 (38):\penalty0 11889--11894, 2024.
\doi{10.1021/acs.nanolett.4c03029}.

\item [Ref. \cite{medina-duenas_orbital-driven_2026}]
\textbf{Joaquín Medina~Dueñas}, Jose~H. García, Stephan Roche, and Luis~M. Canonico.
Orbital-driven field-free switching in low-symmetry van der Waals
  heterostructures.
\emph{Journal of Applied Physics}, 139\penalty0 (13), April
  2026{\natexlab{a}}.
\doi{10.1063/5.0315357}.

\item 
[Ref. \cite{medina-duenas_optimal_2026}]
\textbf{Joaquín Medina~Dueñas}, Santiago Giménez~de Castro, José~H. García, and
  Stephan Roche.
Optimal spin-charge interconversion in graphene through spin-pseudospin entanglement control.
\emph{Communications Physics}, May 2026{\natexlab{b}}.
\href{https://doi.org/10.1038/\detokenize{s42005-026-02658-9}}{doi: 10.1038/ s42005-026-02658-9}
\end{itemize}

%% file: chap2.tex
\chapter{Fundamentals on spin-orbit torque and magnetisation switching}
\label{sec:fundamentals}

This chapter is dedicated to the theoretical framework and methodologies needed to understand the SOT mechanism in 2D materials. We begin from a simple description of a macroscopic ferromagnetic state, and open our way to its dynamical driving by quantum transport, where the coupling between the magnetic moments of the ferromagnetic state and that of the current-carrying electrons bridges the gap between these two worlds. This chapter presents frameworks and methodologies that are well established in the literature, as well as original developments of this thesis, which are duly noted.

\section{A basic description of a ferromagnetic state}
\label{sec:Emag}

We commence reviewing the basic notions on how to describe an existing ferromagnetic state. Most of the content presented is standard textbook physics (see Ref. \cite{aharoni_introduction_1996}, for example). However, including these topics at this point allows us to load some necessary concepts needed for this thesis, and also orient them towards the motive of this thesis: SOT magnetisation switching.

Magnetism has its origin in quantum mechanics due to the many-body exchange interaction, which generates a finite spontaneous magnetic moment within a material. We are now not interested in the details on the origin of this magnetic moment, but only in its description. In a ferromagnetic material the neighbouring magnetic moments try to align with one another, generating a magnetic moment over distances much larger than the atomic length scale. The magnetic state is therefore best described by a continuous vector field: the magnetisation $\bm{m}(\bm{r})$, which corresponds to the density of magnetic moment at position $\bm{r}$.
The local density of magnetic moment is set by the quantum mechanical exchange interaction. Therefore, the magnitude of the magnetisation is considered to be constant throughout the entire material. At temperatures much lower than the Curie temperature (the maximum temperature at which a spontaneous magnetisation persists), the magnetisation is saturated, such that $|\bm{m} (\bm{r})| \!=\! M_\text{s}$, with $M_\text{s}$ the saturation magnetisation. 
In principle the magnetisation is a function of the position, where the interplay between ferromagnetic exchange and dipole field interaction, amongst others, generates spatially varying magnetic domains and textures. In this thesis, however, we are only interested in the configuration where the magnetisation is perfectly aligned throughout the material, such that it defines a macroscopic up or down state when placed in an MRAM ---we do not need more detail than that. With this, we work within the macrospin approximation, where the magnetisation of the entire system is described by a single magnetic moment vector, as if it were a giant spin.

The magnetisation is most conveniently described by the magnetic energy density $E(\bm{m})$. In equilibrium, the magnetisation adopts the configuration that minimises the energy. Within our level of approximation, the magnetic energy comprises three main interactions: the magnetocrystalline anisotropy, the coupling with an external field, and the coupling with its own field.

The magnetocrystalline anisotropy favours the alignment of the magnetisation along a crystallographic axis. This is explained by SOC, where OAM bridges the interaction between the spin and the crystal field, determining a preferred magnetisation direction according to the orbital hybridisations generated in the crystal. Time-reversal symmetry requires the magnetocrystalline anisotropy to be even with respect to magnetisation reversal, and therefore there is no preferred orientation along the anisotropy axis. In the most simple case, there is only one marked anisotropy axis, known as uniaxial anisotropy, represented by the energy density $E_\text{ani} \!=\! -K (\bm{m} \!\cdot\! \hat{\bm{z}})^2$, with $\hat{\bm{z}}$ the anisotropy axis and $K$ the anisotropy energy. If $K \!>\! 0$ the energy is minimised for the magnetisation aligned with the $z$ axis, $\hat{\bm{m}} \!=\! \pm \hat{\bm{z}}$; defining a magnetic easy axis. The minimal energy configurations are separated by an energy barrier $\Delta E \!=\! V M_\text{s}^2 K_\text{ani}$, which stabilises the magnetisation direction along $\pm \hat{\bm{z}}$, with $V$ the system's volume. In particular, for thermal stability at temperature $T$ we require $k_\text{B} T \!\ll\! \Delta E$, with $k_\text{B}$ ---of course--- the Boltzmann constant. On the other hand, if $K \!<\! 0$ the energy is minimised for the magnetisation within the $x$-$y$ plane, defining an easy plane within which the magnetisation can freely rotate with no energy barrier. 

Applying a magnetic field on a ferromagnetic material causes the magnetisation to tilt in order to align parallel to the field. This interaction is captured by the Zeeman magnetic energy density $E_\text{Z} \!=\! -\bm{m} \!\cdot\! \bm{B}$, with $\bm{B}$ the applied magnetic field. Notice that this term is odd with respect to magnetisation reversal, setting a preferred orientation for the magnetisation along the axis set by the applied field.

The magnetisation not only couples to an external field, but also to its own demagnetising field. Indeed, for a finite ferromagnet Maxwell's equation $\partial_{\bm{r}} (\mu_0 \bm{H} + \bm{m}) \!=\! 0$ ($\mu_0$ is the vacuum permeability) demands for a magnetic H field opposite to the magnetisation, generated at the ferromagnet's edges along the magnetisation direction ---the only place where $\partial_{\bm{r}} \bm{m} \!\neq\! 0$ for a macrospin ferromagnet. This field is commonly referred to as the dipole field or demagnetising field, where the name choice typically depends on whether the field is evaluated outside or inside the ferromagnet ---but do not be confused, the physical field is the same regardless of the name. Since we are interested in the ferromagnet's coupling to its own field, we will call it demagnetising field for now. While a quantitative treatment of the field is quite complicated, we are mainly interested in the following feature: the demagnetising field is stronger insofar the ferromagnet's length along the magnetisation direction is shorter. For an ellipse with principal axes $a \!\geq\! b \!\geq\! c$, oriented along the cartesian directions, the demagnetising field takes the form $\bm{H}_\text{d} \!=\! -D_a m_x \hat{\bm{x}} \!-\! D_b m_y \hat{\bm{y}} \!-\! D_c m_z \hat{\bm{z}}$, with $0 \!<\! D_a \!\leq\! D_b \!\leq\! D_c \!<\! 1$. $\bm{H}_\text{d}$ then couples to the magnetisation by a Zeeman-like term; however, contrary to the standard Zeeman energy, now the field is generated by the magnetisation, resulting in a time-reversal-even energy term. With this, the demagnetising field energy takes the form $E_\text{d} = \mu_0 (D_a m_x^2 + D_b m_y^2 + D_c m_z^2)$, similar to a set of uniaxial anisotropy energies along the ellipse principal axes. The resulting effect is the magnetic shape anisotropy, which prefers to orient the magnetisation along the long principal axis. We will commonly treat both the magnetocrystalline and the shape anisotropy within one general magnetic anisotropy term.

In magnetic thin films the demagnetising field sets a strong easy plane magnetic anisotropy, where the out-of-plane dimension is of $\sim$1 nm, while the in-plane dimensions are $\sim$10--100 nm. An easy axis within the plane is generated by an ellipse-shaped film. The shape anisotropy is dominant in bulk transition metal ferromagnets, where the cubic crystal structure quenches OAM and therefore the magnetocrystalline anisotropy. In an MTJ however, the symmetry is reduced at the ferromagnet/insulator interface and a perpendicular magnetocrystalline anisotropy emerges. In standard CoFeB/MgO MTJs the interfacial perpendicular magnetocrystalline anisotropy dominates over the easy plane shape anisotropy for a layer thickness of $\sim$2 nm or less \cite{ikeda_a-perpendicular-anisotropy_2010, dieny_perpendicular_2017}. 

Having established the form of the magnetic energy, let us exemplify a hysteresis switching curve by analysing the minimal energy configurations. For this, we consider a magnetisation $\bm{m}$ with a uniaxial easy axis anisotropy $K \!>\! 0$ along along $\hat{\bm{z}}$, and an applied field along the same direction $\bm{B} \!=\! B \hat{\bm{z}}$. The magnetic energy is then $E = -(M_\text{s}^2 K \,\text{cos}^2\theta \!-\! M_\text{s} B \,\text{cos}\,\theta)$, with $\theta$ the magnetisation angle with respect to $\hat{\bm{z}}$. We solve for the equilibrium positions, where the minimal energy configurations correspond to stable equilibriums. For a large field, such that $B \!>\! B_K$, with $B_K \!=\! 2 M_\text{s} K$, $\theta \!=\! 0$ is the only stable equilibrium. Reducing the field to $|B| \!<\! B_K$, both $\theta \!=\! 0$ and $\theta \!=\! \pi$ are stable equilibriums, with respective energies $-M_\text{s}^2 K \mp M_\text{s} B$. In this regime the magnetisation remains along $\theta \!=\! 0$ because, even though it may not be the global energy minimum, the magnetisation cannot escape the energy barrier. By increasing the negative field to $B \!<\! -B_K$, $\theta \!=\! 0$ becomes unstable and the magnetisation reverts to $\theta \!=\! \pi$, which now is the only stable equilibrium. Upon swiping the field from negative to positive, the $\theta \!=\! \pi$ to $\theta \!=\! 0$ transition occurs at $B \!=\! +B_K$, closing the hysteresis curve.

The previous analysis shows that the coercive field for coherently reversing the macrospin magnetisation is determined by the magnetic anisotropy, as $B_K$. In a real system, however, the coercive field is typically much smaller than the anisotropy field. This is because magnetisation reversal is mainly driven by domain wall propagation and nucleation, rather than by a coherent rotation of a single domain. This is one of the main limitations of the macrospin approximation, which omits the formation of magnetic domains within the ferromagnet.

\subsection{Field-based switching in the astroid MRAM}
\label{sec:Emag_astroid}

We now use our knowledge on the magnetic energy to describe the field-based magnetisation reversal in the astroid MRAM, introduced in section \ref{sec:field-based-writing}. 
We consider an in-plane magnetic state, described by the magnetic anisotropy energy $E_\text{ani} \!=\! (K_\text{ep} m_z^2 \!-\! K_\text{ea} m_y^2)$, with $K_\text{ep}$ and $K_\text{ea}$ the easy plane and easy axis anisotropy parameters respectively, and where we take the magnetic easy axis along $\hat{\bm{y}}$. The $\hat{\bm{y}}$, $\hat{\bm{z}}$ and $\hat{\bm{x}}$ axes are the magnetic easy, hard, and intermediate axes, corresponding to energy minima, maxima, and saddle points.

\begin{figure}[t!]
    \centering
    \includegraphics[width=\textwidth]{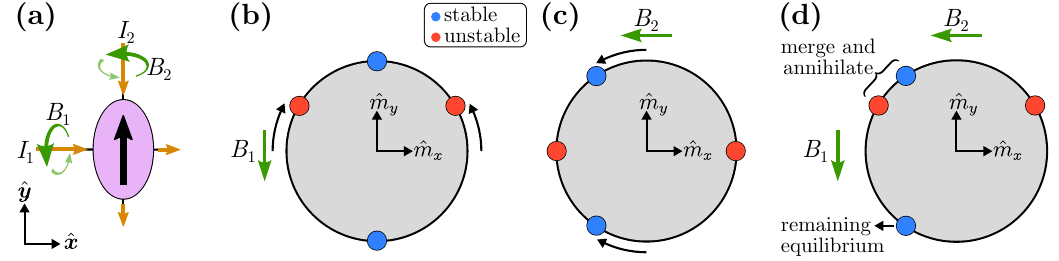}
    \caption{Field-based switching of the astroid MRAM. (a) Scheme of the device, with the free magnetic layer in pink and the applied currents an field in yellow and green arrows. (b) Effect of the field $\bm{B}_1$ on the equilibrium points of the magnetisation within the $x$-$y$ plane. The stable and unstable equilibrium positions are shown in blue and red circles, respectively. Their displacement upon $\bm{B}_1$ is shown in black arrows. (c) Same as (b), for $\bm{B}_2$. (d) The joint effect of both fields. In the upper left quadrant the stable and unstable equilibrium positions merge and annihilate, leaving only one stable equilibrium position in the system, located in the lower hemisphere.}
    \label{fig:astroid-switching}
\end{figure}

The magnetic state sits on two conducting wires, 1 and 2, which extend along $\hat{\bm{x}}$ and $-\hat{\bm{y}}$ respectively. Applying a current along a wire generates an Oersted magnetic field which winds about the current. Considering the ferromagnet lies above the wires, a current $I_{1(2)}$ in wire 1 (2) generates a magnetic field $\bm{B}_1 \!=\! -B_1 \hat{\bm{y}}$ ($\bm{B}_2 \!=\! -B_2 \hat{\bm{x}}$), proportional to the respective current. A scheme of the system is shown in Fig. \ref{fig:astroid-switching}-(a). Since the anisotropy and applied fields favour in-plane magnetisation directions, we restrict our analysis to rotations of $\bm{m}$ within the $x$-$y$ plane, for which we define spherical coordinates about the $\hat{\bm{z}}$ axis and consider $\theta = \pi/2$. The magnetic energy is
\begin{equation}
    E = -M_\text{s}^2 K_\text{ea} \,\text{sin}^2\varphi + M_\text{s} B_1 \,\text{sin}\,\varphi + M_\text{s} B_2 \,\text{cos}\,\varphi \text{ ,}
\end{equation}
with $\varphi$ the angle between $\bm{m}$ and $\hat{\bm{x}}$. We must now find the energy minima in presence of the applied fields. For $0 \!<\! B_1 \!<\! B_K$, with $B_K \!=\! 2 M_\text{s} K_\text{ea}$, the $\hat{\bm{m}} \!=\! \pm \hat{\bm{y}}$ configurations remain energy minima, while the energy maxima at $\hat{\bm{m}} \!=\! \pm \hat{\bm{x}}$ rotate towards $+\hat{\bm{y}}$, as shown in Fig. \ref{fig:astroid-switching}-(b). If $B_1 \!\geq\! B_K$ the $+\hat{\bm{y}}$ configuration becomes an energy maximum, forcing the magnetisation towards the $-\hat{\bm{y}}$ configuration. However, in this case all the bits down wire 1 would also be switched. Therefore we require $|B_1| \!<\! B_K$, and achieve magnetisation switching by the joint action of the $B_1$ and $B_2$ fields. For $0 \!<\! B_2 \!<\! B_K$ the energy minima at $\hat{\bm{m}} \!=\! \pm \hat{\bm{y}}$ rotate towards $-\hat{\bm{x}}$, shown in Fig. \ref{fig:astroid-switching}-(c). We see that within the $0 \!\leq\! \varphi \!\leq\! \pi/2$ quadrant the combined effect of the applied fields moves closer together an energy minimum and maximum, which were originally situated at $\pi/2$ and $0$, respectively. Eventually, a critical point is reached where the minimum and maximum merge and annihilate. The critical point occurs for $B_1^{2/3} + B_2^{2/3} = B_K^{2/3}$. Beyond the critical point there are no local band extrema within the quadrant. The system is then left with only one energy minimum, which is located in the $m_y \!<\! 0$ hemisphere and returns to $\hat{\bm{m}} \!=\! -\hat{\bm{y}}$ when turning off the applied currents. With this, the magnetisation is forced to the $-\hat{\bm{y}}$ configuration. The switching mechanism by the joint action of $\bm{B}_1$ and $\bm{B}_2$ is illustrated in Fig. \ref{fig:astroid-switching}-(d). Reverting the current direction changes the sign of the applied magnetic fields, which results in the annihilation of the energy minimum at $m_y \!<\! 0$. By these means, electrically controlled switching of the magnetic state is achieved, where the switching direction is determined by the current direction. The threshold switching curve is shown in Fig. \ref{fig:astroid-toggle}-(c), where the critical condition $B_1^{2/3} + B_2^{2/3} = B_K^{2/3}$ draws the characteristic astroid shape.

\section{Magnetisation dynamics: the Landau-Lifshitz Gilbert equation}
\label{sec:LLG}

So far, our description of the magnetisation has been fully static, analysing stable and unstable equilibrium configurations derived from the magnetic energy. Now, we shift our attention towards a dynamic description of the magnetisation.

Let us begin with the simple case of a classical magnetic dipole subject to a uniform magnetic field $\bm{B}$ \cite{jackson_classical_1999}. The dipole is represented by an infinitesimal hoop of radius $r$, charge $q$ and mass $\mu$, spinning at an angular velocity $\bm{\omega}$ aligned with the hoop's axis. The rotation of the hoop generates both a magnetic dipole moment $\bm{m} \!=\! \frac{1}{2} \, q r^2 \bm{\omega}$ and an angular momentum $\bm{l} \!=\! \mu r^2 \bm{\omega}$. We define the gyromagnetic ratio $\gamma$ as the ratio of the magnetic moment respect to the angular momentum, such that $\bm{m} \!=\! \gamma \bm{l}$, yielding $\gamma \!=\! q / 2\mu$. The magnetic field exerts a Lorentz force on the charged hoop, generating a torque $\bm{\tau} = \frac{1}{2} qr^2 \bm{\omega} \!\times\! \bm{B} = \bm{m} \!\times\! \bm{B}$. Using the Newtonian equation for the angular momentum, $\text{d}_t \bm{l} \!=\! \bm{\tau}$, we obtain the equation of motion for the magnetic dipole moment, $\text{d}_t \bm{m} = \gamma \bm{m} \!\times\! \bm{B}$. Here, $\text{d}_t \!=\! \text{d} \,/\text{d}t$ represents the absolute derivative with respect to the time $t$. Alternatively, the equation of motion may be obtained from an analytical mechanics framework, where the magnetic field is included by minimal coupling, $\bm{p} \rightarrow \bm{p} \!+\! q \bm{A}$, with $\bm{p}$ the canonical momentum and $\bm{A}$ the magnetic vector potential. From this approach one finds that the energy associated with the magnetic field may be rewritten as $- \bm{m} \!\cdot\! \bm{B}$, like the Zeeman energy term introduced in section \ref{sec:Emag}.

For an isolated electron at rest, its magnetic dipole moment $\bm{m}$ is linked to its spin angular momentum as $\bm{m} \!=\! -g_s \mu_\text{B} \hbar^{-1} \langle \bm{s} \rangle$, with $\langle \bm{s} \rangle$ its spin angular momentum expectation value, $\mu_\text{B} \!=\! e\hbar / 2 m_e$ the Bohr magneton and $m_e$ the electron mass. Different to the classical case, the magnetic moment is now antiparallel to the angular momentum. Here, $g_s \!=\! 2$ is the dimensionless spin $g$-factor, which denotes the deviation of the magnetic moment with respect to the classically expected value, and stems from relativistic effects. Similar to the classical magnetic dipole, under an applied magnetic field the equation of motion is $\text{d}_t \bm{m} = -\gamma_s \,\bm{m} \!\times\! \bm{B}$, where the gyromagnetic ratio is now $\gamma_s = g_s \mu_\text{B} / \hbar = 2 \!\cdot\! (e / 2 m_e)$. The gyromagnetic ratio is also given by the charge-to-mass ratio, as in the classical case, but pondered by the $g$-factor.

A ferromagnet has a finite magnetic moment generated by the electrons within the material. The magnetisation $\bm{m}$ simply corresponds to the magnetic moment per unit volume. It is related to the spin angular momentum density $\langle \bm{s} \rangle$ by $\bm{m} \!=\! -g \mu_\text{B} \hbar^{-1} \, \langle \bm{s} \rangle$. Note that, different to the previous paragraph where isolated electrons were considered, we are now dealing with densities, both for the magnetic moment and spin. Here, the $g$ factor may differ from $g_s$ due to orbital contributions to the magnetic moment via SOC. In transition metal ferromagnets the $g$-factor is in the range 2.1--2.2, due to the quenching of OAM and the relatively small magnitude of SOC. In systems with stronger SOC, smaller effective mass or smaller symmetry group, such as magnetic semiconductors, the $g$-factor may vary significantly \cite{jonker_spin_2004}. A more rigorous treatment would require considering the orbital momentum explicitly, as $\bm{m} = -\mu_\text{B} \hbar^{-1} \, (g_s \langle \bm{s} \rangle + \langle \bm{l} \rangle)$, with $\langle \bm{l} \rangle$ the OAM density, which allows to capture the effects of OAM densities non-collinear to the spin. For the purpose of this thesis, however, the effects of orbital magnetisation will be considered within the $g$-factor simply.
\cite{ralph_spin_2008}

The equation of motion for the magnetisation under a magnetic field is $\text{d}_t \bm{m} \!=\! -\gamma \,\bm{m} \!\times\! \bm{B}$, with $\gamma \!=\! g \mu_\text{B} / \hbar$ the gyromagnetic ratio. Here, $\bm{B}$ is not only composed by an applied external magnetic field, but rather corresponds to the effective magnetic field derived from the magnetic energy density as $\bm{B} \!=\! -\delta E / \delta \bm{m}$, also including contributions from the anisotropy field and any other term included in the magnetic energy. Note that $\bm{B}$ may be a function of the magnetisation, as is the case for the anisotropy field.

So far, the equation of motion only accounts for the precession of the magnetisation about the effective field $\bm{B}$, which stems from the conservative dynamics emerging from the magnetic energy. Phenomenologically, a relaxation of the magnetisation towards the minimum energy configuration, parallel to the effective field, is also observed. 
This effect is included by adding the dissipative damping term $\text{d}_t \bm{m}|_\text{damping} = \alpha M_s^{-1} \bm{m} \times \text{d}_t \bm{m}$, causing the precessional movement to close towards its centre, where $\alpha$ is the dimensionless Gilbert damping parameter controlling the relaxation rate \cite{smith_comment_2008, saslow_landau-lifshitz_2009}. The damping is physically rooted in SOC, and is therefore relatively small in transition metal ferromagnets ($\alpha \sim 0.01$).  Altogether, the dynamic equation for the magnetisation is
\begin{equation}
    \text{d}_t^{} \bm{m} = -\gamma\, \bm{m} \!\times\! \bm{B} + \frac{\alpha}{M_\text{s}}\, \bm{m} \!\times\! \text{d}_t^{} \bm{m} \text{ .}
    \label{eq:LLG-1} 
\end{equation}
This equation is known as the Landau-Lifshitz-Gilbert (LLG) equation. Alternatively, it is many times useful to remove the self-reference on the right-hand side by replacing the time derivative. The LLG equation is then recast as 
\begin{equation}
    \text{d}_t^{} \bm{m} = -\frac{\gamma}{1 + \alpha^2} \Bigg[ \bm{m} \!\times\! \bm{B} + \frac{\alpha}{M_\text{s}} \bm{m} \!\times\! \big( \bm{m} \!\times\! \bm{B} \big) \Bigg] \text{ .}
    \label{eq:LLG-2}
\end{equation}

\subsection{LLG equation: equilibrium analysis}
\label{sec:LLG_equilibrium}

The LLG equation contains information on both the conservative dynamics emerging from the magnetic energy, as well as the dissipative dynamics which drive the magnetisation towards an equilibrium configuration. If the effective field is purely conservative, the damping only describes the relaxation of the magnetisation dynamics towards the equilibrium position dictated by the energy minimum. Beyond this, a non conservative driving field which cannot be expressed as the derivative of an energy term may be included in the dynamics ---as is the case for the DL torque, which we will see later. For this reason, it is necessary to characterise the equilibrium configurations and their stability based on the LLG equation, as follows. The method developed in this subsection is original work of this thesis, which was presented in Ref. \cite{medina-duenas_orbital-driven_2026}.

We begin from Eq. \eqref{eq:LLG-1} and obtain the equilibrium configurations by imposing the steady state condition $\text{d}_t \bm{m} |_\text{eq} \!=\! 0$. The equilibrium configurations thus satisfy $\bm{m} \!\times\! \bm{B} |_\text{eq} \!=\! 0$, indicating that the magnetisation must be parallel to the total field, or that the field at the equilibrium configuration must be zero. In spherical coordinates, with $\theta$ and $\varphi$ the magnetisation polar and azimuthal angles, we rewrite the equilibrium condition as $\hat{\bm{\theta}} \!\cdot\! \bm{B} |_\text{eq} = \hat{\bm{\varphi}} \!\cdot\! \bm{B} |_\text{eq} = 0$.

We now characterise the stability of the equilibrium position. While at equilibrium $\text{d}_t \bm{m} |_\text{eq} \!=\! 0$, when perturbing the magnetisation as $\bm{m} \!=\! \bm{m}_\text{eq} \!+\! \delta \bm{m}$, the dynamics is in general non-zero. We define the stability parameter
\begin{equation}
    \zeta \equiv \bm{m}_\text{eq} \!\cdot \text{d}_t \bm{m} \big|_{\bm{m}_\text{eq} + \delta \bm{m}} \text{ .}
    \label{eq:LLG-eq_condition}
\end{equation} 
For $\zeta \!>\! 0$ the dynamics of the perturbed configuration drives the magnetisation back to the equilibrium configuration, constituting a stable equilibrium. On the contrary, the equilibrium is unstable if $\zeta \!<\! 0$.

We now obtain an explicit expression for the stability parameter $\zeta$. We replace Eq. \eqref{eq:LLG-2} in Eq. \eqref{eq:LLG-eq_condition}, and write the effective field as $\bm{B} = \bm{B}_\text{eq} \!+\! \delta \bm{B}$, with $\bm{B}_\text{eq} \!=\! B_\text{eq} \hat{\bm{m}}_\text{eq}$. With this we have
\begin{equation}
\begin{split}
    \zeta =&\, -\frac{\gamma}{1 + \alpha^2} \Big[ \bm{m}_\text{eq} \!\cdot\! \big( \bm{m} \!\times\! \bm{B} \big) + \frac{\alpha}{M_s} \Big( \big(\bm{m}_\text{eq} \!\cdot\! \bm{m} \big) \big( \bm{m} \!\cdot\! \bm{B} \big) - M_\text{s}^2 \big( \bm{m}_\text{eq} \!\cdot\! \bm{B} \big) \Big) \Big] \\
    =&\, -\frac{\gamma}{1 + \alpha^2} \Big[\delta\bm{B} \!\cdot\! \big( \bm{m}_\text{eq} \!\times\! \delta\bm{m} \big) - \alpha \Big( B_\text{eq} \big( \bm{m}_\text{eq} \!\cdot\! \delta\bm{m} \big) + M_\text{s} \big( \delta\bm{m} \!\cdot\! \delta\bm{B} \big) \Big) \Big]
    \text{ ,}
\end{split}
\label{eq:LLG-eq_aux}
\end{equation}
where we kept the leading order (second order) terms for the second line. We consider the perturbation $\theta \!=\! \theta_\text{eq} \!+\! \delta\theta$ and $\varphi \!=\! \varphi_\text{eq} \!+\! \delta\varphi$, with which the perturbed magnetisation and field are
\begin{subequations}
\begin{equation}
    M_\text{s}^{-1} \delta\bm{m} = \delta\theta \hat{\bm{\theta}} + \delta\varphi \,\text{sin}\,\theta\, \hat{\bm{\varphi}} - \big( \delta\theta^2 + \delta\varphi^2 \,\text{sin}^2\theta \big) \hat{\bm{m}} - \delta\varphi \,\text{cos}\,\theta \big( \delta\varphi \,\text{sin}\,\theta\, \hat{\bm{\theta}} - \delta\theta \hat{\bm{\varphi}} \big) \text{ ,}
\end{equation}
\begin{equation}
\begin{split}
    \delta\bm{B} =&\, \delta\theta \,\partial_\theta \bm{B} + \delta\varphi \,\partial_\varphi \bm{B} \\
    =&\, \delta\theta \big( \hat{\bm{\theta}} B_m + \hat{\bm{m}} \,\partial_\theta B_m + \hat{\bm{\theta}} \,\partial_\theta B_\theta + \hat{\bm{\varphi}} \,\partial_\theta B_\varphi \big) \\ &\, + \delta\varphi \big( \hat{\bm{\varphi}} B_m \,\text{sin}\,\theta + \hat{\bm{m}} \,\partial_\varphi B_m + \hat{\bm{\theta}} \,\partial_\varphi B_\theta + \hat{\bm{\varphi}} \,\partial_\varphi B_\varphi \big) \text{ ,}
\end{split}
\label{eq:LLG-eq_dB}
\end{equation}
\end{subequations}
where evaluation at equilibrium in the right-hand side is implicit to lighten the notation. The field components in Eq. \eqref{eq:LLG-eq_dB} are defined as $B_m = \hat{\bm{m}} \!\cdot\! \bm{B}$, and so for $\theta$ and $\varphi$. Note that the perturbed field need not be expanded to second order as it is always accompanied by a first order term. We replace in Eq. \eqref{eq:LLG-eq_aux} to obtain
\begin{equation}
    \zeta = \frac{M_\text{s}^2 \gamma}{1 + \alpha^2} \Big[ \alpha B_m \Big( \delta\theta^2 + \delta\varphi^2 \,\text{sin}^2\theta \Big) - \Big( \delta\theta \,\partial_\theta \bm{B} + \delta\varphi \,\partial_\varphi \bm{B} \Big) \!\cdot\! \Big( \big( \alpha \delta\theta - \delta\varphi \,\text{sin}\,\theta \big) \hat{\bm{\theta}} + \big( \alpha \delta\varphi \,\text{sin}\,\theta + \delta\theta \big) \hat{\bm{\varphi}} \Big) \Big] \text{ ,}
\label{eq:LLG-eq_cond-1}
\end{equation}
or alternatively
\begin{equation}
\begin{split}
    \zeta = -\frac{M_\text{s}^2 \gamma}{1 + \alpha^2} \Big[& \delta\theta^2 \Big( \alpha \,\partial_\theta B_\theta + \partial_\theta B_\varphi \Big) + \delta\varphi^2 \,\text{sin}\,\theta \Big( \alpha \,\partial_\varphi B_\varphi - \partial_\varphi B_\theta \Big) \\
    &\, + \delta\theta \delta\varphi \Big( \alpha \big( \,\text{sin}\,\theta \,\partial_\theta B_\varphi + \partial_\varphi B_\theta \big) - \text{sin}\,\theta \,\partial_\theta B_\theta + \partial_\varphi B_\varphi \Big) \Big] \text{ .}
\end{split}
\label{eq:LLG-eq_cond-2}
\end{equation}
Since we are only interested in the sign of $\zeta$, we will omit the factor $M_\text{s}^2 \gamma (1 \!+\! \alpha^2)^{-1}$, which is always positive.

The stability condition is $\zeta \!>\! 0$ for a stable equilibrium, meaning that if the magnetisation is slightly perturbed from an equilibrium configuration the dynamics drives the magnetisation back to equilibrium. Note that the sign of $\zeta$ may change according to the direction of the perturbation. This is seen in Eq. \eqref{eq:LLG-eq_cond-2}, for instance in the difference between a $\delta\theta^2$ or a $\delta\varphi^2$ perturbation, or even in the crossed $\delta\theta \delta\varphi$ term, where the sign depends on a positive or negative perturbation. This may be the case for a saddle point, which is an energy minimum or maximum along the orthogonal directions. For these cases we rewrite $\delta \bm{m} \!=\! \delta l ( \hat{\bm{\theta}} \,\text{cos}\,\lambda + \hat{\bm{\varphi}} \,\text{sin}\,\theta \,\text{sin}\,\lambda)$, where the angle $\lambda$ explicitly considers the direction of the perturbation with respect to the $\hat{\bm{\theta}}$ direction. We may then average with respect to $\lambda$ to obtain a unique stability condition.

\subsubsection{Validation with respect to conservative case}

We now explore some basic features of the stability condition. Let us first consider the simplest case of a magnetisation with no anisotropy energy subject to a uniform applied field $\bm{B}$. The equilibrium condition $\text{d}_t \bm{m} \!=\! 0$ yields $\hat{\bm{m}} \!=\! \pm \bm{B} / B \!=\! \pm \hat{\bm{B}}$. To evaluate stability we use Eq. \eqref{eq:LLG-eq_cond-1}; where, because the field is spatially uniform, all the derivative terms are zero. We obtain $\zeta \!=\! \alpha B_m (\delta\theta^2 + \delta\varphi^2 \text{sin}^2\theta)$. We thus see that $\hat{\bm{m}} \!=\! + \hat{\bm{B}}$ yields $\zeta \!>\! 0$ and the equilibrium is stable; whereas $\hat{\bm{m}} \!=\! -\hat{\bm{B}}$ is unstable. From an energy approach, the magnetic energy is $E = -\bm{m} \!\cdot\! \bm{B}$, where we see that $\hat{\bm{m}} \!=\! \pm \hat{\bm{B}}$ correspond to energy minima and maxima respectively, confirming the correspondence between both approaches. In the dynamic approach to stability we developed we see a crucial role played by magnetic damping. Indeed, in the particular case of no damping ($\alpha = 0$) the magnetisation precesses about the applied field but never converges towards the equilibrium position aligned parallel to it. Even though $\hat{\bm{m}} \!=\! \hat{\bm{B}}$ remains a minimum energy configuration, it is not considered stable as the equilibrium condition $\text{d}_t \bm{m} \!=\! 0$ is never satisfied.

We now consider the general case of a conservative field, which is entirely derived from the magnetic energy as $\bm{B} \!=\! - \partial_{\bm{m}} E$. Here we have the relation $\partial_\varphi B_\theta = \text{sin}\,\theta \partial_\theta B_\varphi$, obtained by changing the order of the derivatives, where the expression is evaluated in an equilibrium magnetisation direction. We use Eq. \eqref{eq:LLG-eq_cond-2} and first analyse the $\alpha$-dependent term. We obtain $\zeta = -\alpha (\delta\theta^2 \partial_{\theta,\theta} E + \delta\varphi^2 \partial_{\varphi,\varphi}E + 2 \delta\theta \delta\varphi \partial_{\varphi,\theta} E)$. This expression may be rewritten in terms of the magnetic energy as $\zeta = -\alpha \vec{x}^\text{t} H_E\vec{x}$, with $\vec{x} = (\delta\theta , \delta\varphi)$ and $H_E$ the Hessian matrix of the energy density $E$. This expression corresponds to the second partial derivative test for evaluating local extrema of the multi-varied scalar function $E$, which yields a local minimum if the Hessian is negative-definite ($\vec{x}^\text{t} H \vec{x} \!<\! 0$, for all non-zero $\vec{x}$). We thus observe that the $\alpha$-dependent term yields a stability criterion in correspondence with that obtained from the energy approach. The $\alpha$-independent term, on the other hand, may be positive or negative for a given $(\delta \theta , \delta\varphi)$; however, the $\lambda$ average must be zero. The stability condition is therefore determined by the $\alpha$-dependent term and is in accordance with the energy minimisation.

\subsubsection{Non-conservative case: stability in presence of damping-like torque}

We have successfully validated the dynamical stability criterion here developed against the energy extrema method. The true need for a dynamical approach to stability comes in presence of non-conservative fields, which are not represented in the magnetic energy. This is the case of a magnetisation subject to a DL torque, as occurs in the STT and SOT mechanisms. We now use the dynamical stability criterion to calculate the critical switching fields in this case.

The DL torque along some direction $\hat{\bm{n}}$ is defined by the field $\bm{B}_\text{DL} \!=\! B_\text{DL} \hat{\bm{m}} \!\times\! \hat{\bm{n}}$, such that it enters the magnetisation dynamics in Eq. \eqref{eq:LLG-1} as $\partial_t \hat{\bm{m}} |_\text{DL} = -\gamma M_s^{-1} B_\text{DL} \bm{m} \!\times\! (\bm{m} \!\times\! \hat{\bm{n}})$. Note that this field cannot be represented in the magnetic energy, since $\bm{m} \!\cdot\! \bm{B}_\text{DL} \!=\! 0$. Comparison with Eq. \eqref{eq:LLG-2} reveals that the DL torque induces similar dynamics to that of the intrinsic damping of the magnetisation ---hence the name \textit{damping-like}. While in section \ref{sec:STTmodel} we will show the emergence of the DL torque from the absorption of spin angular momentum along $\hat{\bm{n}}$, for the moment we will simply use the field $\bm{B}_\text{DL}$ here defined.

We consider a ferromagnetic state with an easy axis along $\hat{\bm{z}}$, subject to a DL torque along $\hat{\bm{z}}$. This is the case of STT switching of a PMA magnetisation. The effective field is $\bm{B} = B_K \hat{m}_z \hat{\bm{z}} + B_\text{DL} \hat{\bm{m}} \!\times\! \hat{\bm{z}}$, with $\hat{m}_z \!=\! \,\text{cos}\,\theta$, $B_K \!=\! 2 M_s K$ and $K$ the magnetic anisotropy energy. The system has two equilibrium positions, $\hat{m}_z \!=\! \pm 1$. The stability criterion reads $\zeta \!=\! \delta \theta^2 (\alpha B_K \!+\! B_\text{DL} \hat{m}_z)$. We observe that, while both equilibrium positions are stable only under the anisotropy field, the DL torque competes with the Gilbert damping in one equilibrium position in order to destabilise it. Assuming $B_\text{DL} \!>\! 0$, $\hat{m}_z \!=\! -1$ becomes unstable once the DL torque overcomes the Gilbert damping, $B_\text{DL} \!\geq\! \alpha B_K$. At this point, the magnetisation is forced to the $\hat{m}_z \!=\! +1$ position, as it is the only stable equilibrium position remaining. Dynamically, a magnetisation initially oriented along $\hat{m}_z \!=\! -1$ precesses about the $\hat{\bm{z}}$ axis, with its orbit opening away from the unstable equilibrium until closing into the stable equilibrium.

\subsubsection{Spin-transfer torque switching of perpendicular and in-plane magnetic state}

Now we consider STT switching of an in-plane magnetic state. The anisotropy energy includes both an easy plane component along the $\hat{\bm{z}}$ direction, and an easy axis component along the $\hat{\bm{y}}$ direction. The DL torque is oriented along the easy axis. The effective field is $\bm{B} = B_\text{ea} \hat{m}_y \hat{\bm{y}} + B_\text{DL} \hat{\bm{m}} \times \hat{\bm{y}} - B_\text{ep} \hat{m}_z \hat{\bm{z}}$, with $B_\text{ea(ep)} = 2 M_s K_\text{ea(ep)}$ and $K_\text{ea(ep)}$ the easy axis (easy plane) anisotropy energy. Similar to the previous system, the effective field includes the anisotropy field along the easy axis, and the DL field which winds about the easy axis, with the additional easy plane field which forces the magnetisation back to the $x$-$y$ plane. Like before, the system has two equilibrium positions, along both directions of the easy axis, $m_y \!=\! \pm 1$. We define spherical coordinates with $\theta$ the polar angle about $\hat{\bm{y}}$, and $\varphi$ the azimuthal angle about $\hat{\bm{x}}$. With this, the stability criterion reads $\zeta = \delta \theta^2 (\alpha B_\text{ea} + B_\text{DL} m_y + B_\text{ep} (\alpha \,\text{sin}^2\varphi + m_y \,\text{sin}\,\varphi \,\text{cos}\,\varphi))$. The stability now depends on the direction along which the magnetisation is perturbed out of its equilibrium, as represented by the term proportional to the easy plane field. We average over all $\varphi$ directions, obtaining $\zeta = \delta \theta^2 (\alpha B_\text{ea} + B_\text{DL} m_y + \frac{1}{2}\alpha B_\text{ep})$. The critical DL field to reverse the magnetisation is therefore $B_\text{DL} = \alpha(B_\text{ea} + \frac{1}{2} B_\text{ep})$. 

We observe that, for the same easy axis anisotropy energy (and therefore the same thermal stability), the critical torque required to switch an in-plane magnetic state is larger than that of an out-of-plane state. This is because the in-plane system also presents an easy plane anisotropy which protects the dynamical stability of the equilibrium states. Indeed, by forcing the magnetisation to the $x$-$y$ plane, the magnetisation cannot precess away from the equilibrium positions along the $\hat{\bm{y}}$ axis. On the other hand, for the PMA system the magnetisation can freely precess about the equilibrium positions along $\hat{\bm{z}}$. By analysing the dynamic stability of the equilibrium configurations, we have proven the relevance of PMA for efficient MRAM devices, as was introduced in section \ref{sec:STTmechanism}. This result is not original to this thesis, but is known from Ref. \cite{sun_spin-current_2000}. However, the method used therein involves obtaining the exact trajectory of the conservative system, and then analysing the average energy changes over the trajectory including the non-conservative terms. I believe the method here presented is simpler as it does not involve solving for an exact trajectory, and can be therefore applied to more complicated systems, as well as it is consistent in the approximations used throughout.

\subsection{LLG equation: numerical simulation}

We now direct our attention towards the numerical simulation of the magnetisation dynamics. Such simulations are necessary for more complicated systems where an analytical characterisation of the equilibrium is out of reach, as well as to simply observe the dynamical switching process.

When numerically simulating the LLG dynamics, preserving the magnitude of the magnetisation vector may be a sensible issue. While several specific numerical methods have been developed for this purpose, their technical complexity may difficult their implementation ---see Refs. \cite{reichel_a-comparative_2022, botha_stabilisation_2025} for ad hoc discussions. Alternatively, the magnetisation length may be constrained by a phenomenological extra term in the LLG equation which dynamically stabilises the evolution about $|\hat{\bm{m}}| \!=\! 1$ in a relaxation-time fashion; while preserving the angular dynamics of the original equation. By these means, a modified LLG equation is obtained, which can be directly solved by a standard ordinary differential equation solver. Throughout this thesis we use said method, proposed by Ref. \cite{botha_stabilisation_2025}, to obtain physically sound simulations of the LLG dynamics, which is described as follows.

Eq. \eqref{eq:LLG-2} can in principle be inserted as is to a standard ordinary differential equation solver. However, the dynamics occur in the $\theta$-$\varphi$ plane, and at each time step the magnetisation is updated with a perpendicular component of order $\Delta t$ while the radial component remains unchanged, effectively breaking the constrain on the magnetisation magnitude. Overall, throughout the evolution the magnetisation length increases as $|\bm{m}| \!-\! M_\text{s} \!\sim\! N_t (\Delta t)^2$, with $\Delta t$ the discrete time step, and $N_t$ the number of iterations. To sort this issue, we note that the LLG dynamics occur exclusively along the $\hat{\bm{\theta}}$ and $\hat{\bm{\varphi}}$ axes, and we may introduce an additional term along the radial direction which stabilises the magnetisation length throughout the evolution while preserving the physically relevant dynamics. 

For this, let's return to Eq. \eqref{eq:LLG-1}. To cast the equation as $\text{d}_t \bm{m} = \bm{f}(\bm{m})$ we replace the time derivative in the right hand side, where a triple cross product involving the magnetisation's time derivative appears, $\bm{m} \!\times\! (\bm{m} \!\times\! \text{d}_t \bm{m}) = \frac{1}{2} \bm{m} \,\text{d}_t |\bm{m}|^2 - |\bm{m}|^2 \text{d}_t \bm{m}$, where we used $\text{d}_t |\bm{m}|^2 = 2 \bm{m} \!\cdot\! \text{d}_t \bm{m}$. For a constant magnitude magnetisation the first term is zero, while the second term is non-zero in the $\theta$-$\varphi$ plane. However, the numerical solution of the dynamical equation by a standard method breaks this constrain on the magnetisation magnitude. We therefore allow for the first term to be non-zero, and use it to counter-act the numerical distortions. Motivated by a relaxation-time-like equation of motion, we impose the equation of motion $\text{d}_t |\bm{m}|^2 = \tau_\text{LLG}^{-1} (M_\text{s}^2 \!-\! |\bm{m}|^2)$ on the magnetisation magnitude, which has solution $|\bm{m}|^2(t) = M_\text{s}^2 + \text{e}^{-t/\tau_\text{LLG}} (|\bm{m}_\text{i}|^2 - M_\text{s}^2)$, for the initial condition $\bm{m}_\text{i}$. Therefore, if at any time step the magnetisation length is above saturation, the equation of motion will exponentially stabilise it back. With this, we obtain the LLG equation modified for direct numerical simulation.
\begin{equation}
    \text{d}_t \bm{m} = -\frac{\gamma}{1 + \alpha^2} \Big[ \bm{m} \times \bm{B} + \frac{\alpha}{M_\text{s}}\, \bm{m} \times \big( \bm{m} \times \bm{B} \big) \Big] - \frac{1}{M_\text{s}^2 \tau_\text{LLG}} \bm{m} \big( \big|\bm{m}\big|^2 - M_\text{s}^2 \big) \text{ .}
    \label{eq:LLG-num}
\end{equation}
We are finally left to select an adequate value for the relaxation parameter $\tau_\text{LLG}$. To counteract the increase in the magnetisation length generated by the LLG dynamics in the $\theta$-$\varphi$ plane, we choose $\tau_\text{LLG}$ of order $\sim \Delta t$, so the numerical evaluation of the stabilisation term in Eq. \eqref{eq:LLG-num} is of order $(\Delta t)^{0}$, and its magnitude is therefore primarily dictated by the physically relevant variables $\bm{m}$ and $M_\text{s}$, rather than by numerical parameters. Finally, by numerical inspection, we find an overall good performance of $\tau_\text{LLG} \!=\! 5 \Delta t$. Throughout this thesis, the numerical simulations of LLG dynamics correspond to Eq. \eqref{eq:LLG-num} solved by the standard Runge-Kutta method.

\section{Spin-torque mechanisms and magnetisation dynamics}

The LLG equation describes the magnetisation dynamics under the influence of an effective field $\bm{B}$. While we have detailed how some conservative contributions to the field emerge from the magnetic energy, we have yet to include the driving of the magnetisation by spin-torque effects, such as the STT and SOT mechanisms. In this section we develop a rigorous description of the spin-torque mechanisms and their effect on the magnetisation dynamics enabling magnetisation reversal.

\subsection{A one-dimensional scattering model for STT}
\label{sec:STTmodel}
We begin describing a simple model for the STT mechanism, where the interaction between the magnetisation and the non-equilibrium spin source emerges in a fairly intuitive manner. This model illustrates how the spin-torque mechanisms enable magnetisation driving. 

\begin{figure}[t!]
    \centering
    \includegraphics[width=\textwidth]{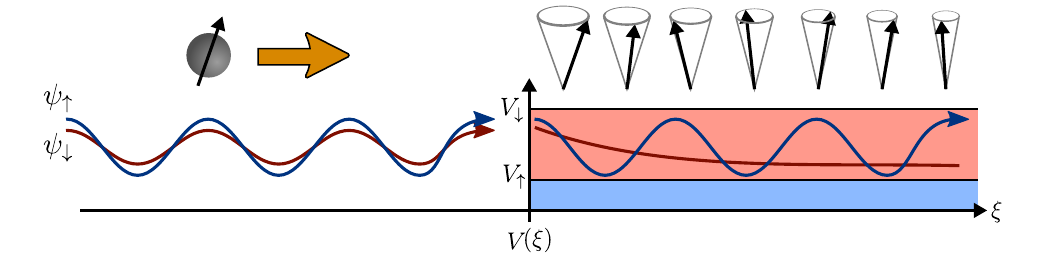}
    \caption{Scattering of an electron incident on the spin-dependent potential step $V_{\uparrow, \downarrow}$. The spin up component is transmitted through the barrier, while the spin down component evanescently decays. As a result, the spin polarisation of the transmitted wave converges to the up direction while precessing.}
    \label{fig:STTscattering}
\end{figure}

We consider a one-dimensional electron scattering problem from a media with no spin splitting to a media with a finite spin splitting, representing the electron flow from the non-magnetic spacer towards the free ferromagnet in a perpendicular current spin valve. The system is described by a spin-dependent step potential, with $\xi$ the one-dimensional spatial variable.
We consider the spin quantisation axis is along some axis $\hat{\bm{z}}$ (with no particular relation to the propagation direction $\xi$), such that the potential is $V(\xi\!<\!0) \!=\! 0$, and $V(\xi\!>\!0) \!=\! V_{\,\uparrow, \downarrow}$ for the spin up ($\uparrow$, along $+\hat{\bm{z}}$) and spin down ($\downarrow$, along $-\hat{\bm{z}}$) states, with $V_{\downarrow} \!>\! V_{\uparrow} \geq 0$. The system is depicted in Fig. \ref{fig:STTscattering}.
By solving the spin-scattering problem of an electron on the surface of the magnetic media, we will show the transfer of angular momentum from the electric current to the ferromagnet.

Let us begin recalling the basic solutions to the spinless scattering of a free electron in a step potential $V$ \cite{sakurai_modern_2021}. An electron with energy $E \!>\! 0$ impacts the potential step from the left, resulting in a transmitted component to the right and a reflected component to the left. These components are respectively represented by the wave functions $\psi_\text{i}$, $\psi_\text{r}$, and $\psi_\text{t}$. For $E \!>\! V$, all three components are travelling waves, where the wave vector in the right is modified due to the finite potential $V$, yielding $k_V = \hbar^{-1} (2m(E - V))^{1/2}$. On the other hand, for $E \!<\! V$, the electron cannot propagate through the right media, resulting in an evanescent wave characterised by the `wave vector' $k_V = \hbar^{-1} |(2m(E - V))^{1/2}|$ ---which is not properly a wave vector, but rather a decay rate--- while the reflected component remains a travelling wave. The wave functions are shown in table \ref{tab:step_potential}.

\begin{table}
\centering
\begin{tabular}{|Sr|Sc|Sc|} \hline
    & $E < V$ & $E > V$ \\ \hline
    incident ($\xi < 0$) & $\psi_\text{i} = a \text{e}^{\text{i} k \xi}$ & $\psi_\text{i} = a \text{e}^{\text{i} k \xi}$ \\
    reflected ($\xi < 0$) & $\psi_\text{r} = r \text{e}^{-\text{i} k \xi}$ ; with $r = a \frac{(k - \text{i} k_V)^2}{k^2 + k_V^2}$ & $\psi_\text{r} = r \text{e}^{-\text{i} k \xi}$ ; with $r = a \frac{k - k_V}{k + k_V}$ \\
    transmitted ($\xi \geq 0$) & $\psi_\text{t} = t \text{e}^{-k_V \xi}$ ; with $t = a \frac{2k (k - \text{i} k_V)}{k^2 + k_V^2}$ & $\psi_\text{t} = t \text{e}^{\text{i} k_V \xi}$ ; with $t = a \frac{2k}{k + k_V}$ \\
    \multirow{2}{*}{wave vectors} & $k = \hbar^{-1} \sqrt{2mE}$ & $k = \hbar^{-1} \sqrt{2mE}$ \\
    & $k_V = \hbar^{-1} \big| \sqrt{2m(E - V)} \big|$ & $k_V = \hbar^{-1} \sqrt{2m(E - V)}$ \\ \hline
\end{tabular}
\caption{Solutions to the one-dimensional scattering problem on a potential step $V(\xi) = V H(\xi)$, with $H$ the Heaviside step function.}
\label{tab:step_potential}
\end{table}

Now back to the spin-dependent potential. The spinor scattering problem may be treated as two sets of the spinless problem, where the wave functions now comprise two components, $\psi = (\psi_{\uparrow} ,\, \psi_{\downarrow})^\text{t}$. The incident state is characterised by a spin polarisation along some direction $\hat{\bm{n}}$, given by $\psi_{\hat{\bm{n}}} = (\text{cos}\,\alpha/2 ,\, \text{sin}\,\alpha/2)^\text{t}$, where we consider $\hat{\bm{n}}$ to lie within the $x$-$z$ plane with an angle $\alpha$ with respect to $\hat{\bm{z}}$. We consider the electron energy $E$ such that only the spin up component propagates through the magnetic media ($V_{\uparrow} \!<\! E \!<\! V_{\downarrow}$). The incident, reflected, and transmitted waves are
\begin{subequations}
\begin{equation}
    \psi_\text{i} = L^{-1/2} \text{e}^{\text{i} k \xi} \begin{pmatrix} \psi_{\hat{\bm{n}},\uparrow} \\ \psi_{\hat{\bm{n}}, \downarrow} \end{pmatrix} \text{ ,}
\end{equation}
\begin{equation}
    \psi_\text{r} = L^{-1/2} \text{e}^{-\text{i} k \xi} \begin{pmatrix} \psi_{\hat{\bm{n}},\uparrow} \frac{k - k_{\uparrow}}{k + k_{\uparrow}} \\
    \psi_{\hat{\bm{n}}, \downarrow} \frac{(k - \text{i} k_{\downarrow})^2}{k^2 + k_{\downarrow}^2} \end{pmatrix} \text{ ,}
\end{equation}
\begin{equation}
    \psi_\text{t} = L^{-1/2} \begin{pmatrix} \text{e}^{\text{i} k_{\uparrow} \xi} \psi_{\hat{\bm{n}}, \uparrow} \frac{2k}{k + k_{\uparrow}} \\
    \text{e}^{-k_{\downarrow} \xi} \psi_{\hat{\bm{n}}, \downarrow} \frac{2k (k - \text{i} k_{\downarrow})}{k^2 + k_{\downarrow}^2} \end{pmatrix} \text{ ,}
\end{equation}
\end{subequations}
where $k_{\uparrow} = \hbar^{-1} (2m(E \!-\! V_{\uparrow}))^{1/2}$ is the wave vector for the propagating spin up component, $k_{\downarrow} = \hbar^{-1} |(2m(E \!-\! V_{\downarrow}))^{1/2}|$ is the decay rate for the evanescent spin down component, and $L$ is the normalisation length of the system.

The propagating waves transport charge and spin throughout the system. The charge current is defined as $I = -\frac{e \hbar}{m} \,\text{Im}\, (\psi^* \partial_\xi \psi)$, while the spin current is $\bm{s}_{I}^{} = \frac{\hbar}{m} \,\text{Im}\, (\psi^* \bm{s} \partial_\xi \psi)$, with $\bm{s} = \frac{\hbar}{2} \tilde{\bm{\sigma}}$ the spin operator, and $\tilde{\bm{\sigma}}$ the Pauli vector. Note that the vector character of the spin current $\bm{s}_{I}^{}$ refers to the direction of the spin polarisation of the current, while the propagation direction of the currents is always along the $\xi$ axis in the one-dimensional system. The charge current of the incident, reflected and transmitted waves is given by 
\begin{subequations}
\begin{equation}
    I_\text{i} = -k \frac{e \hbar}{m} \text{,}
\end{equation}
\begin{equation}
    I_\text{r} = k \frac{e \hbar}{m} \, \frac{k^2 + k_{\uparrow}^2 - 2 k k_{\uparrow} \,\text{cos}\,\alpha}{(k + k_{\uparrow})^2} \text{ ,}
\end{equation}
\begin{equation}
    I_\text{t} = -k_{\uparrow} \frac{e \hbar}{m} \, \frac{4k^2 \,\text{cos}^2\alpha/2}{(k + k_{\uparrow})^2} \text{ ,}
\end{equation}
\label{eq:step_potential-jc}
\end{subequations}
and the spin currents are
\begin{subequations}
\begin{equation}
    \bm{s}_{I,\text{i}} = k \frac{\hbar^2}{2m} \Big[ \text{cos}\,\alpha \,\hat{\bm{z}} + \text{sin}\,\alpha \,\hat{\bm{x}} \Big] \text{ ,}
\end{equation}
\begin{equation}
\begin{split}
    \bm{s}_{I,\text{r}} = -k \frac{\hbar^2}{2m} \Bigg[ & \frac{(k^2 + k_{\uparrow}^2) \text{cos}\,\alpha - 2 k k_{\uparrow}}{(k + k_{\uparrow})^2} \hat{\bm{z}} + \frac{(k - k_{\uparrow}) \,\text{sin}\,\alpha}{(k + k_{\uparrow}) (k^2 + k_{\downarrow}^2)} \Big( (k^2 - k_{\downarrow}^2) \hat{\bm{x}} - 2 k k_{\downarrow} \hat{\bm{y}} \Big) \Bigg] \text{ ,}
\end{split}
\end{equation}
\begin{equation}
\begin{split}
    \bm{s}_{I,\text{t}} = k \frac{\hbar^2}{2m} \Bigg[ \frac{4 k k_{\uparrow} \,\text{cos}^2 \alpha/2}{(k + k_{\uparrow})^2} \hat{\bm{z}} + & \frac{2 \text{e}^{-k_{\downarrow} \xi} k \,\text{sin}\,\alpha}{(k+k_{\uparrow}) (k^2 + k_{\downarrow}^{2})} \Big( 
    (k k_{\uparrow} + k_{\downarrow}^2) (\hat{\bm{x}} \,\text{cos}\, k_{\uparrow} \xi - \hat{\bm{y}} \,\text{sin}\, k_{\uparrow}\xi) \\& + (k k_{\downarrow} - k_{\uparrow} k_{\downarrow}) (\hat{\bm{x}} \,\text{sin}\, k_{\uparrow} \xi + \hat{\bm{y}} \,\text{cos}\, k_{\uparrow} \xi) 
    \Big) \Bigg] \text{ .}
\end{split}
\end{equation}
\label{eq:step_potential-js}
\end{subequations}
The total current throughout the system is then given by the superposition of the corresponding waves, $I(\xi \!<\! 0) \!=\! I_\text{i} \!+\! I_\text{r}$ and $I(\xi \!>\! 0) \!=\! I_\text{t}$, and equivalently for the spin current.

We now analyse the conservation ---or lack thereof--- of the currents. For the charge current, we observe that Eqs. \eqref{eq:step_potential-jc} are independent of the position $\xi$, and satisfy $I_\text{i} \!+\! I_\text{r} \!=\! I_\text{t}$. The charge current is therefore conserved throughout the entire system. The same is true for the spin current along the quantisation axis, $\hat{\bm{z}} \!\cdot\! \bm{s}_{I}^{}$. This is because both the spin up and spin down scattering problems are independent of one another, and the charge and spin-$z$ currents are simply the result of adding or subtracting the magnitudes of the separate components. The in-plane spin, on the other hand, results from the coherent interference of the up and down components. In the non-magnetic media both spin up and spin down components propagate with the same wave vector, and therefore their relative phase is independent of $\xi$, yielding a constant in-plane spin current. Different is the case within the magnetic media, where the spin down component is evanescent. As a result, the in-plane spin current is continuous at the interface and decays within the magnetic media at a rate $k_{\downarrow}$, which corresponds to the decay rate of the spin down wave; and also rotates at an angular frequency $k_{\uparrow}$, which corresponds to the spin up wave vector. The propagating or evanescent nature of the waves, along with the polarisation of the spin current is illustrated in Fig. \ref{fig:STTscattering}. The total variation of the spin current within the ferromagnet is $\Delta \bm{s}_{I}^{} \!=\! \bm{s}_{I}^{}(\infty) \!-\! \bm{s}_{I}^{}(0)$, yielding
\begin{equation}
    \Delta \bm{s}_{I}^{} = -\frac{\hbar^2}{2m} \, \frac{2 k^2 \,\text{sin}\,\alpha [\hat{\bm{x}} (k k_{\uparrow} + k_{\downarrow}^2) + \hat{\bm{y}} (k k_{\downarrow} - k_{\uparrow} k_{\downarrow})]}{(k + k_{\uparrow}) (k^2 + k_{\downarrow}^2)} \text{ .}
    \label{eq:STT-dsI}
\end{equation}
We now assume that the total spin angular momentum of the system is conserved, as occurs in systems with negligible SOC such as transition metal ferromagnets. Then, the spin loss suffered by the electron propagating within the magnetic media must be absorbed by the media's magnetisation. This yields the equation $V_\text{FM} \text{d}_t \bm{s}_\text{FM}^{} = -\Delta \bm{s}_{I}^{}$, with $\bm{s}_\text{FM}^{}$ the spin density of the ferromagnet, and $V_\text{FM}$ its volume. The magnetisation $\bm{m}$ is proportional to the spin density as $\bm{m} \!=\! -\gamma \bm{s}_\text{FM}^{}$, leading to the dynamic equation for the magnetisation $\text{d}_t \bm{m} \!=\! \gamma V_\text{FM}^{-1} \Delta \bm{s}_{I}^{}$. The term on the right hand side of the dynamic equation corresponds to the torque exerted on the magnetisation by the absorption of a spin current: the spin transfer torque. This argument for obtaining the STT dynamics based on spin conservation is many times referred to as the \textit{bookkeeping} argument \cite{haney_current_2008}. We note, however, that the spin is only truly conserved in absence of SOC.

Let's recall that the $(\hat{\bm{x}}, \hat{\bm{y}}, \hat{\bm{z}})$ coordinate system of the spin polarization does not hold any particular relation with the spatial coordinate $\xi$, but merely indicate that the spin quantisation axis of the potential is $\hat{\bm{z}}$, and the incident spin current lies in the $x$-$z$ plane.  With this in mind, we rewrite the dynamic equation as 
\begin{equation}
    \text{d}_t \bm{m} = -\gamma \big( \tau_\text{DL} \hat{\bm{m}} \!\times\! (\hat{\bm{m}} \!\times\! \hat{\bm{n}}) + \tau_\text{FL} \hat{\bm{m}} \!\times\! \hat{\bm{n}} \big) \text{ ,} 
\end{equation}
with $\hat{\bm{m}} = \bm{m} / M_\text{s}$ the magnetisation unit vector. Here, the parameters $\tau_\text{DL(FL)}$ determine the magnitude of the torque along each direction, with $\tau_\text{DL} = (\hat{\bm{x}} \!\cdot\! \Delta \bm{s}_{I}^{}) V_\text{FM}^{-1} / \text{sin}\,\alpha$, and $\tau_\text{FL} = (\hat{\bm{y}} \!\cdot\! \Delta \bm{s}_{I}^{}) V_\text{FM}^{-1} / \text{sin}\, \alpha$. The first term emerges from the absorption of the incident spin current in the direction perpendicular to the magnetisation, and drives $\hat{\bm{m}}$ to a stable position aligned antiparallel to the incident spin current, $\hat{\bm{m}} \rightarrow -\hat{\bm{n}}$. Because of this, it is deemed a DL torque. 
The second term, on the other hand, derives from a spin current component not present in the incident wave, which is generated by the dephasing of the up and down components  upon scattering. This term induces a precessional movement of $\bm{m}$ about $\hat{\bm{n}}$, and it is therefore called a FL torque. From Eq. \eqref{eq:STT-dsI} we note that the sign of $\tau_\text{DL}$ is entirely determined by the incident spin current, whereas that of $\tau_\text{FL}$ also depends on the interface parameters and the energy of the incident wave. In particular, a perfect transmission of the spin up component ($k_{\uparrow} \!=\! k$) results in a vanishing FL torque. These characteristics show that the DL torque constitutes the main driving mechanism in STT, as confirmed by more detailed calculations and experimental results \cite{slonczewski_currents_2002, stiles_anatomy_2002, sankey_measurement_2007,ralph_spin_2008}. Altogether, the torques drive the magnetisation to a position antiparallel to the injected spin, allowing to control the magnetisation direction. 
\cite{slonczewski_current-driven_1996}

\subsection{A rigorous derivation of the spin-torque dynamics}

The bookkeeping argument serves to intuitively understand the STT mechanism. However, it neglects the actual interaction between the current-driven spin source and the magnetisation. We now develop a more rigorous approach to the spin-torque mechanisms. The following derivation is based on Refs. \cite{ralph_spin_2008, haney_current_2008}.

We consider a magnetic material described the effective single-particle hamiltonian within the local spin density approximation \cite{ralph_spin_2008}, 
\begin{equation}
    H = \int \text{d}^3 \bm{r}\, \frac{\hbar^2}{2m} \Big( \partial_{\bm{r}} \psi^\dagger \!\cdot\! \partial_{\bm{r}} \psi \Big) - e V_\text{ext}(\bm{r}) \psi^\dagger \psi - eV_\text{xc}(\bm{r}) \psi^\dagger \psi - \gamma_s \bm{B}_\text{xc}(\bm{r}) \!\cdot\! \bm{s}(\bm{r}) \text{ .}
    \label{eq:LSDAhamiltonian}
\end{equation}
The Hamiltonian is expressed in the second quantisation formalism, with $\psi^\dagger = (\psi_{\uparrow}^\dagger(\bm{r}), \psi_{\downarrow}^\dagger(\bm{r}))$ the spinor creation operator at position $\bm{r}$. The spin density operator is given by $\bm{s} = \psi^\dagger \frac{\hbar}{2} \tilde{\bm{s}} \psi$, with $\tilde{\bm{s}}$ the Pauli vector acting on the spin degree of freedom. 

The first term in Eq. \eqref{eq:LSDAhamiltonian} represents the kinetic energy, with $\partial_{\bm{r}}$ the gradient acting on the real space coordinates. The second term represents the electric potential, where $V_\text{ext}$ is the external scalar potential emerging from non-electron sources, such as the crystal field generated by the lattice ions. The exchange-correlation terms, $V_\text{xc}$ and $\bm{B}_\text{xc}$, emerge from many body effects, such as electron-electron interaction and exchange interaction, and effectively capture these effects for the single-particle Hamiltonian. These many body effects, and in particular the exchange interaction, generate a finite spin density in the many body ground state $\langle \bm{s} \rangle$, which is responsible for the spontaneous magnetisation of the ferromagnetic material. In the local spin density approximation the exchange-correlation field $\bm{B}_\text{xc}$ is assumed to be parallel to the local spin density, $\bm{B}_\text{xc} / |{B}_\text{xc}| \!=\! \langle \bm{s} \rangle / |\langle \bm{s} \rangle|$ at all $\bm{r}$.

The spin density operator satisfies the Heisenberg equation $\text{d}_t \bm{s} = (\text{i} \hbar)^{-1} [\bm{s}, H]$, with $[\cdot , \cdot]$ the commutator. Calculating the commutator we obtain
\begin{equation}
\begin{split}
    \text{d}_t \bm{s} =&\, -\gamma_s \bm{B}_\text{xc} \times \bm{s} - \partial_{\bm{r}} \bm{Q}
    \text{ ,}
\end{split}
\label{eq:LSDAspindynamics}
\end{equation}
with $\bm{Q} = \frac{\hbar}{2} \,\text{Im}\, \psi^\dagger \bm{s} \partial_{\bm{r}} \psi$ the spin current density operator, obtained from the commutator of the spin with the kinetic term of the hamiltonian. Notice that $\bm{Q}$ is actually a second rank tensor, as it has spin and spatial components, where the divergence acts on the spatial coordinates.


Consider the system is subject to an applied current, driving the system out-of-equilibrium as occurs in the spin-torque mechanisms. We decompose the macroscopic expectation value of an observable $\mathcal{O}$ as a current-independent component related to the equilibrium state, $\langle \mathcal{O} \rangle_\text{0}$, and a current-induced component related to the difference between the full non-equilibrium and equilibrium states, $\delta \langle \mathcal{O} \rangle$; namely, $\langle \mathcal{O} \rangle \!=\! \langle \mathcal{O} \rangle_0 \!+\! \delta \langle \mathcal{O} \rangle$. The spontaneous magnetisation corresponds only to the equilibrium component of the spin density, $\bm{m} \!=\! -\gamma \langle \bm{s} \rangle_0$, with $|\bm{m}| \!=\! M_\text{s}$ because we assume the magnetisation is always at saturation. The exchange-correlation field is, by construction, parallel to the full non-equilibrium expectation value of the spin density, and therefore $\bm{B}_\text{xc} \!=\! M_\text{s}^{-1} \gamma |\bm{B}_\text{xc}| (\langle \bm{s} \rangle_0 \!+\! \delta \langle \bm{s} \rangle)$, where we approximate to first order with respect to the current-induced component. The equation of motion for the magnetisation is obtained by taking the expectation value of Eq. \eqref{eq:LSDAspindynamics} for the equilibrium component of the system, 
\begin{equation}
\begin{split}
    \text{d}_t \langle \bm{s} \rangle_0 =&\, -\frac{\gamma_s \gamma |\bm{B}_\text{xc}|}{M_\text{s}} \big( \langle \bm{s} \rangle_0 + \delta \langle \bm{s} \rangle \big) \!\times\! \langle \bm{s} \rangle_0 - \langle \partial_{\bm{r}} \bm{Q} \rangle_0
    \\ \text{d}_t \bm{m} =&\, \frac{\gamma_s \gamma |\bm{B}_\text{xc}|}{M_\text{s}} \bm{m} \!\times\! \delta \langle \bm{s} \rangle
    \text{ ,}
\end{split}
\label{eq:LSDAspindynamics_0}
\end{equation}
where we assume $\langle \partial_{\bm{r}} \bm{Q} \rangle_0 = 0$ to obtain the second line. This assumption is certain in the macrospin approximation, while in a more general case the divergence of the spin current may be recast as $\langle \partial_{\bm{r}} \bm{Q} \rangle \!\propto\! \bm{m} \!\times\! \partial_{\bm{r}}^2 \bm{m}$, which corresponds to a micromagnetic exchange interaction attempting to align a non-collinear magnetic texture \cite{ralph_spin_2008}. Eq. \eqref{eq:LSDAspindynamics_0} corresponds to the equation of motion for the magnetisation under non-equilibrium driving, which is determined by the non-equilibrium spin density generated $\delta \langle \bm{s} \rangle$.

Additional care must be taken for an interfacial setup, as is common for the SOT mechanism. Consider an interface between an insulating ferromagnet and an active SOT material, such that the magnetisation is finite only in the former layer while the non-equilibrium spin density only in the latter. Transport properties are better described by 2D densities within the plane, rather than the 3D densities within Eq. \eqref{eq:LSDAspindynamics_0}. We therefore integrate the out-of-plane direction. In the left side of Eq. \eqref{eq:LSDAspindynamics_0}, $\bm{m}$ is uniform within the entire magnetic layer, and thus we obtain $t_\text{FM} \text{d}_t \bm{m}$, with $t_\text{FM}$ the ferromagnetic layer's thickness. In the right side, $\delta \langle \bm{s} \rangle$ is finite within the SOT layer, while $\bm{m}$ is only within the magnetic layer, and therefore the right side is non-zero only at the interface. We define the exchange energy $J_\text{ex} \!=\! \hbar \gamma_s |\bm{B}_\text{xc} (\bm{r})|_\text{interface}$, such that the spin-dependent hamiltonian term at the interface is $\sim\! \frac{1}{2} J_\text{ex} \hat{\bm{m}} \!\cdot\! \tilde{\bm{s}}$. The dynamic equation reads
\begin{equation}
    \text{d}_t \bm{m} = \frac{\gamma J_\text{ex}}{\hbar M_s t_\text{FM}} \bm{m} \!\times\! \delta \langle \bm{s} \rangle_\text{2D}^{} \text{ ,}
\label{eq:STdynamics}
\end{equation}
where now the non-equilibrium spin density is 2D. From now on we will consider that all the densities are 2D, and drop the subscript.

We have obtained an expression for the spin-torque driving of the magnetisation; however, its relation to the transfer of angular momentum from a spin-polarised current to the magnetisation is not yet clear. Taking the expectation value of Eq. \eqref{eq:LSDAspindynamics} for the full non-equilibrium state of the system we have $\text{d}_t \bm{m} \!=\! \gamma \delta \langle \partial_{\bm{r}} \bm{Q} \rangle$, where we consider a steady state transport regime such that $\text{d}_t \delta \langle \bm{s} \rangle \!=\! 0$.This expression corresponds to the bookkeeping argument used for the STT mechanism in section \ref{sec:STTmodel}, and is only valid in the absence of SOC. Indeed, when including SOC the spin is not conserved, and the books are no longer required to be kept. From a mathematical perspective, additional kinetic terms appear in the spin equation of motion Eq. \ref{eq:LSDAspindynamics} in presence of SOC \cite{shi_proper_2006}. These terms have a finite expectation value only for the current-induced component, and therefore do not affect Eq. \eqref{eq:LSDAspindynamics_0}. 
We observe that the absorption of a spin current and the coupling to a current-induced spin density, which are the common pictures for the STT and SOT mechanisms respectively, are actually not different phenomena but two perspectives of the same effect. For the case of the SOT mechanism, we rely on strong SOC to electrically generate spin, and therefore the latter picture is the adequate.

The magnetisation dynamics represented by Eq. \eqref{eq:LSDAspindynamics_0} captures the spin-torque mechanism; however, it lacks the coupling to an external field, the magnetic anisotropy, and the Gilbert damping terms. This is only because we have not yet bothered to consider them. Indeed, coupling to an external field may be included by a Zeeman-like term in Eq. \eqref{eq:LSDAhamiltonian}, while the magnetocrystalline anisotropy derives from SOC, which we did not consider in Eq. \eqref{eq:LSDAhamiltonian}. These terms are however adequately represented by the classical magnetic energy, as considered in section \ref{sec:Emag}, and do not require the fancy quantum formalism here developed. The damping term, on the other hand, must be phenomenologically introduced in the dynamics. Altogether, we incorporate the spin-torque effects on the classical LLG magnetisation dynamics to obtain
\begin{equation}
    \text{d}_t \bm{m} = -\gamma \bm{m} \!\times\! \bm{B}_\text{con} + \frac{\alpha}{M_s} \bm{m} \!\times\! \text{d}_t \bm{m} + \partial_t \bm{m} \big|_\text{ST} \text{ ,}
\label{eq:STdynamics_LLG}
\end{equation}
with $\partial_t \bm{m}|_\text{ST}$ given by Eq. \eqref{eq:STdynamics}, and $\bm{B}_\text{con} \!=\! - \delta E / \delta \bm{m}$ the conservative effective field derived from the classical magnetic energy $E$. It is also useful to define the torque operator $\bm{T} \!=\! (\hbar M_s)^{-1} J_\text{ex} \bm{m} \!\times\! \bm{s}$, such that $\partial_t \bm{m} |_\text{ST} \!=\! \gamma t_\text{FM}^{-1} \,\delta \langle \bm{T} \rangle$ \cite{manchon_current-induced_2019}. This expression is required in cases where the magnetisation or the exchange coupling cannot be factored out from the non-equilibrium expectation value of the itinerant electrons, as can occur for non-uniform magnetic states for instance. The torque linear response coefficient quantifies the transfer of angular momentum from the current-carrying electrons to the magnetic state through the 2D plane, and therefore takes units of bulk conductivity times a factor $\frac{\hbar}{2e}$. It is commonly referred to as the \textit{spin-torque conductivity} ---the name \textit{torkance} is also found in the literature. If the magnetisation and exchange coupling can be factored out of the expectation value, it is convenient to define the effective SOT field as $\bm{B}_\text{SOT} = - (\hbar M_\text{s} t_\text{FM})^{-1} J_\text{ex} \,\delta \langle \bm{s} \rangle$, such that the spin-torque dynamics enter the LLG equation not by an additional term, but simply by considering the total effective field $\bm{B}_\text{con} + \bm{B}_\text{SOT}$.

\section{Symmetry constraints on the SOT field}
\label{sec:Symm}
In section \ref{sec:SOT_PMA_symmetry} we introduced the crucial role that symmetry constraints play in determining the possible SOT response of a system. The main takeaway there was that high symmetry systems do not allow for PMA switching purely driven by SOT. We now rigorously sustain this conclusion.

The argument developed in section \ref{sec:SOT_PMA_symmetry} was based on the intuitive notion that transforming both our reference frame in which we measure the current-induced spin, as well as the direction of the applied field with respect to the subjacent material, the observed spin must be the same, where the transformation must of course leave the subjacent material invariant. We now formalise this argument in the following way. We consider the system is driven out of equilibrium by an applied electric field $\bm{\mathcal{E}}$, which generates an electric current as well as the effective SOT field $\bm{B}$. The SOT response of the system is also dependent on the magnetisation direction. We therefore write the SOT field as $\bm{B} = \bm{B}(\hat{\bm{m}}, \bm{\mathcal{E}})$. Let $\mathcal{S}$ be a symmetry operation belonging to the system's non-magnetic point group. 
The subjacent crystal is invariant under a transformation by $\mathcal{S}$. Therefore, if the driving field $\bm{\mathcal{E}}$ and the magnetisation are transformed by $\mathcal{S}$, then the non-equilibrium response of the system must by the same as the pre-transformed one, however along the transformed reference frame. We conclude that the SOT field is constrained by 
\begin{equation}
    \mathcal{S}[\bm{B}(\mathcal{S}[\hat{\bm{m}}], \mathcal{S}[\bm{\mathcal{E}}])] = \bm{B}(\hat{\bm{m}}, \bm{\mathcal{E}}) \text{ ,}
    \label{eq:Sconstraint}
\end{equation}
where $\mathcal{S}[\bm{v}]$ denotes the transformation of the vector $\bm{v}$ upon the symmetry operation $\mathcal{S}$. This constraint forces the SOT response to be invariant upon any transformation that leaves the subjacent system invariant. We note that we do not need to worry about the full space group of the system, because any translational symmetry is trivially satisfied as we consider that the applied field, the magnetisation, and the SOT response are spatially uniform.

Transport properties are most commonly computed in the linear response regime with respect to the driving field ---as will be done throughout this thesis. Additionally, we intend to dynamically reverse the magnetisation, and thus, we require understanding the dependence of the SOT response with respect to the direction of the magnetisation throughout the unit sphere. It is therefore convenient to express the symmetry-invariance constraint by expanding $\bm{B}$ in powers with respect to its variables, where we will keep only the linear term with respect to $\bm{\mathcal{E}}$, and an arbitrary order with respect to $\hat{\bm{m}}$ for the moment. 
We note that the magnetisation expansion is performed with respect to its direction, not its magnitude. The expansion therefore comes with the subjacent assumption that the functional forms of the torque that have more nodes in the unit sphere are of smaller magnitude, or at least are less relevant to the magnetisation dynamics and can be truncated at some point. The transformation of a vector $\bm{v}$ upon some symmetry operation is expressed by a unitary matrix $R$ acting on $\bm{v}$ as $\mathcal{S}[\bm{v}] = R \bm{v}$ on radial vectors (such as the electric field) or $\mathcal{S}[\bm{v}] = \text{det}(R)\, R \bm{v}$ on axial vectors (such as the magnetisation and SOT field). The expansion can now be written as $\bm{B} = \chi^{0} \bm{\mathcal{E}} + \hat{m}_i \chi^{i} \bm{\mathcal{E}} + \hat{m}_i \hat{m}_j \chi^{ij} \bm{\mathcal{E}} + \dots$, where a sum over repeated indexes is implied. The symmetry constraint \eqref{eq:Sconstraint} now acts on the set of response tensors as $\chi_{ij}^{a b \dots} = \,\text{det}(R)^{(m)-1} R^{-1}_{ik} R^\text{t}_{jl} R_{a \alpha}^\text{t} R_{b \beta}^\text{t} \chi_{kl}^{\alpha \beta \dots}$, where $(m)$ indicates the order of the expansion term with respect to the magnetisation direction.

We now exemplify by obtaining the symmetry-constrained form of the SOT field in an isotropic system with a mirror symmetry perpendicular to the plane ---actually, infinite of them due to the continuous rotation of the original one. We consider a first order expansion with respect to the magnetisation direction, along with the linear response with respect to the driving field. With this, the SOT field is determined by four response tensors ($\chi^{0}$, $\chi^x$, $\chi^y$ and $\chi^z$), each of six components ---we ignore the $z$ component of the electric field, as transport is constrained to the $x$-$y$ plane. Let us first consider the action of the mirror symmetry about the $y$-$z$ plane, $\mathcal{M}_{yz}$. The transformation matrix is $R [\mathcal{M}_{yz}] = \text{diag}\,(-1, 1, 1)$. With this, the response tensors are constrained to $\chi^\alpha = c_\alpha R^{-1} \chi^\alpha R$, with $\alpha \in \{ 0, x, y, z \}$, and $c_0 \!=\! c_x \!=\! -c_y \!=\! -c_z \!=\! -1$. The following components must be zero: $\chi_{xx}^{0}$, $\chi_{yy}^{0}$, $\chi_{zy}^{0}$, $\chi_{xx}^{x}$, $\chi_{yy}^{x}$, $\chi_{zy}^{x}$, $\chi_{xy}^{y}$, $\chi_{yx}^{y}$, $\chi_{zx}^{y}$, $\chi_{xy}^{z}$, $\chi_{yx}^{z}$, and $\chi_{zx}^{z}$. Only by the action of a mirror plane we have reduced the coefficients of the linear response from 24 to 12. The system also presents mirror symmetry with respect to the $x$-$z$ plane. The vanishing coefficients may be obtained from the previous result interchanging the $x$ and $y$ indices. We obtain the following vanishing coefficients: $\chi_{zx}^{0}$, $\chi_{yx}^{x}$, $\chi_{xy}^{x}$, $\chi_{yy}^{y}$, $\chi_{xx}^{y}$, and $\chi_{zy}^{z}$. We now consider the four-fold rotation of $\pi/2$ about the $\hat{\bm{z}}$ axis, called $C_4$, represented by the matrix
\begin{equation}
    R[C_4] = \begin{pmatrix} 0 & -1 & 0 \\ 1 & 0 & 0 \\ 0 & 0 & 1 \end{pmatrix} \text{ .}
\end{equation}
The rotational symmetry relates the $\chi^x$ and $\chi^y$ tensors as $\chi^x = R^{-1} \chi^y R$, and constrains the $\chi^0$ and $\chi^z$ tensors as $\chi^\alpha = R^{-1} \chi^\alpha R$. As a result, the remaining non-zero coefficients are related by $\chi_{xy}^{0} = -\chi_{yx}^{0}$, $\chi_{xx}^{z} = \chi_{yy}^{z}$, and $\chi_{zx}^{x} = \chi_{zy}^{y}$. Altogether, the symmetry-invariant form of the SOT field is given by 
\begin{equation}
    \bm{B} = \chi_\text{FL} \hat{\bm{z}} \!\times\! \bm{\mathcal{E}} + \chi_\text{DL} \hat{\bm{m}} \!\times\! (\hat{\bm{z}} \!\times\! \bm{\mathcal{E}}) + \tilde{\chi}_\text{DL} (\hat{\bm{m}} \!\cdot\! \bm{\mathcal{E}}) \hat{\bm{z}} \text{ ,}
\label{eq:Bsymm_Cinfv}
\end{equation}
where we defined $\chi_\text{FL} \!=\! \chi_{yx}$, $\chi_\text{DL} \!=\! -\chi_{zx}^{x}$, and $\tilde{\chi}_\text{DL} \!=\! \chi_{xx}^{z} \!+\! \chi_{zx}^{x}$. We identify $\chi_\text{FL}$ and $\chi_\text{DL}$ as the FL and DL torques, which respectively cause the magnetisation to precess about $\hat{\bm{z}} \times \bm{\mathcal{E}}$, and converge to a position aligned with $\hat{\bm{z}} \times \bm{\mathcal{E}}$. Additionally, the system allows an anisotropic damping when the magnetisation lies in-plane or out-of-plane, which leads to to an elliptical precession. This term is captured by $\tilde{\chi}_\text{DL}$. We note that any linear combination of the non-zero linear response coefficients can be used to define the symmetry invariant form of the SOT field. We choose the particular representation in \eqref{eq:Bsymm_Cinfv} to emphasise the form of the FL and DL components, and the allowed assymetry with respect to in-plane or out-of-plane magnetisation. 

\subsection{The \textsc{Symmex} method to automatise the symmetry-based expansion}
\label{sec:symmex}

Reducing the form of the tensor response by symmetry arguments can be a quite tedious procedure, as the amount of components increases exponentially with the order of the expansion, and the symmetry operations have to be applied one by one. Alternatively, the symmetry-constrained form of the response may be constructed by using the basis functions of the system's point group \cite{garcia-ovalle_spin-orbit_2023}. Such approach proves to be less tedious, however it is not as systematic. 

In this context, the objectives traced throughout this thesis demanded for me to develop a systematic method to determine the symmetry-invariant form of the SOT field for any point group and expansions to an arbitrary order. This section is dedicated to presenting said method. The computational implementation is found in the repository \cite{medina-duenas_symmex_2022}, which I call \textsc{Symmex}, as in \textit{symmetry expansion}. Here, we will not discuss the details of the numerical implementation, but rather the theoretical basis behind the method, which reduces its implementation to the use of standard linear algebra tools. The \textsc{Symmex} method/library is original work of this thesis. Though it was not presented in any of the thesis' publications, it was a tool constantly used throughout the process.

Let us begin considering a scalar function $f(\vec{x})$, which is linear with respect to its input variable $\vec{x}$, such that $f(\vec{x}) = \vec{c} \!\cdot\! \vec{x}$, with $\vec{c}$ the vector containing the linear coefficients. Let $\mathcal{S}$ be some symmetry operation that transforms $\vec{x}$ by the matrix $R$, such that $\mathcal{S}[\vec{x}] \!=\! R \vec{x}$. For $f$ to be invariant under $\mathcal{S}$ we require $f(\mathcal{S}[\vec{x}]) \!=\! f(\vec{x})$; or equivalently $\vec{c} \!\cdot\! R \vec{x} = \vec{c} \!\cdot\! \vec{x}$. The symmetry constraint imposes a restriction on the vector of coefficients $\vec{c}$, which determines the allowed form of $f(\vec{x})$. We note that the symmetry constraint is equivalent to requiring that $\vec{c}$ be an eigenstate of $R$ with eigenvalue $+1$. Let $\{\vec{r}_i\}$ be the set of eigenvectors of $R$, with respective eigenvalues $\{ r_i \}$, and $\{ \vec{r}^{+}_\alpha \}$ be the set of those eigenvectors of eigenvalue $+1$. Then, the symmetry-constrained form of $f$ is given by $f(\vec{x}) = \sum_\alpha c_\alpha \vec{r}^{+}_\alpha \!\cdot\! \vec{x}$, where the remaining coefficients $\{ c_\alpha \}$ are free ---in practice, the free coefficients are fitted against simulation or experimental data. The vectors $\{ \vec{r}^+_i \}$ define a basis for the symmetry-invariant form of $f$. We have converted the symmetry invariance problem into an eigenvalue problem over the transformation matrix $R$, which can be easily solved by standard tools. We note that the resulting problem is numeric, not symbolic; all the symbols are contained in the $\vec{x}$ and $\{ c_\alpha \}$ variables, whereas the matrix $R$ takes a specific numeric form for a given symmetry operation.

Beyond the linear case, we consider a dependence of order $x^n$. The function is expressed as $f^{(n)}(\vec{x}) = \sum_i c_{i_1 \dots i_n} x_{i_1} \!\cdots\! x_{i_n}$, where the sum over $i$ represents all the different combinations of $n$ components of the vector $\vec{x}$, $x_{i_1} \!\dots\! x_{i_n}$. The tuples of indexes $(i_1, \!\dots\!, i_n)$ are obtained from the set of combinations with replacement of $n$ elements off the set $\{0, \!\dots\!, N_x \}$, with $N_x$ the length of $\vec{x}$, and where the combination is not ordered, as the variables $\vec{x}$ commute. We rephrase the expansion as a vector product by defining the vector $\vec{X}^{(n)} = (\dots, (x_{i_1} \!\cdots\! x_{i_n}), \dots)$, which contains all the combinations of $\vec{x}$ variables of order $n$. We group the respective coefficients in the vector $\vec{C}^{(n)}$. $\vec{X}^{(n)}$ is transformed by the matrix $R^{(n)}$, with elements $R^{(n)}_{ij} = R_{i_1, j_1} \!\cdots\! R_{i_n, j_n}$. Similar to the previous case, the symmetry constraint now requires $\vec{C}^{(n)}$ to be an eigenvector of $R^{(n)}$ with eigenvalue $+1$. Instead of diagonalising the new $R^{(n)}$ matrix, we construct its eigenstates from $R$. Indeed, it is easy to see that the combination of $R$ eigenstates $(\vec{r}_{i_1} \!\cdot \vec{x}) \cdots (\vec{r}_{i_n} \!\cdot \vec{x})$ is transformed by $\mathcal{S}$ only by the scalar factor $r_{i_1} \!\cdots\! r_{i_n}$. With this, we define $\vec{r}^{(n)}_i$ as the $i$-th eigenstate of $R^{(n)}$, with components $\vec{r}^{(n)}_{i,j} = r_{i_1, j_1} \!\cdots\! r_{i_n, j_n}$, and $\{ \vec{r}^{(n)+}_\alpha \}$ as the set of eigenvectors of eigenvalue $+1$. The symmetry-invariant form of $f^{(n)}$ is therefore $f^{(n)}(\vec{x}) = \sum_{\alpha} c_\alpha \vec{r}^{(n)+}_{\alpha} \!\cdot\! \vec{X}^{(n)}$.

We now generalise to a multivariable function. We consider the function $f^{(n, m)} (\vec{x}, \vec{y})$, of order $n$ with respect to the variable $\vec{x}$ and order $m$ with respect to $\vec{y}$. This function may be written as $f^{(n, m)}(\vec{x}, \vec{y}) = (\vec{C}^{(n)} \cdot \vec{X}^{(n)}) (\vec{D}^{(m)} \cdot \vec{Y}^{(m)})$, where $\vec{X}^{(n)}$ and $\vec{C}^{(n)}$ are defined on the same terms as in the previous paragraph, and we use the next letter in the alphabet for the equivalent definition for variable $\vec{y}$. From here, we see that the multivariable problem is simply the product of two single-variable problems. We therefore rephrase the problem in terms of a single vector by defining the direct product $\vec{X}^{(n,m)} = \vec{X}^{(n)} \otimes \vec{Y}^{(m)}$, containing all the possible combinations of $\vec{x}$ and $\vec{y}$ variables of respective orders $n$ and $m$. With this, $f^{(n, m)} = \vec{C}^{(n,m)} \cdot \vec{X}^{(n,m)}$. The vector $\vec{X}^{(n, m)}$ is transformed by the matrix $R^{(n, m)} = R^{(n)} \otimes S^{(m)}$. Its eigenvectors are $\{ \vec{r}^{(n, m)} \} = \{ \vec{r}^{(n)}_{i} \} \otimes \{ \vec{s}^{(m)}_{j} \}$, with eigenvalues $\{ r^{(n, m)} \} = \{ r^{(n)}_i s^{(m)}_j \}$, and $\{ \vec{r}^{(n, m)+}_\alpha \} $ are the eigenvectors with eigenvalue $+1$. We note that $\{ \vec{r}^{(n, m)+}_\alpha \}$ does not simply correspond to the product of the equivalent sets of each individual space ($\{ \vec{r}^{(n)+}_\alpha \} \otimes \{ \vec{s}^{(m)+}_\alpha \}$), but rather to the set where the product of the individual eigenvalues is $+1$. Finally, the symmetry-constrained function is $f^{(n, m)} = \sum_\alpha c_\alpha \vec{r}^{(n, m)+}_\alpha \!\cdot\! \vec{X}^{(n, m)}$.

We must now consider that symmetry invariance is required over an entire symmetry group, rather than only an individual symmetry operation. For this,  we must intersect the solutions between all symmetry operations within the group. For this part, we will relax the notation involving multivariable functions and high-order expansions, as it is not relevant. The symmetry-invariant form of function $f$ under a symmetry operation $\mathcal{S}$ is defined by the set of vectors $\{ \vec{r}^{\mathcal{S}, +}_\alpha \}$. This set constitutes the basis of a vector space; let's call it $V_{\mathcal{S}}$. We now intersect the spaces $V_{\mathcal{S}_1} \cap V_{\mathcal{S}_2} \!\dots\!$ for the symmetry operations $\{ \mathcal{S}_i \}$ generators of the symmetry group. The intersection is computed by the Zassenhaus algorithm, which provides a basis for the intersection space $\{ \vec{r}^{(\cap)}_\alpha \}$ \cite{luks_some_1997, wiki_zassenhaus_2026}. The symmetry-invariant form of $f$ under the entire symmetry group is represented by linear combinations of the vectors forming the basis of the intersection subspace, $f(\vec{x}) = \sum_\alpha c_\alpha \vec{r}^{(\cap)}_\alpha \cdot \vec{X}$. 

We have rephrased the problem of imposing symmetry invariance on a function to a linear algebra problem. Despite the dense mathematics involved in the previous paragraphs, we emphasise that the marrow of the problem reduces to solving the eigenvalue problem of the symmetries' matrix representation, and computing the intersection of vector spaces; two sub-problems that are easily solved by standard tools or algorithms. Our method is based on solving the simplest problem possible, the lowest order expansion constrained by only one symmetry operation, and then scaling the solution for expansions of arbitrary order and an entire symmetry group. With this, we can systematically impose symmetry invariance on an arbitrary function $f(\vec{x}, \vec{y}, \dots)$ ---provided it can be expanded in powers of its variables, of course.

The SOT field is a vector function of the electric field $\bm{\mathcal{E}}$ and the magnetisation direction $\hat{\bm{m}}$. We define the vector containing the cartesian unit vectors as $\vec{e} = (\hat{\bm{x}}, \hat{\bm{y}}, \hat{\bm{z}})$. The vector function $\bm{B}$ is rewritten as a scalar function with the additional variable $\vec{e}$, $B(\bm{\mathcal{E}}, \hat{\bm{m}}, \vec{e}) = e_x B_x(\bm{\mathcal{E}}, \hat{\bm{m}}) + e_y B_y(\bm{\mathcal{E}}, \hat{\bm{m}}) + e_z B_z(\bm{\mathcal{E}}, \hat{\bm{m}})$, of linear dependence with respect to $\vec{e}$. The symmetry-constraint \eqref{eq:Sconstraint} now reads $B(\bm{\mathcal{E}}, \hat{\bm{m}}, \vec{e}) = B(\mathcal{S}[\bm{\mathcal{E}}], \mathcal{S}[\hat{\bm{m}}], \mathcal{S}[\vec{e}])$. Note that the transformation matrix on each variable may be different. Indeed, $\hat{\bm{m}}$ and $\vec{e}$ are axial vectors of three components, whereas $\bm{\mathcal{E}}$ is a radial vector within the $x$-$y$ plane. This does not suppose an issue for the method. The SOT field expanded with respect to the magnetisation direction, and considering the linear response regime, is therefore given by $\bm{B} = \sum_m B^{(1, m, 1)}(\bm{\mathcal{E}}, \hat{\bm{m}}, \vec{e})$, where the superindex indicates the order of the expansion with respect to the variables. Each of the terms in the sum can be readily calculated by the previous method for imposing symmetry-invariance.

Beyond the SOT field, the \textsc{Symmex} library can be used for any type of expansion, provided one defines the necessary variables and the symmetry's representation on said variables. The conductivity tensor can also be expanded in such manner, where we now compute the resulting current $\bm{j}$ rather than the SOT field $\bm{B}$. In this case, $\vec{e}$ transforms as a radial vector. The symmetry-allowed form of a hamiltonian can also be constructed in the same manner. For instance, the-low energy graphene hamiltonian depends on four variables: the momentum, spin, sublattice (pseudospin) and valley; which are respectively represented by the momentum vector, and three sets of Pauli vectors \cite{foa-torres_introduction_2014}. Defining how the symmetries operate on each variable, we may use the method to obtain the form of the hamiltonian.

\section{Electronic calculations}

The crux for evaluating the SOT performance of a material or device ---from the theoretical perspective embraced in this thesis--- is computing the current induced spin density there generated. For this, we require models that can accurately describe the electronic behaviour of a material, as well as transport calculations to obtain their non-equilibrium response upon a driving current. In this section we describe the main framework and methods used for the calculations of the electronic properties of a system, both in equilibrium and non-equilibrium conditions.

\subsection{A brief introduction to the electronic properties of solids}

A crystalline material basically consists of a periodic structure of atoms. This geometric structure is described by a Bravais lattice, defined by the lattice vectors $\{ \bm{A}_i \}$, with $i=0, 1$, where we assume a 2D system. The electronic potential $V(\bm{r})$ is periodic, such that $V(\bm{r} \!+\! \bm{R}) \!=\! V(\bm{r})$, with $\bm{R} = \sum_i n_i \bm{A}_i$ any translation vector of the lattice, and $n_i \in \mathbb{Z}$. We consider a non-interacting system described by the single-particle hamiltonian is $H \!=\! K \!+\! V$ which respects the periodicity of the lattice, with $K$ the kinetic term. The Bloch theorem dictates that the eigenstates in such periodic potential take the form of plane waves with an additional modulation within the unit cell, which is mathematically expressed as $\psi_{\bm{k}}(\bm{r}) \!=\! \text{e}^{\text{i} \bm{k} \cdot \bm{r}} u_{\bm{k}}(\bm{r})$, with $u(\bm{r})$ a periodic function with the same periodicity of the lattice, and $\bm{k}$ the wave vector. The action of the momentum operator $\bm{p} \!=\! -\text{i} \hbar \partial_{\bm{r}}$ on the Bloch states yields $\bm{p} \psi_{\bm{k}}(\bm{r}) \!=\! \text{e}^{\text{i} \bm{k} \cdot \bm{r}} (\bm{p} + \hbar \bm{k}) u_{\bm{k}}(\bm{r})$. In the representation of the periodic functions $u_{\bm{k}}(\bm{r})$, the momentum operator acquires and additional component due to the wave vector $\bm{k}$. For this reason, $\hbar \bm{k}$ ---and simply  $\bm{k}$, as well--- is called the crystal momentum. Let $\{ \bm{B}_i \}$ be the reciprocal lattice vectors, such that $\bm{A}_i \!\cdot\! \bm{B}_j = 2\pi \delta_{i,j}$. Taking into account the periodicity of the complex phase, as well as the real-space function $u_{\bm{k}}(\bm{r})$, we only require position vectors $\bm{r}$ within the real space unit cell and wave vectors $\bm{k}$ within the reciprocal space unit cell ---the first Brillouin zone--- to describe the complete set of eigenstates of the system.

The Bloch theorem provides important information about the fundamental properties of the electronic eigenstates in a lattice. In order to explicitly obtain these eigenstates, we must also model the electronic structure. The method of choice within this thesis is tight-binding models, introduced in the following. 

We consider that at any position $\bm{r}$ the single-particle hamiltonian can be decomposed as $H(\bm{r}) \!=\! H_\text{at}(\bm{r}) \!+\! \Delta V(\bm{r})$, where $H_\text{at}(\bm{r})$ is the hamiltonian of the isolated atom closest to $\bm{r}$, and $\Delta V(\bm{r})$ contains the contributions from all the other atoms. Assuming $\Delta V$ is small, the Hilbert space of the system may be described by the joint set of eigenstates of all atoms in the lattice. We will neglect the overlap between the eigenstates of different atoms such that the basis is orthogonal. In the simplest case we consider there is only one relevant atomic eigenstate per unit cell, $\phi(\bm{r})$, such that the Hilbert space basis is $\{ \phi_{\bm{R}} (\bm{r}) \} \!=\! \{ \phi (\bm{r} \!-\! \bm{R}) \}$. The Bloch eigenstates are constructed as $\psi_{\bm{k}}(\bm{r}) = \sum_{\bm{R}} \text{e}^{\text{i} \bm{k} \cdot \bm{R}} \phi_{\bm{R}} (\bm{r})$ ---which is no more than the Fourier transform of the lattice coordinate $\bm{R}$ to the reciprocal space coordinate $\bm{k}$. The inverse Fourier transform is $\phi_{\bm{R}}(\bm{r}) \!=\! \frac{V}{(2\pi)^{2}} \int_\text{BZ} \text{d}^2\bm{k}\, \text{e}^{-\text{i} \bm{k} \cdot \bm{R}} \psi_{\bm{k}}(\bm{r})$, where the integral runs over the Brillouin zone and $V$ is the system volume. The periodic part of the Bloch states is $u_{\bm{k}} (\bm{r}) = \sum_{\bm{R}} \text{e}^{-\text{i} \bm{k} \cdot (\bm{r} - \bm{R})} \phi(\bm{r} \!-\! \bm{R})$. For the more general case of $N$ relevant eigenstates per unit cell, the basis is $\{ \phi_{\alpha, \bm{R}} \}$, where $\alpha$ indexes the unit cell Hilbert space basis. We define the Fourier transform of the atomic orbitals $\phi_{\alpha, \bm{k}} = \sum_{\bm{R}} \text{e}^{\text{i} \bm{k} \cdot \bm{R}} \phi_{\alpha, \bm{R}}$, such that any linear combination of them satisfies the Bloch theorem, making it an ideal basis for expressing the system's eigenstates.

Having defined a discrete basis for the Hilbert space, we now represent the hamiltonian of the system in it. We introduce the bra-ket notation $| \phi \rangle$, such that $\phi(\bm{r}) = \langle \bm{r} | \phi \rangle$, with $| \bm{r} \rangle$ the eigenstates of the position operator $\bm{\mathcal{R}}$. The hamiltonian is $H = \sum_{\bm{R}, \bm{R}'} \, \sum_{\alpha, \beta} H_{\Delta \bm{R}, n, \beta} |\phi_{\alpha, \bm{R}} \rangle \langle \phi_{\beta, \bm{R}'} |$, with $H_{\bm{R}, n, \beta} = \langle \phi_{\alpha, \bm{R}} | H | \phi_{\beta, 0} \rangle$, and $\Delta \bm{R} \!=\! \bm{R} \!-\! \bm{R}'$. Transforming to reciprocal space, $H = \frac{V}{(2\pi)^{2}} \int \text{d}^2 \bm{k}\, \mathcal{H}_{\bm{k}}$, with $\mathcal{H}_{\bm{k}} = \sum_{\bm{R}, \alpha, \beta} \text{e}^{-\text{i} \bm{k} \cdot \bm{R}} H_{\bm{R}, \alpha, \beta} | \phi_{\alpha, \bm{k}} \rangle \langle \phi_{\beta, \bm{k}}|$. With this, we observe that the full hamiltonian separates into a set of $\bm{k}$-dependent hamiltonians, where the wave vector $\bm{k}$ simply acts as a parameter of the local hamiltonian. The electronic states of the system are obtained by diagonalising $\mathcal{H}_{\bm{k}}$ within the Brillouin zone. At each $\bm{k}$ point there are $N$ states, of energies $\{ E_{n, \bm{k}} \}$ and wave functions $\{ | E_{n, \bm{k}} \rangle \}$. 

The representation of the equilibrium electronic eigenstates in reciprocal space is the band structure of the system. Along with the energies, we may also express the distribution of any microscopic observable $\mathcal{O}$ throughout the band structure, expressed as $\mathcal{O}_{n, \bm{k}} = \langle E_{n, \bm{k}} | \mathcal{O} | E_{n, \bm{k}} \rangle$. The velocity of the Bloch states is central to transport properties. The velocity operator is given by $\bm{v} \!=\! -(\text{i} \hbar)^{-1} [H, \bm{\mathcal{R}}]$. We assume that the position operator is diagonal in the orbital basis, such that $\bm{\mathcal{R}} | \phi_{\alpha, \bm{R}} \rangle = (\bm{R} + \bm{r}_\alpha) | \phi_{n, \bm{R}} \rangle$, with $\bm{r}_\alpha$ the centre of orbital $\phi_\alpha(\bm{r})$ with respect to the unit cell origin. With this, the velocity operator is $\bm{v} =  \frac{V}{(2\pi)^{2}}\int \text{d}^2\bm{k}\, \bm{v}_{\bm{k}}$, with $\bm{v}_{\bm{k}} = \sum_{\bm{R}, \alpha, \beta} (\bm{R} \!+\! \bm{r}_\alpha \!-\! \bm{r}_\beta) \text{e}^{-\text{i} \bm{k} \cdot \bm{R}} H_{\bm{R}, \alpha, \beta} | \phi_{\alpha, \bm{k}} \rangle \langle \phi_{\beta, \bm{k}} |$. The velocity of the Bloch state $| E_{n, \bm{k}} \rangle$ is therefore given by the gradient of its dispersion, $\bm{v}_{n, \bm{k}} = \hbar^{-1} \partial_{\bm{k}} E_{n, \bm{k}}$. Another quantity that is central to spin-related transport is the spin polarisation of the Bloch states, which is called the spin texture. It is given by $\bm{s}_{n, \bm{k}} = \langle E_{n, \bm{k}} | \bm{s} | E_{n, \bm{k}} \rangle$, with $\bm{s}$ the spin operator. We will generalise the nomenclature to call $\mathcal{O}_{n, \bm{k}} = \langle E_{n, \bm{k}} | \mathcal{O} | E_{n, \bm{k}} \rangle$ the $\mathcal{O}$ texture for any operator $\mathcal{O}$.

We have developed a description of all the possible single-particle electronic states in the phase space composed by the position $\bm{r}$ and the wave vector $\bm{k}$, with an additional discrete band index $n$. The system is however composed not by one, but by many electrons. The macroscopic properties of the system can be analysed statistically, in terms of the average number of particles in the microscopic states throughout the phase space. The average occupation of state $|E_{n, \bm{k}} \rangle$ is denoted by $f_{n, \bm{k}}$. In equilibrium the microscopic states are populated by Fermi-Dirac statistics, given by $f_{n, \bm{k}} |_\text{eq} \!=\! f_\text{FD}(E_{n, \bm{k}} \!-\! \varepsilon_\text{F})$, with $f_\text{FD}(E) \!=\! (\text{e}^{E/k_\text{B}T} \!+\! 1)^{-1}$ the Fermi function, $T$ the temperature, and $\varepsilon_\text{F}$ the Fermi level or chemical potential. Though in principle $\varepsilon_\text{F}$ can be a function of the position, we will consider a homogeneous system, such that it is spatially constant. At zero temperature the Fermi-Dirac statistics populates the states of lower energy, where the Fermi level $\varepsilon_\text{F}$ marks the limit between occupied and unoccupied states. At a finite temperature the transition smoothens.

The macroscopic expectation value of an observable $\mathcal{O}$, is given by the sum of its expectation value in each microscopic state, pondered by the probability of occupying said state. Since we are considering infinitely periodic systems, we are more concerned with the $\mathcal{O}$ density, which we denote as $\langle \mathcal{O} \rangle$. Mathematically, $\langle \mathcal{O} \rangle = (2\pi)^{-2} \sum_n \int \text{d}^2 \bm{k}\, f_{n, \bm{k}} \langle \mathcal{O} \rangle_{n, \bm{k}}$. Because the occupation ultimately depends on the energy of the states, a relevant quantity is the density of states $\rho(\varepsilon)$, which indicates the amount of states at an energy $\varepsilon$, such that the overall equilibrium occupation at that energy is $f_\text{FD}(\varepsilon - \varepsilon_\text{F}) \rho(\varepsilon)$. With this, the density of states is 
\begin{equation}
\begin{split}
    \rho(\varepsilon) =&\, (2\pi)^{-2} \sum_n \int \text{d}^2 \bm{k}\, \delta(\varepsilon - E_{n, \bm{k}}) \\
    =&\, \text{Tr}\, \delta(\varepsilon - H) \text{ ,}
\end{split}
\label{eq:DOS}
\end{equation}
where the first expression computes the trace in the Bloch quasiparticle basis, while the second expression is more general.

\subsection{Transport calculations: a semiclassical approach}
\label{sec:SCtransport}

Our ultimate objective is to compute the current-driven spin density in a material in order to evaluate its SOT performance. While in the previous section we focused on the equilibrium description of an electronic system, we now turn our attention towards it's response under an applied electric current ---its transport properties. We begin this path with a transport framework based on the semiclassical dynamics of the Bloch quasiparticles.

We consider system of a known band structure, where a uniform electric field $\bm{\mathcal{E}}$ is applied to drive the system out of equilibrium and generate an electric current. We consider a weak driving field and obtain the first order response of the system. The electric field is described by means of the spatially uniform vector potential $\bm{A}(t)$, such that $\bm{\mathcal{E}} \!=\! -\partial_t \bm{A}$. The hamiltonian is thus modified by minimal coupling, $\bm{p} \rightarrow \bm{p} \!+\! e\hbar^{-1} \bm{A}$, with $\bm{p}$ the canonical momentum. We note here that the translational symmetry of the system is preserved, as the vector potential $\bm{A}$ is spatially uniform, and therefore our toolkit on periodic systems remains valid. However, when introducing the vector potential both the canonical momentum $\bm{p}$ and the crystal momentum $\bm{k}$ become gauge dependent. We therefore introduce the gauge-independent crystal momentum $\bm{k} \!=\! \bm{k}^{(0)} \!+\! e\hbar^{-1} \bm{A}$, with $\bm{k}^{(0)}$ the crystal momentum in absence of an applied field.

The gauge-invariant crystal momentum $\bm{k}$ now constitutes the appropriate phase-space variable. The electric field acts as a force, with dynamic equation $\text{d}_t \bm{k} \!=\! -e \hbar^{-1} \bm{\mathcal{E}}$. Note however that this force does not accelerate the electrons in a kinetic sense, as the electron velocity is not proportional to $\bm{k}$, but is rather represented by the velocity operator. At a given $\bm{k}$ point the instantaneous eigenstates present the same functional form as those of the band structure obtained in equilibrium conditions. However, because the crystal momentum is now time-dependent, the true eigenstates do not correspond to the instantaneous eigenstates. Their first order response with respect to the applied field is given by the first order adiabatic correction. The correction to the instantaneous eigenstate $| E_{n, \bm{k}} \rangle$ is
\begin{equation}
\begin{split}
    | \delta E_{n, \bm{k}} \rangle =&\, -\text{i}\hbar \sum_{m \neq n} \frac{\langle E_{m, \bm{k}} | \text{d}_t E_{n, \bm{k}} \rangle}{E_{n, \bm{k}} - E_{m, \bm{k}}} | E_{m, \bm{k}} \rangle \\
    =&\, \text{i}e \mathcal{E}_j \sum_{m \neq n} \frac{\langle E_{m, \bm{k}} | \partial_{k_j} E_{n, \bm{k}} \rangle}{E_{n, \bm{k}} - E_{m, \bm{k}}} | E_{m, \bm{k}} \rangle
    \text{ ,}
\end{split}
\label{eq:eigenstate_neq}
\end{equation}
where we used the dynamic equation for $\text{d}_t \bm{k}$ to obtain the second line, and a sum over the index $j$ is implied. The true eigenstates are therefore $\{\, | E_{n, \bm{k}} \rangle + | \delta E_{n, \bm{k}} \rangle \,\}$. With this, the $\mathcal{O}$ texture acquires a non-equilibrium component, 
\begin{equation}
    \delta \mathcal{O}_{n, \bm{k}} = \text{Re}\, 2 \langle E_{n, \bm{k}} | \mathcal{O} | \delta E_{n, \bm{k}} \rangle \text{ .}
\label{eq:Otext_neq}
\end{equation}
The electrically-induced $\mathcal{O}$ value for each Bloch state can generate a macroscopic electrically induced $\mathcal{O}$ expectation value when summing over all occupied states. 

This adiabatic correction has been mainly discussed for the case of the velocity operator \cite{xiao_berry_2010}, where the Berry curvature of the bands couples to the applied field to generate a velocity component perpendicular to it, $\delta \bm{v}_{n, \bm{k}} \!=\! e\hbar^{-1} \bm{\mathcal{E}} \!\times\! \bm{\Omega}_{n, \bm{k}}$. This component is commonly referred to as the anomalous velocity, and bridges the relation between transport properties and the topology of the subjacent band structure \cite{adams_energy_1959, thouless_quantized_1982}. Additionally, similar approaches have been made in the context of spin and OAM transport. Indeed, in spin-conserving systems the Berry curvature is opposite in each spin band, leading to a spin Hall effect \cite{sinova_spin_2015}. In systems with OAM textures, an orbital Hall effect emerges from the semiclassical OAM dynamics, where Bloch quasiparticles of opposite velocity acquire an opposite non-equilibrium OAM \cite{go_intrinsic_2018}. A similar approach was performed for the SHE \cite{dimitrova_spin-hall_2005}. Beyond Hall transport and into SOT, a DL torque was shown in magnetic systems with SOC, which emerges from the non-equilibrium spin polarisation of the Bloch states, rather than from the absorption of a spin current \cite{kurebayashi_an_2014}.

Eq. \eqref{eq:Otext_neq} was obtained from quantum corrections to the eigenstates due to the adiabatic dynamics of the momentum. Alternatively, we may rephrase the problem semiclassically, in terms of the dynamics of the $\mathcal{O}$ polarisation for the Bloch states under non-equilibrium driving. Such an approach was originally proposed by constructing a wave packet of Bloch electrons which obeys semiclassical dynamics, where the anomalous velocity emerges from the equations of motion \cite{sundaram_wave-packet_1999}. For the case of SOT, this approach was considered at a qualitative level to explain the origin of the DL torque in Ref. \cite{kurebayashi_an_2014}. In section \ref{sec:2DEG_SOT} we expand on this topic, bringing quantitative precision to this approach for the simple case of an electron gas with no internal structure other than spin, while in section \ref{sec:SpSdynamics} we generalise the method for a graphene system.

Now that we have considered the effects of the driving field on the microscopic states, we focus on the non-equilibrium response of the occupation function \cite{di-ventra_electrical_2008}. To this purpose, we employ the Boltzmann transport equation, which statistically describes the dynamics of an ensemble of many particles, such as the electron gas of Bloch states here considered. The Liouville theorem dictates that the phase-space distribution of a conservative Hamiltonian system is constant, formulated as $\text{d}_t f(\bm{r}, \bm{k}, t) \!=\! 0$. For Bloch electrons in a crystal, however, there are many interactions that we neglect, such as impurities in the material which break the translational symmetry of the lattice, and many-body interactions such as electron-electron and electron-phonon interactions, amongst others. This leads to the breaking of the Liouville theorem, yielding the Boltzmann transport equation, $\text{d}_t f \!=\! \partial_t f|_\text{coll}$. Here, $\partial_t f|_\text{coll}$ is the \textit{collision integral}, which captures all scattering events that break the Liouville theorem. In the most simple case ---and the only one we will consider in this thesis--- the collision integral is treated by the relaxation time approximation, which indicates that the distribution function $f$ relaxes to local equilibrium $f^\text{eq}$ at a time scale $\tau$. Stated mathematically, $\partial_t f|_\text{coll} \!=\! -\delta f / \tau$, with $\delta f \!=\! f \!-\! f^\text{eq}$. For the time-derivative we make use of the dynamic equations for $\text{d}_t \bm{r}$ and $\text{d}_t \bm{k}$ to obtain $\text{d}_t f \!=\! (\partial_t \!+\! \text{d}_t \bm{r} \!\cdot\! \partial_{\bm{r}} \!+\! \text{d}_t \bm{k} \!\cdot\! \partial_{\bm{k}}) f$. In our Bloch-electron gas the distribution is time-independent and spatially uniform, therefore $\text{d}_t f \!=\! -e \hbar^{-1} \bm{\mathcal{E}} \!\cdot\! \partial_{\bm{k}} f$. The Boltzmann equation reads, reinstating the band and momentum subindexes,
\begin{equation}
\begin{split}
    - \frac{\delta f_{n, \bm{k}}}{\tau} =&\, -\frac{e}{\hbar} \bm{\mathcal{E}} \cdot \partial_{\bm{k}} f_{n, \bm{k}} \\
    =&\, \frac{e}{\hbar} \big( \bm{\mathcal{E}} \cdot \partial_{\bm{k}} E_{n, \bm{k}} \big) \,\, \big( \!-\!\partial_E f_\text{FD}(E_{n, \bm{k}} - \varepsilon_\text{F}) \big)
    \text{ ,}
\label{eq:occupation_neq}
\end{split}
\end{equation}
where we assume a uniform relaxation time for all states. We observe that the non-equilibrium occupation $\delta f_{n, \bm{k}}$ displaces electrons from states with a velocity parallel to $\bm{\mathcal{E}}$ to anti-parallel velocity states.

Altogether, the non-equilibrium $\mathcal{O}$ density is
\begin{equation}
    \Delta \langle \mathcal{O} \rangle = \sum_n \int \frac{\text{d}^2 \bm{k}}{(2\pi)^2}\, \Big( f_{n, \bm{k}} \,\delta \mathcal{O}_{n, \bm{k}} + \delta f_{n, \bm{k}} \, \mathcal{O}_{n, \bm{k}} \Big) \text{ ,} 
    \label{eq:O_neq_sc}
\end{equation}
with $\delta \mathcal{O}_{n, \bm{k}}$ and $\delta f_{n, \bm{k}}$ respectively given by Eqs. \eqref{eq:Otext_neq} and \eqref{eq:occupation_neq}. We have here used the capital letter delta, $\Delta$, to emphasise in the notation that the non-equilibrium component refers to the macroscopic $\mathcal{O}$ density, rather than a property of the Bloch states.
We observe two physically distinct terms. The first term emerges from the electrically induced modification of the Bloch states which generates a non-equilibrium $\mathcal{O}$ texture, where all the occupied equilibrium states ---the Fermi sea--- contribute to transport. This term is of intrinsic nature, as the resulting contribution to $\langle \mathcal{O} \rangle$ is fully determined by the crystal lattice via the Bloch states. Explicitly, the Fermi sea contribution to the non-equilibrium $\mathcal{O}$ density is
\begin{equation}
    \Delta \langle \mathcal{O} \rangle_\text{sea} (\varepsilon_\text{F}) = \sum_n \int \frac{\text{d}^2 \bm{k}}{(2 \pi)^2}\, f_\text{FD}(E_{n, \bm{k}} - \varepsilon_\text{F})\, \sum_{m \neq n} -2e \mathcal{E}_j \frac{\text{Im}\, \langle E_{n, \bm{k}} | \mathcal{O} | E_{m, \bm{k}} \rangle \langle E_{m, \bm{k}} | \partial_{k_j} \mathcal{H}_{\bm{k}} | E_{n, \bm{k}} \rangle}{(E_{n, \bm{k}} - E_{m, \bm{k}})^2} \text{ ,}
\label{eq:O_neq_sc_sea}
\end{equation}
where we used $\langle E_{m, \bm{k}} | \partial_{\bm{k}} E_{n, \bm{k}} \rangle \!=\! \langle E_{m, \bm{k}} | \partial_{\bm{k}} \mathcal{H}_{\bm{k}} | E_{n, \bm{k}} \rangle / (E_{n, \bm{k}} \!-\! E_{m, \bm{k}})$. On the other hand, the second term in Eq. \eqref{eq:O_neq_sc} emerges from the scattering between different Bloch states which generates a non-equilibrium occupation, where only the states located at the Fermi surface ---the limit between occupied and unoccupied states in equilibrium--- contribute, as they are the only ones that can scatter to an equilibrium-unoccupied state infinitesimally close in energy. This term is of extrinsic nature, as it is determined by properties that break the ideal Bloch description of the system and contribute to the collision integral of the Boltzmann equation. The Fermi surface contribution is 
\begin{equation}
    \Delta \langle \mathcal{O} \rangle_\text{surf} (\varepsilon_\text{F}) = \sum_n \int \frac{\text{d}^2 \bm{k}}{(2 \pi)^2} \Big( \!-\!\partial_E f_\text{FD}(E_{n, \bm{k}} - \varepsilon_\text{F}) \Big) \, \frac{-e \tau}{\hbar} \big( \bm{\mathcal{E}} \!\cdot\! \partial_{\bm{k}} E_{n, \bm{k}} \big) \, \mathcal{O}_{n, \bm{k}} \text{ .}
\label{eq:O_neq_sc_surf}
\end{equation}
The present framework provides an intuitive interpretation on the physical origin of transport properties in a solid, which can be linked to the equilibrium properties of Bloch states.

\subsection{The Kubo-Bastin formula for quantum transport}
\label{sec:KBtransport}

Transport properties are strongly influenced by extrinsic mechanisms which escape the ideal Bloch description of a solid. The most relevant of such, for the present thesis, are impurities in the crystal, which are represented in the single-particle hamiltonian by an electric potential that breaks the periodicity of the lattice. In strongly disordered systems quantum coherence between scattering events leads to localisation of the electron waves, a feature which is not captured by the semiclassical dynamics of Bloch electrons. Furthermore, it may lead to a failure in the assumption of a subjacent band structure described by Bloch states over which transport is explained. This scenario requires for a transport framework which is non-perturbative with respect to disorder, and includes quantum coherence over the mesoscopic system size. To this purpose, we will employ the Kubo-Bastin formula for quantum transport.

We begin deriving the Kubo-Bastin formula, following Refs. \cite{di-ventra_electrical_2008, chadova_electronic_2017}.
We consider a closed quantum system described by the hamiltonian $H$ and density matrix $\rho$. The system is initially in global equilibrium at temperature $T$, described by the density matrix $\rho_\text{eq} \!=\! \text{e}^{-H / k_\text{B} T} / \mathcal{Z}$, with $\mathcal{Z} \!=\! \text{Tr}\, \text{e}^{-H / k_\text{B} T}$. The system is adiabatically driven out of equilibrium by a weak electric field $\bm{\mathcal{E}}(t)$, which we will consider to first order ---the linear response regime. The electric field is represented by the time-dependent perturbation hamiltonian $H_\mathcal{E} (t) \!=\! e \,\bm{r} \!\cdot\! \bm{\mathcal{E}}(t)$, which we rewrite as $H_\mathcal{E} (t) \!=\! T(t) \tilde{H}_\mathcal{E}$, with $T(t)$ a scalar function containing the time-dependence (scalar in the sense that it is not an operator, but it may still be a vector). With this, our goal is to obtain the linear response tensor $\chi$, such that the macroscopic non-equilibrium expectation value density of an observable $\mathcal{O}$ is given by $\Delta \langle \mathcal{O} \rangle (t) = \langle \mathcal{O} \rangle (t) - \langle \mathcal{O} \rangle_\text{eq} = \chi_j^{} \mathcal{E}_j (t)$, where a sum over the spatial index $j$ is implied.

Standard quantum mechanics dictates that the expectation value density of the observable $\mathcal{O}$ is $\langle \mathcal{O} \rangle \!=\! V^{-1} \,\text{Tr}\, (\rho \mathcal{O})$. Performing first-order time-dependent perturbation theory on the von Neumann equation for the density matrix evolution, we obtain
\begin{equation}
    \rho(t) = \rho_\text{eq} - \frac{\text{i}}{\hbar} \int_{-\infty}^{t} \text{d}\tau\, T(\tau) \big[ \tilde{H}_{\mathcal{E}}^\text{I}(\tau - t), \rho_\text{eq} \big] \text{ ,}
\end{equation}
where we defined the interaction picture operator $\mathcal{A}^\text{I}(t) = \text{e}^{\text{i} H t / \hbar} \mathcal{A} \text{e}^{-\text{i} H t / \hbar}$ for an operator $\mathcal{A}$. With this, the non-equilibrium expectation value of $\mathcal{O}$ is
\begin{equation}
\begin{split}
    \delta \langle \mathcal{O} \rangle (t) =&\, -\frac{\text{i}}{\hbar V} \int_{-\infty}^{0} \text{d}\tau\, T(t + \tau) \,\text{Tr}\, \Big( \Big[ \tilde{H}_{\mathcal{E}}^\text{I} (\tau) \,,\, \rho_\text{eq} \Big] \, \mathcal{O}\Big) \\
    =&\, V^{-1} \int_0^{1/k_\text{B} T} \text{d}\beta \, \int_{-\infty}^{0} \text{d}\tau\, T(t + \tau) \,\text{Tr}\, \Big( \rho_\text{eq} \, \partial_\tau \tilde{H}_{\mathcal{E}}^{I}(\tau - \text{i}\hbar \beta) \, \mathcal{O} \Big) \text{ ,}
\end{split}
\end{equation}
where we used the Kubo identity $[\mathcal{A}^\text{I}(t) , \rho_\text{eq}] = -\text{i}\hbar \rho \int_0^{1/k_\text{B} t} \text{d}\beta\, \text{d}_t \mathcal{A}^\text{I}(t - \text{i} \hbar \beta)$ to obtain the second line. 

At this point, we are at the Kubo formula for linear response. We now assume the system is composed of non-interacting electrons, such that the many-body $N$-particle problem reduces to a single-particle problem populated by Fermi-Dirac statistics, with Fermi level $\varepsilon_\text{F}$. We additionally consider a harmonic form of the applied field, $\bm{\mathcal{E}}(t) \!=\! \text{e}^{-\text{i} (\omega + \text{i}s) t} \bm{\mathcal{E}}_0$, where we will take the d.c. limit $\omega \!\rightarrow\! 0$, and the adiabatic limit $s \!\rightarrow\! 0^{+}$. We define the linear response tensor $\chi$, such that $\Delta \langle \mathcal{O} \rangle (t) = \chi \bm{\mathcal{E}}(t)$. The linear response tensor is expressed as
\begin{equation}
    \chi_j = \frac{\text{i}\hbar}{V} \int \text{d}\varepsilon f_\text{FD}(\varepsilon - \varepsilon_\text{F}) \,\text{Tr}\, \Big[ \delta(\varepsilon - H) \, \mathcal{O} \, \partial_\varepsilon G^{+}(\varepsilon - H) J_j - \text{h.c.} \Big] \text{ ,}
\label{eq:KB}
\end{equation}
with $\bm{J} = -e \bm{v}$ the electric current operator, $G^{+}(\varepsilon - H) = \text{lim}_{s\rightarrow 0^{+}} (\varepsilon - H + \text{i}\hbar s)^{-1}$ the retarded Green function, and where h.c. represents the hermitian conjugate.

Eq. \eqref{eq:KB} is the Kubo-Bastin formula for the linear response of operator $\mathcal{O}$. We will regularise the Dirac delta function using the Green function, as $\delta(\varepsilon \!-\! H) \!=\! -\pi^{-1} \text{Im}\, G^+(\varepsilon \!-\! H)$. With this, transport properties may be readily computed by implementing Eq. \eqref{eq:KB} in the desired system. We may further manipulate this expression to decompose it in Fermi sea and Fermi surface contributions, in order to gain deeper intuition on the nature of the transport phenomena, and also validate our knowledge obtained from semiclassical transport. To this purpose, we use the decomposition proposed in Ref. \cite{bonbien_symmetrized_2020}, where Fermi sea and Fermi surface terms where identified in the antisymmetric and symmetric form of Eq. \eqref{eq:KB} with respect to the permutation $\mathcal{O} \!\leftrightarrow\! \bm{J}$. By these means, we obtain $\chi \!=\! \chi_\text{sea} \!+\! \chi_\text{surf}$, with
\begin{subequations}
\begin{equation}
    \chi_{j ,\, \text{sea}} = \frac{2\hbar}{\pi V} \int \text{d}\varepsilon\, f_\text{FD}(\varepsilon - \varepsilon_\text{F}) \, \text{Im}\, \Big( \text{Tr}\, \Big[ \text{Im}\, G^+(\varepsilon - H) \, \mathcal{O} \, \partial_\varepsilon \text{Re}\, G^+(\varepsilon - H) J_j \Big] \Big) \text{ ,}
\label{eq:KBsea}
\end{equation}
\begin{equation}
    \chi_{j ,\, \text{surf}} = \frac{\hbar}{\pi V} \int \text{d}\varepsilon\, \Big(- \partial_\varepsilon f_\text{FD}(\varepsilon - \varepsilon_\text{F}) \Big) \,\text{Tr} \Big[ \text{Im}\, G^+(\varepsilon - H) \, \mathcal{O} \, \text{Im}\, G^+(\varepsilon - H) \, J_j  \Big] \text{ .}
\label{eq:KBsurf}
\end{equation}
\label{eq:KBseasurf}
\end{subequations}

In Eq. \eqref{eq:KB} and Eqs. \eqref{eq:KBseasurf} disorder is included in the hamiltonian $H$, which is treated on equal footing as the lattice hamiltonian. The Kubo-Bastin framework is therefore, a priori, exact with respect to the effects of disorder. However, computing transport properties requires computing the Green function of the system, as well as the several products and traces of operators. This task is computationally demanding in mesoscopic systems where disorder plays a strong role in transport, and specific numerical methods are required. We will consider two regimes for treating disorder. These regimes correspond to an approximate and a non-perturbative treatment of disorder, which are respectively of simple and demanding numerical implementation. We introduce them in the following.

\subsubsection{The constant broadening approximation}

In the constant broadening approximation disorder is not explicitly included in the hamiltonian $H$, but rather we consider that the effect of disorder is to induce a finite lifetime on the propagation of the electrons throughout the system described by $H$. With this, the hamiltonian simply corresponds to that of the pristine lattice where electrons take the form of Bloch quasiparticles. The finite lifetime is represented by substituting $H \!\rightarrow\! H \!-\! \text{i} \eta$, such that the $H$ eigenstates decay at a rate $\text{e}^{-\eta t / \hbar}$. The retarded Green function is now $G^+(\varepsilon \!-\! H) \!=\! (\varepsilon \!-\! H \!+\! \text{i} \eta)^{-1}$.

The trace in Eqs. \eqref{eq:KBseasurf} can be computed in the basis of Bloch states. With this, we obtain
\begin{subequations}
\begin{equation}
    \chi_{j ,\, \text{sea}} = 2\hbar \int \frac{\text{d}^2\bm{k}}{(2\pi)^2} \sum_{n, m} f_\text{FD}(E_{n, \bm{k}} - \varepsilon_\text{F}) \frac{\text{Im}\, \langle E_{n, \bm{k}} | \mathcal{O} | E_{m, \bm{k}} \rangle \langle E_{m, \bm{k}} | J_j | E_{n, \bm{k}} \rangle}{ (E_{n, \bm{k}} - E_{m, \bm{k}})^2 + \eta^2} \, \frac{(E_{n, \bm{k}} - E_{m, \bm{k}})^2 - \eta^2}{ (E_{n, \bm{k}} - E_{m, \bm{k}})^2 + \eta^2} \text{ ,}
\label{eq:KBsea_eta}
\end{equation}
\begin{equation}
    \chi_{j ,\, \text{surf}} = \frac{\hbar}{\pi} \int \frac{\text{d}^2\bm{k}}{(2\pi)^2} \sum_{n, m} \int \text{d}\varepsilon \Big(-\partial_\varepsilon f_\text{FD}(\varepsilon - \varepsilon_\text{F}) \Big) \frac{ \eta^2 \,\text{Re}\, \langle E_{n, \bm{k}} | \mathcal{O} | E_{m, \bm{k}} \rangle \langle E_{m, \bm{k}} | J_j | E_{n, \bm{k}} \rangle}{ [(\varepsilon - E_{n, \bm{k}})^2 + \eta^2] [(\varepsilon - E_{m, \bm{k}})^2 + \eta^2]} \text{ .}
\label{eq:KBsurf_eta}
\end{equation}
\label{eq:KBseasurf_eta}
\end{subequations}
To implement Eqs. \eqref{eq:KBseasurf_eta} we must simply obtain the band structure of the pristine lattice, obtain the matrix representation of $\mathcal{O}$ and $\bm{J}$ in the eigenbasis, and perform the numerical integrals.

The constant broadening approximation converges to the semiclassical transport result for a small broadening. For the Fermi sea contribution, if $\eta$ is smaller than the energy gaps, all the factors involving $\eta$ are dominated by $(E_{n, \bm{k}} \!-\! E_{m, \bm{k}})$, where we note that the $n \!=\! m$ term is zero because of a null imaginary part of the matrix elements. With this, the correspondence between Eq. \eqref{eq:KBsea_eta} and Eq. \eqref{eq:O_neq_sc_sea} is obtained. For the second term, we have two Lorentzian functions centred at $E_{n, \bm{k}}$ and $E_{m, \bm{k}}$. For a small broadening the Lorentzian functions converge to a Dirac delta. We use $\sum_{n,m} \text{Im}\,G^+(\varepsilon \!-\! E_{n, \bm{k}}) \,\text{Im}\, G^+(\varepsilon \!-\! E_{m, \bm{k}}) = \sum_n [\text{Im}\, G^+(\varepsilon \!-\! E_{n, \bm{k}})]^2$, and $\int \text{d}\varepsilon\, \eta^2 / (\varepsilon^2 + \eta^2)^2 = \pi / 2\eta$. With this, the Fermi surface term reduces to Eq. \eqref{eq:O_neq_sc_surf}, with relaxation time $\tau = \hbar / 2\eta$. We note that at a smaller broadening larger is the relaxation time, where Fermi surface properties diverge in the limit $\eta \rightarrow 0^+$. 

\subsubsection{The Kernel polynomial method: non-perturbative treatment of disorder}

We now describe an approach to transport calculations within the Kubo-Bastin formalism where disorder is treated in a non-perturbative fashion. Here, the hamiltonian of the system comprises both the pristine lattice hamiltonian as well as the non-periodic disorder potential. Computing the Green function by inverting the hamiltonian is numerically prohibitive, as it scales with the cube of the mesoscopic system size $N$ ($\propto\! N^3$). The kernel polynomial method (KPM) overcomes this limitation, resulting in transport calculations of linear order with respect to the system size. We now focus on the polynomial expansion of the Green function ---the most relevant component of the KPM from this thesis' perspective--- and its consequences on the physical interpretation of transport results. For a more complete description of the KPM, we recommend the reader Refs. \cite{weisse_the-kernel_2006, fan_linear_2021}.

The Chebyshev polynomials, $\{ T_m(x) \}$, are a family of polynomials that form a complete basis for real functions within the range $-1 \!<\! x \!<\! 1$. They may be defined recursively, such that $T_0(x) \!=\! 1$, $T_1(x) \!=\! x$, and $T_n(x) \!=\! 2x T_{n-1}(x) \!-\! T_{n-2}(x)$, for $n \!\geq\! 2$. With this, we need not to invert the hamiltonian to obtain the Green function, but we may expand it in Chebyshev polynomials. First we must rescale the hamiltonian $H \!\rightarrow\! \tilde{H}$ such that the eigenvalues of $\tilde{H}$ lie within the $(-1, 1)$ range. We generalise the notation where the tilde represents the rescaled version of any energy-like variable. Any function of the hamiltonian is now expanded in a series of Chebyshev polynomials. For the imaginary part of the Green function we have $\text{Im}\, G^+(\varepsilon \!-\! H) = \sum_m g_m \,\text{Im}\,\bar{G}^+_m(\tilde{\varepsilon}) \, T_m(\tilde{H})$, with
\begin{equation}
    \text{Im}\, \bar{G}^+_m = \frac{(2 - \delta_{0, m}) T_m(\tilde{\varepsilon})}{\pi \sqrt{1 - \tilde{\varepsilon}^2}}
\end{equation}
the coefficients of the expansion. The expansion must of course be finite, which introduces Gibbs oscillations. The $\{ g_m \}$ coefficients damp the oscillations. We use the Jackson kernel, which defines the damping factors as
\begin{equation}
    g_m = \frac{(M + 1 - m) \,\text{cos}\,(\frac{\pi m}{M+1}) + \text{sin}\,(\frac{\pi m}{M+1}) \,\text{cot}\, (\frac{\pi}{M+1})}{M+1} \text{ ,}
\end{equation}
where $M$ is the order of the finite expansion. With this, the Green function does not require inverting the full hamiltonian, but rather applying a series of matrix products.

The finite expansion of the Green function in Chebyshev polynomials induces a broadening of its sharp peaks. Similar to the constant broadening approximation, the numerical broadening represents a quasiparticle lifetime and induces a transport relaxation time. We now obtain an expression for the numerically induced relaxation time. This calculation constitutes an original development of this thesis, presented in Ref. \cite{medina-duenas_optimal_2026}.
Following the procedure of the previous section, the relaxation time derived from the KPM expansion is $\tau_\text{KPM}(\varepsilon_\text{F}) = \hbar \pi^{-1} \int \text{d}\varepsilon\, [\text{Im}\,G^+(\varepsilon_\text{F} - \varepsilon)]^2$, where the Green function must now be expanded in Chebyshev polynomials. We obtain
\begin{equation}
\begin{split}
    \tau_\text{KPM}(\varepsilon_\text{F}) =&\, \frac{\hbar}{\pi \Delta E} \sum_{m_1, m_2} g_{m_1} g_{m_2} \,\text{Im}\, G^+_{m_1}(\tilde{\varepsilon_\text{F}}) \,\text{Im}\, G^+_{m_2}(\tilde{\varepsilon_\text{F}}) \int_{-1}^{1} \text{d}\tilde{\varepsilon}\, T_{m_1}(\tilde{\varepsilon}) T_{m_2}(\tilde{\varepsilon}) \\
\end{split}
\label{eq:KPMtime}
\end{equation}
which must be solved numerically. Here, $\Delta E$ is the bandwidth used to rescale the energy variables. Additionally, the variance of a delta function expanded in Chebyshev polynomials is given by $\eta_\text{KPM}(\varepsilon) = M^{-1} \pi \Delta E (1 - \tilde{\varepsilon}^2 + M^{-1}(3 \tilde{\varepsilon}^2 - 2))^{1/2}$. We therefore try to express the KPM relaxation time as a term proportional to $\eta_\text{KPM}^{-1}$, similar to the relation obtained in the constant broadening approximation. Numerically solving Eq. \eqref{eq:KPMtime}, we find that for a sufficiently large expansion, the KPM relaxation time converges to $\tau_\text{KPM}(\varepsilon) \!=\! 0.925 \hbar \,\eta_\text{KPM}(\varepsilon)^{-1}$.
This relaxation time is of purely numerical origin, as it stems from the numerical method, not from physical mechanisms. However, our objective when employing the KPM method is to simulate physical disorder modelled in the hamiltonian, which induces a physical relaxation time $\tau_p$ due to the scattering of the Bloch electrons on the disorder potential. We must therefore make sure that the extrinsic transport properties are determined by $\tau_p$, rather than $\tau_\text{KPM}$. For this, at a given disorder value the order of the KPM expansion must be increased ---or alternatively, at a given numerical setup the disorder strength must be increased--- until observing that extrinsic transport properties, such as the longitudinal conductivity, are determined by the physical disorder. At the crossover between both regimes, the physical relaxation time can be obtained by the relation $\tau_\text{eff}^{-1} = \tau_\text{KPM}^{-1} + \tau_p^{-1}$, with $\tau_\text{eff}^{}$ the effective relaxation time that fits the numerical results \cite{fan_linear_2021}. 
In this thesis we also developed a method to improve the precision of the KPM calculations, based on improving both the spectral broadening $\eta_\text{KPM}$ and the relaxation time $\tau_\text{KPM}$ by decreasing the bandwidth needed to rescale the hamiltonian. This method is however specific to a graphene system, and will be presented in section \ref{sec:gr-R-KM_REEdisorder}.


\section{Spin-orbit torque in a 2D electron gas}
\label{sec:2DEG}

In this section we consider the paradigmatic system of a 2D electron gas (2DEG) and calculate the SOT response and magnetisation switching performance therein. We consider such elementary system to demonstrate the methodology introduced throughout this chapter and establish some basic notions on the calculation of SOT response.
This section serves as a bridge between the introduction and fundamentals previously exposed, and the developments presented in the following chapters.

We consider a generalised model of a magnetic Rashba 2DEG, described by the hamiltonian
\begin{equation}
    \mathcal{H}_{\bm{k}} = \mathcal{H}_{0, k} - \frac{\Lambda_{\text{R},k}}{2} \hat{\bm{\varphi}} \cdot \tilde{\bm{s}} - \frac{J_\text{ex}}{2} \hat{\bm{m}} \cdot \tilde{\bm{s}} \text{ .}
\label{eq:2DEG_hamiltonian}
\end{equation}
where $\tilde{\bm{s}}$ is the Pauli vector acting on the spin degree of freedom, and the spin operator is $\bm{s} = \frac{\hbar}{2} \tilde{\bm{s}}$. We will use the word \textit{spin} for both operators, making clear by context to which we refer. The first term corresponds to the kinetic term, which is rotationally symmetric and does not act on the spin degree of freedom. The second term represents Rashba SOC, which emerges from broken inversion symmetry. The helical spin momentum locking is captured by the direction of the Rashba field along $\hat{\bm{\varphi}} \!=\! \hat{\bm{z}} \!\times\! \hat{\bm{k}}$, as is required by symmetries, while the magnitude of the Rashba field is generalised by the rotationally symmetric function $\Lambda_{\text{R}, k}$. Magnetic exchange is represented by the third term, where $\hat{\bm{m}}$ is the magnetisation direction and the exchange splitting $J_\text{ex}$ does not depend on the momentum. Most commonly a free electron model is used, where $\mathcal{H}_{0, k}$ is quadratic with respect to $k$, and $\Lambda_\text{R}$ is linear. However, we will consider the representation in Eq. \eqref{eq:2DEG_hamiltonian} to develop a wider analysis, which allows to generalise to other systems, as done in section \ref{sec:grSOT-2DEG} for a Dirac dispersion.

The minimal ingredients required for the SOT mechanism are spin-momentum locking and magnetic exchange. The former requires broken inversion symmetry, as $\bm{k} \!\rightarrow\! -\bm{k}$ under inversion symmetry, and $\bm{s} \!\rightarrow\! -\bm{s}$ under time-reversal symmetry, which would suppress any term coupling spin and momentum. The higher non-magnetic symmetry point group that supports this feature is $C_{\infty v}$, composed by axial symmetry about the out-of-plane $\hat{\bm{z}}$ axis, along with an infinite set of vertical mirror planes, such as the $x$-$z$ mirror and its rotations about $\hat{\bm{z}}$. Magnetic exchange additionally induces a finite magnetic moment in equilibrium. Hamiltonian \eqref{eq:2DEG_hamiltonian} represents a general model comprising only the previously discussed minimal features for SOT.

We now describe the band structure defined by $\mathcal{H}_{\bm{k}}$. We define the effective magnetic field as $\bm{B}_{\bm{k}} = \Lambda_{\text{R}, k} \hat{\bm{\varphi}} + J_\text{ex} \hat{\bm{z}}$, such that $\mathcal{H}_{\bm{k}} = \mathcal{H}_{0, k} - \frac{1}{2} \bm{B}_{\bm{k}} \!\cdot\! \tilde{\bm{s}}$. The energy bands and eigenstates are
\begin{subequations}
\begin{equation}
    E_{\mu, \bm{k}} = \mathcal{H}_{0, k} + \frac{\mu}{2} B_{\bm{k}} \text{ ,}
\label{eq:2DEG_energy}
\end{equation}
\begin{equation}
    | E_{\mu, \bm{k}} \rangle = \frac{1}{\sqrt{2 B_{\bm{k}}}} \begin{pmatrix} \sqrt{B_{\bm{k}} - \mu B_{\bm{k}, z}} \\ -\mu \text{e}^{\text{i} \beta} \sqrt{B_{\bm{k}} + \mu B_{\bm{k}, z}} \end{pmatrix} \text{ ,}
\label{eq:2DEG_eigen}
\end{equation}
\end{subequations}
where the basis elements correspond to the spin states \{$| \!+\! \hat{\bm{z}} \rangle$, $| \!-\! \hat{\bm{z}} \rangle$\}, with $\mu \!=\! \pm$ the band index, and $\beta \!=\! \,\text{arg}\, (B_{\bm{k}, x} \!+\! \text{i} B_{\bm{k}, y})$. The bands $E_{\mu, \bm{k}}$ describe the dispersion dictated by the spinless term $\mathcal{H}_{0, k}$ with a splitting of $B_{\bm{k}} \!=\! |\bm{B}_{\bm{k}}|$. The spin texture of the bands are $\tilde{\bm{s}}_{\mu, \bm{k}} \!=\! -\mu \hat{\bm{B}}_{\bm{k}}$, with $\hat{\bm{B}}_{\bm{k}} \!=\! \bm{B}_{\bm{k}} / B_{\bm{k}}$. 

\subsection{The spin-orbit torque response}
\label{sec:2DEG_SOT}

\begin{figure}[b!]
    \centering
    \includegraphics[width=\textwidth]{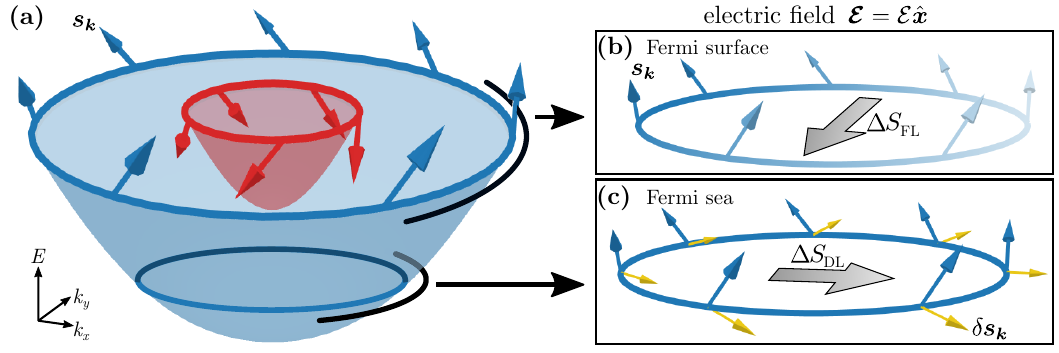}
    \caption{(a) Bands and spin texture (blue/red surfaces and arrows respectively) of a 2DEG with Rashba SOC and out-of-plane magnetisation. Under an electric field $\bm{\mathcal{E}} \!=\! \mathcal{E} \hat{\bm{x}}$: (b) at the Fermi surface the states antiparallel to the filed are overpopulated (indicated by colour transparency), generating the FL spin density $\Delta S_\text{FL}$ (silver arrow), and (c) within the Fermi sea the Bloch states acquire a non-equilibrium spin texture $\delta \bm{s}_{\bm{k}}$ (yellow arrows) generating the DL spin density $\Delta S_\text{DL}$ (silver arrow).}
    \label{fig:2DEG_neqS}
\end{figure}

The torque is orthogonal to the magnetisation, and therefore admits two components, which can be written as $\partial_t \bm{m} |_\text{SOT} = -\gamma [a\, \hat{\bm{m}} \!\times\! \hat{\bm{n}} + b\, \hat{\bm{m}} \!\times\! (\hat{\bm{m}} \!\times\! \hat{\bm{n}})]$. For $\hat{\bm{n}}$, $a$ and $b$ independent of the magnetisation direction, these two contributions correspond to the FL and DL torques, which respectively cause the magnetisation to precess about $\hat{\bm{n}}$ and converge towards a direction aligned with $\hat{\bm{n}}$. For a high symmetry system, such as $\mathcal{H}_{\bm{k}}$ of point group $C_{\infty v}$, $\hat{\bm{n}}$ corresponds to an in-plane direction perpendicular to the driving electric field, $\hat{\bm{n}} \!=\! \hat{\bm{z}} \!\times\! \hat{\bm{\mathcal{E}}}$. In the constant relaxation time transport regime described in section \ref{sec:SCtransport}, these two contributions derive from the Fermi surface and Fermi sea responses respectively. Indeed, upon a driving electric field $\bm{\mathcal{E}}$ the occupation of the Bloch states is redistributed favouring states with a velocity antiparallel to the applied field. Because the spin texture winds about the momentum direction, this generates an in-plane spin density perpendicular to the driving field, $\propto\! \hat{\bm{z}} \!\times\! \bm{\mathcal{E}}$. This charge-to-spin conversion mechanism is the REE. Within the Fermi sea, on the other hand, the eigenstates are modified due to the non-equilibrium driving, which generates a non-equilibrium component to the spin texture perpendicular to the equilibrium spin texture of the band structure, resulting in a spin density $\propto\! \hat{\bm{m}} \!\times\! (\hat{\bm{z}} \!\times\! \bm{\mathcal{E}})$. These mechanisms are illustrated in Fig. \ref{fig:2DEG_neqS}.

The actual dependence of the SOT response with respect to the magnetisation in general includes more contributions, and can be obtained from a symmetry analysis of the response tensor, as discussed in section \ref{sec:Symm}. 
The symmetry constrained form of the non-equilibrium spin density for point group $C_{\infty v}$, expanded to first order with respect to the magnetisation direction, is given by 
\begin{equation}
    \Delta \langle \bm{s} \rangle = \chi_\text{FL}^{} \hat{\bm{z}} \times \bm{\mathcal{E}} + \chi_\text{DL}^{} \hat{\bm{m}} \times (\hat{\bm{z}} \times \bm{\mathcal{E}}) + \tilde{\chi}_\text{DL}^{} (\hat{\bm{m}} \!\cdot\! \bm{\mathcal{E}}) \hat{\bm{z}} \text{ ,}
\label{eq:2DEG_Bsymm}
\end{equation}
with $\chi_\alpha^{}$ the corresponding linear response coefficients wih respect to the applied field. This result was actually obtained in Eq. \eqref{eq:Bsymm_Cinfv} for the effective SOT field, which is proportional to the non-equilibrium spin density as $\bm{B}_\text{SOT} = (\hbar M_s t_\text{FM})^{-1} J_\text{ex} \Delta \langle \bm{s} \rangle$. The first two terms in Eq. \eqref{eq:2DEG_Bsymm} correspond to the standard FL and DL components, while the third term, $\tilde{\chi}_\text{DL}^{}$ represents an anisotropy between the in-plane and out-of-plane damping causing an elliptical precession.

We calculate the non-equilibrium spin density within the semiclassical transport framework presented in section \ref{sec:SCtransport}, in the zero temperature limit. The Fermi surface non-equilibrium spin density is obtained from Eq. \eqref{eq:O_neq_sc_surf}, which yields
\begin{equation}
    \Delta \langle \bm{s} \rangle_\text{surf} (\varepsilon_\text{F}) = \frac{-e \tau}{2} \, \sum_{\mu = \pm} \int \frac{\text{d}^2\bm{k}}{(2\pi)^2} \delta \Big( k - E_{\mu, \bm{k}}^{-1}(\varepsilon_\text{F}) \Big) \bigg( \bm{\mathcal{E}} \cdot \frac{\partial_{\bm{k}} E_{\mu, \bm{k}}}{|\partial_{\bm{k}} E_{\mu, \bm{k}}|} \bigg) \, \tilde{\bm{s}}_{\mu, \bm{k}} \text{ .}
\label{eq:2DEG_Ssurf}
\end{equation}
Within the integral the Dirac delta function selects only the Bloch states at the Fermi contour, the term containing $\bm{\mathcal{E}}$ represents the imbalance in the carrier distribution, and the final term is the spin polarisation of the Bloch states. For an out-of-plane magnetisation the dispersion is isotropic, with which the carrier redistribution is odd in momentum space, and therefore only the momentum-odd component of the spin texture yields a finite contribution. We obtain
\begin{equation}
    \Delta \langle \bm{s} \rangle_\text{surf} = \hat{\bm{z}} \!\times\! \bm{\mathcal{E}}\, \frac{e\tau}{8\pi} \sum_{\mu = \pm} \mu k \frac{\Lambda_{\text{R}, k}}{B_{0, k}} \,\text{sign}\Big( \partial_k (\mathcal{H}_{0, k} + \frac{\mu}{2} B_{0, k}) \Big) \bigg|_{k_{\text{F}, \mu}} \text{ ,}
\label{eq:2DEG_Ssurf_result}
\end{equation}
with $B_{0, k} = (J_\text{ex}^2 + \Lambda_{\text{R}, k}^2)^{1/2}$, and $k_{\text{F}, \mu}$ the Fermi momentum of band $\mu$. This equation determines the response coefficient for the FL spin density. We see that the FL spin density is indeed generated by the REE, where the helical part of the spin texture is represented by $\Lambda_\text{R} / B_0$. This process is illustrated in Fig. \ref{fig:2DEG_neqS}-(b).

For a finite in-plane magnetisation the dispersion becomes anisotropic. Higher order contributions with respect to the magnetisation direction can be obtained by expanding $B_{\bm{k}}$ in terms of the interplay between the exchange and Rashba fields, $\hat{\bm{m}} \!\cdot\! \hat{\bm{\varphi}}$. For the Fermi surface contribution, we find no additional finite contributions up to first order.

The Fermi sea response is generated by the non-equilibrium spin texture emerging due to the modification of the eigenstates under the driving field. Using Eqs. \eqref{eq:eigenstate_neq} and \eqref{eq:Otext_neq}, the non-equilibrium spin texture is
\begin{equation}
    \delta \tilde{\bm{s}}_{\mu, \bm{k}} = \frac{-2e}{B_{\bm{k}}^2} \,\text{Im}\, \langle E_{\mu, \bm{k}} | \tilde{\bm{s}} | E_{-\mu, \bm{k}} \rangle \langle E_{-\mu, \bm{k}} | ( \bm{\mathcal{E}} \!\cdot\! \partial_{\bm{k}} ) \mathcal{H}_{\bm{k}} | E_{\mu, \bm{k}} \rangle \text{ .}
\label{eq:2DEG_Ssea_neqStext}
\end{equation}
Here, $\delta \tilde{\bm{s}}_{\mu, \bm{k}}$ is expressed in terms of the off-diagonal matrix elements of the spin and velocity operators, which provides limited intuition on its physical origin. Instead, we develop a method where the non-equilibrium spin texture emerges from the semiclassical dynamics of the Bloch electrons under a driving electric field. This approach was first explored in Ref. \cite{kurebayashi_an_2014}, to qualitatively explain the origin of the DL torque with no spin transfer. We now develop on this approach to gain further intuition on the origin of the DL SOT and obtain quantitative precision. This calculation constitutes an original contribution of this thesis, presented in Ref. \cite{medina-duenas_emerging_2024}.

We begin from the equation of motion for the crystal momentum, $\text{d}_t \bm{k} \!=\! -e \hbar^{-1} \bm{\mathcal{E}}$, and for the spin polarisation, $\text{d}_t \langle \tilde{\bm{s}} \rangle_{\mu, \bm{k}} \!=\! -\hbar^{-1} \bm{B}_{\bm{k}} \!\times\! \langle \tilde{\bm{s}} \rangle_{\mu, \bm{k}}$. In equilibrium the spin polarisation aligns with the effective field, and therefore $\text{d}_t \langle \tilde{\bm{s}} \rangle \!=\! 0$; while under the driving field the displacement of the momentum generates the dynamics $\text{d}_t \langle \tilde{\bm{s}} \rangle_{\mu, \bm{k}} = - e \hbar^{-1} (\bm{\mathcal{E}} \!\cdot\! \partial_{\bm{k}}) \langle \tilde{\bm{s}} \rangle_{\mu, \bm{k}}$. The spin polarisation therefore tilts from its equilibrium position. We separate the spin polarisation $\langle \tilde{\bm{s}} \rangle_{\mu, \bm{k}}$ into an equilibrium component corresponding to the spin texture $\tilde{\bm{s}}_{\mu, \bm{k}}$ plus a non equilibrium component to be determined $\delta \tilde{\bm{s}}_{\mu, \bm{k}}$; namely, $\langle \tilde{\bm{s}} \rangle_{\mu, \bm{k}} = \tilde{\bm{s}}_{\mu, \bm{k}} + \delta \tilde{\bm{s}}_{\mu, \bm{k}}$. Replacing in the spin equation of motion, we obtain
\begin{equation}
    -\frac{e}{\hbar} \big( \bm{\mathcal{E}} \cdot \partial_{\bm{k}} \big) \tilde{\bm{s}}_{\mu, \bm{k}} = - \frac{1}{\hbar} \bm{B}_{\bm{k}} \times \delta \tilde{\bm{s}}_{\mu, \bm{k}} \text{ ,}
\end{equation}
where we approximate $\text{d}_t\, \delta \tilde{\bm{s}}_{\mu, \bm{k}} \sim \mathcal{O}(\mathcal{E}^2) \sim 0$, consistent with the linear response regime. Keeping in mind that the spin polarisation must have unit magnitude, we have $\delta \tilde{\bm{s}}_{\mu, \bm{k}} \perp \bm{B}_{\bm{k}}$. With this, the non-equilibrium spin texture is
\begin{equation}
\begin{split}
    \delta \tilde{\bm{s}}_{\mu, \bm{k}} =&\, -\frac{e}{B_{\bm{k}}^2} \bm{B}_{\bm{k}} \times \big( \bm{\mathcal{E}} \cdot \partial_{\bm{k}} \big) \tilde{\bm{s}}_{\mu, \bm{k}} 
    \\ =&\, -\frac{e}{B_{\bm{k}}^2} \tilde{\bm{s}}_{\mu, \bm{k}} \times \big( \bm{\mathcal{E}} \cdot \partial_{\bm{k}} \big) \bm{B}_{\bm{k}}
    \text{ ,}
\end{split}
\label{eq:2DEG_Ssea_neqStext_sc}
\end{equation}
where the second line is obtained using $\tilde{\bm{s}}_{\mu, \bm{k}} \!=\! -\mu \hat{\bm{B}}_{\bm{k}}$. The origin of the non-equilibrium spin texture is now interpreted in the following manner: As the crystal momentum is displaced by the driving electric field, the Bloch quasiparticles perceive a varying effective magnetic field. The spin polarisation therefore is not aligned with the instantaneous magnetic field, and precesses about it, tilting the spin polarisation from its equilibrium configuration. This process is illustrated in Fig. \ref{fig:2DEG_neqS}-(c). Eq. \eqref{eq:2DEG_Ssea_neqStext_sc} can be easily proven to be equivalent to \eqref{eq:2DEG_Ssea_neqStext}, by explicitly computing the off-diagonal matrix elements using the eigenstates in Eq. \eqref{eq:2DEG_eigen}. With this, the emergence of the Fermi sea response is rephrased from interband transitions, to intraband semiclassical dynamics.

Returning to hamiltonian \eqref{eq:2DEG_hamiltonian}, we calculate the Fermi sea non-equilibrium spin density up to first order with respect to $\hat{\bm{m}}$. We obtain 
\begin{equation}
\begin{split}
    \Delta \langle \bm{s} \rangle_\text{sea} =&\, -\frac{e\hbar}{2} \sum_{\mu = \pm} \int \frac{\text{d}^2 \bm{k}}{(2 \pi)^2} H(\varepsilon_\text{F} - E_{\mu, \bm{k}})\, \frac{1}{B_{\bm{k}}^2} \tilde{\bm{s}}_{\mu, \bm{k}} \times \big( \bm{\mathcal{E}} \!\cdot\! \partial_{\bm{k}} \big) \bm{B}_{\bm{k}}
    \\ =&\, \frac{e \hbar}{8 \pi} \sum_{\mu = \pm} \mu \int \text{d}k \, H(\varepsilon_\text{F} - E_{\mu, \bm{k}})\, \bigg( \frac{J_\text{ex} \partial_k (k \Lambda_{\text{R}, k})}{B_{0, k}^3} \hat{\bm{m}} \!\times\! \big( \hat{\bm{z}} \!\times\! \bm{\mathcal{E}} \big) - \frac{3 J_\text{ex} \Lambda_{\text{R}, k}^3}{2 B_{0, k}^5} \big( \hat{\bm{m}} \!\cdot\! \bm{\mathcal{E}} \big) \hat{\bm{z}} \bigg)
    \text{ ,}
\end{split}
\label{eq:2DEG_Ssea}
\end{equation}
with $H$ the Heaviside step function, and where we approximate $B_{\bm{k}}$ to first order with respect to $\hat{\bm{m}} \!\cdot\! \hat{\bm{\varphi}}$ in the second line.
The only momentum dependence of $\bm{B}_{\bm{k}}$ stems from the Rashba term. 
The first term in Eq. \eqref{eq:2DEG_Ssea} stems from the precession of the spin texture component parallel to $\hat{\bm{m}}$, which generates a contribution to $\delta \tilde{\bm{s}}_{\mu, \bm{k}}$ perpendicular to $\hat{\bm{m}}$ even in momentum space, yielding a finite spin density for an isotropic dispersion. The second term derives from the precession of the helical component of the spin texture, which generates an out-of-plane $\delta \tilde{\bm{s}}_{\mu, \bm{k}}$ odd in $k$ space; and therefore requires an in-plane magnetisation to yield a finite spin density contribution. The first and second terms of this equation determine the spin density linear response coefficients $\chi_\text{DL}^{}$ and $\tilde{\chi}_\text{DL}^{}$, respectively. 

The case of a free electron gas, with a quadratic kinetic term and a linear Rashba field, has been previously studied ---for instance in Refs. \cite{manchon_theory_2008,manchon_theory_2009, van-der-Bijl_current-induced_2012,li_intraband_2015}--- where we may check the general forms for the spin density adjusting for the corresponding hamiltonian terms. In particular, for a free electron gas with a dominating exchange splitting $J_\text{ex} \!\gg\! \Lambda_{\text{R}, k}$, the non-equilibrium spin density is
\begin{equation}
    \delta \langle \bm{s} \rangle = -\frac{e m \alpha}{\pi \hbar} \bigg( \frac{\tau}{\hbar} \hat{\bm{z}} \!\times\! \bm{\mathcal{E}} + \frac{1}{J_\text{ex}} \hat{\bm{m}} \!\times\! \big( \hat{\bm{z}} \!\times\! \bm{\mathcal{E}} \big) \bigg) \text{ ,}
\end{equation}
where we use $\mathcal{H}_{0, k} = \hbar^2 k^2 / 2m$ and $\Lambda_{\text{R}, k} = 2 \alpha k$. These results accurately corresponds with Ref. \cite{li_intraband_2015}, corroborating the validity of te general formulas \eqref{eq:2DEG_Ssurf} and \eqref{eq:2DEG_Ssea}. We additionally mention that the intrinsic DL torque here calculated vanishes in the free electron 2DEG due to vertex corrections \cite{qaiumzadeh_spin-robit_2015}; however, the cancellation is particular to the quadratic free electron dispersion.

\subsection{Magnetisation dynamics and field-assisted PMA switching}
\label{sec:2DEG_field-assisted}

We combine the transport calculations for the spin density with the LLG equation to study the effect of SOT driving on the magnetisation dynamics. In particular, we show the process of field-assisted PMA switching by a high symmetry SOT response. This calculation is based on Ref. \cite{lee_threshold_2013}.

\begin{figure}[t!]
    \centering
    \includegraphics[width=\textwidth]{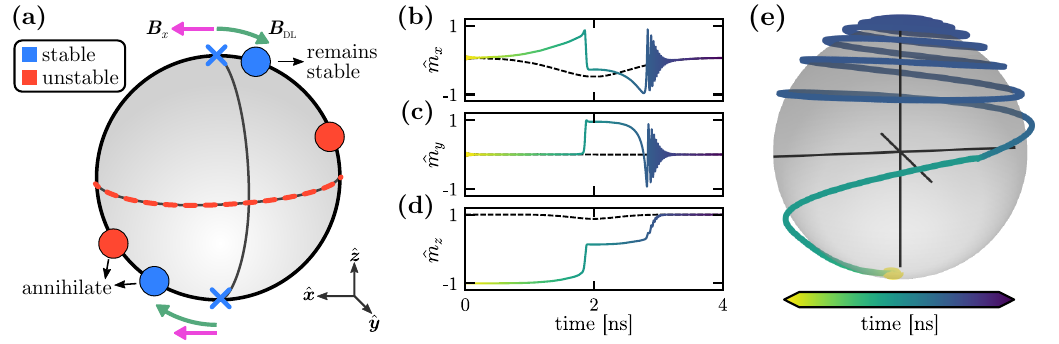}
    \caption{(a) Depiction of the field-assisted PMA switching in the magnetisation unit sphere. The stable and unstable equilibriums are shown in blue and red. The blue crosses and dashed red line indicate the equilibriums with no external fields. The blue and red circles indicate the equilibriums under $B_x$ and $B_\text{DL}$, represented in magenta and turquoise arrows. PMA switching is achieved as the stable and unstable equilibriums in $\hat{m}_z \!<\! 0$ annihilate, while the stable equilibrium in $\hat{m}_z \!>\!0$ remains. (b--e) Time dependent magnetisation dynamics. The colourmapped curve shows a state that is switched from $\hat{m}_z \!=\! -1$ to $\hat{m}_z \!=\! +1$, and the dashed black curve (only panels (b--d)) shows a state that starts and remains in $\hat{m}_z \!=\! +1$ [gaussian current pulse centred at 2 ns, with variance $0.6^2 \,\text{ns}^2$].}
    \label{fig:2DEG_PMAswitching}
\end{figure}

Consider a perpendicular magnetic state described by the effective field $\bm{B}_\text{PMA} \!=\! B_\text{PMA} \hat{m}_z \hat{\bm{z}}$, with $B_\text{PMA} \!=\! 2 M_\text{s} K_\text{PMA}$ and $K_\text{PMA}$ the PMA energy. In equilibrium, the system presents two stable positions for the magnetisation at the north and south poles, $\hat{\bm{m}} \!=\! \pm \hat{\bm{z}}$, while the equator $m_z \!=\! 0$ is an unstable equilibrium, as indicated by the blue crosses and dashed red line in Fig. \ref{fig:2DEG_PMAswitching}-(a). Under SOT driving, the effective field is $\bm{B} \!=\! B_\text{PMA} \hat{m}_z \hat{\bm{z}} \!+\! B_\text{FL} \hat{\bm{y}} \!+\! B_\text{DL} \hat{\bm{m}} \!\times\! \hat{\bm{y}}$, with $B_\text{FL(DL)}$ the magnitude of the FL (DL) SOT field ---we ignore the component $\tilde{\bm{B}}_\text{DL}$. The FL torque tilts both stable equilibrium positions towards the $\hat{\bm{y}}$ direction (assuming $B_\text{FL} \!>\! 0$), where at $B_\text{FL} \!=\! B_\text{PMA}$ the equilibriums stemming from both poles converge towards $\hat{\bm{y}}$. On its turn, the DL torque tilts the $\hat{m}_z \!=\! \pm 1$ equilibrium towards $\mp \hat{\bm{x}}$, while the unstable equilibrium originally at $\hat{m}_x \!=\! \mp 1$ is tilted towards $\pm \hat{\bm{z}}$, bringing closer together stable and unstable equilibriums (assuming $B_\text{DL} \!>\! 0$). At $B_\text{DL} = \frac{1}{2} B_\text{PMA}$ the stable and unstable equilibriums merge and annihilate, leaving only one stable equilibrium position along $\hat{\bm{y}}$, which is stable for $B_\text{DL} \!>\! \frac{1}{2} \alpha B_\text{PMA}$. In both cases, the stable equilibriums at $\hat{m}_z \!\gtrless\! 0$, initially stemming from the north and south poles, are eliminated at the same time. Therefore PMA switching cannot be performed only by the action of the SOT field, as it does not induce a preferred out-of-plane direction.

A preferred out-of-plane direction can be induced by an applied magnetic field parallel to the current \cite{lee_threshold_2013}. Indeed, on its own, an applied field $B_x \hat{\bm{x}}$ tilts both equilibriums at the poles towards $\hat{\bm{x}}$ (assuming $B_x \!>\! 0$). The interplay between $B_x$ and $B_\text{DL}$ is different in both hemispheres, as indicated in Fig. \ref{fig:2DEG_PMAswitching}-(a), where the turquoise and magenta arrows represent $B_\text{DL}$ and $B_x$, respectively. By increasing the magnitude of the fields the stable and unstable equilibriums at $\hat{m}_z \!<\! 0$ come closer together, eventually merging and annihilating, leaving no stable equilibrium position in the hemisphere. On the contrary, in the $\hat{m}_z \!>\! 0$ hemisphere the stable equilibrium remains, as the two fields counteract. Additionally, $\hat{\bm{m}} \!=\! \hat{\bm{y}}$ is a stable equilibrium position due to the large $B_\text{DL}$, which in presence of the applied field $B_x$ acquires small $\hat{m}_x \!>\! 0$ and $\hat{m}_z \!>\! 0$ components. As a consequence, the magnetisation is forced the $\hat{m}_z \!>\! 0$ hemisphere, where all the remaining stable equilibrium positions are located. Reversing the sign of one of the field favours the opposite hemisphere. We consider $B_x \!\ll\! B_\text{PMA}$, and obtain the critical field at which the stable equilibriums are eliminated, which now depend on the hemisphere ---a calculation without assuming small $B_x$ can be found in Ref. \cite{lee_threshold_2013}. We omit the FL contribution for this analysis, as it does not generate a preferred hemisphere. We find that the stable equilibrium at $\hat{m}_z \!\gtrless\! 0$ is eliminated at the critical point $B_\text{DL} \!=\! \frac{1}{2} (B_\text{PMA} \!\pm\! \sqrt{2} B_x)$. 

We now compute the critical switching current for field-assisted PMA switching. We consider $\beta_\text{DL}$ the DL linear response coefficients with respect to the current $j$, such that $B_\text{DL} = \beta_\text{DL} j$. With this, we may calculate the critical switching current from the critical DL field obtained previously. The critical switching current is
\begin{equation}
    j_c = \frac{B_\text{PMA}}{2 \beta_\text{DL}} \bigg( 1 - \sqrt{2}\frac{B_x}{B_\text{PMA}} \bigg) \text{ .}
\end{equation}
Alternatively, we may rephrase the critical switching current in terms of the DL efficiency $\theta_\text{DL}$, as is most common in the literature. $\theta_\text{DL}$ quantifies the transmission of angular momentum through the 2D interface and the magnetic material with respect to the charge flow within the active SOT layer as an adimensional ratio. It is calculated as $\theta_\text{DL} \!=\! \frac{2e}{\hbar} \tau_\text{DL} / \sigma_\text{3D}$, with $\sigma_\text{3D}$ the 3D conductivity of the active SOT layer, and $\tau_\text{DL}$ the DL spin-torque conductivity. $\tau_\text{DL}$ is obtained from the spin density linear response coefficient as $\tau_\text{DL} \!=\! -\hbar^{-1} J_\text{ex} \chi_\text{DL}$, with which $\beta_\text{DL} \!=\! -(M_\text{s} t_\text{FM} \sigma_\text{3D})^{-1} \tau_\text{DL}$. Altogether, we rewrite the critical switching current as 
\begin{equation}
    j_\text{c} = \frac{2e}{\hbar}\, \frac{M_\text{s} t_\text{FM}}{\theta_\text{DL}}\, \frac{B_\text{PMA}}{2} \bigg( 1 - \sqrt{2} \frac{B_x}{B_\text{PMA}}\bigg)
    \text{ .}
\label{eq:2DEG_jcritical}
\end{equation}
This equation is most commonly used to estimate the critical switching current for field-assisted PMA switching.

The dynamic process of field-driven PMA switching is shown in Fig. \ref{fig:2DEG_PMAswitching}-(b--e). The curve with a colourmap corresponds to a magnetic state starting at $\hat{m}_z \!=\! -1$ switched to $\hat{m}_z \!=\! +1$ by the applied current, where a gaussian current pulse centred at 2 ns is considered. We observe that for low currents the magnetisation is tilted from $-\hat{\bm{z}}$ to $\hat{m}_x \!<\! 1$, until reaching the critical point at $t \!\approx\! 2 \,\text{ns}$ where it transitions to the equilibrium at $+\hat{\bm{y}}$ with a small $\hat{m}_z \!>\! 0$ component; and as the current decreases the magnetisation relaxes to $+\hat{\bm{z}}$. On the other hand, the dashed black curve in panels (b--d) shows the dynamics of a state that starts at $\hat{m}_z \!=\! +1$, which is only tilted towards $\hat{m}_x \!>\! 0$ by the current pulse, and returns to its initial position.

%% file: chap3.tex
\chapter{Spin-charge interconversion and spin-orbit torque in graphene}
\label{sec:graphene}

This chapter is devoted to the study of SCI and SOT in graphene-based systems, with particular focus on understanding the effects of the interplay between spin and pseudospin angular momentum degrees of freedom. We first overview the state of the art of the field in section \ref{sec:graphene_overview}, and then introduce the model employed for our calculations in section \ref{sec:graphene_model}. We then analyse SCI in non-magnetic graphene-based systems, where we consider the REE and the SHE in sections \ref{sec:REEgraphene} and \ref{sec:SHEgraphene}, respectively. In particular, we demonstrate optimal SCI in the REE by tuning spin-pseudospin entanglement, and also the reinstatement of a finite SHE in presence of disorder. Followingly, we consider a magnetic system where we analyse the SOT mechanisms in graphene in section \ref{sec:SOTgraphene}. We demonstrate that spin-pseudospin coupling accounts for a torque mechanism particular to graphene. We observe the emergence of finite SOT contributions throughout topological gaps, and explore a topological origin of SOT in section \ref{sec:topoSOTgraphene}. This chapter includes results presented in Refs. \cite{medina-duenas_emerging_2024,medina-duenas_topologically_2024,medina-duenas_optimal_2026}, as well as additional results developed during the writing of this thesis.


\section{Overview}
\label{sec:graphene_overview}

Graphene holds a preferential place in the realm of 2D materials. Not only was its isolation the spark that ignited the field; but also, it is arguably the highest exponent of proximity effects and engineering of a material's properties in van der Waals heterostructures. On its own, graphene has no magnetic order, and has negligible SOC and hyperfine interaction \cite{foa-torres_introduction_2014}. For these reasons, the spin diffusion length reaches the micron scale, making bare graphene an ideal channel for spin transport \cite{zomer_long-distance_2012, gebeyehu_spin_2019}. On the other hand, SOC and magnetic properties can be imprinted on graphene by proximity effects in van der Waals heterostructures. Indeed, proximity-induced SOC has been demonstrated in interfaces with TMDs \cite{ghiasi_large_2017, benitez_strongly_2017, zihlmann_large_2018, safeer_room-temperature_2019, ghiasi_charge-to-spin_2019, benitez_tunable_2020, herling_gate_2020, ingla-ayns_electrical_2021} and topological insulators \cite{lee_proximity_2015, khokhriakov_tailoring_2018, song_spin_2018}. On a theoretical level, proximity-induced SOC is commonly predicted by ab initio calculations on the heterostructure where the proximitised Dirac band structure is observed and fitted to an effective model \cite{gmitra_graphene_2015, kochan_model_2017, naimer_twist_2024}, while it can be experimentally measured by spin relaxation and SCI phenomena \cite{benitez_spin-orbit_2020}. The resulting form of the SOC is linked to the broken symmetries at the interface that enable the spin splitting, where unconventional SOC and SCI in graphene-based heterostructures has been shown by the use of low-symmetry TMDs or moiré stacking \cite{hoque_all-electrical_2021, camosi_resolving_2022, yang_twist-angle-tunable_2024, sierra_room-temperature_2025}. Proximity-induced magnetic exchange interaction in graphene has been demonstrated in interfaces both with bulk and van der Waals magnetic materials \cite{leutenantsmeyer_proximity_2016, tang_approaching_2017, wu_large_2020, karpiak_magnetic_2019, yang_a-seamless_2024}. Theoretical predictions are also commonly achieved from ab initio calculations \cite{hallal_tailoring_2017}, while experimental detection commonly relies on  spin and magneto-transport \cite{leutenantsmeyer_spin_2018}. In these systems, the magnetic proximity effect is many times accompanied by proximity-induced SOC \cite{tang_approaching_2017, yang_a-seamless_2024}. Alternatively, graphene could be proximitised on each side by a different material to further tune its properties \cite{zollner_swapping_2020}.

The combination of SOC and magnetic proximity effects has also motivated theoretical research on SOT in proximitised graphene \cite{dyrdal_current-induced_2015, zollner_scattering_2020, sousa_skew_scattering_2020, rassekh_proximity-induced_2026}. 
Ref. \cite{dyrdal_current-induced_2015} demonstrated that including magnetic exchange on Rashba graphene generates a non-equilibrium spin density component additional to that of the non-magnetic REE, which is of intrinsic character ---independent of the momentum scattering time. Here, disorder effects were included as vertex corrections, remarkably obtaining an enhancement of the pristine torques ---notoriously opposite to the case of a conventional magnetic 2DEG, where vertex corrections cancel the DL torque \cite{qaiumzadeh_spin-robit_2015, ado_microscopic_2017}.
Refs. \cite{zollner_scattering_2020, sousa_skew_scattering_2020} discuss the emergence of an extrinsic DL torque generated by skew scattering. Ref. \cite{sousa_skew_scattering_2020} develops a semiclassical transport formalism in a general proximitised graphene model, where only the non-equilibrium response of the electron occupation is studied. Here, beyond the standard FL torque stemming from the REE, an extrinsic DL torque generated by skew scattering is predicted, which scales monotonically with the disorder strength. On the other hand, Ref. \cite{zollner_scattering_2020} considers a WS\textsubscript{2}/graphene/Cr\textsubscript{2}Ge\textsubscript{2}Te\textsubscript{6} trilayer and develops an effective proximitised graphene model from ab initio calculations, where transport calculations are realised by the non-equilibrium Green function formalism. Intrinsic torques are not observed in these works. We note that this conclusion is most likely not physical but methodological, as in Ref. \cite{sousa_skew_scattering_2020} only the Fermi surface response to the applied current is considered, and in Ref. \cite{zollner_scattering_2020} the non-equilibrium Green function formalism struggles to capture Fermi sea responses \cite{joao_reconciling_2025}; while Ref. \cite{dyrdal_current-induced_2015} affirms the persistence of the intrinsic DL torque considering the vertex corrections. Both intrinsic and extrinsic torques are observed in Ref. \cite{rassekh_proximity-induced_2026}, which considers a bilayer composed of graphene and trigonal CrSBr, where the 2D ferromagnet accounts for both SOC and magnetic proximity effects. Here, transport is computed by the non-equilibrium Green function formalism taking care to include the Fermi sea response. As a result, an intrinsic DL torque is observed, which is however of smaller magnitude than the extrinsic torques. This work, however, does not explore the effects of disorder on the SOT response. 
On the experimental perspective, the generation of SOT by SOC-graphene has not been explored \cite{tang_spin-orbit_2021}. While some investigations include graphene layers in SOT setups \cite{galceran_passivation_2022, vera_large-area_2024}, there are other conducting materials of relevant SOC, and therefore the role of graphene for SCI and SOT in such systems cannot be determined.

Electrons in graphene behave as massless Dirac fermions in two-dimensions. The internal structure of the Dirac particles, however, is not the physical spin but rather stems from the bipartite structure of the honeycomb lattice. The sublattice degree of freedom is therefore labelled the \textit{pseudospin}, which corresponds to a distinct form of angular momentum \cite{mecklenburg_spin_2011}. Most of the unique transport properties observed in bare graphene emerge from pseudospin-related effects. Examples of such are Klein tunnelling \cite{young_quantum_2009, stander_evidence_2009}, half-integer quantum Hall effect \cite{zhang_experimental_2005} and weak localisation \cite{mccann_weak-localization_2006, tikhonenko_weak_2008}. SOC in graphene is mediated by the pseudospin, and thus, spin-pseudospin correlations play a central role for spin-related transport phenomena. Indeed, the interplay between spin and pseudospin coherence generates a rich transport landscape, allowing for either weak localisation or weak anti-localisation in SOC graphene, where the symmetry of the SOC term plays a relevant role \cite{mccann_z_2012, volkl_magnetotransport_2017, amann_counterintiuitive_2022, icking_weak_2026}. In particular, weak localisation in the strong SOC regime ---a feature which may not be realised in a conventional 2DEG--- was shown to be driven by spin-pseudospin entanglement \cite{sousa_weak_2022}. Spin-pseudospin entanglement has also been shown to induce a spin relaxation mechanism particular to graphene, where the coupled spin-pseudospin dynamics generate a faster spin dephasing \cite{tuan_pseudospin-driven_2014}. Another example is the terahertz spin-light coupling induced by the coupled spin-pseudospin dynamics for electric dipole spin resonance \cite{denisov_terahertz_2024}.

SCI has been intensively investigated in graphene-based heterostructures due to the rich SOC proximity effects there observed. Nevertheless, the role of spin-pseudospin coupling and entanglement therein remains unclear. Furthermore, SOT in graphene-based heterostructures has not been intensively studied, and neither have the microscopic mechanisms generating torque been clearly elucidated, nor the role of spin-pseudospin entanglement been therein explored. This chapter tackles the previously exposed issues.

\section{Model}
\label{sec:graphene_model}

In this section we present the graphene model which we will use for calculations. We introduce both the real-space tight-binding hamiltonian, as well as the $\bm{k} \!\cdot\! \bm{p}$ model for low-energy excitations.

\begin{figure}[t!]
    \centering
    \includegraphics[width=\textwidth]{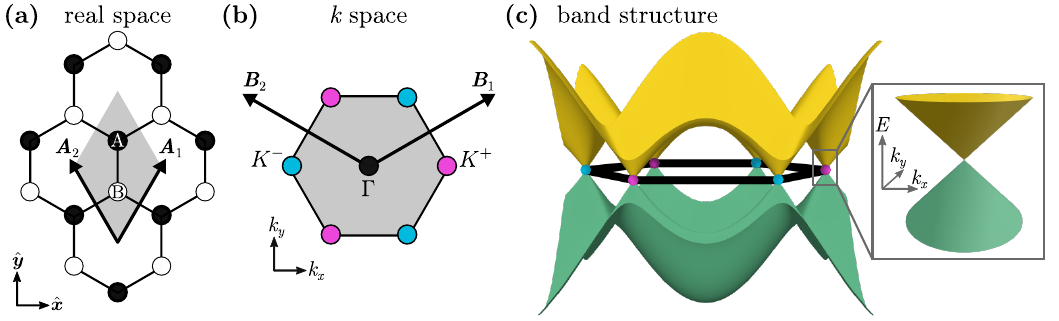}
    \caption{(a) Graphene lattice, with the unit cell shaded in gray. (b) $k$ space of the lattice, with the Brillouin zone shaded in gray, the $K^{\pm}$ valleys in magenta/cyan circles, and the $\Gamma$ point in a black circle. (c) Band structure of the system in the full Brillouin zone (main panel), and the low-energy Dirac cone dispersion near the valleys (inset).}
    \label{fig:gr_model}
\end{figure}

The hexagonal graphene lattice is described by a triangular Bravais lattice wih two carbon atoms in the unit cell, labelled A and B, as shown in Fig. \ref{fig:gr_model}-(a). The lattice vectors are $\bm{A}_{1,2} = \frac{a_0}{2} (\pm \hat{\bm{x}} \!+\! \sqrt{3} \hat{\bm{y}})$, and the position of the carbon atoms are $\bm{r}_\text{A(B)} = \pm \frac{a_0}{2\sqrt{3}} \hat{\bm{y}}$, with $a_0 = 0.246 \,\text{nm}$ the lattice constant. The electronic structure is well described by considering a single $p_z$ orbital per carbon atom.

Bare graphene is modelled by a tight-binding model comprising only nearest neighbour hoppings. The hamiltonian is
\begin{equation}
    H_\text{gr} = \sum_{\bm{R}} -\gamma_0 \Big( b_{\bm{R}}^\dagger a_{\bm{R}}^{} + b_{\bm{R} + \bm{A}_1}^\dagger a_{\bm{R}}^{} + b_{\bm{R} + \bm{A}_2}^\dagger a_{\bm{R}}^{} \Big) + \text{h.c.} \text{ ,}
\label{eq:H_gr}
\end{equation}
with $\gamma_0 \!=\! 2.7 \,\text{eV}$ the nearest neighbour hopping, and where the sum runs over all translation vectors of the lattice $\bm{R} \!=\! n_1 \bm{A}_1 \!+\! n_2 \bm{A}_2$, with $n_1 , n_2 \in \mathbb{Z}$. We defined the second quantisation annihilation operator on sublattice A(B) at the unit cell located at $\bm{R}$ as $a_{\bm{R}}$($b_{\bm{R}}$). We consider an infinitely periodic graphene sheet, and introduce the Fourier transform consistent with the Bloch theorem,
\begin{equation}
    a_{\bm{R}}^{\dagger} = \int \frac{\text{d}^2 \bm{k}}{(2\pi)^2} \text{e}^{-\text{i} \bm{k} \cdot \bm{R}} a_{\bm{k}}^\dagger \text{ ,}
\end{equation}
and equivalently for sublattice B, where $a_{\bm{k}}^{}$ ($b_{\bm{k}}^{}$) is the annihilation operator for an electron of crystal momentum $\bm{k}$ at sublattice A(B). With this, the reciprocal space hamiltonian is $H_{\text{gr}, \bm{k}} = \psi_{\bm{k}}^\dagger \mathcal{H}_{\text{gr}, \bm{k}} \psi_{\bm{k}}^{}$, with $\psi_{\bm{k}}^\dagger = (a_{\bm{k}}^\dagger, b_{\bm{k}}^\dagger)$ and
\begin{equation}
    \mathcal{H}_{\text{gr}, \bm{k}} = -\gamma_0 \begin{pmatrix} 0 & 1 + \text{e}^{\text{i} \bm{k} \cdot \bm{A}_1} + \text{e}^{\text{i} \bm{k} \cdot \bm{A}_2} \\ 1 + \text{e}^{-\text{i} \bm{k} \cdot \bm{A}_1} + \text{e}^{-\text{i} \bm{k} \cdot \bm{A}_2} & 0 \end{pmatrix} \text{ .}
\end{equation}
The resulting band structure in the Brillouin zone is shown in Fig. \ref{fig:gr_model}-(c). The reciprocal lattice vectors $\bm{B}_{1(2)}$ satisfy $\bm{A}_i \!\cdot\! \bm{B}_j = 2\pi \delta_{i,j}$, and the Brillouin zone corresponds to the Wigner-Seitz cell of the reciprocal lattice, as shown in panel (b). We observe the characteristic Dirac cones forming at the high-symmetry $K^\pm$ points, known as valleys, located at $\bm{K}^\pm \!=\! \pm\frac{1}{3} (\bm{B}_1 \!-\! \bm{B}_2)$.

The low-energy excitations can be described by a continuum model expanding the hamiltonian about the $K^\pm$ points. The low-energy hamiltonian at valley $\tau$, with $\tau \!=\! \pm$, is
\begin{equation}
    \mathcal{H}_{\text{gr}, \bm{k}, \tau} = \hbar v_\text{gr} (\tau k_x \sigma_x + k_y \sigma_y ) \text{ ,}
    \label{eq:Hdirac}
\end{equation}
with $\hbar v_\text{gr} \!=\! \sqrt{3}\gamma_0 a_0 / 2$ the velocity of electrons in bare graphene, and where the momentum $\bm{k}$ is with respect to the respective $K^\pm$ point. Here, we have defined the Pauli vector $\bm{\sigma}$ which acts on the sublattice degree of freedom, and contains in each component Pauli matrices defined as is standard, 
\begin{equation}
    \sigma_x = \begin{pmatrix} 0 & 1 \\ 1 & 0 \end{pmatrix} 
    \hspace{1em}\text{,}\hspace{2em}
    \sigma_y = \begin{pmatrix} 0 & -\text{i} \\ \text{i} & 0 \end{pmatrix}
    \hspace{1em}\text{,}\hspace{2em}
    \sigma_z = \begin{pmatrix} 1 & 0 \\ 0 & -1 \end{pmatrix} \text{ .}
\end{equation}
Eq. \eqref{eq:Hdirac} has the form of the hamiltonian of the Dirac equation for massless fermions \cite{straub_weyl_2005}, where the sublattice degree of freedom represents the internal structure of the particles, playing the role of the spin in the original Dirac equation. For this reason, the sublattice degree of freedom is deemed the pseudospin.

The pseudospin-momentum locking in Eq. \eqref{eq:Hdirac} is different in both valleys. In order to simplify the analytical treatment, we transform the $\tau \!=\! -$ hamiltonian by $\sigma_y$. With this, the bare graphene hamiltonian is $\mathcal{H}_{\text{gr}, \bm{k}} \!=\! \hbar v_\text{gr} \tau_0 \bm{k} \!\cdot \tilde{\bm{\sigma}}$, with $\tilde{\sigma}_i = \sigma_i$ ion valley $\tau \!=\! +$ and $\tilde{\sigma}_i = \sigma_y \sigma_i \sigma_y$ in valley $\tau \!=\! -$, where now both valleys have the same momentum dependence. We have additionally introduced the Pauli vector $\bm{\tau}$ acting on the valley degree of freedom. In the $\bm{k} \!\cdot\! \bm{p}$ model the velocity operator is given by $\bm{v} = \hbar^{-1} \partial_{\bm{k}} \mathcal{H}_{\bm{k}} = v_\text{gr} \tau_0 \tilde{\bm{\sigma}}_\text{ip}$, and therefore the current operator is $\bm{J} = -e v_\text{gr} \tau_0 \tilde{\bm{\sigma}}_\text{ip}$, where $\tilde{\bm{\sigma}}_\text{ip}$ is the in-plane component of $\tilde{\bm{\sigma}}$.

We now focus on the SOC hamiltonian terms. To include the spin degree of freedom, the creation operators comprise two spin components, $a_{\bm{R}}^\dagger = (a_{\bm{R}, \uparrow}^\dagger, a_{\bm{R}, \downarrow}^\dagger)$ ---and equivalently for sublattice B--- and we introduce the Pauli vector $\tilde{\bm{s}}$ acting on the spin subspace. The physical spin operator is $\bm{s} \!=\! \frac{\hbar}{2} \tilde{\bm{s}}$. We will refer to both $\tilde{\bm{s}}$ and $\bm{s}$ as \textit{spin}. SOC in bare graphene is negligible, as it is of the $\mu \text{eV}$ scale, which derives from the low atomic mass of carbon \cite{gmitra_band-structure_2009}. SOC properties in graphene must therefore be induced by external agents, such as interfaces, adatom decoration or chemical functionalisation. The resulting form of the induced SOC is strongly dependent on the symmetries that are broken in the modified graphene system.

The graphene lattice is of point group $D_{\text{6d}}$. The symmetry group can be generated by a $2\pi/6$ rotation about $\hat{\bm{z}}$ ($R_6^{z}$), and mirror symmetries with respect to the $y$-$z$ ($\mathcal{M}_{yz}$) and $x$-$y$ ($\mathcal{M}_{xy}$) planes, where all other spatial symmetries can be formed by combining the generators and the translation symmetry of the lattice. Additionally, the system presents time-reversal symmetry ($\mathcal{T}$). Our fundamental requirement is that the hamiltonian must remain invariant under transformation of any of the system's symmetries.

We now obtain the Kane-Mele SOC term, which does not result from symmetry breaking, but rather respects the symmetries of bare graphene. For this reason, it is many times referred to as \textit{intrinsic} SOC; however, the intrinsic value is negligible and it must be enhanced by extrinsic effects ---we prefer to name it \textit{Kane-Mele}. We begin discarding the possibility of a nearest neighbour spin-dependent hopping: Such hopping is represented by $\text{i}\gamma_i b_{\bm{R}}^\dagger \tilde{s}_i a_{\bm{R}}$, where the remaining nearest neighbour hoppings can be constructed by rotational and translational symmetry. Time-reversal symmetry reverses the spin direction and conjugates complex numbers. Therefore, invariance under time reversal demands $\gamma_i \!\in\! \mathbb{R}$. Under $\mathcal{M}_{xy}$ symmetry the spin components within the mirror plane flip sign, imposing $\gamma_x \!=\! \gamma_y \!=\! 0$. Similarly, invariance under $\mathcal{M}_{yz}$ imposes $\gamma_y \!=\! \gamma_z \!=\! 0$. With this, a spin-dependent nearest neighbour hopping is discarded.

The first spin-dependent component allowed is the second neighbour hopping, of the form $\text{i} \gamma_i a_{\bm{R} + \bm{A}_1 - \bm{A}_2}^\dagger \tilde{s}_i a_{\bm{R}}^{}$. $\mathcal{T}$ and $\mathcal{M}_{xy}$ impose the same constraints than in the previous case. Now however, the fermionic operators are interchanged by $\mathcal{M}_{yz}$, and no additional constraint results on $\gamma_z$. We define the Kane-Mele SOC parameter, $\lambda_\text{KM} \!=\! 6\sqrt{3} \gamma_z$, with which we write the Kane-Mele SOC hamiltonian in real space and in the $\bm{k} \!\cdot\! \bm{p}$ model as
\begin{subequations}
\begin{equation}
\begin{split}
    H_{\text{KM}} = \sum_{\bm{R}} \frac{\text{i} \lambda_\text{KM}}{6 \sqrt{3}} \Big[&\, a_{\bm{R} + \bm{A}_1 - \bm{A}_2}^\dagger \tilde{s}_z a_{\bm{R}}^{} + a_{\bm{R} + \bm{A}_2}^\dagger \tilde{s}_z a_{\bm{R}}^{} + a_{\bm{R} - \bm{A}_1}^\dagger \tilde{s}_z a_{\bm{R}}^{} 
    \\&\, 
    - b_{\bm{R} + \bm{A}_1 - \bm{A}_2}^\dagger \tilde{s}_z b_{\bm{R}}^{} - b_{\bm{R} + \bm{A}_2}^\dagger \tilde{s}_z b_{\bm{R}}^{} - b_{\bm{R} - \bm{A}_1}^\dagger \tilde{s}_z b_{\bm{R}}^{} \Big] + \text{h.c.} \text{ ,}
\end{split}
\label{eq:KMhamiltonianRS}
\end{equation}
\begin{equation}
    \mathcal{H}_{\text{KM}, \bm{k}} = - \frac{\lambda_\text{KM}}{2} \tau_0 \tilde{\sigma}_z \tilde{s}_z \text{ ,}
\end{equation}
\label{eq:KMhamiltonianKP}
\end{subequations}
respectively. From the continuum model, we observe that Kane-Mele SOC introduces a term proportional to $\tilde{\sigma}_z$, which opens a gap in the Dirac cone, of opposite sign for each spin polarisation. As a result, Kane-Mele SOC induces the topological quantum SHE in graphene \cite{kane_Z2_2005}. Kane-Mele SOC is typically enhanced in proximitised or decorated systems where a heavy atom lies at the center of the benzene ring, respecting the sixfold rotational symmetry, and doting with spin dependence the second neighbour hoppings that cross through the ring \cite{weeks_engineering_2011}.

Graphene-based heterostructures most commonly break the mirror symmetry with respect to the graphene plane, due to the different materials above and below the graphene layer and the resulting out-of-plane electric field. The resulting interaction is the Rashba SOC. Let us revisit the spin-dependent nearest neighbour hopping, and loose the $\mathcal{M}_{xy}$ invariance constraint. As a result, a purely imaginary $\tilde{s}_x$-dependent hopping is allowed, of the form $\text{i} \gamma_x b_{\bm{R}}^\dagger \tilde{s}_x a_{\bm{R}}^{}$. We define the Rashba SOC parameter as $\lambda_\text{R} \!=\! 3 \gamma_x$, and write the Rashba SOC hamiltonian in real space and in the $\bm{k} \!\cdot\! \bm{p}$ model as
\begin{subequations}
\begin{equation}
    H_{\text{R}} = \sum_{\bm{R}} \frac{\text{i} \lambda_\text{R}}{3} \Big[ b_{\bm{R} + \bm{A}_1}^\dagger \frac{-\tilde{s}_x + \sqrt{3} \tilde{s}_y}{2} a_{\bm{R}}^{} + b_{\bm{R} + \bm{A}_2}^\dagger \frac{-\tilde{s}_x - \sqrt{3} \tilde{s}_y}{2} a_{\bm{R}}^{} + b_{\bm{R}}^\dagger \tilde{s}_x a_{\bm{R}}^{} \Big] + \text{h.c.}
\label{eq:H_R}
\end{equation}
\begin{equation}
    \mathcal{H}_{\text{R}, \bm{k}} =  \frac{\lambda_\text{R}}{2} \tau_0\, \hat{\bm{z}} \!\cdot\! (\tilde{\bm{\sigma}} \times \tilde{\bm{s}}) \text{ ,}
\label{eq:RhamiltonianKP}
\end{equation}
\end{subequations}
respectively. From
Eq. \eqref{eq:RhamiltonianKP} we observe reveals that the bands split acquiring an in-plane spin polarisation perpendicular to the pseudospin polarisation. Returning to the kinetic term in Eq. \eqref{eq:Hdirac}, the pseudospin texture is radial, and therefore the resulting spin texture is helical. This effect is known as the Rashba effect ---hence the name Rashba SOC--- and is not particular to graphene, but general to interfaces with SOC \cite{bychkov_properties_1984, manchon_new_2015}.  However, different to a conventional 2DEG where the Rashba effect directly couples the spin to the momentum, in graphene the coupling is mediated by the pseudospin. This allows for a finite splitting at zero momentum, resulting in a vertical splitting of the spin-helical bands. An energy window is formed where only one spin helicity intersects the Fermi level, yielding favourable conditions for the REE \cite{offidani_optimal_2017}. Additionally, Rashba SOC also generates spin-pseudospin entanglement, which is most prominent near the band edges \cite{de-moraes_emergence_2020}.

Interfacing graphene with a magnetic insulator induces magnetic ordering in graphene via proximity effects, where spin injection from the magnetic layer to graphene generates a spin splitting in the graphene electrons \cite{yang_proximity_2013}. In the most simple case, a uniform exchange splitting is generated throughout the entire system, representing a ferromagnetically ordered graphene system. The resulting hamiltonian is diagonal, both in real and reciprocal space, respectively given by
\begin{equation}
    H_\text{ex} = - \sum_{\bm{R}} \frac{J_\text{ex}}{2} \Big[ a_{\bm{R}}^\dagger \big( \hat{\bm{m}} \!\cdot\! \tilde{\bm{s}} \big) a_{\bm{R}}^{} + b_{\bm{R}}^\dagger \big( \hat{\bm{m}} \!\cdot\! \tilde{\bm{s}} \big) b_{\bm{R}}^{} \Big] 
    \hspace{1em} \text{,} \hspace{2em}
    \mathcal{H}_{\text{ex}, \bm{k}} = - \frac{J_\text{ex}}{2} \tau_0 \sigma_0 \big( \hat{\bm{m}} \!\cdot\! \tilde{\bm{s}} \big) \text{ ,}
\label{eq:H_ex}
\end{equation}
with $\hat{\bm{m}}$ the magnetisation direction, and $J_\text{ex}$ the exchange splitting. We mention that more elaborate models may be developed, resulting for instance in sublattice-dependent spin splitting, spin-dependent renormalisation of the velocity, or a spin-dependent gap \cite{yang_proximity_2013, hallal_tailoring_2017}. However, we will limit our analysis to the uniform spin splitting in Eq. \eqref{eq:H_ex}. Additionally, magnetic graphene-based heterostructures can also induce SOC in graphene, which will be considered separately in the corresponding SOC hamiltonian term \cite{qiao_quantum_2014,hallal_tailoring_2017}.

We now briefly introduce other interactions that may occur in graphene-based heterostructures. Breaking sublattice symmetry is relevant in graphene/TMD bilayers \cite{gmitra_graphene_2015, gmitra_trivial_2016}. This generates a different onsite energy for each sublattice, represented by the staggered potential $H_\text{st} = \sum_{\bm{R}} \frac{1}{2} M (a_{\bm{R}}^\dagger a_{\bm{R}}^{} - b_{\bm{R}}^\dagger b_{\bm{R}}^{})$. In the $\bm{k} \!\cdot\! \bm{p}$ model, we obtain $\mathcal{H}_{\text{st}, \bm{k}} = \frac{1}{2} M \tau_z \tilde{\sigma}_z \tilde{s}_0$. Additionally, the spin-dependent second neighbour hopping is also allowed to be sublattice dependent. The average between both sublattices corresponds to the Kane-Mele SOC, while the difference now corresponds to valley Zeeman SOC, represented in the $\bm{k} \!\cdot\! \bm{p}$ hamiltonian as $\mathcal{H}_{\text{VZ}, \bm{k}} = -\frac{1}{2} \lambda_\text{VZ} \tau_z \tilde{\sigma}_0 \tilde{s}_z$. This term corresponds to an effective valley-dependent exchange splitting along the out-of-plane direction. Graphene/topological insulator form a $\sqrt{3} \!\times\! \sqrt{3}$ supercell, where Kekulè distortions may take place \cite{lin_competing_2017, ruiz-tijerina_spin-valley_2024}. In particular, the Kekulè-O distortion occurs if the supercell is formed by a proximitised atom at the center of the benzene ring, as is favourable for inducing Kane-Mele SOC. The Kekulè-O distortion is represented in the $\bm{k} \!\cdot\! \bm{p}$ model by $\mathcal{H}_{\text{Kek}, \bm{k}} = \frac{1}{2} M_{\text{Kek}} \tau_x \tilde{\sigma}_z \tilde{s}_0$, which couples the two valleys due to the folding of the band structure in the supercell. For completeness, we mention other interactions which can occur in graphene-based heterostructures, but that will not be considered in this thesis, such as the pseudospin inversion asymmetry SOC \cite{gmitra_spin-orbit_2013} and radial Rashba SOC \cite{song_spin_2018}.

In order to study SCI and SOT in graphene-based heterostructures, we will focus on the effects of Rashba and Kane-Mele SOC, which are most relevant for spin-momentum locking. In magnetic systems, we additionally consider a uniform ferromagnetic exchange interaction. The remaining interactions will be briefly discussed where adequate.

\section{The Rashba-Edelstein effect in non-magnetic graphene with spin-orbit coupling}
\label{sec:REEgraphene}

In this section we unveil the role of spin-pseudospin entanglement for SCI via the REE in graphene and propose an optimal regime for the REE achieving maximal efficiency. We consider a non-magnetic graphene system, and demonstrate the manipulation of spin-pseudospin entanglement by the interplay of Rashba and Kane-Mele SOC. While spin angular momentum is not a conserved quantity due to Rashba SOC, we show that a combined spin-pseudospin operator is conserved, representing the interconversion between pure spin and pseudospin textures, to a spin-pseudospin entangled band structure with quenched spin. Kane-Mele SOC tunes the spin-entanglement balance. By these means, we propose the optimisation of the REE up to maximal efficiency of 100\%, surpassing the previous theoretical maximum, predicted in systems with no Kane-Mele SOC where the role of spin-pseudospin entanglement was not analysed \cite{offidani_optimal_2017}. Finally, we demonstrate the enhanced REE is robust  to disorder, by performing real-space simulations of micron-scale systems including disorder.

\subsection{The role of spin-pseudospin entanglement}

We consider a non-magnetic graphene system endowed with Rashba SOC and Kane-Mele SOC. The hamiltonian in the low-energy $k \!\cdot\! p$ model is given by
\begin{equation}
    \mathcal{H}_{\bm{k}} = \hbar v_\text{gr} \tau_0 \tilde{s}_0\, \bm{k} \!\cdot\! \tilde{\bm{\sigma}} - \frac{\lambda_\text{R}}{2} \tau_0 \,\hat{\bm{z}} \!\cdot\! (\tilde{\bm{s}} \times \tilde{\bm{\sigma}}) - \frac{\lambda_\text{KM}}{2} \tau_0 \tilde{s}_z \tilde{\sigma}_z \text{ .}
\label{eq:gr-R-KM_hamiltonian}
\end{equation}
We observe that the hamiltonian is indistinct for both valleys, and we will therefore omit the valley degree of freedom in the following analysis. Other interactions that may emerge in proximitised graphene systems are considered in appendix \ref{sec:grSCI_others}.

Let us first consider the limit of large momentum, where spin-pseudospin entanglement is negligible \cite{de-moraes_emergence_2020}. Here, the kinetic term dominates Eq. \eqref{eq:gr-R-KM_hamiltonian}, and the bands separate into two sets  of fully pseudospin-polarised bands along the positive or negative radial direction, $\langle \tilde{\bm{\sigma}} \rangle_{\bm{k}} = \pm \hat{\bm{k}}$. 
In polar coordinates within the $x$-$y$ plane Rashba SOC reads $\frac{1}{2} \lambda_\text{R} (\tilde{s}_\varphi  \tilde{\sigma}_k \!-\! \tilde{s}_k \tilde{\sigma}_\varphi)$, where $\hat{\bm{\varphi}} \!=\! \hat{\bm{z}} \!\times\! \hat{\bm{k}}$, and we define the Pauli matrices $\tilde{\sigma}_k = \tilde{\bm{\sigma}} \!\cdot\! \hat{\bm{k}}$, and so for the remaining components.
Because of the radial pseudospin polarisation, only the first term in the Rashba SOC hamiltonian is relevant, which generates a spin splitting of the bands into clockwise and counter-clockwise spin helicity $\langle \tilde{\bm{s}} \rangle_{\bm{k}} = \pm \hat{\bm{\varphi}}$. The remaining terms, namely the $\tilde{s}_k \tilde{\sigma}_\varphi$ term of the Rashba SOC, and the Kane-Mele SOC, are irrelevant, as they mix states with opposite pseudospin polarisation with much smaller strength than the kinetic term. We conclude that at large momentum the band structure is composed of two sets of linear bands, with positive and negative velocity $\pm v_\text{gr}$, each with a spin-splitting of $\lambda_\text{R}$ along the helical direction. We label the resulting eigenstates according to the radial pseudospin direction $\mu$ and the spin helicity $\xi$ (with $\mu, \xi \!=\! \pm$), which have the fully separable form $|\xi , \mu \rangle = | \xi \hat{\bm{\varphi}} \rangle_{\tilde{s}} \!\otimes\! | \mu \hat{\bm{k}} \rangle_{\tilde{\sigma}}$. Here, the first and second components correspond to the spin and pseudospin projected states, where we define $|\hat{\bm{n}}\rangle_{\sigma}$ such that $(\bm{\sigma} \!\cdot\! \hat{\bm{n}}) |\hat{\bm{n}}\rangle_{\sigma} = |\hat{\bm{n}}\rangle_{\sigma}$. 

Near the Dirac point the SOC terms become of comparable strength to the kinetic term. This generates a hybridisation of the asymptotic pure states, leading to spin-pseudospin entanglement. 

We consider the basis composed of the asymptotic eigenstates, \{$| +,- \rangle$, $| -,+ \rangle$, $| -,- \rangle$, $| +,+ \rangle$\}. We define the spin-pseudospin winding as $\chi = -\text{sign}\, \hat{\bm{z}} \!\cdot\! \langle \tilde{\bm{s}} \!\times\! \tilde{\bm{\sigma}} \rangle$, where the $\chi \!=\! +$ ($\chi \!=\! -$) subspace is composed by the basis elements $\{ | +,- \rangle ,\, | -,+ \rangle \}$ ($\{ | -,- \rangle ,\, | +,+ \rangle \}$). With this, the hamiltonian is decomposed into two decoupled terms for each winding direction. We rewrite the hamiltonian as $\mathcal{H}_{\bm{k}} = \bigoplus_{\chi=\pm} \mathcal{H}_{\chi, \bm{k}}$, with
\begin{equation}
    \mathcal{H}_{\chi, \bm{k}} = \chi \frac{\lambda_\text{R}}{2} \mathbb{1}_{2 \!\times\! 2} - \begin{pmatrix} 
    +\hbar v_\text{gr} k & \frac{1}{2} (\lambda_\text{KM} + \chi \lambda_\text{R}) \\
    \frac{1}{2} (\lambda_\text{KM} + \chi \lambda_\text{R}) & -\hbar v_\text{gr} k
    \end{pmatrix} \text{ ,}
\label{eq:gr-R-KM_chihamiltonian}
\end{equation}
where the matrix elements correspond to the basis states $|-\chi, - \rangle$ and $|+\chi, + \rangle$. We observe that $\mathcal{H}_{\chi, \bm{k}}$ has the form of a Dirac cone in the pseudospin subspace; where however, now each radial pseudospin state carries a helical spin-pseudospin locking with winding direction $\chi$. The kinetic hamiltonian is spinless and promotes a linear dispersion with radial pseudospin polarisation, as occurs in bare graphene. Meanwhile, the $\tilde{s}_k \tilde{\sigma}_\varphi$ Rashba term and the Kane-Mele term hybridise the radially pseudospin-polarised states with no complex phase. This is similar to the staggered onsite term in a spinless graphene system which opens a gap at the Dirac point and lifts the pseudospin texture out of the plane. However, opposite to the staggered potential, now the pseudospin texture is not tilted out of the plane by the hybridisation, but because of the spin-pseudospin winding spin-pseudospin entanglement is formed, which quenches the pseudospin texture. Indeed, the hybridisation promotes maximally entangled states of the form $\frac{1}{\sqrt{2}}(|-\chi, -\rangle \pm |+\chi,+ \rangle)$ at $k\!=\!0$. Finally, the $\tilde{s}_\varphi \tilde{\sigma}_k$ Rashba term constitutes an energy shift of the energies.

\begin{figure}[t!]
    \centering
    \includegraphics[width=\textwidth]{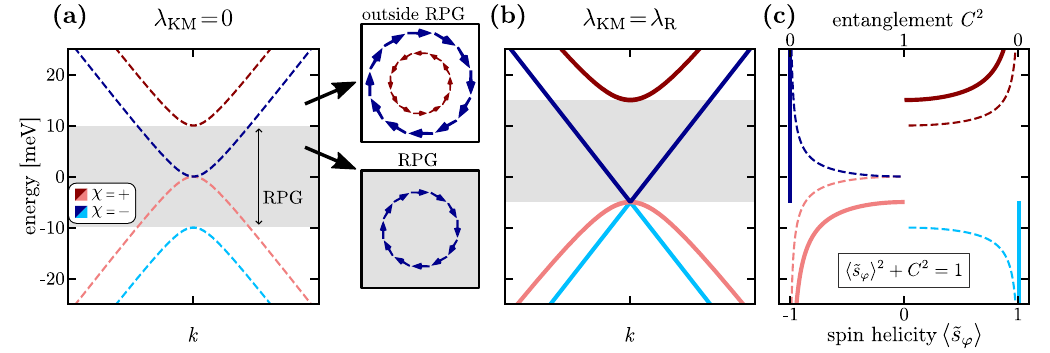}
    \caption{(a) Band structure of pure Rashba graphene ($\lambda_\text{KM} = 0$). The Rashba pseudogap (RPG) is shaded in gray, while the light and dark red (blue) curves correspond to the $\chi \!=\! +$ ($\chi \!=\! -$ Dirac cones). The insets depict a typical Fermi contour outside and inside the Rashba pseudogap. (b) Same as (a), with $\lambda_\text{KM} \!=\! \lambda_\text{R}$. (c) Spin helicity (bottom axis) and spin-pseudospin entanglement (top axis) of the bands. Kane-Mele SOC reduces the gap in the blue cone, suppressing entanglement and enhancing the spin helicity throughout the pseudogap. [$\lambda_\text{R} = 10 \,\text{meV}$]}
    \label{fig:gr-R-KM_bands}
\end{figure}

We solve the eigenvalue problem of Eq. \eqref{eq:gr-R-KM_chihamiltonian}. The energies are $E_{\chi, \pm} = \chi \lambda_\text{R} / 2 \pm \varepsilon_\chi$, with $\varepsilon_\chi = [(\hbar v_\text{gr} k)^2 + \Delta_\chi^2 / 4]^{1/2}$ and $\Delta_\chi = -(\lambda_\text{KM} + \chi \lambda_\text{R})$, and where we drop the $\bm{k}$ subindex for simplicity. The bands form a Dirac cone with a gap of $|\Delta_\chi|$, as seen in Fig. \ref{fig:gr-R-KM_bands}, where the $\chi \!=\! +$ ($\chi \!=\! -$) cone is depicted in red (blue) tones. For the moment, we will focus in the case of $\lambda_\text{KM} \!=\! 0$, shown in panel (a). The gap of the red $\chi \!=\! +$ (blue $\chi \!=\! -$) cone is crossed by the upper (lower) band of the opposite cone, forming the Rashba pseudogap, shaded in gray, where the Fermi level is intersected by only one band. The insets depict a typical Fermi contour outside and inside the Rashba pseudogap, where only one helical Fermi contour occurs in the latter case, while Fermi contours of opposite helicity occur in the former. The hamiltonian eigenstates are
\begin{equation}
    | E_{\chi, \pm} \rangle = \frac{1}{\sqrt{2 \varepsilon_\chi}} \begin{pmatrix}
    -\text{sign}(\Delta_\chi) \sqrt{\varepsilon_\chi \mp \hbar v_\text{gr} k} \\ \pm \sqrt{\varepsilon_\chi \pm \hbar v_\text{gr} k} 
    \end{pmatrix} \text{ .}
\label{eq:gr-R-KM_estates}
\end{equation}
The pseudospin and spin operators projected to the $\chi$ subspace are diagonal, respectively given by $\tilde{\bm{\sigma}} = \text{diag} (-\hat{\bm{k}}, +\hat{\bm{k}})$ and $\tilde{\bm{s}} = \text{diag} (-\chi \hat{\bm{\varphi}}, +\chi \hat{\bm{\varphi}})$. With this, the pseudospin and spin textures are $\langle \bm{\sigma} \rangle_{\chi, \pm} = \pm \rho_\chi \hat{\bm{k}}$ and $\langle \tilde{\bm{s}} \rangle_{\chi, \pm} = \pm \chi \rho_\chi \hat{\bm{\varphi}}$, with $\rho_\chi = \hbar v_\text{gr} k / \varepsilon_\chi$. The helical spin texture $\langle \tilde{s}_\varphi \rangle$ is shown in panel (c) of Fig. \ref{fig:gr-R-KM_bands}. Even though the pseudospin and spin textures respectively remain radial and helical throughout the entire spectrum, their magnitudes are quenched near the Dirac point. We quantify the spin-pseudospin entanglement using the concurrence, which quantifies the entanglement from 0 (separable) to 1 (maximally entangled) \cite{wootters_entanglement_1998,de-moraes_emergence_2020}. It is computed as follows. For a pair of coupled two-level systems, the concurrence of the state $|\psi\rangle$ is $C_\psi = | \langle \psi | \sigma_y^\text{A} \sigma_y^\text{B} | \psi^* \rangle |$, where $\sigma_z^\text{A(B)}$ is the Pauli matrix along the quantisation axis in subsystem A (B), and $| \psi^*\rangle$ is the complex conjugated wave function. We employ the same definition, but quantising the pseudospin and spin along $\hat{\bm{k}}$ and $\hat{\bm{\varphi}}$ respectively, and additionally note that the eigenstates in Eq. \eqref{eq:gr-R-KM_estates} are purely real. The concurrence is thus $C_{\chi, \pm} = | \langle \tilde{s}_k \tilde{\sigma}_\varphi \rangle_{\chi, \pm} | = |\Delta_\chi| / 2 \varepsilon_\chi$. We note that $\langle \tilde{\sigma}_\varphi \rangle_{\chi, \pm} = \langle \tilde{s}_k \rangle_{\chi, \pm} = 0$, and therefore $\langle \tilde{s}_k \tilde{\sigma}_\varphi \rangle_{\chi, \pm}$ reflects the non-separability of the wave function. Opposite to the spin and pseudospin textures, the concurrence is maximal at $k=0$ and decays for a larger momentum, as seen in Fig. \ref{fig:gr-R-KM_bands}-(c).

The quenching of the spin texture near the Dirac point indicates that spin is not a conserved quantity for the Bloch quasiparticles. Indeed, the respective commutators of the radial pseudospin and helical spin operators with the hamiltonian are non-zero. They are respectively given by
\begin{subequations}
\begin{equation}
    \big[ \mathcal{H}, \tilde{\sigma}_k \big] = -\text{i} \lambda_\text{KM} \tilde{s}_z \tilde{\sigma}_\varphi + \text{i} \lambda_\text{R} \tilde{s}_k \tilde{\sigma}_z \text{ ,}
\end{equation}
\begin{equation}
    \big[ \mathcal{H}, \tilde{s}_\varphi \big] = -\text{i} \lambda_\text{R} \tilde{s}_z \tilde{\sigma}_\varphi + \text{i} \lambda_\text{KM} \tilde{s}_k \tilde{\sigma}_z \text{ .}
\end{equation}
\label{eq:gr-R-KM_commutators}
\end{subequations}
Instead, the conserved quantities take the form of coupled spin-pseudospin operators. The spin-pseudospin winded structure of the hamiltonian naturally suggests the operator $\mathcal{Q}_0 = \tilde{s}_\varphi \tilde{\sigma}_k$ as a conserved quantity. In fact, in Eq. \eqref{eq:gr-R-KM_chihamiltonian} we already saw that it is proportional to the identity within each $\chi$ subspace, and therefore it commutes with the hamiltonian. It's eigenvalues are $\pm 1$, and it's expectation value for the eigenstates is $\langle \mathcal{Q}_0 \rangle_{\chi, \pm} = \chi$.
The separable contribution to $\langle \mathcal{Q}_0 \rangle$ is given by $\langle \mathcal{Q}_0 \rangle_\text{sep} = \langle \tilde{s}_\varphi \rangle \langle \tilde{\sigma}_k \rangle$, which is determined by the pure spin and pseudospin textures. On the other hand, we find that the non-separable contribution, given by $\langle \mathcal{Q}_0 \rangle - \langle \mathcal{Q}_0 \rangle_\text{sep}$, is determined by the spin-pseudospin entanglement. Indeed, $\langle \tilde{s}_\varphi \tilde{\sigma}_k \rangle_{\chi, \pm} - \langle \tilde{s}_\varphi \rangle_{\chi, \pm} \langle \tilde{\sigma}_k \rangle_{\chi, \pm} = \chi (1 - \rho_\chi^2) = \chi C_{\chi, \pm}^2$. With this, we conclude that $\mathcal{Q}_0 = \tilde{s}_\varphi \tilde{\sigma}_k$ is a conserved quantity of the Bloch quasiparticles, which represents the interconversion of angular momentum from the individual spin and pseudospin projections to spin-pseudospin entanglement. We explicitly show that the entanglement is proportional to the quenching of the individual spin and pseudospin textures by expressing
\begin{subequations}
\begin{equation}
    \langle \tilde{\bm{s}} \rangle_{\chi, \pm}^2 + C_{\chi, \pm}^2 = 1 \text{ ,}
\end{equation}
\begin{equation}
    \langle \tilde{\bm{\sigma}} \rangle_{\chi, \pm}^2 + C_{\chi, \pm}^2 = 1 \text{ .}
\end{equation}
\end{subequations}

Additionally, we find two more conserved quantities represented by coupled spin-pseudospin operators. We calculate a few more commutators, to obtain $[\mathcal{H}, \tilde{\sigma}_z \tilde{s}_z] = -2\text{i} \hbar v_\text{gr} k \tilde{s}_z \tilde{\sigma}_\varphi$ and $[\mathcal{H}, \tilde{\sigma}_\varphi \tilde{s}_k] = 2\text{i} v_\text{gr} k \tilde{s}_k \tilde{\sigma}_z$. Also using Eq. \eqref{eq:gr-R-KM_commutators}, we obtain the conserved quantities
\begin{subequations}
\begin{equation}
    \mathcal{Q}_1 = \tilde{\sigma}_k - \frac{1}{2\hbar v_\text{gr} k} \big( \lambda_\text{KM} \tilde{s}_z \tilde{\sigma}_z + \lambda_\text{R} \tilde{s}_k \tilde{\sigma}_\varphi \big) \text{ ,}
\end{equation}
\begin{equation}
    \mathcal{Q}_2 = \tilde{s}_\varphi - \frac{1}{2\hbar v_\text{gr} k} \big( \lambda_\text{R} \tilde{s}_z \tilde{\sigma}_z + \lambda_\text{KM} \tilde{s}_k \tilde{\sigma}_\varphi \big) \text{ .}
\end{equation}
\end{subequations}
We note the relation $\tilde{s}_z \tilde{\sigma}_z = \tilde{s}_k \chi \tilde{\sigma}_\varphi$. The expectation value for the conserved quantities is $\langle \mathcal{Q}_1 \rangle_{\chi, \pm} = \langle \tilde{\sigma}_k \rangle_{\chi, \pm} + \chi \Delta_\chi (2\hbar v_\text{gr} k)^{-1} \, \langle \tilde{s}_k \tilde{\sigma}_\varphi \rangle_{\chi, \pm}$, and $\langle \mathcal{Q}_2 \rangle_{\chi, \pm} = \langle \tilde{s}_\varphi \rangle_{\chi, \pm} + \Delta_\chi (2\hbar v_\text{gr} k)^{-1} \langle \tilde{s}_k \tilde{\sigma}_\varphi \rangle_{\chi, \pm}$. With this, $\mathcal{Q}_1$ and $\mathcal{Q}_2$ can also be interpreted as the interconversion of angular momentum from pure pseudospin or spin textures to spin-pseudospin entanglement.

In this context, the interplay between Kane-Mele SOC and Rashba SOC can be used to tune the spin-pseudospin entanglement throughout the band structure, and therefore the helical spin texture as well.
The band structure of Rashba graphene including Kane-Mele SOC is shown in Fig. \ref{fig:gr-R-KM_bands}-(b), for the case of $\lambda_\text{KM} \!=\! \lambda_\text{R}$. We observe that Kane-Mele SOC opens the gap in the red $\chi \!=\! +$ cone and closes it in the blue $\chi \!=\! -$ one (assuming $0 \leq \lambda_\text{KM} \leq \lambda_\text{R}$).
With this, the Rashba pseudogap is shifted upwards in energy, and the upper $\chi \!=\! -$ band becomes most relevant throughout the pseudogap. The spin-pseudospin entanglement is reduced in the blue $\chi \!=\! -$ Dirac cone, thereby enhancing the spin helicity throughout the pseudogap, as seen in panel (c). This leads to an enhancement of the REE, which we demonstrate below.

\begin{figure}[t!]
    \centering
    \includegraphics[width=\textwidth]{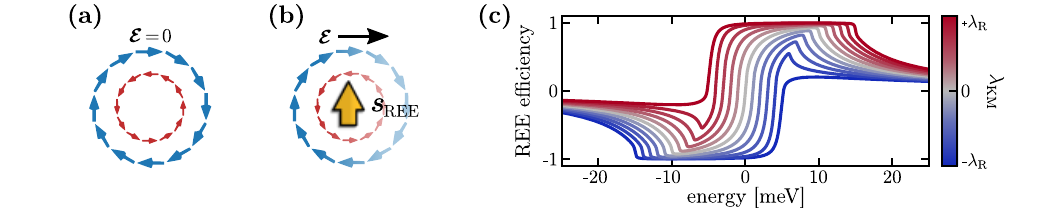}
    \caption{(a) Depiction of Fermi contours with helical spin-momentum locking, represented by the blue and red arrows, with no applied electric field ($\bm{\mathcal{E}} = 0$). (b) Depiction of the REE, where the applied electric field $\bm{\mathcal{E}}$ generates a redistribution of the carrier occupation, represented by the faded Fermi contours, generating a spin density $\bm{s}_\text{REE} \propto \hat{\bm{z}} \!\times\! \bm{\mathcal{E}}$ (yellow arrow). (c) REE efficiency as a function of the Fermi energy in the relaxation time approximation, for different values of $\lambda_\text{KM}$. The REE efficiency is optimised to maximal efficiency $\pm 1$ for $\lambda_\text{KM} \!=\! \pm \lambda_\text{R}$. [$\lambda_\text{R} = 10 \,\text{meV}$]}
    \label{fig:gr-R-KM_REE}
\end{figure}

In the REE, the helical spin texture characteristic of Rashba systems generates a current-driven spin density perpendicular to the applied current. This effect is illustrated in panels (a) and (b) of Fig. \ref{fig:gr-R-KM_REE}, where a driving electric field $\bm{\mathcal{E}}$ generates a redistribution of the carrier occupation throughout the spin-helical Fermi contours, generating a macroscopic spin density $\bm{S}_\text{REE} \propto \hat{\bm{z}} \!\times \bm{\mathcal{E}}$. We quantify the REE efficiency adopting the definition proposed in Ref. \cite{offidani_optimal_2017}, which corresponds to the adimensional ratio between the transversal non-equilibrium spin density and the longitudinal electric current. Considering the driving field $\bm{\mathcal{E}}$ along $\hat{\bm{x}}$ the REE efficiency is $\Theta_\text{REE} = 2 e v_\text{tr} \, \Delta \langle s_y \rangle / (\hbar \, \Delta \langle J_x \rangle)$, with $\bm{s} \!=\! \frac{\hbar}{2} \tilde{\bm{s}}$ and $\bm{J} \!=\! -e v_\text{gr} \tilde{\bm{\sigma}}$ the spin and current operators. Here, $v_\text{tr}$ corresponds to the transport velocity required to adimensionalise the spin-to-current ratio. Within a perturbative treatment of disorder $v_\text{tr}$ remounts to the Fermi velocity obtained from the band structure, $v_\text{F} = \hbar^{-1} \partial_k E$, as originally considered. 

We first consider transport in the semiclassical regime under the relaxation time approximation, equivalent to the constant broadening approximation for Kubo-Bastin transport with a small broadening. The relaxation time $\tau_\eta$ and the Kubo-Bastin spectral broadening $\eta$ are related by $\tau_\eta = \hbar / 2\eta$. Using Eqs. \eqref{eq:occupation_neq} and \eqref{eq:O_neq_sc}, we obtain for the non-equilibrium expectation values
\begin{subequations}
\begin{equation}
    \Delta \langle s_y \rangle = - \frac{e \mathcal{E} \tau_\eta}{4\pi \hbar} \sum_{k_\text{F}} k \frac{\hbar}{2} \langle \tilde{s}_\varphi \rangle \,\text{sign} \langle \tilde{\sigma}_k \rangle \, \Big|_{k_\text{F}} \text{ ,}
\end{equation}
\begin{equation}
    \Delta \langle J_x \rangle = \frac{e^2 v_\text{gr} \mathcal{E} \tau_\eta}{4\pi \hbar} \sum_{k_\text{F}} k \Big| \langle \tilde{\sigma}_k \rangle \Big|_{k_\text{F}} \text{ ,}
\label{eq:gr-R-KM_Jx}
\end{equation}
\end{subequations}
where the sum is performed over all Fermi momenta at Fermi level $\varepsilon_\text{F}$. Both the transverse spin density and the longitudinal electric current are Fermi surface phenomena, proportional to $\tau_\eta$, and therefore the REE efficiency is independent of the relaxation time. 

Within the Rashba pseudogap there is a single Fermi momentum per valley, and $\Theta_\text{REE}$ is uniquely determined by the spin helicity of the band crossing the pseudogap, $\Theta_\text{REE} = \langle \tilde{s}_\varphi \rangle \allowbreak \,\text{sign}\, \langle \tilde{\sigma}_k \rangle |_{k_\text{F}}$. On the other hand, outside the pseudogap Fermi contours of opposite helicities partially counteract one another. The REE efficiency is therefore maximised at the high energy edge of the pseudogap, yielding
\begin{equation}
    \text{max}\, \Theta_\text{REE} = \frac{2 \sqrt{2 \lambda_\text{R} (\lambda_\text{R} + \lambda_\text{KM})}}{3\lambda_\text{R} + \lambda_\text{KM}} \text{ ,}
\label{eq:gr-R-KM_maxREE}
\end{equation}
where we have considered $\lambda_\text{R}, \lambda_\text{KM} \geq 0$. $\Theta_\text{REE}(\varepsilon_\text{F})$ is shown in Fig. \ref{fig:gr-R-KM_REE}-(c) for different values of $\lambda_\text{KM}$, demonstrating the enhancement of the REE due to Kane-Mele SOC. Not only does the maximum value of $|\Theta_\text{REE}|$ increase with $\lambda_\text{KM}$, but also it peaks throughout a wider spectral range. Remarkably, the REE is optimised up to maximal efficiency of $\Theta_\text{REE} = \pm 1$ for $\lambda_\text{KM} = \pm\lambda_\text{R}$, due to the complete suppression of spin-pseudospin entanglement throughout the Rashba pseudogap, surpassing the previous theoretical maximum \cite{offidani_optimal_2017}. 

\subsection{Response to disorder}
\label{sec:gr-R-KM_REEdisorder}

Beyond the relaxation time approximation, we demonstrate the robustness of the enhanced REE by performing transport simulations in real space in disordered systems, treating impurity scattering in a non-perturbative fashion. We consider the hamiltonian in Eq. \eqref{eq:gr-R-KM_hamiltonian} in its real space representation, and include Anderson disorder. Anderson disorder is represented by inserting a random on-site energy at each atom, which follows a uniform distribution in the range $[-W/2, W/2]$, with $W$ the disorder strength. We employ the KPM for transport simulations, as described in section \ref{sec:KBtransport}, where however, additional developments are needed. Because we intend to discern transport phenomena occurring within the Rashba pseudogap, we require a spectral resolution on the meV scale. Furthermore, a large system size is necessary to avoid spurious finite size effects related to the long quasiparticle lifetime generated by the small spectral broadening. We develop an energy filtering technique to achieve such specifications, as explained in the following. This method was developed along with Santiago Giménez de Castro, coauthor of Ref. \cite{medina-duenas_optimal_2026}. 

In standard KPM calculations, the spectral resolution is estimated as $\eta_\text{KPM} \approx \Delta E \pi / M$, while a finite size of $N \!\times\! N$ unit cells discretises the continuous spectrum as $\Delta \varepsilon \approx \hbar v_\text{gr} 2\pi / N a_0$ near the Dirac point. With these considerations, achieving meV spectral resolution would require a Chebyshev expansion of order $M \!\approx\! 25000$ in a system of $\approx\! 5 \!\times\! 10^8$ carbon atoms ($N \!=\! 15000$), out of reach for conventional KPM implementations \cite{joao_kite_2020, fan_linear_2021}.

The gist of the energy filtering is as follows: We note that only the $k$ points near the $K^\pm$ valleys are relevant for transport properties in the low-energy regime. While in disordered systems the $k$ space representation no longer diagonalises the hamiltonian, it remains a valid space to represent the system in ---nothing impedes us from defining a Fourier transform. We transform the hamiltonian to momentum space, where we will compute the calculations. The pristine component of the hamiltonian is diagonal in $k$ space, while the disorder potential is not. We consider a target energy window about charge neutrality within which we intend to compute transport properties. The target window defines a target subspace of $k$ points about the $K^{\pm}$ valleys by the pristine band structure. The disorder potential couples Bloch states within the target subspace with Bloch states outside it, with the effect of this interaction roughly of the order $|w|^2 / (E_\text{out} - E_\text{in})$, where $w$ is the disorder term sampled from the uniform distribution, and $E_\text{in(out)}$ the energy of the Bloch state in(out) of the target window. We consider a cutoff energy window wider than the target window, which determines the subspace of $k$ points employed in the calculation. We project the hamiltonian to the subspace set by the cutoff window and perform the KPM calculations in the projected system. With this, the bandwidth of the system is reduced to the cutoff energy, thereby requiring a smaller Chebyshev expansion to reach the same energy resolution; while the Hilbert space size is reduced to that of the cutoff $k$ subspace, which reduces the computational cost of each algebraic operation. The cutoff window must be adjusted to converge the KPM results within the target window, capturing the relevant disorder-induced scattering events of the Bloch states. This aspect limits the method to weak and moderate disorder values, as a stronger disorder requires a larger cutoff window, eventually impeding the truncation of $k$ space while retaining accurate results. Altogether, by the developed energy filtering technique of the KPM, we were able to simulate a graphene sheet of $\sim\! 28 \mu \text{m}^2$ ($23000 \!\times 23000$ unit cells, $\sim\! 10^9$ atoms). For a disorder strength up to $W \!=\! \gamma_0 \!=\! 2.7 \,\text{eV}$, we achieved a KPM spectral broadening of $\eta_\text{KPM} \!\sim\! 1 \,\text{meV}$, obtained by an expansion of $M=800$ Chebyshev moments in the energy window $[-160 \,\text{meV}, 160 \,\text{meV}]$. With this energy window, the Hilbert space reduces in $\sim\! 99.95 \%$ (245424 relevant $k$ points).

In order to compute the REE efficiency in disordered systems with a non-perturbative approach, we must construct a definition for the transport velocity which does not remount to band structure properties, but rather relies on macroscopic properties which can be computed by the KPM method. Let us begin from the constant broadening approximation. The longitudinal conductivity is $\sigma(\varepsilon_\text{F}) = \Delta \langle J_x \rangle (\varepsilon_\text{F}) / \mathcal{E}$, with $\Delta \langle J_x \rangle (\varepsilon_\text{F})$ given by Eq. \eqref{eq:gr-R-KM_Jx}; while the density of states is $\rho(\varepsilon_\text{F}) = (2\pi)^{-1} \sum_{k_\text{F}} k (\hbar v_\text{gr} \langle \tilde{\bm{\sigma}} \rangle)^{-1} |_{k_\text{F}}$. We therefore define the transport velocity as as $v_\text{tr} (\varepsilon_\text{F}) = \sqrt{2 \sigma (\varepsilon_\text{F}) / e^2 \rho(\varepsilon_\text{F}) \tau_\text{KPM}(\varepsilon_\text{F})}$. This definition remounts to the band structure Fermi velocity $v_\text{F} = v_\text{gr} \langle \tilde{\sigma}_k \rangle$ for the case of a single Fermi contour in constant broadening approximation, where $\tau_\text{KPM}$ must be replaced by $\tau_\eta$. However, defined on these terms, it is generalised to multiple Fermi contours in a non-perturbative disorder treatment, where the density of states and the conductivity are computed by the KPM.

\begin{figure}[t!]
    \centering
    \includegraphics[width=\textwidth]{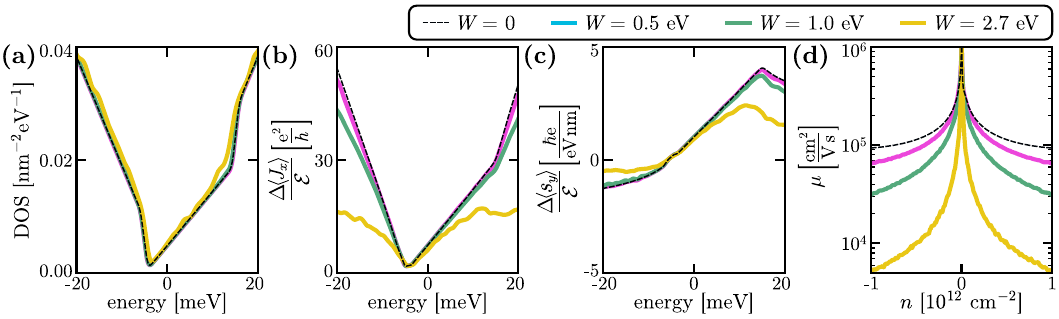}
    \caption{KPM calculations in disordered system, with Anderson disorder parameter $W$ as indicated in the legend. (a) density of states, (b) conductivity $\Delta \langle J_x \rangle / \mathcal{E}$ and (c) REE spin density linear response $\Delta \langle s_y \rangle / \mathcal{E}$; calculated directly from the KPM. (d) Mobility versus charge density. [$\lambda_\text{R} \!=\! \lambda_\text{KM} \!=\! 10 \,\text{meV}$].}
    \label{fig:gr-R-KM_disorder}
\end{figure}

We now offer an interpretation of this transport velocity in terms of the carrier wave packet evolution. We may use the Einstein relation to write the conductivity as $\sigma(\varepsilon_\text{F}) \!=\! e^2 \rho(\varepsilon_\text{F}) D$, with $D(\varepsilon_\text{F}) = \text{lim}_{t \rightarrow \infty} \Delta X^2(\varepsilon_\text{F}, t) / 2t$ the diffusion coefficient, where $\Delta X^2 (\varepsilon_\text{F}, t)$ is the mean square displacement of the wave packet, and $t$ its evolution time. The largest time scale accessible within the KPM simulations corresponds to $\tau_\text{KPM}$, which can be interpreted as the quasiparticle coherence time \cite{fan_linear_2021}. We thus take $D(\varepsilon_\text{F}) = \Delta X^2 (\varepsilon_\text{F}, \tau_\text{KPM}) / 2 \tau_\text{KPM}$. With this, the transport velocity reads $v_\text{tr}(\varepsilon_\text{F}) = \sqrt{\Delta X^2 (\varepsilon_\text{F}, \tau_\text{KPM})} / \tau_\text{KPM}$, which we interpret as the mean velocity of the carriers throughout their evolution.

\begin{figure}[t!]
    \centering
    \includegraphics[width=\textwidth]{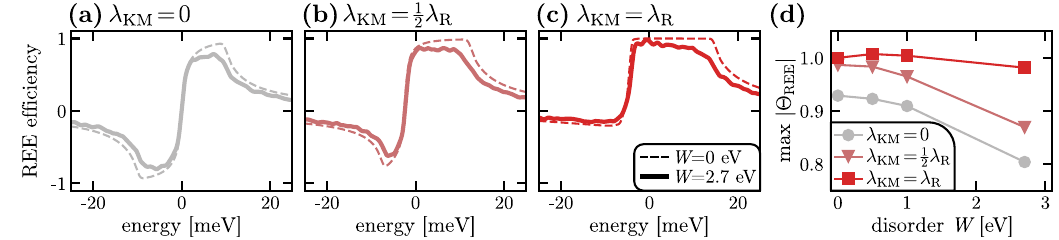}
    \caption{REE in disordered systems. (a--c) REE efficiency $\Theta_\text{REE}$ for the clean $W \!=\! 0$ (dashed curve) and disordered $W \!=\! 2.7 \,\text{eV}$ systems (solid curve), for $\lambda_\text{KM} \!=\! 0$, $\frac{1}{2} \lambda_\text{R}$ and $\lambda_\text{R}$, respectively. (d) Maximal REE efficiency, $\text{max}\, |\Theta_\text{REE}|$ with respect to the disorder strength. The colour code for $\lambda_\text{KM}$ follows that of Fig. \ref{fig:gr-R-KM_REE}. [$\lambda_\text{R} = 10 \,\text{meV}$].}
    \label{fig:gr-R-KM_REEdisorder}
\end{figure}

In Fig. \ref{fig:gr-R-KM_disorder} we show the results for the real space calculations in a disordered system with $\lambda_\text{KM} = \lambda_\text{R}$, while we include in appendix \ref{app:gr-R-KM_KPMresults} the results for different values of $\lambda_\text{KM}$. We calculate the density of states, the conductivity $\Delta \langle J_x \rangle  / \mathcal{E}$ and the REE spin density linear response coefficient $\Delta \langle s_y \rangle$ directly using the KPM, given by Eqs. \eqref{eq:DOS} and \eqref{eq:KB}. Additionally, we compute the mobility as a function of the charge density in each system based on the Drude model \cite{foa-torres_introduction_2014}. For the highest explored Anderson disorder parameter of $W \!=\! 2.7 \,\text{eV}$ we observe a mobility below $10^4 \,\text{cm}^2 / \text{V} \,\text{s}$ at a charge density $n = \pm10^{12} \,\text{cm}^{-2}$, comparable to experimental samples of moderate disorder \cite{tan_measurement_2007}. For smaller $W$ values the mobility increases to $\sim 10^5 \,\text{cm}^2 / \text{V} \,\text{s}$, approaching the regime of ultra-clean graphene samples \cite{dean_boron_2010, tyagi_ultra-clean_2022}. However, care must be taken, as for small $W$ values the conductivity is also limited by the numerical broadening of the Green functions, not only by the physical disorder. We observe that increasing disorder in general reduces both $\Delta \langle J_x \rangle$ and $\Delta \langle s_y \rangle$, as they are Fermi surface phenomena, as seen in panels (b) and (c) of Fig. \ref{fig:gr-R-KM_disorder}. The disorder-induced suppression is smaller within the Rashba pseudogap, consistent with the absence of backscattering in a single Fermi contour with spin-momentum locking \cite{schwab_spin-charge_2011}. On the other hand, outside the pseudogap $\Delta \langle J_x \rangle$ and $\Delta \langle s_y \rangle$ are more sensitive to disorder due to scattering between Fermi contours of opposite helicity. The transition between both regimes is rather sharp for small disorder values, and fades for larger disorder, resulting in a stronger suppression of $\Delta \langle J_x \rangle$ and $\Delta \langle s_y \rangle$ at the pseudogap edges. This is most likely due to the emergence of mid-pseudogap states generated by the disorder potential, as observed in the density of states in panel (a), which enable otherwise forbidden backscattering processes.

The REE efficiency characterises the ratio of charge carriers that generate a spin density. We observe in Fig. \ref{fig:gr-R-KM_REEdisorder} that it remains remarkably robust to disorder, where the main limitation is the disorder-induced smearing of the pseudogap edges. By these means, including Kane-Mele SOC not only increases the maximum REE efficiency, as shown by Eq. \eqref{eq:gr-R-KM_maxREE} obtained in the relaxation time approximation, but also grants further robustness to SCI against disorder. Indeed, for $\lambda_\text{KM} \!=\! 0$ spin-pseudospin entanglement is most relevant at charge neutrality point and decays increasing the energy. Therefore, $\Theta_\text{REE}$ is maximised at the pseudogap edges. This is precisely the spectral range that is most sensitive to disorder effects, and therefore, the maximum REE efficiency decreases with disorder, as shown in Fig. \ref{fig:gr-R-KM_REEdisorder}-(a). On the other hand, for $\lambda_\text{KM} \!=\! \lambda_\text{R}$, spin-pseudospin entanglement is removed throughout the entire pseudogap and $\Theta_\text{REE}$ is not only fully optimal, but also forms a plateau-shaped maximum. This plateau grants an additional robustness to the REE, as observed in panel (c). In panel (d) we show the maximal REE efficiency, $\text{max}\, |\Theta_\text{REE}|$, for different disorder strengths. We observe that for $\lambda_\text{KM} \!=\! 0$ the maximal efficiency decreases monotonically with respect to the disorder strength. On the other hand, for $\lambda_\text{KM} \!=\! \lambda_\text{R}$, $\text{max}\, |\Theta_\text{REE}|$ is preserved for weak disorder and only slightly decreases at higher disorder values. We finally note that for weak disorder it takes values slightly larger than unity, which we explain by the noise generated by the stochastic trace approximation, rather than effects of the physical disorder.

\section{The spin Hall effect in non-magnetic graphene with spin-orbit coupling}
\label{sec:SHEgraphene}

We now study the effects of the interplay between Rashba and Kane-Mele SOC on the SHE in graphene. While on their own each of these forms of SOC constitutes a paradigmatic SHE scenario ---Kane-Mele SOC generates the topological quantum SHE robust to disorder \cite{kane_Z2_2005}, while Rashba SOC generates an SHE extremely fragile to disorder, as also occurs in a Rashba 2DEG \cite{inoue_suppression_2004, milletari_covariant_2017}--- the interplay between both terms remains not fully understood. 

Kane-Mele SOC on its own opens a gap at the charge neutrality point, corresponding to the quantum SHE described by the $\mathbb{Z}_2$ topological invariant, with the spin quantisation axis along $\hat{\bm{z}}$ \cite{kane_Z2_2005}. Upon introducing spin-momentum locking, as occurs with Rashba SOC, the out-of-plane spin is no longer conserved in the system. However, for $\lambda_\text{KM} \!>\! \lambda_\text{R}$ the bulk band gap remains open, and the SHE is topological and robust to disorder, as described by the spin Chern number matrix \cite{sheng_nondissipative_2005, sheng_quantum_2006}. The spin Hall conductivity in this regime remains a sensitive issue, as it is not quantised due to the non-conservation of the spin, and different methods can yield different values due to the definition of the spin current operator in a spin-non-conserving system \cite{sheng_nondissipative_2005, shi_proper_2006}. On this topic, we will maintain the standard spin current definition $\bm{J}^{\alpha} = 1 / 2 \, \{ \bm{v}, s_\alpha \}$, with $\{ \cdot , \cdot \}$ the anti-commutator, as is most common for bulk transport calculations.

On the other hand, in a pure Rashba system the SHE effect has been shown to be suppressed by disorder. While the intrinsic Fermi sea transport contribution yields a finite SHE \cite{dyrdal_spin_2009}; this contribution is countered by an arbitrary scalar disorder \cite{milletari_covariant_2017}. Upon introducing Kane-Mele SOC, with $\lambda_\text{R} > \lambda_\text{KM}$, the intrinsic contribution shows the emergence of a peak in the SHE at the charge neutrality point \cite{dyrdal_spin_2009}. The effect of disorder in this regime remains unexplored. 

We consider a system described by hamiltonian \eqref{eq:gr-R-KM_hamiltonian}. We calculate the SHE conductivity $\sigma_\text{SHE}$, which corresponds to the linear response coefficient of the spin current operator $J_y^z = \hbar v_\text{gr} / 2 \, \tilde{\sigma}_y \tilde{s}_z$, where we assume the driving field is applied along $\hat{\bm{x}}$. We focus on the SHE in the $0 \leq \lambda_\text{KM} \leq \lambda_\text{R}$ regime and its response to disorder.

\begin{figure}[t!]
    \centering
    \includegraphics[width=\textwidth]{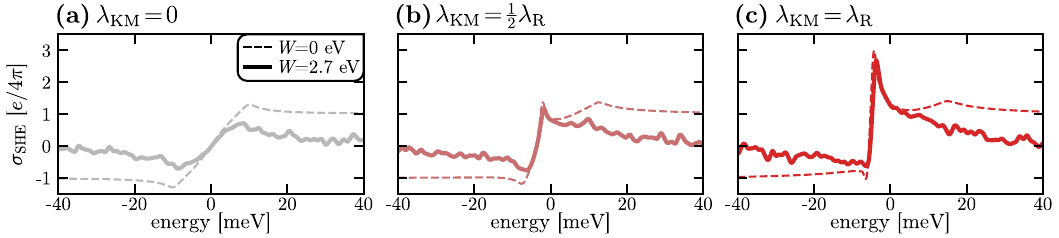}
    \caption{SHE conductivity in graphene with Rashba and Kane-Mele SOC. $\lambda_\text{KM} \!=\! 0$, $\lambda_\text{R} / 2$ and $\lambda_\text{R}$ in panels (a--c), for disorder values $W \!=\! 0$ (dashed) and $W \!=\! 2.7 \,\text{eV}$ (solid) disordered systems [$\lambda_\text{R} \!=\! 10 \,\text{meV}$].}
    \label{fig:gr-R-KM_SHEdisorder}
\end{figure}

Let us begin analysing the intrinsic SHE contribution in absence of disorder, as shown by the dashed curves in Fig. \ref{fig:gr-R-KM_SHEdisorder}. These calculations were performed by real-space KPM simulations with a vanishing Anderson disorder parameter, and remount to the constant broadening approximation. The SHE is generated by interband transitions, as described by Eq. \eqref{eq:KBsea_eta}. Exploiting the rotational symmetry of the hamiltonian, and approximating for a small broadening, the SHE conductivity is
\begin{equation}
    \sigma_\text{SHE} (\varepsilon_\text{F}) = 2 \int \frac{\text{d}k}{4\pi} \sum_{\chi, \mu = \pm} k f_\text{FD}^{} (E_{\chi, \mu} - \varepsilon_\text{F}^{}) \sum_{\chi', \mu' = \pm} \frac{\Omega_{\chi, \mu ; \chi', \mu'}}{(E_{\chi,\mu} - E_{\chi', \mu'})^2 + \eta_\text{KPM}^2} \text{ ,}
\end{equation}
where the factor $2$ stems from the valley degeneracy, and $\Omega$ is an antisymmetric matrix containing the velocity and spin velocity matrix elements involved in the interband transitions, given by
\begin{equation}
    \Omega_{\chi, \mu ; \chi', \mu'} = \,\text{Im}\,  \langle E_{\chi, \mu} | \tilde{s}_z \tilde{\sigma}_{k} | E_{\chi', \mu'}  \rangle \langle E_{\chi', \mu'} | \tilde{\sigma}_{\varphi} | E_{\chi, \mu}  \rangle - \langle E_{\chi, \mu} | \tilde{s}_z \tilde{\sigma}_{\varphi} | E_{\chi', \mu'}  \rangle \langle E_{\chi', \mu'} | \tilde{\sigma}_{k} | E_{\chi, \mu}  \rangle \text{ .}
\end{equation}
The $\Omega$ elements are explicitly given by
\begin{subequations}
\begin{equation}
    \Omega_{\chi,\mu;-\chi,\mu} = \frac{\chi \mu}{4} \bigg( \frac{|\Delta_+|}{\varepsilon_+} + \frac{|\Delta_-|}{\varepsilon_-} \bigg) \text{ ,} 
\label{eq:gr-R-KM_omega1}
\end{equation}
\begin{equation}
    \Omega_{\chi,+;\chi,-} = \chi \frac{|\Delta_\chi|}{2 \varepsilon_\chi} \text{ ,}
\label{eq:gr-R-KM_omega2}
\end{equation}
\begin{equation}
    \Omega_{\chi, \mu; -\chi, -\mu} = \frac{\chi \mu}{4} \bigg( \frac{|\Delta_+|}{\varepsilon_+} - \frac{|\Delta_-|}{\varepsilon_-} \bigg) \text{ .}
\label{eq:gr-R-KM_omega3}
\end{equation}
\end{subequations}
We identify three types of interband transitions. Eq. \eqref{eq:gr-R-KM_omega1} represents transitions between bands of opposite winding $\chi$ and the same pseudospin direction; that is, both valence or both conduction bands. In the asymptotic $k \!\rightarrow\! \infty$ limit both $\chi$ subspaces have the same internal structure, aside from an energy shift $\chi\frac{1}{2} \lambda_\text{R}$. Therefore, the interband transition remounts to that of a conventional Rashba 2DEG within each pseudospin polarisation \cite{sinova_universal_2004}. Accordingly, the intrinsic SHE is $\sigma_\text{SHE} \rightarrow \pm 2 \!\times\! e / 8\pi$ in the high energy limit, as shown by the dashed curves in Fig. \ref{fig:gr-R-KM_SHEdisorder}. The remaining $\Omega$ elements, in Eqs. \eqref{eq:gr-R-KM_omega2} and \eqref{eq:gr-R-KM_omega3} represent interband transitions between a valence and a conduction band, and are therefore most relevant for $k \!\rightarrow\! 0$. 
Eq. \eqref{eq:gr-R-KM_omega2} represents transitions between the conduction and valence band of the same winding $\chi$. They are proportional to $|\Delta_\chi|$, which hybridises the pure asymptotic states and generates spin-pseudospin entanglement within the Dirac cone. This contribution accounts for the local peaks in $\sigma_\text{SHE}$ at the Rashba pseudogap edges. 
Finally, the $\Omega$ elements in Eq. \eqref{eq:gr-R-KM_omega3} correspond to interband transitions between states of opposite $\chi$ and opposite pseudospin direction. The most relevant contribution stems from the $E_{+,-}$ and $E_{-,+}$ bands, which touch at $k \!=\! 0$. The transition is proportional to the difference in entanglement between the two $\chi$ subspaces. $\Omega_{+-,-+}$ vanishes for $\lambda_\text{KM} \!=\! 0$, where the SHE smoothly transitions from negative to positive values throughout the Rashba pseudogap, as seen in Fig. \ref{fig:gr-R-KM_SHEdisorder}-(a). However, $\Omega_{+-,-+}$ is finite for $\lambda_\text{KM} \!\neq\! 0$, generating an \textit{a priori} divergent peak in $\sigma_\text{SHE}$, only regularised by the numerically induced broadening of the Green function, shown in panels (b) and (c).

Having identified the behaviour of the intrinsic SHE in the clean limit, we now study the response to disorder. We compute the SHE conductivity by real-space KPM simulations considering a disorder strength of $W \!=\! 2.7 \,\text{eV}$, with the same KPM parameters as in section \ref{sec:gr-R-KM_REEdisorder}. The results are shown by the solid curves in Fig. \ref{fig:gr-R-KM_SHEdisorder}. Let us first consider the pure Rashba graphene system ($\lambda_\text{KM} \!=\! 0$), shown in panel (a). Our real-space simulations capture the disorder-induced suppression of the intrinsic SHE, in accordance with theoretical predictions \cite{milletari_covariant_2017}. In the high energy regime this result is highly expected, as the vanishing of the intrinsic SHE in a 2DEG has been intensively debated and demonstrated by analytic and numerical methods \cite{inoue_suppression_2004, mishchenko_spin_2004, raimondi_spin-hall_2005, dimitrova_spin-hall_2005, khaetskii_nonexistence_2006}. In the low energy regime, on the other hand, our results constitute the first numerical demonstration ---to my knowledge--- of the vanishing of the intrinsic SHE in a Rashba-Dirac system, as predicted in Ref. \cite{milletari_covariant_2017}. Such result showcases the power of our methodology for the treatment of disorder effects. 

When including Kane-Mele SOC, shown in panels (b) and (c) of Fig. \ref{fig:gr-R-KM_SHEdisorder}, we also observe a suppression of the intrinsic SHE in the high energy regime. Indeed, as previously shown in terms of interband transitions, the system still remounts to a conventional 2DEG in this regime. At charge neutrality, on the other hand, we observe a remarkably different behaviour, where the peak in the SHE conductivity generated by Kane-Mele SOC remains strongly robust to disorder. By these means, the interplay between Rashba and Kane-Mele SOC reinstates a finite SHE in a Rashba-Dirac system, even in the Rashba-dominated regime where there is no topological SHE gap. This result resembles that obtained for for valley-Zeeman SOC, where the interplay with the Rashba field yields a finite SHE \cite{milletari_covariant_2017}. However, we note that in the latter case inter-valley scattering strongly suppresses the SHE, while in the present system both inter- and intra-valley scattering act on the same level.

\section{Spin-orbit torque in graphene-based systems}
\label{sec:SOTgraphene}

Graphene-based systems with both proximity induced SOC and magnetism can be harnessed for SOT applications. Such a system could be achieved in different manners. For instance, in a trilayer device with graphene as the middle layer, proximitised on one side by a strong SOC material such as a TMD or topological insulator, and on the other side by a magnetic insulator \cite{zollner_swapping_2020,zollner_scattering_2020}. Alternatively, a single magnetic material may dote graphene with both proximity-induced magnetic and SOC properties \cite{qiao_quantum_2014, hallal_tailoring_2017}. In this section we study the behaviour of SOT in graphene-based systems, with the focus of understanding the microscopic mechanisms generating the SOT response in graphene. To this purpose, we compute the non-equilibrium spin density from quantum transport calculations, and develop different semiclassical frameworks to elucidate the origin of the SOT response. Our results reveal a crossover from a 2DEG-like behaviour to a distinct mechanism determined by spin-pseudospin coupling, particular to graphene. We additionally explore the response to disorder of the FL and DL torques.

We consider a minimal model for a graphene-based system comprising only the elementary interactions required for SOT applications; that is, spin-momentum locking induced by Rashba SOC, and ferromagnetic spin splitting. The hamiltonian is $H \!=\! H_\text{gr} \!+\! H_\text{R} \!+\! H_\text{ex}$. For low energy excitations near the valleys, the $k \!\cdot\! p$ hamiltonian is
\begin{equation}
    \mathcal{H}_{\bm{k}} = \hbar v_\text{gr} \tau_0 \tilde{s}_0\, \bm{k} \!\cdot\! \tilde{\bm{\sigma}} - \frac{\lambda_\text{R}}{2} \tau_0\, \hat{\bm{z}} \!\cdot\! \big( \tilde{\bm{s}} \!\times\! \tilde{\bm{\sigma}} \big) - \frac{J_\text{ex}}{2} \tau_0 \big( \hat{\bm{m}} \!\cdot\! \tilde{\bm{s}} \big)  \tilde{\sigma}_0 \text{ .}
\label{eq:grSOT_hamiltonian}
\end{equation}
Proximity-induced Rashba SOC in graphene is typically in the meV range, while exchange splitting can range from meV to even hundreds of meV \cite{gmitra_trivial_2016,tang_approaching_2017,wu_large_2020}. We thus focus in the regime dominated by the magnetic exchange, $J_\text{ex} \!\gg\! \lambda_\text{R}$. We will also focus on the analysis of the conventional FL and DL contributions to the SOT field, for which we will in general consider the magnetisation to be out-of-plane, $\hat{\bm{m}} \!=\! \hat{\bm{z}}$ and $J_\text{ex} \!>\! 0$.

\begin{figure}[t!]
    \centering
    \includegraphics[width=\textwidth]{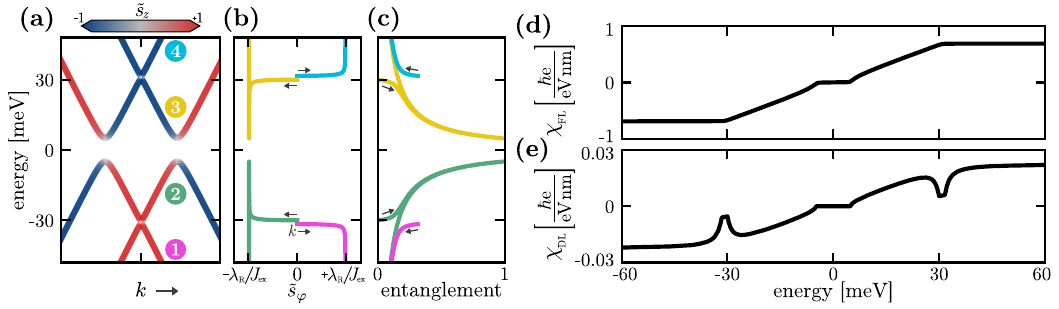}
    \caption{Band structure properties and SOT response in magnetic Rashba graphene. (a) Band structure of the system. The colour of the curves represents the out-of-plane spin polarisation. The bands are enumerated as 1--4. (b) Helical spin texture $\langle \tilde{s}_\varphi \rangle$ of the bands. (c) Spin-pseudospin entanglement throughout the band structure, quantified by the concurrence. The colour of the curves in panels (b, c) indicates the band index, as labelled in panel (a), and the gray arrows indicate the $k \!=\! 0$ point, and the direction of increasing momentum. (d, e) FL and DL components of the non-equilibrium spin density, respectively. [$J_\text{ex} \!=\! 60 \,\text{meV}$, $\lambda_\text{R} \!=\! 10 \,\text{meV}$, Kubo-Bastin broadening $\eta \!=\! 1 \,\text{meV}$]}
    \label{fig:grSOT}
\end{figure}

The band structure of the system is shown in Fig. \ref{fig:grSOT}, where we additionally show the spin texture and spin-pseudospin entanglement throughout the spectrum, in panels (a--c). Because $J_\text{ex}$ is the dominant energy scale, the form of the bands may be understood in terms of the opposite $\langle \tilde{s}_z \rangle \!=\! \pm$ spin polarisations. The magnetisation splits the Dirac cones according to their out-of-plane spin polarisation, where the $\langle \tilde{s}_z \rangle \!=\! \pm$ Dirac cone is centred at energy $\mp J_\text{ex} \!/\! 2$, as shown in panel (a).  The bands emerging from the Dirac cones maintain their out-of-plane spin polarisation, where the Rashba SOC additionally generates a helical spin texture, shown in panel (b). At the centre of the spectrum the two spin-split Dirac cones cross, where Rashba SOC opens a gap between the top $\langle \tilde{s}_z \rangle \!=\! +$ and bottom $\langle \tilde{s}_z \rangle \!=\! -$ bands. This band gap has been predicted to host a quantum anomalous Hall phase due to the skyrmion-like spin texture formed by the band inversion, where the spin polarisation of valence band goes from $\!+\hat{\bm{z}}$ to $\!-\hat{\bm{z}}$ with a helical winding at the transition, while the opposite occurs for the conduction band \cite{qiao_quantum_2010}. The band inversion occurring between bands of opposite $\langle \tilde{s}_z \rangle$ and $\langle \sigma_k \rangle$ polarisations generates a peak in spin-pseudospin entanglement, as seen in panel (c), where the spin and pseudospin textures are largely quenched, and the only component that remains is the helical component of the spin texture. An additional peak in spin-pseudospin entanglement occurs at the Dirac points, where the radial pseudospin texture vanishes allowing Rashba SOC to couple states of opposite spin and pseudospin polarisation. This generates a gap of $\approx\! \lambda_\text{R}^{2} / J_\text{ex}$ at the spin-split Dirac points.

We calculate the non-equilibrium spin density $\Delta \langle \bm{s} \rangle$ generated in the system using the Kubo-Bastin equation in the constant broadening approximation. 
The FL and DL spin density components are determined by their linear response coefficients $\chi_\text{FL(DL)}^{}$, such that $\Delta s_\text{FL(DL)} \!=\! \chi_\text{FL(DL)}^{} \mathcal{E}$, with $\bm{\mathcal{E}}$ the driving electric field and $\Delta s_\text{FL} \!=\!  (\hat{\bm{z}} \!\times\! \hat{\bm{\mathcal{E}}}) \!\cdot \Delta \langle \bm{s} \rangle$ ($\Delta s_\text{DL} \!=\!  -\hat{\bm{\mathcal{E}}} \!\cdot \Delta \langle \bm{s} \rangle$), as indicated by Eq. \eqref{eq:2DEG_Bsymm}. The results are shown in in panels (d) and (e) of Fig. \ref{fig:grSOT}, for the FL and DL spin density response coefficients, respectively. For $\varepsilon_\text{F} \!<\! -J_\text{ex} / 2$ there are two Fermi contours which correspond to the bottom bands emerging from both Dirac cones, which have opposite spin textures. In this energy range the non-equilibrium spin density is roughly constant with respect to the Fermi level, for both FL and DL components. As the energy increases the Fermi contours shrink until reaching the spin majority Dirac point at $\varepsilon_\text{F} \!=\! -J_\text{ex} / 2$, where only the outer Fermi contour remains. At this point the DL spin density exhibits a sharp dip in its magnitude, while the FL spin density remains unaffected. For $-J_\text{ex} / 2 \!<\! \varepsilon_\text{F} \!<\! 0$ the two Fermi contours correspond to the top and bottom bands of the spin majority and spin minority Dirac cones; where as the Fermi level increases the former contour expands while the latter shrinks. Here, both the FL and DL spin densities decrease in magnitude until vanishing when reaching the gap, where the two Fermi contours merge. The non-equilibrium spin density shows the same behaviour, however with opposite sign, for $\varepsilon_\text{F} \!>\! 0$. We now analyse the behaviour of the non-equilibrium spin density from different semiclassical frameworks in order to understand the microscopic origin of the SOT response in graphene-based systems.

\subsection{A 2DEG-like interpretation of SOT in graphene: validity and limitations}
\label{sec:grSOT-2DEG}

\begin{figure}[b!]
    \centering
    \includegraphics[width=\textwidth]{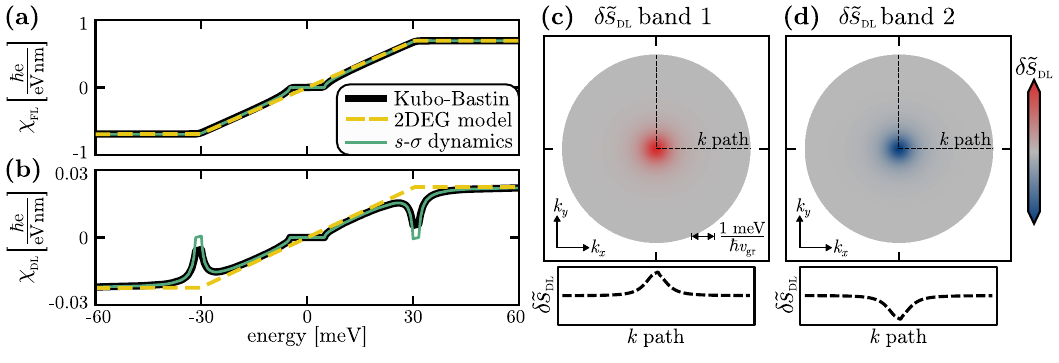}
    \caption{Semiclassical models for the non-equilibrium spin density in graphene. (a, b) FL and DL components of the non-equilibrium spin density, respectively, comparing the Kubo-Bastin calculations (solid black curves) with the 2DEG-like model (dashed yellow curves) and coupled spin-pseudospin dynamics (thin green curves) semiclassical models. (c, d) DL component of the non-equilibrium spin texture in $k$ space, for bands 1 (bottom-most) and 2 (second bottom-most), respectively, as labelled in Fig. \ref{fig:grSOT}. The colourmap is indicated on the right, and the scale of the $k$ space is indicated in panel (c). The bottom plots show $\delta \tilde{s}_\text{DL}^{}$ through the indicated $k$ path. [$J_\text{ex} \!=\! 60 \,\text{meV}$, $\lambda_\text{R} \!=\! 10 \,\text{meV}$, Kubo-Bastin broadening $\eta \!=\! 1 \,\text{meV}$, semiclassical relaxation time $\tau \!=\! \hbar / 2\eta$]}
    \label{fig:grSOT_sc}
\end{figure}

The behaviour of the non-equilibrium spin density far from the spin-pseudospin entanglement peaks may be well understood in terms of the 2DEG paradigm. Indeed, while SOC in graphene couples the spin and pseudospin degrees of freedom, if spin-pseudospin entanglement is negligible we have $\langle \tilde{s}_i \tilde{\sigma}_j \rangle \!=\! \langle \tilde{s}_i \rangle \langle \tilde{\sigma}_j \rangle$. We may then define an effective Rashba field for each pseudospin polarisation that couples to the spin degree of freedom, which behaves as a classical vector rather than a vector of operators. We now model the non-equilibrium spin density in graphene based on the 2DEG model developed in section \ref{sec:2DEG}. We consider $\hbar v_\text{gr} k \!\gg\! \lambda_\text{R}$, such that the bands have a well defined pseudospin polarisation along the radial direction, $\langle \tilde{\bm{\sigma}} \rangle \!=\! \nu \hat{\bm{k}}$, with $\nu \!=\! \pm$. With this, each pseudospin polarised subspace is described by the spinless hamiltonian $\mathcal{H}_0 \!=\! \nu \hbar v_\text{gr} k$, forming electron-like and hole-like bands for $\nu \!=\! +$ and $\nu \!=\! -$, respectively. The effective magnetic field is $\bm{B} \!=\! J_\text{ex} \hat{\bm{z}} \!-\! \nu \lambda_\text{R} \hat{\bm{\varphi}}$, such that $\mathcal{H} = \mathcal{H}_0 - \frac{1}{2} \bm{B} \!\cdot\! \tilde{\bm{s}}$. Note that this approach omits the interaction between bands of opposite pseudospin polarisation, and therefore is not valid in the vicinity of the Dirac points nor in the vicinity of the band gap at the band centre; whereas in the rest of the spectrum the approximations considered are consistent with the system's band structure. We use Eqs. \eqref{eq:2DEG_Ssurf_result} and \eqref{eq:2DEG_Ssea} to obtain the value of the spin densities throughout the spectrum, given by
\begin{subequations}
\begin{equation}
    \chi_\text{FL}^{} (\varepsilon_\text{F}) = 2 \times \frac{e \tau}{8\pi} \,\frac{\lambda_\text{R}}{\hbar v_\text{gr} (J_\text{ex}^2 + \lambda_\text{R}^2)^{1/2}} \begin{cases}
    \text{sign}\,(\varepsilon_\text{F})\,(J_\text{ex}^2 + \lambda_\text{R}^2)^{1/2} & \text{if}\, |\varepsilon_\text{F}| \geq \frac{1}{2} (J_\text{ex}^2 + \lambda_\text{R}^2)^{1/2} \\
    2 \varepsilon_\text{F} & \sim
    \end{cases} \text{ ,}
\end{equation}
\begin{equation}
    \chi_\text{DL}^{} (\varepsilon_\text{F}) = 2 \times \frac{e\hbar}{8\pi} \,\frac{J_\text{ex} \lambda_\text{R}}{\hbar v_\text{gr} (J_\text{ex}^2 + \lambda_\text{R}^2)^{3/2}} \begin{cases}
    \text{sign}\,(\varepsilon_\text{F})\,(J_\text{ex}^2 + \lambda_\text{R}^2)^{1/2} & \text{if}\, |\varepsilon_\text{F}| \geq \frac{1}{2} (J_\text{ex}^2 + \lambda_\text{R}^2)^{1/2} \\
    2 \varepsilon_\text{F} & \sim
    \end{cases} \text{ ,}
\end{equation}
\label{eq:grSOT_2DEGresult}
\end{subequations}
where the factor 2 is due to the valley degeneracy. The result of these calculations is shown in dashed yellow curves in panels (a) and (b) of Fig. \ref{fig:grSOT_sc}, for the FL and DL spin densities, respectively. The 2DEG-like model shows good agreement with the Kubo-Bastin calculations (shown in thick black curves) within its regime of validity, where the bands separate into subspaces of well defined pseudospin polarisation, accurately capturing the SOT response at a quantitative level.
For $\varepsilon_\text{F} \!<\! -(J_\text{ex}^2 + \lambda_\text{R}^2)^{1/2}$, only the hole-like bands corresponding to the $\langle \tilde{\sigma}_k \rangle \!=\! -$ subspace are partially filled. The two spin-split bands generate competing contributions to the spin density, which yields a spin density constant with respect to $\varepsilon_\text{F}$, as the dispersion is linear and the effective magnetic field is independent of $k$. A similar situation, however for the electron-like bands, occurs for $\varepsilon_\text{F} \!>\! (J_\text{ex}^2 + \lambda_\text{R}^2)^{1/2}$. On the other hand, for $\varepsilon_\text{F} \!<\! (J_\text{ex}^2 + \lambda_\text{R}^2)^{1/2}$ only one band of each subspace is partially filled, where the dominant carriers are holes for $\varepsilon \!<\! 0$ and electrons for $\varepsilon \!>\! 0$. As a result, the non-equilibrium spin density linearly transitions between the two high energy values. At the centre of the spectrum the 2DEG-like model omits the formation of a band gap; however, it does capture the cancellation between the contributions stemming from both Fermi contours, yielding a vanishing spin density at charge neutrality. At $\varepsilon_\text{F} \!\sim\! \pm J_\text{ex} / 2$ the spin density stemming from the $\langle \tilde{s}_z \rangle \!=\! \mp$ Dirac point coexists with that of the outer band stemming from the opposite Dirac cone. At the Dirac point the main approximation of the 2DEG-like model fails, as the pseudospin polarisation is not well defined due to the vanishing momentum. The FL spin density is dominated by the outer Fermi contour as it is a Fermi surface response, and therefore continues to be accurately captured by the 2DEG-like model, as seen in Fig. \ref{fig:grSOT_sc}-(a). On the other hand, the DL spin density presents sharp features centred at $\varepsilon_\text{F} \!\sim\! \pm J_\text{ex} / 2$, which are not captured by the 2DEG-like model, shown in Fig. \ref{fig:grSOT_sc}-(b). This difference indicates the emergence of a strong contribution to the Fermi sea non-equilibrium spin density occurring at the Dirac point, whose origin is different to that of a 2DEG-like system. 

\subsection{Beyond the 2DEG regime: coupled spin-pseudospin dynamics}
\label{sec:SpSdynamics}

We have seen that at the Dirac point the DL non-equilibrium spin density shows a behaviour that is not explained by the 2DEG paradigm for the SOT mechanisms. In this section we elucidate the physical origin of the Fermi sea SOT response at the Dirac point, for which we develop a semiclassical model for the non-equilibrium spin density incorporating spin-pseudospin correlations. 

As $k$ approaches zero spin-pseudospin entanglement becomes relevant as the pseudospin polarisation is not uniquely defined by the kinetic term $\hbar v_\text{gr} \bm{k} \!\cdot\! \tilde{\bm{\sigma}}$, but also by its coupling to the spin via Rashba SOC. The Fermi sea response, responsible for the DL spin density, emerges from the spin dynamics of the Bloch electrons under a driving electric field. In graphene the spin is not only coupled to an effective magnetic field but also to the pseudospin degree of freedom, resulting in coupled spin-pseudospin dynamics different to the 2DEG paradigm. 
Consider the general hamiltonian
\begin{equation}
    \mathcal{H}_{\bm{k}} = - \frac{1}{2} B_{i} \tilde{s}_i - \frac{1}{2} \beta_{i} \tilde{\sigma}_i - \frac{1}{2} \Lambda_{ij} \tilde{s}_i \tilde{\sigma}_j \text{ ,}
\end{equation}
where $\bm{B}$ and $\bm{\beta}$ are the effective magnetic and pseudomagnetic fields, which are classical vectors that couple to the spin and pseudospin respectively, and spin-pseudospin coupling is represented by the matrix $\Lambda$. These quantities are in general a function of the momentum $\bm{k}$. The hamiltonian also admits a term independent of spin and pseudospin, which we do not consider as it is irrelevant to the spin-pseudospin dynamics. The internal structure of the system is represented by 15 operators; 3 spin operators $\tilde{s}_i$, 3 pseudospin operators $\tilde{\sigma_i}$, and 9 spin-pseudospin operators $\rho_{ij} \equiv \tilde{s}_i \tilde{\sigma}_j$. Using the Ehrenfest theorem the corresponding equations of motion are
\begin{subequations}
\begin{equation}
    \text{d}_t \langle \tilde{s}_i \rangle = - \hbar^{-1} \epsilon_{ijk} \big( B_j \langle \tilde{s}_k \rangle + \Lambda_{jl} \langle \rho_{kl} \rangle \big) \text{ ,}
\end{equation}
\begin{equation}
    \text{d}_t \langle \tilde{\sigma}_i \rangle = - \hbar^{-1} \epsilon_{ijk} \big( \beta_j \langle \tilde{\sigma}_k \rangle + \Lambda_{lj} \langle \rho_{lk} \rangle \big) \text{ ,}
\end{equation}
\begin{equation}
    \text{d}_t \langle \rho_{ij} \rangle = - \hbar^{-1} \epsilon_{ikl} \big( \Lambda_{kj} \langle \tilde{s}_l \rangle + \Lambda_{ik} \langle \tilde{\sigma}_l \rangle + B_k \langle \rho_{lj} \rangle + \beta_k \langle \rho_{il} \rangle \big) \text{ ,}
\end{equation}
\label{eq:grSOT_SpSdynamics}
\end{subequations}
with $\epsilon_{ijk}$ the Levi-Civita symbol. In appendix \ref{sec:SpSdynamicsAPP} we present a general method to solve the problem of the coupled spin-pseudospin dynamics for an arbitrary hamiltonian with spin and pseudospin internal structure. Here, we focus on the role of the spin-pseudospin coupling for the non-equilibrium spin density near the Dirac point.

The coupled spin-pseudospin dynamic equations for magnetic Rashba graphene are given by Eq. \eqref{eq:grSOT_SpSdynamics} in a general form, which must be adjusted considering hamiltonian \eqref{eq:grSOT_hamiltonian}. For an out-of-plane magnetisation the DL spin density is antiparallel to the driving electric field. We find that the in-plane components of the spin texture $\tilde{s}_k$ and $\tilde{s}_\varphi$, along with the components $\rho_{zi}$ ($i \!=\! k, \varphi, z$) decouple from the remaining variables, forming an independent system of dynamic equations. The system of equations is given by
\begin{equation}
    \hbar \text{d}_t \begin{pmatrix} \langle \tilde{s}_k \rangle_\text{eq} \\ \langle \tilde{s}_\varphi \rangle_\text{eq} \\ \langle \rho_{zk} \rangle_\text{eq} \\ \langle \rho_{z\varphi} \rangle_\text{eq} \\ \langle \rho_{zz} \rangle_\text{eq} \end{pmatrix} = \begin{pmatrix}
    0 & J_\text{ex} & \lambda_\text{R} & 0 & 0 \\
    -J_\text{ex} & 0 & 0 & \lambda_\text{R} & 0 \\
    -\lambda_\text{R} & 0 & 0 & 0 & 0 \\
    0 & -\lambda_\text{R} & 0 & 0 & -2 \hbar v_\text{gr} k \\
    0 & 0 & 0 & 2 \hbar v_\text{gr} k & 0
    \end{pmatrix} \begin{pmatrix} \delta \langle \tilde{s}_k \rangle \\ \delta \langle \tilde{s}_\varphi \rangle \\ \delta \langle \rho_{zk} \rangle \\ \delta \langle \rho_{z\varphi} \rangle \\ \delta \langle \rho_{zz} \rangle \end{pmatrix} \text{ ,}
\label{eq:grSOT_spsdynamics_5x5}
\end{equation}
where the expectation values are taken for a Bloch state of momentum $\bm{k}$ in band $n$, and we ommit the corresponding subindexes for simplicity in the notation. Similar to section \ref{sec:2DEG_SOT}, we have considered the expectation values of the form $\langle \mathcal{O} \rangle \!=\! \langle \mathcal{O} \rangle_\text{eq} + \delta \langle \mathcal{O} \rangle$, where $\langle \mathcal{O} \rangle_\text{eq}$ corresponds to the equilibrium expectation value represented in the band structure, while $\delta \langle \mathcal{O} \rangle$ corresponds to the electrically driven non-equilibrium value. The system of equations is linearly dependent, and therefore we may combine them to obtain an operator $\mathcal{Q}$ such that $\text{d}_t \langle \mathcal{Q} \rangle \!=\! 0$ ---a conserved quantity. We find
\begin{equation}
    \mathcal{Q} = 2 \lambda_\text{R} \hbar v_\text{gr} k \tilde{s}_\varphi - 2 J_\text{ex} \hbar v_\text{gr} k \rho_{zk} - \lambda_\text{R}^2 \rho_{zz} \text{ .}
\end{equation}
We impose the additional constraint $\delta \langle \mathcal{Q} \rangle = 0$, with which \eqref{eq:grSOT_spsdynamics_5x5} can be inverted to obtain the non-equilibrium expectation values. The resulting in-plane components of the non-equilibrium spin texture are
\begin{subequations}
\begin{equation}
    \delta \langle \tilde{s}_k \rangle = \frac{e}{\lambda_\text{R}} \, \big( \bm{\mathcal{E}} \!\cdot\! \partial_{\bm{k}} \big) \langle \rho_{zk} \rangle_\text{eq} \text{ ,}
\end{equation}
\begin{equation}
    \delta \langle \tilde{s}_\varphi \rangle =  \frac{-e}{(J_\text{ex}^2 + \lambda_\text{R}^2) (2 \hbar v_\text{gr} k)^2 + \lambda_\text{R}^4} \big( J_\text{ex} (2 \hbar v_\text{gr} k)^2 \, \big( \bm{\mathcal{E}} \!\cdot\! \partial_{\bm{k}} \big) \langle \tilde{s}_k \rangle_\text{eq} - \lambda_\text{R}^3 \, \big( \bm{\mathcal{E}} \!\cdot\! \partial_{\bm{k}} \big) \langle \rho_{z\varphi} \rangle_\text{eq} \big) \text{ ,}
\end{equation}
\end{subequations}
where we have used $\text{d}_t = -e\hbar^{-1} (\bm{\mathcal{E}} \cdot \partial_{\bm{k}})$, with $\bm{\mathcal{E}}$ the driving electric field. This result reveals that in graphene the non-equilibrium spin texture emerges not only from spin-momentum locking, as in a 2DEG, but also from the momentum locking of the coupled spin-pseudospin polarisations $\langle \rho \rangle_\text{eq}$. These contributions are more relevant near the Dirac point. Indeed, at large momentum the spin operators $\tilde{s}_k$ and $\tilde{s}_\varphi$ dominate the dynamics. 
Considering $\hbar v_\text{gr} k \gg \lambda_\text{R}$ we have $(\bm{\mathcal{E}} \!\cdot\! \partial_{\bm{k}}) \langle \rho_{zk} \rangle_\text{eq} = \lambda_\text{R} J_\text{ex}^{-1} (\bm{\mathcal{E}} \!\cdot\! \partial_{\bm{k}}) \langle \tilde{s}_{\varphi} \rangle_\text{eq}$, as obtained from the conserved quantity condition $\text{d}_t \langle \mathcal{Q} \rangle \!=\! 0$, with which the in-plane non-equilibrium spin texture is $\delta \langle \tilde{\bm{s}} \rangle \!\approx\! \hbar J_\text{ex}^{-1} \hat{\bm{z}} \!\times\! (\bm{\mathcal{E}} \!\cdot\! \partial_{\bm{k}}) \langle \tilde{\bm{s}} \rangle_\text{eq}$, where we also considered $J_\text{ex} \!\gg\! \lambda_\text{R}$. This result is equivalent to that of a 2DEG, as expressed by Eq. \eqref{eq:2DEG_Ssea_neqStext_sc}. On the contrary, for small $k$ the spin-pseudospin operators $\rho_{zk}$ and $\rho_{z\varphi}$ dominate the dynamics. In the $\hbar v_\text{gr} k \!\sim\! \lambda_\text{R}$ regime we have $\delta \langle \tilde{s}_i \rangle = -\hbar \lambda_\text{R}^{-1} (\bm{\mathcal{E}} \!\cdot\! \partial_{\bm{k}}) \langle \rho_{zi} \rangle_\text{eq}$, for $i \!=\! k, \varphi$. In panels (c) and (d) of Fig. \ref{fig:grSOT_sc} we show the DL component of non-equilibrium spin texture $\delta \tilde{s}_\text{DL}$ in $k$ space for the two bottom bands, which form the spin majority Dirac cone at $k \!=\! 0$. We observe a strong peak in $|\delta \tilde{s}_\text{DL}|$ centred about $k \!=\! 0$ due to the spin-pseudospin coupling dominated regime of the non-equilibrium spin dynamics near the Dirac point.
We compute the non-equilibrium spin density within the present semiclassical framework considering the coupled spin-pseudospin dynamics. The results are shown in thin green curves in panels (a) and (b) of Fig. \ref{fig:grSOT_sc}, where we compare to the quantum transport Kubo-Bastin calculations, shown in thick black curves. We observe an excellent agreement between the two methods throughout the entire spectrum. Most importantly, at the Dirac points, located at $\varepsilon_\text{F} \!=\! \pm J_\text{ex} / 2$, the coupled spin-pseudospin dynamics approach accurately captures the sharp features of the DL spin density. We only observe a difference in the value of $\chi_\text{DL}^{}$ within the Dirac point semi-gap, which is caused because the Kubo-Bastin framework considers and energy broadening within the calculations, whereas the semiclassical Fermi sea response does not. These results confirm that the coupling between spin and pseudospin accounts for a distinct mechanism generating an SOT response in graphene. 

\subsection{Response to disorder}

We analyse the response to disorder of the non-equilibrium spin density generated in the graphene-based system. For this, we consider the hamiltonian $H \!=\! H_\text{gr} \!+\! H_\text{R} \!+\! H_\text{ex} \!+\! H_\text{st}$ in the real-space representation, and include Anderson disorder, represented by a random on-site energy at each atom, which follows a uniform distribution in the range $[-W/2, W/2]$, with $W$ the disorder strength. We employ the KPM for transport simulations, as described in section \ref{sec:KBtransport}. We consider a system of $1024 \!\times\! 1024$ unit cells ($\approx\! 0.05 \,\mu\text{m}^2$, $\sim\! 2 \!\times\! 10^6$ atoms), with a Chebyshev expansion of 1867 moments, achieving a KPM spectral broadening of $\eta_\text{KPM} \!\approx\! 15 \,\text{meV}$ at the band centre. We note that the present simulations are not performed using the implementations to the KPM described in section \ref{sec:gr-R-KM_REEdisorder}, reaching the limit of the computational resources available at a smaller system size and coarser spectral broadening. The reason for this is that the present simulations were performed before than those in section \ref{sec:gr-R-KM_REEdisorder}, in a chronological sense. Also, the present simulations consider a staggered on-site potential in addition to the Rashba and exchange terms previously considered throughout this section, which is also due to the original context in which these simulations were performed, in Ref. \cite{medina-duenas_emerging_2024}. The staggered on-site potential introduces a term proportional to $\tau_z \tilde{\sigma}_z$ in the low-energy hamiltonian, which induces an out-of-plane pseudospin polarisation at the Dirac point opposite for both valleys. As a result, the effects of spin-pseudospin entanglement at the Dirac point are cancelled out between both valleys, as will be shown in section \ref{sec:SOTtopo_DP}. This aspect is not relevant for our simulations, as the KPM spectral broadening is considerably larger that the gap at the Dirac point.

\begin{figure}[t!]
    \centering
    \includegraphics[width=\textwidth]{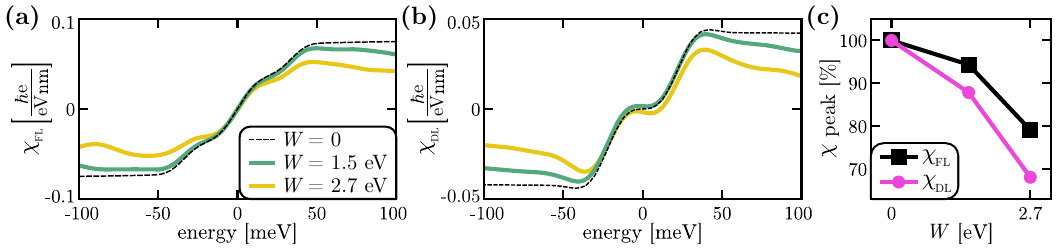}
    \caption{KPM calculations in disordered systems. (a, b) FL and DL spin density, respectively, for a disorder parameter of $W \!=\! 0$ (dashed thin black), 1.5 eV (solid green) and 2.7 eV (solid yellow curves). (c) Peak value of $\chi_\text{FL}^{}$ (black, squares) and $\chi_\text{DL}^{}$ (magenta, circles) with respect to the $W \!=\! 0$ system. [$J_\text{ex} \!=\! 40 \,\text{meV}$, $\lambda_\text{R} \!=\! 10 \,\text{meV}$, $M \!=\! 5 \,\text{meV}$, KPM broadening $\eta_\text{KPM} \!\approx\! 15 \,\text{meV}$ at the band centre.]}
    \label{fig:grSOT_disorder}
\end{figure}

The calculations of the non-equilibrium spin density in disordered systems are shown in Fig. \ref{fig:grSOT_disorder}. We will focus our analysis on positive energies for simplicity, while the spin density shows the same behaviour with opposite sign for negative energies.
We first note that the relatively large KPM spectral broadening smears out the features of the curves, reducing the correspondence with respect to the band structure features. Indeed, for the pristine system of $W \!=\! 0$, we observe that both $\chi_\text{FL}^{}$ and $\chi_\text{DL}^{}$ peak at $\varepsilon_\text{F} \!\approx\! 50 \,\text{meV}$, marking the transition between electron and hole-like carriers to only electron-like carriers, as seen in panels (a) and (b). However, from a band structure perspective the peak should occur at the spin-split Dirac point, located at $20 \,\text{meV}$, for $J_\text{ex} \!=\! 40 \,\text{meV}$. Additionally, the asymptotic high-energy values for $\chi_\text{FL}^{}$ and $\chi_\text{DL}^{}$ in the present simulations is smaller than the semiclassical calculations in Eq. \eqref{eq:grSOT_2DEGresult}, as the correspondence between both methods diminishes with large $\eta_\text{KPM}$. These consequences of the large spectral broadening occur for all disorder values. We observe that increasing disorder reduces both the FL and DL components. The disorder-induced suppression is stronger for $\varepsilon_\text{F} \!>\! 50 \,\text{meV}$, and the peak value of the non-equilibrium spin density is consistently reached at $\varepsilon_\text{F} \!\approx\! 50 \,\text{meV}$, for all disorder values, as observed in panels (a,b) of Fig. \ref{fig:grSOT_disorder}. In panel (c) we show the reduction of the peak value of the spin density with respect to the pristine system. We observe that for the largest disorder parameter explored of $W \!=\! 2.7 \,\text{eV}$, the FL and DL spin densities are reduced to 68\% and 79 \% of their value in the pristine system, respectively. The DL contribution shows a better resilience, as it is a Fermi sea property.

We consider the magnetic Rashba graphene system for PMA switching. The low-energy hamiltonian presents axial symmetry about the $K^{\pm}$ valleys, and therefore the torque response is of $C_{\infty v}$ point group symmetry, as presented in section \ref{sec:2DEG}. While the SOT field on its own cannot reverse an out-of-plane magnetisation, PMA switching is enabled by an applied magnetic field parallel to the current. The critical switching current is given by Eq. \eqref{eq:2DEG_jcritical}, which is mainly determined by the DL torque efficiency $\theta_\text{DL}$. The torque efficiency is given by $\theta_\alpha \!=\! -2e \hbar^{-2} J_\text{ex} \chi_\alpha / (t_\text{gr}^{-1} \sigma)$, with $\sigma$ the longitudinal 2D conductivity of the system. We consider the peak value of $\chi_\text{DL}^{}$ in Fig. \ref{fig:grSOT_disorder}-(b), corresponding to $\chi_\text{DL}^{} \!\approx\! 0.03 \, \hbar e \,(\text{eV} \, \text{nm})^{-1}$. At the same energy level the 2D conductivity is of $\sigma \!\approx\! 1 e^2 / \hbar$ and the FL spin density coefficient is $\chi_\text{FL} \!\approx\! 0.3$. The DL torque efficiency is $\theta_\text{DL} \!=\! 10^{-3}$, considering the graphene thickness $t_\text{gr} \!=\! 0.26 \,\text{nm}$ \cite{rickhaus_the_2020}. We take typical values for the remaining parameters of $M_\text{s} \!=\! 10^6 \,\text{A} / \text{m}$, $t_\text{FM} \!=\! 1 \,\text{nm}$, $B_\text{PMA} \!=\! 1 \,\text{T}$ and $B_x \!=\! 0.05 \,\text{T}$. The resulting critical switching current is $j_\text{c} \!\approx\! 1.3 \!\times\! 10^{11} \,\text{A} \,\text{cm}^{-2}$. The estimated switching current exceeds graphene's breakdown current by 2 orders of magnitude \cite{belotcerkovtceva_extreme_2025}, severely limiting the capabilities of graphene for PMA switching applications.

\section{Spin-orbit torque and topological phases}
\label{sec:topoSOTgraphene}

Graphene with Rashba SOC and magnetic exchange has been predicted to exhibit interesting topological properties. Indeed, the system is predicted to be a quantum anomalous Hall insulator, where topological charges emerge both at the spin-split Dirac points and at the band gap \cite{qiao_quantum_2010, qiao_microscopic_2012, qiao_quantum_2014}. At the same time, our calculations for the DL non-equilibrium spin density show a strong source sharply centred about the Dirac point, which we have shown has a physical origin in spin-pseudospin correlations. The coexistence between such DL spin density and topological charges hint at the possibility of an SOT response in graphene linked to topological properties. We now investigate on the connection between the Fermi sea non-equilibrium spin density and topological phases in graphene, such as the quantum Hall, quantum spin Hall, and quantum valley Hall phases. For this, we separately consider the regions of interest of the dispersion where band inversions take place; namely, the two spin-split Dirac points, and the band gap at the centre of the spectrum. We develop effective models describing the band inversions, where we demonstrate that the DL spin density is originated by the Berry curvature of the bands, sharing the same origin as the topological Hall transport.

For this section, we will consider a graphene system with Rashba SOC and magnetic exchange, and also Kane-Mele SOC and a staggered onsite potential. While the first two terms constitute the basic ingredients required for a SOT response, as well as the quantum anomalous Hall phase; the remaining terms, all proportional to $\tilde{\sigma}_z$, will allow us to explore different topological phases by tuning the mass term of the Dirac cone. The $k \!\cdot\! p$ hamiltonian is given by
\begin{equation}
    \mathcal{H}_{\bm{k}} = \hbar v_\text{gr} \tau_0 \tilde{s}_0\, \bm{k} \!\cdot\! \tilde{\bm{\sigma}} - \frac{\lambda_\text{R}}{2} \tau_0 \, \hat{\bm{z}} \!\cdot\! \big( \tilde{\bm{s}} \!\times\! \tilde{\bm{\sigma}} \big) - \frac{J_\text{ex}}{2} \tau_0 \tilde{s}_z \tilde{\sigma}_0 - \frac{\lambda_\text{KM}}{2} \tau_0 \tilde{s}_z \tilde{\sigma}_z + \frac{M}{2} \tau_z \tilde{s}_0 \tilde{\sigma}_z \text{ .}
\end{equation}
where we considered the magnetisation along $\hat{\bm{z}}$. While we do not explicitly consider valley-Zeeman SOC, it may be easily included by considering a valley dependent exchange energy. Similar to the previous section, we will focus on the regime dominated by the magnetic exchange, $J_\text{ex} \gg \lambda_\text{R}, \lambda_\text{KM}, M$. We express the hamiltonian in matrix form using the basis \{$| \!+\!+ \rangle$, $| \!+\!- \rangle$, $| \!-\!+ \rangle$, $| \!-\!- \rangle$\}, with $| \mu\nu \rangle \!=\! | \mu \hat{\bm{z}} \rangle_{\tilde{s}} \!\otimes\! | \nu \hat{\bm{z}} \rangle_{\tilde{\sigma}}$, and $\mu , \nu = \pm$; corresponding to pure states with spin and pseudospin polarisation along $\pm \hat{\bm{z}}$. Because the hamiltonian is diagonal in the valley subspace we may analyse each valley separately, while considering the valley index $\tau \!=\! \pm$ in the staggered onsite potential term. Our final results must of course be summed over both valleys. With this, we separate the hamiltonian into $2 \!\times\! 2$ blocks,  
\begin{equation}
    \mathcal{H}_{\bm{k}} = \begin{pmatrix} \mathcal{H}_+ & \mathcal{H}_{+-} \\ \mathcal{H}_{-+} & \mathcal{H}_- \end{pmatrix} \text{ ,}
\end{equation}
where $\mathcal{H}_\pm$ describes the isolated subspace of spin polarisation along $\pm \hat{\bm{z}}$, and $\mathcal{H}_{+-} \!=\! \mathcal{H}_{-+}^\dagger$ describes the interaction between them. The hamiltonian blocks are
\begin{subequations}
\begin{equation}
    \mathcal{H}_{\mu} =\, -\mu\frac{J_\text{ex}}{2} + \begin{pmatrix}
    -\frac{1}{2} (\mu \lambda_\text{KM} - \tau M ) & \hbar v_\text{gr} k \text{e}^{-\text{i}\varphi} \\
    \hbar v_\text{gr} k \text{e}^{+\text{i}\varphi} & \frac{1}{2} (\mu \lambda_\text{KM} - \tau M )
    \end{pmatrix} \text{ ,}
\label{eq:SOTtopo_Hmu}
\end{equation}
\begin{equation}
    \mathcal{H}_{+-} =\, \begin{pmatrix}
    0 & 0 \\ -\text{i} \lambda_\text{R} & 0 \end{pmatrix} \text{ .}
\end{equation}
\end{subequations}
The exchange interaction $J_\text{ex}$ splits the Dirac cones according to their spin polarisation, with the $\langle \tilde{s}_z \rangle \!=\! \pm$ cone shifted $\mp \frac{1}{2} J_\text{ex}$. In each cone the Kane-Mele SOC and staggered potential open a gap, where the competition or collaboration between them depends on the spin and valley polarisation. The off-diagonal block represents the interaction between both spin-split cones, generated by Rashba SOC. With this, we now study the non-equilibrium spin density response and topological properties at the band inversions.

\subsection{The spin-split Dirac points}
\label{sec:SOTtopo_DP}

\begin{figure}[t!]
    \centering
    \includegraphics[width=\textwidth]{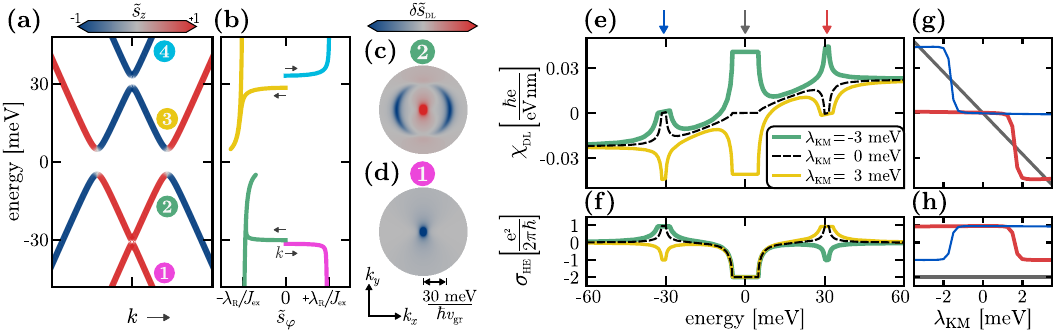}
    \caption{Fermi sea SOT of topological origin. (a) Band structure of the magnetic Rashba graphene system including Kane-Mele SOC. The colour of the curves represents the out-of-plane spin polarisation. The bands are enumerated as 1--4. (b) Helical spin texture $\langle \tilde{s}_\varphi \rangle$ of the bands. (c, d) DL component of the non-equilibrium spin texture in $k$ space for band 2 (second bottom-most) and band 1 (bottom-most), respectively, as labelled in panel (a). The colour map is indicated at the top, the scale of the $k$ space is indicated at the bottom, and we have considered the driving electric field along $\hat{\bm{x}}$. (e, f) DL spin density and Hall conductivity, respectively, for different values of $\lambda_\text{KM}$. (g, h) $\chi_\text{DL}^{}$ and $\sigma_\text{HE}^{}$ as a function of $\lambda_\text{KM}$ at energy levels corresponding to the spin majority Dirac point (blue curves), spin minority Dirac point (red curve), and band gap (gray curves), as indicated by the coloured arrows on top of panel (e). [$J_\text{ex} \!=\! 60 \,\text{meV}$, $\lambda_\text{R} \!=\! 10 \,\text{meV}$, $M \!=\! 0$, and $\lambda_\text{KM} \!=\! 3 \,\text{meV}$ in panels (a--d)]}
    \label{fig:SOTtopo}
\end{figure}

We begin studying the DL spin density and the band topology at the spin-split Dirac points. The two spin-polarised cones may be considered to be well separated as long as the momentum is in the vicinity of the Dirac point such that $\hbar v_\text{gr} k \!\ll\! J_\text{ex} / 2$, so the exchange splitting remains the dominant energy scale. We use the decimation method, as described in appendix \ref{app:SOTtopo_decimation}, to obtain an effective description of the $\langle \tilde{s}_z \rangle \!=\! \mu$ subspace dressed by the coupling with the subspace of opposite polarisation \cite{levstein_tuning_1990, pastawski_tight_2001}. The effective hamiltonian describing the $\mu$ subspace near an energy level $\varepsilon$ is $\mathcal{H}_\mu^\text{eff} = \mathcal{H}_\mu - \mathcal{H}_{\mu,-\mu} (\mathcal{H}_{-\mu} - \varepsilon)^{-1} \mathcal{H}_{-\mu,\mu}$. We set $\varepsilon = -\mu J_\text{ex} / 2$ corresponding to the centre of the $\langle \tilde{s}_z \rangle \!=\! \mu$ Dirac cone, and approximate to linear order with respect to $J_\text{ex}^{-1}$, to obtain
\begin{equation}
    \mathcal{H}_\mu^\text{eff} = -\mu \frac{J_\text{ex}}{2} \tilde{\sigma}_0 + \hbar v_\text{gr} \bm{k} \!\cdot\! \tilde{\bm{\sigma}} + \frac{1}{2}\bigg( \frac{\lambda_\text{R}^2}{J_\text{ex}} - \mu \lambda_\text{KM} + \tau M \bigg) \tilde{\sigma}_z \text{ .}
\label{eq:SOTtopo_hamiltonian-dec}
\end{equation}
The term proportional to $\lambda_\text{R}$ is derived from the decimation, whereas the remaining terms correspond to the bare $\mathcal{H}_\mu$. The interaction with $\mathcal{H}_{-\mu}$ generates an effective mass term $\lambda_\text{R}^2 / J_\text{ex} \tilde{\sigma}_z$, equal in both Dirac cones. This term is similar to the Haldane term as its sign is independent of the spin and valley polarisations. The origin of the effective Haldane term is rooted in the promotion of spin-pseudospin entangled states by Rashba SOC, which couples the states $| \!+\!- \rangle$ and $| \!-\!+ \rangle$ of opposite spin and pseudospin polarisations, pushing them outwards in energy. As a result, the pseudospin polarisation $\langle \tilde{\sigma}_z \rangle \!=\! -$ is energetically favoured in both Dirac cones. The effective Haldane term competes with $\lambda_\text{KM}$ and $M$ already present in the bare $\mathcal{H}_{\mu}$ to determine the nature of the Dirac cone gap. The Haldane-like gap was actually been present throughout the previous section as well, as seen for instance in the band structure portrayed in Fig. \ref{fig:grSOT}-(a--c); while the interplay with $\lambda_\text{KM}$ is shown in Fig. \ref{fig:SOTtopo}-(a--b), where we observe different gaps at the spin-split Dirac cones. We define $\Delta_{\mu} = \lambda_\text{R}^2/J_\text{ex} - \mu \lambda_\text{KM} + \tau M$ as the effective mass of the Dirac cone of spin $\langle \tilde{s}_z \rangle \!=\! \mu$. The energy bands and eigenstates of hamiltonian \eqref{eq:SOTtopo_hamiltonian-dec} are
\begin{subequations}
\begin{equation}
    E_{\mu\nu} = -\mu\frac{J_\text{ex}}{2} + \nu E_\mu \text{ ,}
\end{equation}
\begin{equation}
    | E_{\mu\nu} \rangle = \frac{1}{\sqrt{2 E_\mu}} \begin{pmatrix}
    \sqrt{E_\mu + \nu \Delta_\mu / 2} \\ -\nu \sqrt{E_\mu - \nu \Delta_\mu / 2}
    \end{pmatrix} \text{ ,}
\end{equation}
\label{eq:SOTtopo_eigen}
\end{subequations}
with $E_\mu^2 = (\hbar v_\text{gr} k)^2 + \Delta_\mu^2 / 4$, and $\nu \!=\! \pm$ the band index.

The renormalisation of $\mathcal{H}_\mu$ also generates an effective form of the spin operator in the decimated system. While the bare $\mathcal{H}_\mu$ subspace is composed by spin states polarised along $\langle \tilde{\bm{s}} \rangle \!=\! \mu \hat{\bm{z}}$, the renormalisation effectively captures the interaction the $\langle \tilde{\bm{s}} \rangle \!=\! -\mu \hat{\bm{z}}$ states in $\mathcal{H}_{-\mu}$. The superposition of states with opposite out-of-plane spin generates an in-plane spin polarisation. The effective spin operator represented in the reduced $2 \!\times\! 2$ system, is given by
\begin{equation}
    \tilde{\bm{s}}^\text{eff} = \mu \bigg( \tilde{\sigma}_0 \hat{\bm{z}} - \frac{\lambda_\text{R}}{J_\text{ex}} \hat{\bm{z}} \times \tilde{\bm{\sigma}} \bigg) \text{ ,}
\label{eq:SOTtopo_Seff}
\end{equation}
The first term corresponds to the non-renormalised contribution, and indicates that the bare $\mathcal{H}_{\mu}$ hamiltonian is composed of states polarised as $\langle \tilde{\bm{s}} \rangle \!=\! \mu \hat{\bm{z}}$. The second term is obtained from the decimation, and accounts for the helical winding of the spin and pseudospin textures due to the interaction with the spin $\langle \tilde{\bm{s}} \rangle \!=\! -\mu \hat{\bm{z}}$ subspace via Rashba SOC. Additionally, the pseudospin operator is not renormalised at the level of approximation we are interested, and is simply represented by the Pauli vector $\tilde{\bm{\sigma}}$. With this, the spin and pseudospin textures of the bands in Eq. \eqref{eq:SOTtopo_eigen} are $\tilde{\bm{\sigma}}_{\mu\nu} = \nu (\hbar v_\text{gr} \bm{k} + \frac{\Delta_\mu}{2} \hat{\bm{z}}) / E_\mu$, and $\tilde{\bm{s}}_{\mu\nu} = \mu \hat{\bm{z}} - \mu\nu \lambda_\text{R} \hbar v_\text{gr} k \hat{\bm{\varphi}} / (J_\text{ex} E_\mu)$.

It is well known that a Dirac hamiltonian of the form $\mathcal{H}_{\bm{k}} = \hbar v_\text{gr} \bm{k} \!\cdot\! \tilde{\bm{\sigma}} + \frac{1}{2}\Delta \tilde{\sigma}_z$, such as in Eq. \eqref{eq:SOTtopo_hamiltonian-dec}, is topologically characterised by a half-integer Chern number of $\mathcal{C}_\text{valley} = -\frac{1}{2} \text{sign}(\Delta)$ at each valley, where the total Chern number is the sum over both valleys. The Chern number captures the phase change of the Bloch wave functions throughout the entire Brillouin zone, by a factor $2\pi$, and therefore is quantised to integer values. This topological property determines the Hall conductivity within the gap as $\sigma_\text{HE} = \frac{e^2}{2\pi\hbar}\, \mathcal{C}$ \cite{hasan_colloquim_2010, fruchart_an_2013}. The dependence of $\Delta$ with the valley and spin degrees of freedom yields a variety of topological phases in different graphene-based systems, such as quantum Hall effect (Haldane term, constant sign) \cite{haldane_model_1988}, quantum spin Hall effect (Kane-Mele SOC, spin-dependent sign) \cite{kane_quantum_2005} and quantum valley Hall effect (staggered potential, valley-dependent sign) \cite{xiao_valley-constrasting_2007}.

Let us now apply this knowledge to hamiltonian \eqref{eq:SOTtopo_hamiltonian-dec}. The Hall conductivity within the gap of the $\langle \tilde{s}_z \rangle \!=\! \mu$ polarised Dirac cone is $\sigma_{\text{HE}, \mu} \!=\! \frac{1}{2} \sum_\tau \text{sign} (\Delta_\mu)$, considering both valleys, expressed in units of $e^2 / 2\pi  \hbar$. A spin Hall current is also generated due to the spin polarisation of the Dirac cones, yielding the spin Hall conductivity $\sigma_{\text{SHE}, \mu} = -\mu \sigma_{\text{HE}, \mu}$, in units of $e / 4\pi$. The Hall conductivity as a function of the Fermi level is shown in Fig. \ref{fig:SOTtopo}-(f) for different values of $\lambda_\text{KM}$. If the effective Haldane term $\lambda_\text{R}^2 / J_\text{ex}$ dominates the gap, the Hall conductivity at all Dirac cones is $\frac{1}{2}$, yielding $\sigma_{\text{HE}, \mu} \!=\! +1$ for both $\mu \!=\! \pm$, as shown by the dashed black curve in Fig. \ref{fig:SOTtopo}-(f). On the other hand, if Kane-Mele SOC dominates the gap, the effective mass changes sign in the $\mu \!=\! \text{sign}(\lambda_\text{KM})$ cone, reversing the Hall conductivity; while the effective mass remains of the same sign and increases in magnitude in the opposite cone; as shown by the yellow and green curves in Fig. \ref{fig:SOTtopo}-(f), for positive and negative $\lambda_\text{KM}$ respectively. This behaviour with respect to Kane-Mele SOC is shown in panel (h), in red and blue curves for $\mu \!=\! \pm$, respectively. If $\tau M$ dominates the gap, the two valleys of the same spin polarisation generate opposite contributions, yielding a zero net Hall conductivity at the Dirac points. 

The connection between the DL spin density and topological properties is rooted in Eq. \eqref{eq:SOTtopo_Seff}. Indeed, this equation establishes that in the vicinity of the Dirac point the spin and pseudospin operators are proportional, however with their direction winding about one another. Additionally, the pseudospin determines the electric current operator as $\bm{J}  \!=\! -e v_\text{gr} \tilde{\bm{\sigma}}_\text{ip}$. With this, the in-plane spin is expressed as $\tilde{\bm{s}}_\text{ip} \!=\! \mu \lambda_\text{R} (e v_\text{gr} J_\text{ex})^{-1} \hat{\bm{z}} \!\times\! \bm{J}$. For an out-of-plane magnetisation $\hat{\bm{m}} \!=\! \hat{\bm{z}}$, the DL spin density corresponds to the non-equilibrium spin density antiparallel to the driving electric field $\bm{\mathcal{E}}$, $\Delta \bm{s}_\text{DL} = -\hat{\bm{\mathcal{E}}} \!\cdot\! \Delta \langle \bm{s} \rangle$, with $\bm{s} = \frac{\hbar}{2} \tilde{\bm{s}}$ the spin operator with $\hbar/2$ units. It is therefore proportional to the Hall current $(\hat{\bm{z}} \!\times\! \hat{\bm{\mathcal{E}}}) \!\cdot\! \Delta \langle \bm{J} \rangle$, establishing a direct connection between the DL SOT and the topological Hall effect. The DL spin density linear response coefficient emerging at the gap of the $\langle \tilde{s}_z \rangle \!=\! \mu$ Dirac cone is
\begin{equation}
    \chi_\text{DL}^{} = \mu  \frac{e \lambda_\text{R}}{4\pi v_\text{gr} J_\text{ex}} \mathcal{C} \text{ .}
\end{equation}
This result reveals a topological origin of the DL spin density at the Dirac point, which is determined by the band topology via the Chern number. 
We note however that, while the Hall conductivity at the Dirac point is quantised to integer values (in units of $e^2 / 2\pi\hbar$), the DL spin density is not, as the proportionality between the spin and current depends on the system parameters. In particular, the quotient $\lambda_\text{R} / J_\text{ex}$ determines the DL spin density contribution, as Rashba SOC favours the in-plane spin emerging from the winding about the pseudospin, while the magnetic exchange pins the spin along the magnetisation direction. However, for a given system, the DL spin density contribution emerging from the Dirac cone gap is restrained to $\pm 1$ or $0$, in units of $e \lambda_\text{R} / 4\pi v_\text{gr} J_\text{ex}$, and cannot take intermediate values.
Fig. \ref{fig:SOTtopo}-(e) shows $\chi_\text{DL}^{} (\varepsilon_\text{F})$ for different values of $\lambda_\text{KM}$. We here observe that when the Haldane-like term dominates the gap the Dirac point contribution to $\chi_\text{DL}^{}$ generates a dip for both spin polarisations (dashed black curves), whereas when Kane-Mele SOC dominates the gap the contribution at the spin $\mu \!=\! \text{sign} (\lambda_\text{KM})$ Dirac point is reversed (solid yellow and green curves). The behaviour of $\chi_\text{DL}^{}$ with respect to $\lambda_\text{KM}$ is shown in panel (g), where we observe a step-like behaviour at the point where Kane-Mele SOC dominates the gap, demonstrating that the Dirac point contribution to $\chi_\text{DL}^{}$ is constrained to discrete values.

We note that at the same energy level, the gap of one spin-polarised Dirac cone coexists with a gap-crossing band stemming from the opposite cone. Therefore, the gap is not global, but is a semi-gap affecting only one spin polarisation. The topological properties previously discussed only correspond to the contribution of this particular band inversion, while a rigorous characterisation of the band topology at this energy level is impeded by the absence of a global gap. Additionally the resulting transport properties may coexist with contributions stemming from the gap-crossing band. This is not the case for the Hall conductivity, as can be seen by the plateau-shaped peaks in Fig. \ref{fig:SOTtopo}-(f) which emerge from zero. However, for the DL spin density the corresponding plateaus are tilted and emerge from a finite value, due to finite contributions to $\chi_\text{DL}^{}$ emerging from other bands in the spectrum.

\subsection{The quantum anomalous Hall effect band gap}
\label{sec:SOTtopo_QAHE}

At the centre of the spectrum the top and bottom bands of the $\langle \tilde{s}_z \rangle \!=\! +$ and $\langle \tilde{s}_z \rangle \!=\! -$ Dirac cones, respectively, form an avoided crossing opening a band gap. A quantum anomalous Hall effect (QAHE) of Chern number $\mathcal{C} \!=\! \pm 2$ has been predicted to emerge within the gap \cite{qiao_quantum_2010}, as confirmed by our calculations in Fig. \ref{fig:SOTtopo}-(f). The origin of the QAHE has been interpreted in terms of the skyrmion-like spin texture of the bands, which varies from $\pm \hat{\bm{z}}$ to $\mp \hat{\bm{z}}$ for $k$ smaller to larger than the band edge $k$, with a helical winding at the transition \cite{qiao_quantum_2010,qiao_microscopic_2012}. Additionally, our calculations reveal the emergence of a finite DL spin density throughout the QAHE phase, as shown in panel (e). In this section, we will study the origin of the DL spin density within the QAHE band gap and analyse its relation to the band topology.

Let us first interpret the origin of the DL spin density at the QAHE gap in terms of semiclassical transport. As was shown in section \ref{sec:SpSdynamics}, the non-equilibrium spin texture originating the DL spin density emerges from the variation of the in-plane spin texture as $\delta \langle \tilde{\bm{s}}_\text{ip} \rangle \!=\! -e J_\text{ex}^{-1} \hat{\bm{z}} \!\times\! (\partial_{\bm{k}} \!\cdot\! \bm{\mathcal{E}}) \langle \tilde{\bm{s}}_\text{ip} \rangle_\text{eq}$, where we consider the large $k$ regime. For the case of $\lambda_\text{KM} \!=\! M \!=\! 0$, as considered throughout section \ref{sec:SpSdynamics}, the band structure and spin texture are shown in Fig. \ref{fig:grSOT}, where the band inversion at the gap occurs between the top band of the $\langle \tilde{s}_z \rangle \!=\! +$ and the bottom band of the $\langle \tilde{s}_z \rangle \!=\! -$ Dirac cones, which have opposite out-of-plane spin textures and the same spin helicity. Here, both Dirac cones have the same effective mass, determined by the Haldane-like term obtained in Eq. \eqref{eq:SOTtopo_hamiltonian-dec}. The hybridisation between bands of opposite out-of-plane spin polarisation does not generate an additional in-plane spin component; but rather spin-pseudospin entanglement is formed as the bands have antiparallel pseudospin polarisation, and the spin helicity thus remains constant throughout the band inversion, as seen in panels (b) and (c) of Fig. \ref{fig:grSOT}. The DL spin density at the gap vanishes due to the cancellation between the electron and hole contributions. On the other hand, for $\lambda_\text{KM} \!\neq\! 0$, the effective mass is different between both Dirac cones, and the pseudospin state of the bands forming the band inversion are no longer orthogonal between them. In this case, the hybridisation of bands with opposite out-of-plane spin polarisation generates an in-plane spin polarisation along $\hat{\bm{\varphi}}$, resulting in a sharp variation of the helical spin texture at the band inversion. The corresponding band structure is shown in Fig. \ref{fig:SOTtopo}-(a), where the different effective mass is manifest in the gap magnitude of each spin-split Dirac cone, while the helical spin texture generated at the band inversion is observed in panel (b). The strong spin-momentum locking at the band inversion generates a peak in the non-equilibrium spin texture, as shown in \ref{fig:SOTtopo}-(c) for the valence band of the gap. On the contrary, the bottom-most band does not display this peak, as it does not take part in the band gap, shown in panel (d). As a result, a finite DL spin density emerges within the gap due to the filled valence band.

The previous analysis reveals the origin of the DL spin density plateau within the QAHE gap in terms of the spin and pseudospin textures. However, its relation to band topology remains unclear. To tackle this issue, we will develop an effective model for the band inversion and reveal the connection between the DL spin density and Hall current responses using a quantum transport formulation.

To obtain an effective description of the QAHE band gap we develop the following procedure. We begin obtaining the bands of the bare spin-split Dirac cones. With this, we identify the subspace formed by the top $\langle \tilde{s}_z \rangle \!=\! +$ and bottom $\langle \tilde{s}_z \rangle \!=\! -$ bands, that form the QAHE gap. With this, we obtain an effective 2-band model describing the gap using the decimation method. Throughout the calculation we consider $J_\text{ex}$ as the dominating energy scale, and the momentum of the order of $\hbar v_\text{gr} k \!\sim\! J_\text{ex} / 2$, such that it describes the vicinity of the band inversion. We here directly show the resulting effective model, while the full calculations are performed in appendix \ref{app:SOTtopo_QAHEgap}. The subspace effectively describing the QAHE gap is formed by bands $E_{++}$, and $E_{--}$, where $E_{\mu\nu}$ corresponds the top/bottom ($\nu \!=\! \pm$) band of the bare $\langle \tilde{s}_z \rangle \!=\! \mu$ Dirac cone. We define $\bm{\varsigma}$ as the Pauli vector describing this $2 \!\times\! 2$ subspace. With this, the effective hamiltonian is
\begin{equation}
    \mathcal{H}^\text{eff} = \bigg( \hbar v_\text{gr} k - \frac{J_\text{ex}}{2} \bigg) \varsigma_z + \frac{\lambda_\text{R}}{2} \bigg( 1 - \frac{\tau M}{J_\text{ex}} \bigg) \varsigma_\varphi \text{ .}
\label{eq:SOTtopo_QAHEhamiltonian}
\end{equation}
$\mathcal{H}^\text{eff}$ describes the band inversion forming the QAHE gap, where the valence band transitions from a dominant projection on $E_{++}$ to $E_{--}$ as the momentum increases, while the conduction band does the opposite. The band inversion is centred about $k_\text{g} \!=\! J_\text{ex} / 2\hbar v_\text{gr}$, where a gap of magnitude $\lambda_\text{R} (1 \!-\! \tau M / J_\text{ex})$ is formed due to the hybridisation between both bands. At the gap the states are polarised along $\varsigma_\varphi \!=\! \mp$ for the valence and conduction band, respectively (assuming $\lambda_\text{R} \!>\! 0$). The effective spin and pseudospin operators in the decimated system are
\begin{subequations}
\begin{equation}
    \tilde{\bm{s}}^\text{eff} = \varsigma_z \hat{\bm{z}} - \frac{\lambda_\text{KM}}{J_\text{ex}} \varsigma_k \hat{\bm{k}} + \frac{1}{J_\text{ex}} \bigg( \lambda_\text{R} \varsigma_0 - \lambda_\text{KM} \varsigma_\varphi \bigg) \hat{\bm{\varphi}} \text{ ,}
\label{eq:SOTtopo_QAHEspin}
\end{equation}
\begin{equation}
    \tilde{\bm{\sigma}}^\text{eff} = \frac{1}{J_\text{ex}} \bigg( -\lambda_\text{KM} \varsigma_0 + \tau M \varsigma_z + \lambda_\text{R} \varsigma_\varphi \bigg) \hat{\bm{z}} + \varsigma_z \hat{\bm{k}} + \frac{\lambda_\text{R}}{J_\text{ex}} \varsigma_k \hat{\bm{\varphi}} \text{ .}
\label{eq:SOTtopo_QAHEpseudospin}
\end{equation}
\end{subequations}
From $\tilde{s}^\text{eff}_\varphi$ we observe that both $E_{++}$ and $E_{--}$ share the same spin helicity of $\lambda_\text{R} / J_\text{ex}$, while Kane-Mele SOC generates an additional contribution at the band inversion. The first term in $\tilde{\sigma}^\text{eff}_z$ indicates that $\lambda_\text{KM}$ generates a common out-of-plane pseudospin polarisation for $E_{++}$ and $E_{--}$. These considerations are consistent with the semiclassical analysis previously discussed.

The Hall effect conductivity within the band gap is computed using Eq. \eqref{eq:KBsea_eta}, taking $\mathcal{O} \!=\! J_y$, the driving electric field along $\hat{\bm{x}}$, and $\eta \!\rightarrow\! 0$. We obtain
\begin{equation}
\begin{split}
    \sigma_\text{HE} =&\, 2\hbar e^2 v_\text{gr}^2 \sum_{\tau=\pm} \int \frac{\text{d}^2 \bm{k}}{(2\pi)^2} \, \frac{\text{Im}\, \langle E_{-}^\text{eff} | \tilde{\sigma}_y | E_{+}^\text{eff} \rangle \langle E_{+}^\text{eff} | \tilde{\sigma}_x | E_{-}^\text{eff} \rangle}{(E_{-}^\text{eff} - E_{+}^\text{eff})^2} 
    \\ =&\, \frac{\hbar e^2 v_\text{gr}^2}{\pi} \sum_{\tau=\pm} \frac{\lambda_\text{R}}{J_\text{ex}} \int \text{d}k\, k \frac{\text{Im}\, \langle E_{-}^\text{eff} | \varsigma_k | E_{+}^\text{eff} \rangle \langle E_{+}^\text{eff} | \varsigma_z | E_{-}^\text{eff} \rangle}{(E_{-}^\text{eff} - E_{+}^\text{eff})^2}
    \text{ ,}
\end{split}
\label{eq:SOTtopo_QAHE_HE}
\end{equation}
with $E_{\pm}^\text{eff}$ the conduction and valence bands of the effective 2-band system, and where the second line is obtained expressing $\tilde{\bm{\sigma}}$ in polar coordinates and using Eq. \eqref{eq:SOTtopo_QAHEpseudospin}. $\sigma_\text{HE}$ may now be analytically solved, as performed in appendix \ref{app:SOTtopo_QAHEgap}.
We obtain $\sigma_\text{HE} = -2 \,\text{sign} (J_\text{ex})$, in units of $e^2/2 \pi \hbar$, confirming the topological QAHE of Chern number $\mathcal{C} \!=\! \pm 2$, and providing theoretical ground for the $\sigma_\text{HE}$ computational results shown in Fig. \ref{fig:SOTtopo}-(f, h). We note that, even though the QAHE has been studied in several occasions \cite{qiao_quantum_2010,qiao_microscopic_2012, qiao_quantum_2014}, this is to my knowledge the first analytical model describing the band inversion in the literature.

Along the same lines, we calculate the DL spin density using Eq. \eqref{eq:KBsea_eta}, and taking $\mathcal{O} \!=\! -s_x$. We obtain
\begin{equation}
\begin{split}
    \chi_\text{DL}^{} 
    =&\, -\frac{\hbar^2 e v_\text{gr}}{4 \pi} \, \frac{\lambda_\text{KM}}{J_\text{ex}} \sum_{\tau=\pm} \int \text{d}k\, k \, \frac{\text{Im}\, \langle E_{-}^\text{eff} | \varsigma_k | E_{+}^\text{eff} \rangle \langle E_{+}^\text{eff} | \varsigma_z | E_{-}^\text{eff} \rangle}{(E_{-}^\text{eff} - E_{+}^\text{eff})^2} \\
    =&\, -\frac{e \lambda_\text{KM}}{8 \pi v_\text{gr} \lambda_\text{R}} \mathcal{C}
    \text{ ,}
\end{split}
\label{eq:SOTtopo_QAHE_DL}
\end{equation}
where the first line is obtained expressing the operators in polar coordinates and using Eq. \eqref{eq:SOTtopo_QAHEspin}, while the second by replacing Eq. \eqref{eq:SOTtopo_QAHE_HE}. With this, we find that the DL spin density shares a common origin with the Hall current, as it is expressed in terms of the same interband transitions. The final result of Eq. \eqref{eq:SOTtopo_QAHE_DL} reveals that the DL spin density within the QAHE gap is determined by the band topology via the Chern number.
The origin of the connection between the DL spin density and topology lies in the generation of a helical spin texture at the band inversion due to the hybridisation of bands with opposite out-of-plane spin polarisation with a common pseudospin polarisation, as previously discussed in terms of the semiclassical transport framework. The out-of-plane spin polarisation is determined by the ratio between the exchange and Rashba fields $J_\text{ex} / \lambda_\text{R}$, while the common pseudospin polarisation correspond to its out-of-plane component and is proportional to the ratio between the effective mass and the band gap momentum, yielding $\lambda_\text{KM} / J_\text{ex}$.
For this reason, the spin density is related to the Hall current and the Chern number by a factor $\lambda_\text{KM} / \lambda_\text{R}$, as confirmed by the numerical transport calculations in Fig. \ref{fig:SOTtopo}-(g). An interesting feature of the DL spin density generated in the QAHE gap is that it is not limited by the dominating energy scale $J_\text{ex}$, and can therefore yield a large value for small values of the SOC parameters. Furthermore, contrary to the conventional FL and DL responses, this contribution is inversely proportional to Rashba SOC, and increases with smaller $\lambda_\text{R}$, which however reduces the gap size.

\section{Conclusions}

Throughout this chapter we have studied different SCI and SOT mechanisms in both magnetic and non-magnetic graphene-based systems; focusing on understanding the unique characteristics of the Dirac electrons in graphene and the physics enabled by the interplay between the spin and pseudospin degrees of freedom. In non-magnetic systems of graphene doted with proximity-induced SOC, we have demonstrated that the interplay between spin and pseudospin enables an optimal regime for the SCI via the REE, achieving maximal efficiency, as well as the reinstatement of a finite SHE robust to disorder. Including proximity-induced magnetisation, we demonstrated that the coupled spin-pseudospin dynamics account for a novel SOT mechanism particular to graphene; in particular, the emergence of strong SOT plateaus within topological gaps, proposing a link between SOT and topological phases. Altogether, our results ellucidate unique SCI and SOT phenomena occurring in graphene-based systems, driven by the spin-pseudospin interplay.

%% file: chap4.tex
\chapter{Janus chromium dichalcogenides as an all-in-one spin-orbit torque platform}
\label{sec:CrXTe}

In this chapter we study the SOT response in the magnetic TMDs CrSTe and CrSeTe, which correspond to Janus forms of the room-temperature van der Waals ferromagnet CrTe\textsubscript{2}. These systems exhibit an out-of-plane magnetic ground state, are electrically conductive with strong SOC, and present a low-symmetry crystal structure; thereby comprising on their own the necessary ingredients for field-free PMA switching by the SOT mechanism in a self-torque scheme. This chapter includes results presented in Ref. \cite{vojacek_field-free_2024}. 

\section{Overview}

Beyond the interfacial paradigm for SOT in multi-layer setups, a non-centrosymmetric magnetic material with SOC exhibits both SCI and a magnetic state coupled to the current-driven spin source, thereby enabling the SOT mechanism on its own. This scheme is commonly known as \textit{self-torque} or \textit{self-induced torque}. Self-induced SOT driving has been observed in ferromagnetic semiconductors with bulk inversion asymmetry \cite{kurebayashi_an_2014, yoshimi_current-driven_2018}, as well as several alloys containing magnetic transition metals \cite{liu_electrical_2020, tang_bulk_2020, seki_spin-orbit_2021, lee_spin-orbit_2020, liu_current-induced_2022}. In the latter, inversion symmetry must be broken by non-crystalline effects, such as a composition gradient. In van der Waals ferromagnets the self-torque scheme may be particularly relevant, as relevant SOC is required to induce a strong magnetocrystalline anisotropy and stabilise magnetic order in two dimensions \cite{lado_on_2017}.

Field-free PMA switching by self-torques has been demonstrated in a single-layer PtCo device with an out-of-plane composition gradient \cite{liu_current-induced_2022}. Here, field-free switching is driven by the interplay between the conventional DL torque and the low-symmetry \textit{3m torque}, which is characteristic of point group $C_{3v}$ (also called 3m) \cite{johansen_current_2019, liu_symmetry-dependent_2021, garcia-ovalle_spin-orbit_2023}. $C_{3v}$ is composed by three-fold rotational symmetry about the $z$ axis, and three vertical mirror planes related by the three-fold rotation. While field-free switching by the 3m torque had been previously demonstrated in a CoPt/CuPt interface \cite{liu_symmetry-dependent_2021}, the realisation in the single layer CoPt device demonstrates that the torque can be originated within the magnetic material itself, rather than be induced by the interface.

The 3m torque was first predicted in the 2D conductive magnet Fe\textsubscript{3}GeTe\textsubscript{2}, where it was associated with a current-induced in-plane magnetic anisotropy \cite{johansen_current_2019}. It has been observed in Fe\textsubscript{3}GeTe\textsubscript{2} \cite{zhang_gigantic_2020, martin_strong_2022} and Fe\textsubscript{3}GaTe\textsubscript{2} \cite{deng_room-temperature_2024}; where however, the mirror symmetry about the layer plane suppresses the DL torque impeding field-free PMA switching. The family of magnetic TMDs ---such as CrTe\textsubscript{2} \cite{freitas_ferromagnetism_2015}, MnSe\textsubscript{2} \cite{ohara_room_2018} and VSe\textsubscript{2} \cite{bonilla_strong_2018}, amongst others \cite{ohara_room_2018, li_synthesis_2018}--- are of interest, as they exhibit a high $T_\text{c}$ down to the ultra-thin limit \cite{sun_room_2020, bonilla_strong_2018, ohara_room_2018}. In the 1T phase they are metallic with strong SOC, and present an in-plane trigonal symmetry similar to the 3m kind; however, inversion symmetry forbids an SOT response. Breaking the symmetry between the top and bottom faces of the crystal is thus necessary to harness such trigonal systems for field-free PMA switching.


In this section, we study the SOT response in the magnetic TMD CrTe\textsubscript{2}, and its Janus forms CrSTe and CrSeTe. CrTe\textsubscript{2} is a conductive room-temperature $T_\text{c}$ van der Waals ferromagnet with a PMA state \cite{freitas_ferromagnetism_2015, sun_room_2020,zhang_room-temperature_2021}. In ultra-thin films a charge density wave phase has been signalled to enhance the magnetic phase \cite{otero-fumega_controlled_2020,sun_ferromagnetism_2021}. In its Janus forms, the Te atom on one face of the monolayer is substituted by S or Se, thereby breaking inversion symmetry on the crystal field level. Such Janus structures have been realised for non-magnetic TMDs \cite{lu_janus_2017, zhang_janus_2017, sant_synthesis_2020}. In magnetic systems, the Janus form has been predicted to promote strong Dzyaloshinskii-Moriya interaction, Rashba SOC and the emergence of SOT \cite{liang_very_2020, smaili_janus_2021, cui_strain-tunable_2020}; though their experimental realisation remains unachieved. 

In this chapter we study the SOT mechanism in monolayers of Janus CrXTe (X=S, Se) by a self-torque scheme, and contrast their performance to non-Janus CrTe\textsubscript{2} with inversion symmetry externally broken by an out-of-plane applied electric field. We employ an end-to-end methodology, starting from first principles calculations to construct tight-binding models and perform transport calculations, with which we study the SOT-driven magnetisation dynamics. The construction of the tight-binding models is presented in section \ref{sec:CrXTe_model}, while the analysis of the SOT response and magnetisation dynamics is presented in section \ref{sec:CrXTe_SOT}. We predict field-free PMA switching with a low-to-moderate critical switching currents in the Janus systems (as low as $3 \!\times\! 10^6 \,\text{A} \,\text{cm}^{-2}$), orders of magnitude better than the field-assisted CrTe\textsubscript{2}. Our results promote chromium-based Janus monolayers as an efficient all-in-one SOT platform.

\section{From ab initio to tight binding models}
\label{sec:CrXTe_model}

We perform first principles calculations on the selected materials to determine their electric, magnetic and mechanic properties. We use density functional theory (DFT) with GGA-PBE pseudopotentials and an effective Hubbard $U$ correction. The first principles calculations were developed by Libor Voj\'{a}\v{c}ek, equal contribution coauthor of Ref. \cite{vojacek_field-free_2024}. For further details on this aspect we refer to Libor's excellent PhD. thesis in Ref. \cite{vojacek_multiscale_2024}.

\begin{figure}[t!]
    \centering
    \includegraphics[width=\textwidth]{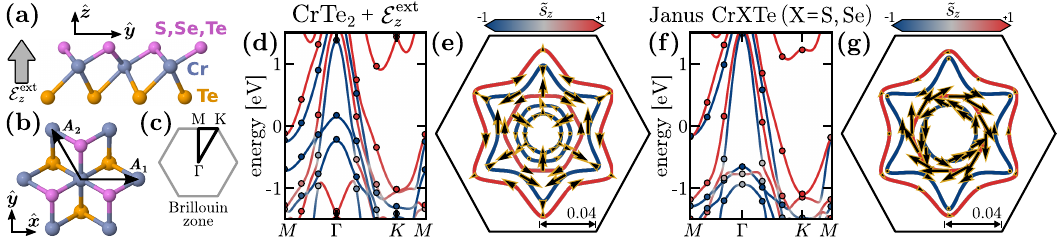}
    \caption{CrXTe (X $=$ S, Se, Te) systems and models. (a, b) Side and top view of the crystal, with $\bm{A}_{1,2}$ the lattice vectors, and $\mathcal{E}_z^\text{ext}$ the applied out-of-plane electric field (only for CrTe\textsubscript{2}). (c) Brillouin zone. (d, e) Band structure and Fermi level spin texture for field-assisted CrTe\textsubscript{2}, with $\mathcal{E}_z^\text{ext} \!=\! 2 \,\text{V} \,\text{nm}^{-1}$. The band structure curves, and spin texture black arrows are obtained from the Wannier model; while the band structure circles and spin texture yellow arrows are obtained from DFT. The out-of-plane spin is indicated by the colourbar, and the in-plane spin magnitude is indicated by the scale. (f, g) Same as panels (d) and (e), for Janus CrSeTe.}
    \label{fig:CrXTe_bands}
\end{figure}

The Hubbard correction is set on the Cr $d$ orbitals, and is fit to match the ARPES band structure of CrTe\textsubscript{2} \cite{zhang_room-temperature_2021}. We obtain $U \!=\! 3 \,\text{eV}$. Calculations of the phonon spectra determine that all CrXTe systems are more dynamically stable in the metallic 1T phase than in the semiconducting 1H phase. The 1T crystal structure is shown in Fig. \ref{fig:CrXTe_bands}-(a, b). 
The ab initio-predicted lattice constant, of 0.363 nm in monolayer CrTe\textsubscript{2}, is found to underestimate experimental conditions, where a lattice constant of 0.377--0.381 nm was observed in ultra-thin CrTe\textsubscript{2} films, with little variation with respect to bulk systems \cite{meng_anomalous_2021, zhang_room-temperature_2021,sun_ferromagnetism_2021}. The difference is of $\sim$4\%. We assume a similar mismatch should occur for the Janus forms CrSTe and CrSeTe, which have not yet been synthesised.
The variation of the lattice constant may depend on the substrate, synthesis method and thickness of the system. To take into account these possibilities, we will systematically study the CrXTe systems as a function of uniform tensile strain within the layer plane. This should not be interpreted as an external strain applied on the system, but rather as a variation of the lattice constant with respect to the ab initio-predicted value. Our calculations indicate that tensile strain shifts the magnetic ground state from in-plane in the relaxed lattice to out-of-plane in the strained one, where the transition occurs at $\approx\! 1\%$ strain. This is also consistent with the underestimation of the lattice constant by DFT, as a PMA has been well reported in CrTe\textsubscript{2}.

An electrostatic analysis from first principles calculations reveals strong inversion symmetry breaking in the Janus CrXTe systems. Charge transfer occurs from the Cr to the chalcogen atoms due to their difference in electronegativity. In Janus systems the charge in the top and bottom chalcogen atoms differs, generating an internal out-of-plane electric field $\mathcal{E}_z^\text{int}$. We find $\mathcal{E}_z^\text{int} \!=\! 2.2 \,\text{V}\,\text{nm}^{-1}$ for CrSTe, and $\mathcal{E}_z^\text{int} \!=\! 1.2 \,\text{V}\,\text{nm}^{-1}$ for CrSeTe. In CrTe\textsubscript{2}, on the other hand, inversion symmetry must be broken by an external out-of-plane electric field, whose value within the material is screened by the electric permittivity. We calculate the relative permittivity of CrTe\textsubscript{2} to be $52.9$. An applied field of $\mathcal{E}_z^\text{ext} \!=\! 2 \,\text{V}\,\text{nm}^{-1}$ ---the highest explored value--- generates an electric field of only $\approx\! 0.04 \,\text{V}\,\text{nm}^{-1}$ within the material; while achieving a net field strength comparable to the Janus systems would require $\mathcal{E}_z^\text{ext} \!\sim\! 100 \,\text{V}\,\text{nm}^{-1}$, completely out of experimental reach. Based on these electrostatic considerations, we expect considerably larger SOT effects in the Janus forms.

We construct tight binding models based on maximally localised Wannier functions from the DFT calculations \cite{marzari_maximally_2012}. Wannier functions constitute a real-space representation of the Bloch states obtained from their inverse Fourier transform, where an arbitrary unitary transformation can be performed to obtain different Wannier functions. Optimising the unitary transformation to minimise the spread of the real-space functions, yields maximally localised Wannier functions. These functions are used as a basis set to construct a tight-binding model, as they present short-range interaction. This procedure allows to interpolate a band structure computed by first principles on a coarse $k$ grid to arbitrary $k$ points, with which transport properties can be computed. 

In systems with SOC the unitary transformation acting on the Bloch eigenstates to localise the Wannier functions combines states of different spin polarisation. As a result, the spin operator in the Wannier basis does not have the form of a Pauli matrix acting within the internal subspace of each Wannier function, but presents non-zero matrix elements between different Wannier functions, and between different unit cells. An adequate representation of the spin operator in the Wannier basis is elementary to obtain accurate spin textures and reliable spin transport results.

We construct the Wannier tight-binding model from a 25$\times$25 coarse $k$ grid with a basis of 22 Wannier functions per unit cell, comprising the Cr $d$ and chalcogen $p$ orbitals. We quantify the quality of the model by comparing the tight-binding band structure and spin texture to those obtained by DFT along a high-symmetry path in $k$ space. We obtain a root-mean-square error of $\approx\! 1 \,\text{meV}$ for the energies, and $\approx\! 0.01 \,\frac{\hbar}{2}$ for the spin texture, demonstrating a well-converged model.

The Wannier models and their accurate interpolation of ab initio properties is presented in Fig. \ref{fig:CrXTe_bands}, depicted by the field-assisted CrTe\textsubscript{2} with $\mathcal{E}_z^\text{ext} \!=\! 2 \,\text{V} \,\text{nm}^{-1}$ and the Janus CrSeTe. We compare the interpolated Wannier model to DFT results for the band structure in panels (d, f), and for the spin texture at the Fermi level in panels (e, g). The band structure curves are obtained from the Wannier model, while the discrete circles are obtained from DFT. For the spin texture, the black arrows correspond to the Wannier model while the yellow ones to DFT. We observe an excellent agreement between both results, demonstrating the accuracy of the constructed tight-binding models.

The strong inversion symmetry breaking in the Janus systems, as compared to the electric field assisted CrTe\textsubscript{2}, is manifested in the spin texture. As shown in Fig. \ref{fig:CrXTe_bands}-(e), the in-plane spin texture of the electric-field-assisted CrTe\textsubscript{2} shows a very weak helical wrapping about the Fermi contour. Rather, the spin texture is dominated by components odd with respect to $\mathcal{T} \mathcal{M}_{xz}$ ---the composition of time-reversal and reflection about the $x$-$z$ plane, where $\mathcal{T}$ is necessary to account for the magnetic symmetry group--- which emerge from the broken symmetry about the $x$-$z$ plane in the 1T crystallographic phase. On the other hand, the in-plane spin texture of CrSeTe, shown in panel (g), is predominantly of Rashba character: odd under $\mathcal{M}_{xy}$ as it emerges from broken $\mathcal{M}_{xy}$ symmetry, generating the characteristic helical spin-momentum locking.

\section{The spin-orbit torque response}
\label{sec:CrXTe_SOT}

\subsection{Method}

The symmetry-constrained form of the non-equilibrium spin density for point group $C_{3v}$, up to first order with respect to the magnetisation direction, is
\begin{equation}
    \Delta \langle \bm{s} \rangle = \chi_\text{FL}^{} \hat{\bm{z}} \times \bm{\mathcal{E}} + \chi_\text{DL}^{} \hat{\bm{m}} \times (\hat{\bm{z}} \times \bm{\mathcal{E}}) + \tilde{\chi}_\text{DL}^{} (\hat{\bm{m}} \cdot \bm{\mathcal{E}}) \hat{\bm{z}} + \chi_\text{3m}^{} [(\mathcal{E}_x \hat{m}_y + \mathcal{E}_y \hat{m}_x) \hat{\bm{x}} + (\mathcal{E}_x \hat{m}_x - \mathcal{E}_y \hat{m}_y) \hat{\bm{y}}] \text{ .}
\label{eq:CrXTe_Bsymm}
\end{equation}
The first three terms are already present in point group $C_{\infty v}$, as described in section \ref{sec:2DEG_SOT}, where $\chi_\text{FL}^{}$ and $\chi_\text{DL}^{}$ correspond to the conventional FL and DL components. The last term in Eq. \eqref{eq:CrXTe_Bsymm}, proportional to $\chi_\text{3m}^{}$, is the 3m component of the spin density, which accounts for the 3m torque. A sizeable 3m torque, in conjunction with the conventional DL component, has been shown to enable field-free PMA switching \cite{liu_symmetry-dependent_2021}.

We quantify the SOT response by the spin-torque conductivity $\tau \!=\! \hbar^{-1} J_\text{ex} \chi$, such that the torque acting on the magnetisation is $\bm{T} = \hat{\bm{m}} \!\times\! \tau \bm{\mathcal{E}}$, with $J_\text{ex}$ the magnetic spin splitting. Note that here we have assumed the exchange splitting is uniform throughout the system, as it is factored out of the macroscopic expectation value. We calculate the exchange splitting as the average spectral difference between the spin minority and spin majority density of states, $J_\text{ex} \!=\! \int \text{d}\varepsilon (\rho_{\uparrow} \!-\! \rho_\downarrow)$, with $\rho_{\uparrow(\downarrow)}(\varepsilon)$ the spin-projected density of states along $+\hat{\bm{m}}$ ($-\hat{\bm{m}}$) at energy $\varepsilon$.

We use the Wannier tight binding models to compute spectral and transport properties. We consider fully periodic systems and compute the expectation values by the KPM at each $k$ point. Transport properties are computed by the Kubo-Bastin equations, as given by Eq. \eqref{eq:KB}. Similar to the constant broadening approximation, there is no physical disorder potential, but rather it is treated only by the finite quasiparticle lifetime generated by the broadening of the Green function's peaks. In this case, the broadening is induced by the finite Chebyshev expansion, rather than by explicitly considering a finite $\eta$ value. These approximations suffice to compare the effects of the different inversion-symmetry-breaking mechanisms involved in each system. We select the KPM parameters to obtain a broadening of $\eta_\text{KPM}^{} \!\approx\! 25 \,\text{meV}$ at the band centre, roughly equal to room temperature. The exact parameter values vary from one system to another, as they depend on their respective bandwidth. Roughly, the bandwidth is of 10 eV, where we use a Chebyshev expansion of 600 moments, and a grid of 400$\times$400 $k$ points ---equivalent to a real-space system of 400$\times$400 unit cells.

We compute the non-equilibrium spin density with the current applied along the two in-plane cartesian directions for a set of 18 magnetisation directions: $\theta \!=\! 0,\pi$; 8 $\varphi$ angles at $\theta \!=\! \frac{\pi}{2}$; and 4 $\varphi$ angles at $\theta \!=\! \frac{\pi}{4},\frac{3\pi}{4}$; with $\theta$ and $\varphi$ the spherical angles. This set captures all the magnetisation directions that can be represented by a second order expansion of $\hat{\bm{m}}$. Note that each of these systems requires its own ab initio and Wannier calculations, which highlights the computational capability and automatisation of the DFT $\rightarrow$ Wannier $\rightarrow$ Kubo-Bastin transport workflow. This yields a total of $3 \!\times\! 2 \!\times\! 18$ Kubo-Bastin simulations for the spin density, where the response tensor is indexed by the cartesian components of the spin, driving field, and magnetisation direction. To discern the symmetry-constrained response coefficients we define the matrix $W$ containing the weight of each of the symmetry-constrained functional forms on the cartesian-indexed response tensor, such that $\vec{\chi}_\text{cart} \!=\! W \vec{\chi}_\text{sym}$, where $\vec{\chi}_\text{cart}$ and $\vec{\chi}_\text{sym}$ contain all the cartesian-indexed and symmetry-constrained linear response coefficients, respectively. Using the left pseudo-inverse $W^+ \!=\! (W^\text{t} W)^{-1} W^\text{t}$ \cite{campbell_generalized_2009}, the symmetry-constrained coefficients are $\vec{\chi}_\text{sym} = W^+ \vec{\chi}_\text{cart}$. For this procedure we expand the SOT response up to second order with respect to $\hat{\bm{m}}$, as shown in appendix \ref{app:CrXTe}, allowing us to capture better the variations of the SOT response in the magnetisation unit sphere.

\subsection{Results}

The equilibrium electrostatic and spin texture analyses foresee an enhanced SOT response in Janus systems compared to those of the electric-field-assisted CrTe\textsubscript{2}. This is confirmed and quantified by transport calculations. 

\begin{figure}[b!]
    \includegraphics[width=\textwidth]{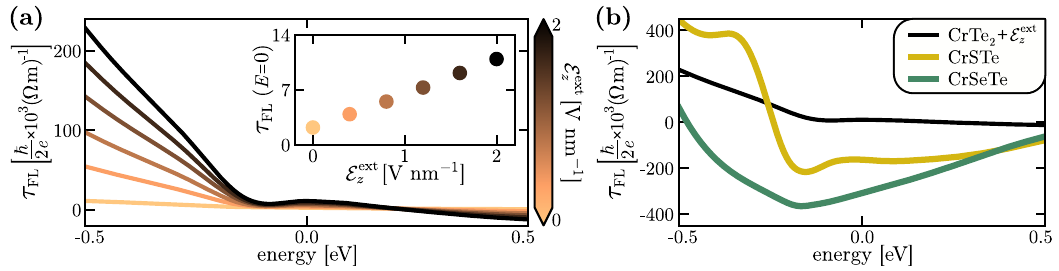}
    \caption{Spin-torque conductivity in CrXTe. (a) $\tau_\text{FL}^{}$ as a function of the Fermi level (main panel) in CrTe\textsubscript{2}, for different applied out-of-plane field $\mathcal{E}_z^\text{ext}$ (colourbar). Inset: $\tau_\text{FL}^{}$ at the DFT-predicted Fermi level $E \!=\! 0$ as a function of $\mathcal{E}_z^\text{ext}$. (b) $\tau_\text{FL}^{}$ in unstrained CrSTe (yellow curves), CrSeTe (green curves) and CrTe\textsubscript{2} with $\mathcal{E}_z^\text{ext} \!=\! 2 \,\text{V} \,\text{nm}^{-1}$ (black curves).}
    \label{fig:CrXTe_FL}
\end{figure}

Our results confirm the emergence of an SOT response in CrTe\textsubscript{2} by applying an out-of-plane electric field $\mathcal{E}_z^\text{ext}$ to break inversion symmetry. This is showcased for the FL torque in Fig. \ref{fig:CrXTe_FL}, while all other torque components exhibit the same trend, as shown in appendix \ref{app:CrXTe}. In the centrosymmetric system ($\mathcal{E}_z^\text{ext} \!=\! 0$) the SOT response is small, yet finite, which we attribute to the error range with which the Wannier model captures the system's symmetries. This value can be regarded as an error margin of the transport calculations. Under the applied $\mathcal{E}_z^\text{ext}$ field, the SOT response increases linearly throughout the entire spectrum, with values well above the model's error range, confirming the physical origin of the torque from inversion-symmetry breaking. The linear dependence persists throughout the entire $\mathcal{E}_z^\text{ext}$ range explored, showing that even large fields up to $2 \,\text{V} \,\text{nm}^{-1}$ remain perturbative with respect to the internal crystal field. We observe a larger FL torque for energies below the DFT-predicted Fermi level, which we associate with larger Fermi contours closer to the edges of the Brillouin zone. At the Fermi level, $\tau_\text{FL}$ compares moderately with other 2D systems, with values on the order of $10^3 \frac{\hbar}{2e} (\Omega \,\text{m})^{-1}$.

The Janus forms, CrSTe and CrSeTe, show a much larger SOT response compared to CrTe\textsubscript{2}, consistent with the analysis of the inversion-symmetry-breaking mechanisms. As shown in Fig. \ref{fig:CrXTe_FL}-(b), the Janus systems show a FL torque at the Fermi level of $\sim\! 10^5 \frac{\hbar}{2e} (\Omega \,\text{m})^{-1}$, 10--100 times larger than that of CrTe\textsubscript{2}. This enhancement is present throughout a wide energy window about the Fermi level, and holds for all SOT components (see appendix \ref{app:CrXTe}). The obtained values are comparable with the higher torques reported on systems based on 2D materials \cite{hidding_spin-orbit_2020, zhao_nanoelectronics_2026}, which however rely on spin transfer from an active SCI material to a ferromagnet: whereas our results are obtained in a self-torque scheme.

\begin{figure}[t!]
    \includegraphics[width=\textwidth]{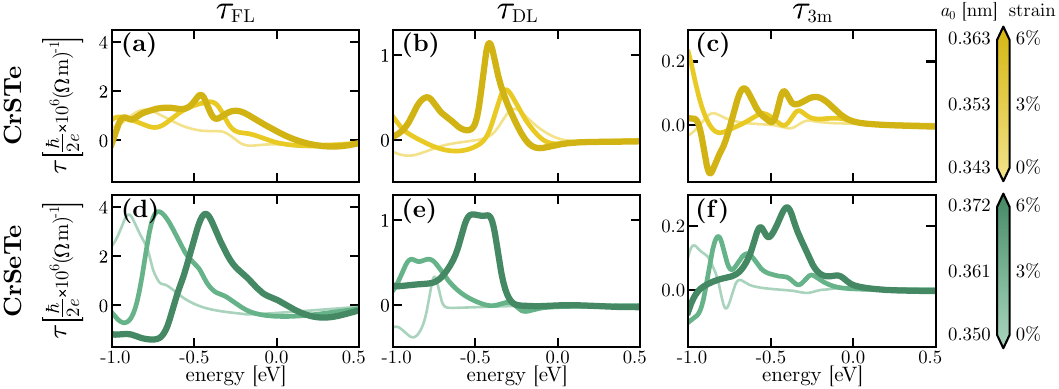}
    \caption{Spin-torque conductivity with respect to strain. (a--c) FL, DL, and 3m spin torque conductivity components for CrSTe, respectively. (d--f) The same for CrSeTe. The strain values and corresponding lattice constant are indicated in the colourbar.}
    \label{fig:CrXTe_strain}
\end{figure}

To explore the possibility of field-free PMA switching based on Janus CrXTe, it is necessary to analyse their magnetic properties and SOT response with respect to the lattice constant; in particular, those above the DFT-predicted value. We consider systems with a tensile strain such that the lattice constant is dilated in 0\%, 3\% and 6\% with respect to the DFT-predicted value. Our ab initio calculations predict that the unstrained systems have an in-plane magnetic anisotropy, while a PMA occurs for strain $>$1\%. Fig. \ref{fig:CrXTe_strain} shows the FL, DL and 3m spin-torque conductivities for the different strain values explored, as well as the resulting lattice constant. We observe that in general the SOT response improves by increasing the strain, yielding larger spin-torque conductivity values in a reasonable energy window about the Fermi level.

We use our first principles and transport calculations to estimate the critical switching current for field-free PMA switching. Consider a current applied along $\hat{\bm{x}}$, such that it traverses the vertical mirror plane $\mathcal{M}_{yz}$. The high-symmetry FL and DL torques drive the magnetisation towards an in-plane position perpendicular to the driving electric field, $\hat{\bm{m}}\!=\! \hat{\bm{y}}$. At this position, the 3m torque generates an SOT field parallel to the driving current, which in conjunction with the DL torque tilts the stable equilibrium position from the $y$ axis acquiring a finite out-of-plane component. A preferred hemisphere is thus established, enabling field-free PMA switching. We observe that the 3m effective field takes the role of the applied field in the field-assisted PMA switching mechanism, described in section \ref{sec:2DEG_field-assisted}. The critical switching current $j_\text{c}$ can be therefore estimated by Eq. \eqref{eq:2DEG_jcritical}, with the replacement $B_x \!\rightarrow\! B_\text{3m}$. Additionally, we observe a relevant FL torque, which may be included in the critical current estimation \cite{taniguchi_critical_2015}, yielding 
\begin{equation}
    j_\text{c}^\text{II} = \frac{2e}{\hbar} \, \frac{M_\text{s} t_\text{FM}}{\theta_\text{DL}} \, B_\text{PMA} \bigg( \frac{2 \alpha}{\beta (2 + \alpha \beta)} \bigg)^{1/2} \bigg( 1 - \frac{B_\text{3m}^2}{2 B_\text{PMA}^2} \bigg)^{1/2} \text{ ,}
\label{eq:CrXTe_current}
\end{equation}
with $\beta \!=\! \tau_\text{FL} / \tau_\text{DL}$. To zero-th order with respect to $B_\text{3m}$, the two expressions for the critical current are related by $j_\text{c}^\text{II} \!=\! 2 j_\text{c}^\text{I} [2\alpha / (2\beta \!+\! \alpha\beta^2)]^{1/2}$, with $j_\text{c}^\text{I}$ given by Eq. \eqref{eq:2DEG_jcritical}.

\begin{figure}[t!]
    \includegraphics[width=\textwidth]{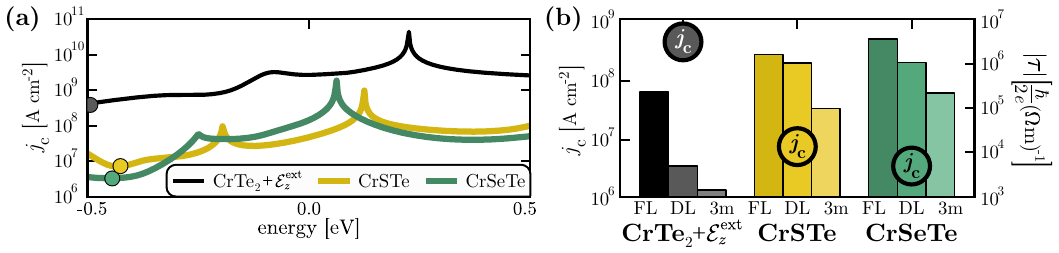}
    \caption{Critical current estimation. (a) Critical current $j_\text{c}$ for CrSTe (yellow curve) and CrSeTe (green curve) with 6\% strain; and CrTe\textsubscript{2} with $\mathcal{E}_z^\text{ext} \!=\! 2 \,\text{V} \,\text{nm}^{-1}$ and no strain (black curve). The minimum value within the explored energy range is marked in a circle. (b) Optimal performance for each system, showing $j_\text{c}$ (circles, left $y$-axis) and the corresponding spin-torque conductivities $\tau_\text{FL,DL,3m}^{}$ (bars, right $y$-axis). $j_\text{c}$ is calculated by Eq. \eqref{eq:CrXTe_current}.}
\label{fig:CrXTe_current}
\end{figure}

To estimate the switching current the spin-torque and electrical conductivities are obtained from our transport simulations. $M_\text{s}$ and $t_\text{FM}$ are obtained from our first principles calculations. The remaining parameters; namely, $\alpha$ and $B_\text{PMA}$, are mostly dependent on experimental conditions. We choose $\alpha \!=\! 0.01$ and $B_\text{PMA} \!=\! 0.1 \,\text{T}$. The calculated critical switching currents are shown in Fig. \ref{fig:CrXTe_current}-(a), for the strained Janus systems, and the unstrained field-assisted CrTe\textsubscript{2}. The potential of Janus CrXTe is once again manifested, achieving switching currents 10--100 times smaller than those of CrTe\textsubscript{2}. At the DFT-predicted Fermi level, the switching current is of $4.7 \!\times\! 10^7 \,\text{A} \,\text{cm}^{-2}$ and $1.42 \!\times\! 10^8 \,\text{A} \,\text{cm}^{-2}$ for CrSTe and CrSeTe, respectively; while that of the field-assisted CrTe\textsubscript{2} exceeds $10^9 \,\text{A} \,\text{cm}^{-2}$. The overall optimal performance is obtained for CrSeTe at $0.4 \,\text{eV}$ below the DFT-predicted Fermi level, yielding $j_\text{c} \!=\! 3 \!\times\! 10^6 \,\text{A} \,\text{cm}^{-2}$, for which the power dissipation density is $P \!=\! j_\text{c}^2 / \sigma \!=\! 7 \!\times\! 10^{13} \,\text{W} \,\text{m}^{-3}$. From the integral of the density of states, this energy level corresponds to a 3\% hole doping. We sum up our results in Fig. \ref{fig:CrXTe_current}-(b), showing the spin-torque conductivities and the corresponding critical switching current for the chromium-telluride-based systems at their respective best-performance point. Overall, the critical switching current predicted in the Janus CrSTe and CrSeTe is highly competitive amongst all-van der Waals SOT systems, which range from $1.2 \!\times\! 10^6 \,\text{A} \,\text{cm}^{-2}$ as reported in WTe\textsubscript{2}CrTe\textsubscript{2} \cite{shi_field-free_2024} and Bi\textsubscript{2}Se\textsubscript{3}/Fe\textsubscript{3}GeTe\textsubscript{2} \cite{lohmann_highly_2023}, to $1.8 \!\times\! 10^7 \,\text{A} \,\text{cm}^{-2}$ in ZrTe\textsubscript{2}/CrTe\textsubscript{2} \cite{ou_ZrTe2CrTe2_2022, zhao_nanoelectronics_2026}. Finally, we note that the switching current here calculated in the macrospin approximation corresponds to an upper bound with respect to experimental conditions, as the switching process is mainly driven by domain wall nucleation and propagation.

\section{Conclusions}
Altogether, we have found that magnetic chromium-based Janus TMDs offer a remarkable SOT performance. Concatenating ab initio and quantum transport methodologies, we have shown that the large SOT response stems from huge internal electric fields due to their asymmetric crystal structure. Calculations on the SOT-driven magnetisation dynamics yield a competitive switching current; with the additional advantage of neither requiring assistance of external fields nor the transmission of spin current through an imperfect interface. Such results present magnetic Janus TMDs as efficient materials for designing all-in-one SOT devices.

\vfill

%% file: chap5.tex
\chapter{Orbital-driven field-free perpendicular magnetisation switching in low-symmetry heterostructures}
\label{sec:orbSOT}

In this chapter we study the role of the OAM degree of freedom for the generation of out-of-plane torques in low-symmetry interfaces. We centre our analysis on a low-symmetry non-magnet/ferromagnet bilayer system, where we investigate on the interplay between SCI processes occurring within the non-magnetic layer, and the interfacial mechanisms emerging at the interface by orbital hybridisation and spin-orbital interconversion within the ferromagnet. We conclude on the generation of low-symmetry torques at the interface driven by orbital effects. This chapter includes results presented in Ref. \cite{medina-duenas_orbital-driven_2026}.

\section{Overview}

The field of orbitronics ---similar to spintronics--- aims to manipulate the OAM degree of freedom within materials, and harness it for information processing, reading and/or storage \cite{jo_spintronics_2024, cysne_orbitronics_2025}. Some milestones in this field include the realisation of the orbital Hall effect and orbital REE, demonstrating the generation of electrically driven sources of OAM \cite{bernevig_orbitronics_2005, choi_observation_2023, ivchenko_new_1978, salemi_orbitally_2019}. Such effects may be used for electrical manipulation of a magnetic state, where the OAM source can interact with the magnetisation and drive its dynamics. This interaction, however, requires SOC within the magnetic material to convert the OAM into a spin density, which then couples to the magnetisation. By these means, non-equilibrium OAM sources commonly coexist with spin sources, where both play a relevant role in the SOT mechanism.

The rising interest for orbital effects within the context of SOT motivates us to revisit its physical origin. 
A traditional view of the SOT mechanism contemplates \textit{pure} spin sources that interact with the magnetisation ---such as a pure spin current injected to a ferromagnet or a pure spin density emerging from spin-momentum locking--- where the OAM can be dismissed. More recent developments signal orbital torques, where an OAM current or density represents a magnetisation driving mechanism physically discernible from the spin one \cite{chen_giant_2018, go_orbital_2020, ding_harnessing_2020, lee_efficient_2021, lee_orbital_2021}.
However, in systems with relevant SOC the separation between spin and OAM torques becomes diffuse, as both degrees of freedom become deeply intertwined and spin-orbital interconversion processes take place \cite{bihlmayer_rashba-like_2022}. Such non-separation is more so in a quasi-2D system, as it cannot be decomposed in subsystems with and without SOC. We will continue to refer as \textit{spin-orbit torque} to the mechanism of electrical magnetisation driving by SCI ---or spin-orbital-charge interconversion, if you will--- including scenarios where the OAM plays a relevant role.

A group of van der Waals materials of low crystal symmetry ---such as the TMDs WTe\textsubscript{2} and MoTe\textsubscript{2}, and TaIrTe\textsubscript{4} \cite{macneill_control_2016,safeer_room-temperature_2019,liu_raman_2018}; all type II Weyl semimetals--- have gained large interest for SOT applications as the active SCI layer. These materials allow for an out-of-plane non-equilibrium spin source upon a driving current perpendicular to the only mirror plane of the system, thereby enabling field-free PMA switching when integrated in magnetic heterostructures \cite{liu_two-dimensional_2020}. However, the interpretation on the microscopic origin of the current-driven torque varies. Some experimental reports on magnetic heterostructures comprising WTe\textsubscript{2} or TaIrTe\textsubscript{4} assign the out-of-plane SHE occurring within the bulk of the SCI material, and the consequent spin injection to the ferromagnet, as the dominant SOT mechanism \cite{wei_field-free_2023, liu_field-free_2023,zhang_room_2023, bainsla_large_2024,pandey_tunable_2025}. However, the thickness-dependence of the out-of-plane DL torque in WTe\textsubscript{2}-based heterostructures has been shown to be weak, signaling an interfacial mechanism \cite{macneill_control_2016, macneill_thickness_2017,li_spin-momentum_2018}. An orbital origin for the out-of-plane torques has also been proposed, where a finite Berry curvature dipole within the SCI material generates an out-of-plane OAM due to the self-rotation of Bloch electrons, which is then transferred to the ferromagnet \cite{ye_orbit-transfer_2022}. Experiments on WTe\textsubscript{2}-based magnetic heterostructures argue for the orbital nature of the torques based on their low interaction with an external magnetic field \cite{pan_room-temperature_2023}; however, the role of spin-orbital interconversion within the ferromagnetic layer ---crucial for orbital-driven SOT mechanisms--- was not addressed. The Berry curvature dipole has also been explored in TaIrTe\textsubscript{4} by means of the non linear Hall effect in non-magnetic devices, where the thickness dependence also indicates dominant interfacial effects \cite{kumar_room-temperature_2021, wang_room-temperature_2022}.
Altogether, although numerous demonstrations of out-of-plane torques and the resultant field-free PMA switching exist \cite{shin_spin-orbit_2022, kao_deterministic_2022, wei_field-free_2023, zhang_room_2023, liu_field-free_2023, bainsla_large_2024,kajale_field-free_2024, zhang_robust_2024, pandey_tunable_2025}, their microscopic origin remains debated. Some unknowns that persist regard the interplay between the spin and OAM degrees of freedom, the relative relevance of bulk and interfacial phenomena, and the role of the ferromagnetic material for SCI and SOT.

In this chapter we study the SCI and SOT mechanisms in low-symmetry van der Waals interfaces. We consider a minimal tight-binding model for a 1T\textsubscript{d}-TMD exhibiting low-symmetry SCI interfaced with a high-symmetry ferromagnet, where the models are introduced in section \ref{sec:orbSOT_model}. We then analyse the SCI mechanisms in the isolated TMD layer in section \ref{sec:orbSOT_TMD}. We show that the low-symmetry of the TMD is passed on to the otherwise symmetric ferromagnet via orbital hybridisation at the interface, enabling a local OAM texture with broken symmetries, and the consequent spin textures generated through SOC in the ferromagnet. In section \ref{sec:orbSOT_nonmag} we study the interplay between the spin source generated within the TMD layer and the interfacial orbital-driven SCI processes. By computing the SOT response and simulating the SOT-driven magnetisation dynamics, presented in section \ref{sec:orbSOT_switching}, we demonstrate that the low-symmetry torques emerging by orbital hybridisation at the interface enable field-free PMA switching. A theoretical analysis of the magnetisation dynamics subject to both the conventional in-plane torques and low-symmetry out-of-plane torques, reveals two distinct switching regimes, for which we derive analytical formulas estimating the critical switching current.

\section{Model}
\label{sec:orbSOT_model}

We present the models that will be used for the calculations. For the low-symmetry TMD we use the minimal model introduced in Refs. \cite{garcia_canted_2020, vila_low-symmetry_2021}, while we model the adjacent ferromagnet by a commensurate lattice parametrised by a Slater-Koster hamiltonian \cite{slater_simplified_1954}.

In the low-symmetry 1T\textsubscript{d} and 1T' TMD phases the chalcogen atoms arrange about the transition metal in a distorted octahedral structure, thereby doubling the unit cell and reducing the trigonal symmetry of the 1T phase. The structural distortion causes a band inversion between the chalcogen $p$ orbitals and the transition metal $d$ orbitals, which is expected to host a topological quantum SHE \cite{qian_quantum_2014, fei_edge_2017, tang_quantum_2017, wu_observation_2018}. The TMD model is constructed from a $k \!\cdot\! p$ hamiltonian about the BZ zone centre, capturing the topological properties and spin texture of the band inversion. It is formed by two orbitals of $p_y$ and $d_{yz}$ character arranged on a rectangular lattice. We represent the orbital and spin subspaces by the Pauli vectors $\bm{\tau}$ and $\tilde{\bm{s}}$, where the physical spin operator is $\bm{s} = \frac{\hbar}{2} \tilde{\bm{s}}$. Inversion symmetry is represented by $\mathcal{I} \!=\! -\tau_z$, and the mirror symmetries about the three cartesian planes are $\mathcal{M}_{xy} \!=\! \text{i} \tau_z \tilde{s}_z$, $\mathcal{M}_{yz} \!=\! \text{i} \tau_0 \tilde{s}_x$ and $\mathcal{M}_{xz} \!=\! -\text{i} \tau_0 \tilde{s_y}$. The hamiltonian is
\begin{equation}
    \mathcal{H}_{\bm{k}} = m_p k^2 \tau_0 + (m_d k^2 + \delta) \tau_z + \beta k_y \tau_y + \eta \tau_x + \tau_x \otimes \big( \Lambda_x k_y \tilde{s}_x + \Lambda_y k_x \tilde{s}_y + \Lambda_z k_x \tilde{s}_z \big) \text{ .}
\label{eq:orbSOT_TMDkp}
\end{equation}
The first four terms correspond to the spinless hamiltonian, where the quadratic dispersion of the $p_y$ and $d_{yz}$ orbitals is determined by $m_p \!+\! m_d$ and $m_p \!-\! m_d$, respectively; while $\delta$ parametrizes the band inversion at $k \!=\! 0$. The term proportional to $\beta$ accounts for the distorted octahedral structure, breaking $\mathcal{M}_{xz}$ mirror symmetry. The term proportional to $\eta$, on its turn, accounts for inversion symmetry breaking. For $\eta \!=\! 0$ the system corresponds to the centrosymmetric phase 1T' characterized by point group $C_{2h}$, composed by $\mathcal{M}_{yz}$ , a twofold rotation about $\hat{\bm{x}}$, and inversion symmetry. In contrast, for $\eta \!\neq\! 0$ the symmetry is reduced to the $C_s$ point group, where only the mirror symmetry $\mathcal{M}_{yz}$ is preserved, corresponding to the non-centrosymmetric 1T\textsubscript{d} phase. The final term in Eq. \eqref{eq:orbSOT_TMDkp} accounts for SOC, which opens a gap at the crossing between the $p_y$ and $d_{yz}$ bands. 

\begin{figure}[t!]
    \centering
    \includegraphics[width=\textwidth]{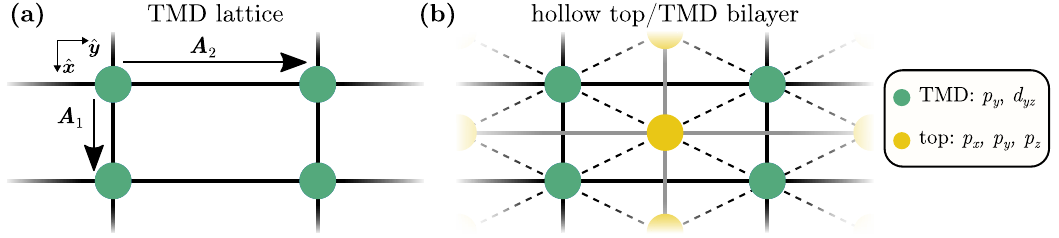}
    \caption{Illustration of the TMD/top bilayer. (a) Depiction of the TMD lattice, showing the TMD orbitals (green circles) and hoppings (black solid lines). The lattice vectors $\bm{A}_1$ and $\bm{A}_2$. are indicated (b) Depiction of TMD/top bilayer with hollow stacking, including the top orbitals (yellow circles), top-layer hoppings (gray solid lines) and inter-layer hoppings (dashed lines).}
    \label{fig:orbSOT_stacking}
\end{figure}

The full tight-binding model corresponding to Eq. \eqref{eq:orbSOT_TMDkp} considers a rectangular lattice with unit vectors $\bm{A}_1 \!=\! A_1 \hat{\bm{x}}$ and $\bm{A}_2 \!=\! A_2 \hat{\bm{y}}$, with the $p_y$ and $d_{yz}$ orbitals concentric within the unit cell, as illustrated in Fig. \ref{fig:orbSOT_stacking}-(a) \cite{garcia_canted_2020,vila_low-symmetry_2021}. The hamiltonian is
\begin{equation}
\begin{split}
    H_\text{TMD} =&\, \sum_{\bm{R}} c_{\bm{R}}^\dagger \bigg( \Delta + \big( 4 m_d + \delta \big) \tau_z + \eta \tau_x \bigg) c_{\bm{R}}^{} + \bigg[ \sum_{i = 1,2} c_{\bm{R} + \bm{A}_i}^\dagger \big( m_p + m_d \tau_z \big) c_{\bm{R}}^{} + \text{i} \frac{\beta}{2} c_{\bm{R} - \bm{A}_2}^\dagger \tau_y c_{\bm{R}}^{} + 
    \\ &\, \text{i} \frac{1}{2} \bigg( c_{\bm{R} + \bm{A}_1}^\dagger \tau_x \big( \Lambda_z \tilde{s}_z + \Lambda_y \tilde{s}_y \big) c_{\bm{R}}^{} + c_{\bm{R} + \bm{A}_2}^\dagger \Lambda_x \tau_x \tilde{s}_x c_{\bm{R}}^{} \bigg) + \text{h.c.} \bigg] \,\text{ ,}
\end{split}
\end{equation}
where $c_{\bm{R}}^\dagger = (c_{p_y, \bm{R}}^\dagger , c_{d_{yz}, \bm{R}}^\dagger)$ is the creation operator in the unit cell centred at $\bm{R}$, and with each orbital doted with an internal spinor structure. $\Delta$ represents a uniform energy shift of the entire spectrum. The previous model has been shown to reasonably characterise different TMDs in the low-symmetry phases \cite{garcia_canted_2020,vila_low-symmetry_2021}. Here, we use the parameters fitted for 1T\textsubscript{d}-MoTe\textsubscript{2}, shown in table \ref{tab:orbSOT_TMDparams}, unless stated otherwise.

To explore the SOT applications based on the low-symmetry TMDs we also consider a bilayer system where the TMD is interfaced with a ferromagnetic layer ---which we call \textit{top} layer. For the top layer we consider a rectangular lattice commensurate with the TMD, composed of three concentric $p_x$, $p_y$ and $p_z$ orbitals per unit cell. The top layer is modelled using a Slater-Koster parametrisation for the intra- and inter-layer hoppings, together with an on-site SOC term and an onsite ferromagnetic spin splitting. The top-layer hamiltonian is
\begin{equation}
\begin{split}
    H_\text{top} =&\, \sum_{\bm{R}, \alpha} p_{\alpha, \bm{R}}^\dagger \bigg( \Delta_\text{top} - \frac{J_\text{ex}}{2} \big( \hat{\bm{m}} \cdot \tilde{\bm{s}} - \tilde{s}_0 \big) \bigg) p_{\alpha, \bm{R}}^{} + \sum_{\beta, i=x,y,z} \lambda_\text{top} \, p_{\alpha, \bm{R}}^\dagger \big( \bm{L}_{\alpha \beta} \cdot \tilde{\bm{s}} \big) p_{\beta, \bm{R}}^{} \\&\, + \bigg[ \sum_{i=1, 2} \sum_{\beta=x,y,z} E_\text{SK}(p_\beta, p_\alpha, \bm{A}_i)\, p_{\beta, \bm{R} + \bm{A}_i}^\dagger p_{\alpha, \bm{R}}^{} + \text{h.c.} \bigg] \text{ ,}
\end{split}
\label{eq:orbSOT_top}
\end{equation}
where $p_{\alpha, \bm{R}}^\dagger$ is the creation operator at orbital $p_\alpha$ in the unit cell centred at $\bm{R}$, which is also doted with an internal spin structure, and the $\alpha$ and $\beta$ sums run over the $p_x$, $p_y$ and $p_z$ orbitals. The first term contains the magnetic spin splitting, with $J_\text{ex}$ the exchange energy, and an energy shift $\Delta_\text{top} + \frac{J_\text{ex}}{2}$. The second term represents SOC in the top layer, with $\bm{L}$ the OAM operator defined by the $p$ orbitals, and $\lambda_\text{top}$ the SOC energy. The final term contains the hoppings, parametrised by the Slater-Koster integrals $E_\text{SK}$. For the case of $p$-$p$ interactions, the Slater-Koster hopping integrals are
\begin{equation}
    E_\text{SK}(p_\alpha, p_\beta, \bm{r}) = ( \bm{e}_\alpha \cdot \hat{\bm{r}} ) ( \bm{e}_\beta \cdot \hat{\bm{r}} ) (V_\sigma^{pp} - V_{\pi}^{pp}) + \delta_{\alpha, \beta} V_\pi^{pp} \text{ ,}
\label{eq:orbSOT_SKpp}
\end{equation}
with $\hat{\bm{r}} = \bm{r}/|\bm{r}|$, $\bm{e}_x \!=\! \hat{\bm{x}}$, and so for $y$ and $z$; and $V_\sigma^{pp}$ and $V_\pi^{pp}$ the two-centre integrals. We optimise the parameters of the top-layer hamiltonian to maximise the band-matching with the TMD bands near the band inversion, where the low-symmetry features of the TMD are most prominent. The values used are given by Table \ref{tab:orbSOT_SKparams}, unless stated otherwise.

For the interface we consider a hollow stacking, where the TMD orbitals locate at the centre of the rectangular top-layer lattice, as shown in Fig. \ref{fig:orbSOT_stacking}-(b). The inter-layer hamiltonian is given by
\begin{equation}
\begin{split}
    H_\text{IL} = \sum_{\bm{R}, \alpha} \sum_{\Delta \bm{R}} &\, \big( 1 + \beta_\text{IL}^{} \,\text{sign}\,(\delta\bm{r} + \Delta\bm{R}) \!\cdot\! \hat{\bm{y}} \big) \bigg( E( p_y, p_\alpha, \delta\bm{r} + \Delta\bm{R} ) c_{p_y, \bm{R} + \Delta\bm{R}}^\dagger \, p_{\alpha, \bm{R}}^{} 
    \\&\, + E ( d_{yz}, p_\alpha, \delta\bm{r} + \Delta\bm{R} ) c_{d_{yz}, \bm{R} + \Delta\bm{R}}^\dagger \,p_{\alpha, \bm{R}}^{} \bigg) + \text{h.c.} \text{ ,}
\end{split}
\end{equation}
where the $\Delta\bm{R}$ sum runs over \{$0$, $-\bm{A}_1$, $-\bm{A}_2$, $-\bm{A}_1 \!-\! \bm{A}_2$\}, and $\delta\bm{r} \!=\! \frac{1}{2}(\bm{A}_1 \!+\! \bm{A}_2) \!-\! A_3 \hat{\bm{z}}$ is the vector from a top layer orbital to a TMD orbital within a unit cell, with $A_3 \!=\! 1 \,\text{nm}$ the inter-layer distance. The hoppings consider a component given by the standard Slater-Koster parametrisation, and an additional component proportional to $\beta_\text{IL}$, which represents a directional hopping with opposite sign along the $\pm \hat{\bm{y}}$ directions. Such contribution captures the distorted orthorhombic structure of the TMD and breaks the $\mathcal{M}_{xz}$ symmetry at the interface. We use $\beta_\text{IL} = \beta/2m_d \approx 0.52$, thus implementing in the inter-layer hamiltonian the same proportion of directional-versus-isotropic hopping as in the TMD hamiltonian. The inter-layer Slater-Koster $p$-$p$ hopping integral is given by Eq. \eqref{eq:orbSOT_SKpp}, where we use different values $U_\sigma^{pp}$ and $U_\pi^{pp}$ for the two-centre integrals, while the $d$-$p$ hopping integral is
\begin{equation}
    E(d_{yz}, p_\alpha, \bm{r}) = ( \hat{\bm{y}} \cdot \hat{\bm{r}}) ( \hat{\bm{z}} \cdot \hat{\bm{r}}) (\bm{e}_{\alpha} \cdot \hat{\bm{r}}) (\sqrt{3} U_\sigma^{dp} - U_\pi^{dp}) + ( \hat{\bm{y}} ( \hat{\bm{z}} \cdot \hat{\bm{r}}) + \hat{\bm{z}} ( \hat{\bm{y}} \cdot \hat{\bm{r}})) \cdot \bm{e}_\alpha \,U_\pi^{dp} \text{ .}
\end{equation}
The inter-layer two-centre integrals $U$ are given by Table \ref{tab:orbSOT_SKparams}, unless stated otherwise. The inter-layer hopping amplitudes dictate the strength of the inter-layer band hybridisations and avoided band crossing. The selected values yield avoided crossings in the range of 10--100 meV, in accordance with first principles calculations on a WTe\textsubscript{2}/Fe\textsubscript{3}GeTe\textsubscript{2} interface \cite{ning_efficient_2025}.

\begin{table}[h!]
\centering
\begin{tabular}{|c|c|c|c|c|c|c|c|c|c|c|}
    \hline $A_1$ [nm] & $A_2$ [nm] & $\Delta$ & $\delta$ & $\eta$ & $m_d$ & $m_p$ & $\beta$ & $\Lambda_x$ & $\Lambda_y$ & $\Lambda_z$ \\ \hline
    0.34607 & 0.63066 & -467.8 & 415.3 & 5.4 & -417.0 & -67.1 & 432.3 & 94.8 & 159.2 & -89.6 \\ \hline
\end{tabular}
\caption{TMD model parameters used, unless stated otherwise, corresponding to 1T\textsubscript{d}-MoTe\textsubscript{2}. All units are in meV, except for $A_1$ and $A_2$.}
\label{tab:orbSOT_TMDparams}
\end{table}

\begin{table}[h!]
    \centering
    \begin{tabular}{|c|c|c|c|c|c|c|c|c|c|c|c|c|} \hline
        $\Delta_\text{top}$ & $J_\text{ex}$ & $\lambda_\text{top}$ & $V_\sigma^{pp}$ & $V_\pi^{pp}$ & $\beta_\text{IL}$ & $U_\sigma^{pp}$ & $U_\pi^{pp}$ & $U_\sigma^{dp}$ & $U_\pi^{dp}$ \\ \hline
        900 & 500 & 100 & -480 & -240 & 0.52 & 80 & 40 & 80 & 40 \\ \hline
    \end{tabular}
    \caption{Parameters used for the top and inter-layer hamiltonian, unless stated otherwise. All units are in meV, except for $\beta_\text{IL}$ (unit-less).}
    \label{tab:orbSOT_SKparams}
\end{table}

\section{Non-equilibrium spin response in a 1T\textsubscript{d} transition metal dichalcogenide}
\label{sec:orbSOT_TMD}

\begin{figure}[t!]
    \centering
    \includegraphics[width=\textwidth]{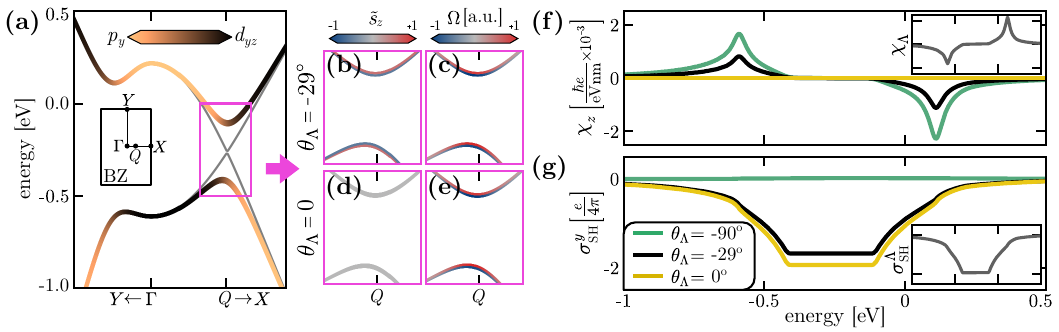}
    \caption{1T\textsubscript{d} TMD model. (a) Band structure, without SOC (thin gray curves) and with SOC (thick colour curves), where the colourmap indicates the orbital character. A scheme of the Brillouin zone is shown as inset. (b--e) $\tilde{s}_z$ texture and Berry curvature ($\Omega$, in arbitrary units) close to the $Q$ point, for $\theta_\Lambda \!=\! -29^\circ$ (as for MoTe\textsubscript{2}) and $\theta_\Lambda \!=\! 0^\circ$. (f) Out-of-plane non-equilibrium spin density response $\chi_z^{}$ (main panel) and $\chi$ parallel to the SOC field $\chi_\Lambda^{}$ (inset). (g) $y$-polarized SHE conductivity $\sigma_\text{SH}^y$ (main panel) and $\hat{\bm{\Lambda}}_{yz}$-polarised SHE conductivity $\sigma_\text{SH}^\Lambda$ (inset). Panels (f) and (g) show the $\theta_\Lambda \!=\! -90^\circ$ (green), $\theta_\Lambda \!=\! -29^\circ$ (black) and $\theta_\Lambda \!=\! 0^\circ$ (yellow) systems, and the gary curve in the inset applies for all systems.}
    \label{fig:orbSOT_TMD}
\end{figure}

We begin analysing the spin properties of the bare 1T\textsubscript{d} TMD layer, where the low-symmetry crystal structure allows for spin responses otherwise forbidden in systems of higher symmetry; most notably, the generation of an out-of-plane non-equilibrium spin density. The band structure of the system is shown in panel (a) of Fig. \ref{fig:orbSOT_TMD}, showing the band inversion between the $p_y$ and $d_{yz}$ orbitals. Along the $\Gamma$-$Y$ path ($k_x \!=\! 0$) the avoided crossing at the band inversion is mainly driven by the distorted octahedral structure, as captured by the $\beta$ parameter in hamiltonian \eqref{eq:orbSOT_TMDkp}. Along the $\Gamma$-$X$ path ($k_y \!=\! 0$), on the other hand, the bands intersect forming a tilted Dirac cone in absence of SOC \cite{garcia_electrical_2022}, denoted by the thin gray lines. The Dirac point is located at the $Q$ point of the Brillouin zone. Including SOC opens a gap generating a Berry curvature at the band inversion. Here, the orbital character is polarised along $\langle \tau_x \rangle \!=\! \pm$, while the spin states align parallel or antiparallel to the $y$-$z$-plane projection of the SOC field, $\bm{\Lambda}_{yz} \!=\! \Lambda_y \hat{\bm{y}} \!+\! \Lambda_z \hat{\bm{z}}$, denoted by $\langle \tilde{s}_{\Lambda} \rangle \!=\! \pm$.

For $\eta \!=\! 0$ symmetry enforces a degeneracy between the pair of states $| \tau_x \!=\! + ,\, \tilde{s}_\Lambda \!=\! + \rangle$ and $| -,\!- \rangle$ for the conduction sub-bands; and the pair $| +,\!- \rangle$ and $| -,\!+ \rangle$ for the valence sub-bands. Although the spin-polarised Berry curvature is finite, the degeneracy enforces an exact cancellation of the contribution of the two sub-bands. For $\eta \!\neq\! 0$ the symmetry group is reduced allowing a splitting of the valence and conduction bands at the $Q$ point. The spin channels are separated, generating a finite Berry curvature at the band edges with a persistent spin texture along $\pm \hat{\bm{\Lambda}}_{yz}$. It has been predicted that in these systems the orientation of the persistent spin texture, and therefore the SOC field, can be strongly modulated by an out-of-plane electric field, which may be externally applied or induced by the substrate \cite{garcia_electrical_2022}. Such rotations are not associated with a relevant modification of the band gap magnitude. Therefore, we study the changes of the spin properties of the system under such rotations, with $\theta_\Lambda$ the angle between $\bm{\Lambda}_{yz}$ and $\hat{\bm{y}}$. By rotating the SOC field the direction of the persistent spin texture at the $Q$ point is modified, while perfectly retaining the Berry curvature at the band inversion. This is shown in panels (b--e) of Fig. \ref{fig:orbSOT_TMD}, comparing the system for $\theta_\Lambda \!=\! -29^\circ$ ---as for 1T\textsubscript{d}-MoTe\textsubscript{2}--- and for $\theta_\Lambda \!=\! 0^\circ$, completely suppressing the out-of-plane spin polarisation.

We now study the transport properties of the system for a driving electric field applied perpendicular to the $\mathcal{M}_{yz}$ mirror plane, $\bm{\mathcal{E}} \!=\! \mathcal{E} \hat{\bm{x}}$. We use the Kubo-Bastin formalism in the constant broadening approximation, as given by Eq. \eqref{eq:KBseasurf_eta}, where we set the Kubo-Bastin broadening to 25 meV, roughly equal to room temperature. We consider the non-equilibrium spin density ($\mathcal{O} \!=\! \bm{s}$), and the spin Hall current ($\mathcal{O} \!=\! \frac{1}{2} \{ v_y, \bm{s} \}$); with respective linear response coefficients $\chi_i^{}$ and $\sigma_\text{SH}^{i}$. We focus on the $\chi_z^{}$ and $\sigma_\text{SH}^{y}$ components, which are enabled by the low-symmetry crystal structure with broken $\mathcal{M}_{xz}$ symmetry.

The non-equilibrium spin density $\Delta \langle \bm{s} \rangle$ is a Fermi surface response in a non-magnetic system. We observe that $\chi$ is small, on the order of $\sim\! 10^{-3} \hbar e \,(\text{eV} \,\text{nm})^{-1}$ at its peak, as shown in panel (f) of Fig. \ref{fig:orbSOT_TMD}. At the band edges the spin texture is nearly $k$-independent, while the splitting of the valence and conduction sub-bands is of the order of the inversion-symmetry-breaking parameter $\eta \!=\! 5.4 \,\text{meV}$, limiting the generation of a net spin polarisation by a Fermi surface population imbalance. $\Delta \langle \bm{s} \rangle$ peaks at the energy level where the Fermi contours transition from separated pockets about $Q$ to concentric rings about $\Gamma$, corresponding to the band extrema along the $\Gamma \!\rightarrow\! Y$ path in Fig. \ref{fig:orbSOT_TMD}-(a), where the Fermi contour of the sub-bands are most different. 
By rotating the SOC field we observe that the non-equilibrium spin density aligns with the direction of $\bm{\Lambda}$. As shown in Fig. \ref{fig:orbSOT_TMD}-(f), $\chi_z^{}$ retains its shape and is rescaled by the $z$ component of $\hat{\bm{\Lambda}}_{yz}$, eventually vanishing for $\theta_\Lambda \!=\! 0^\circ$; while the non-equilibrium spin density parallel to $\bm{\Lambda}_{yx}$ is preserved for all angles, as shown in the inset. For the spin Hall current, we observe the quantum SHE phase throughout the gap, quantised to $|\sigma_\text{SH}| \!=\! 2 \!\times\! e/4\pi$ for all $\theta_\Lambda$ values, shown in Fig. \ref{fig:orbSOT_TMD}-(g). Similar to the spin density, where the spin-polarisation of the current follows the direction of the SOC field, as demonstrated by the scaling of the $y$-polarised current in the main panel, and the preservation of the spin-polarised current parallel to $\bm{\Lambda}_{yz}$ in the inset. We conclude that the out-of-plane spin response ---both the spin density and spin current--- of the 1T\textsubscript{d} TMDs  enabled by its low-symmetry crystal structure, may be sensitive to device specifics such as substrate effects. This sensitivity must be taken into consideration to detect and harness the low-symmetry spin response.

\section{Proximity-induced spin and orbital polarisation: the non-magnetic case}
\label{sec:orbSOT_nonmag}

We now study how the TMD imprints its low-symmetry properties on an adjacent symmetric material. We consider a high-symmetry commensurate lattice stacked on the TMD, as explained in section \ref{sec:orbSOT_model}, which we refer to as the top layer. For this section, we consider the top layer is non-magnetic ($J_\text{ex} \!=\! 0$), as it allows us to better discern the proximity induced spin textures and SCI processes. 

\begin{figure}[t!]
    \centering
    \includegraphics[width=\textwidth]{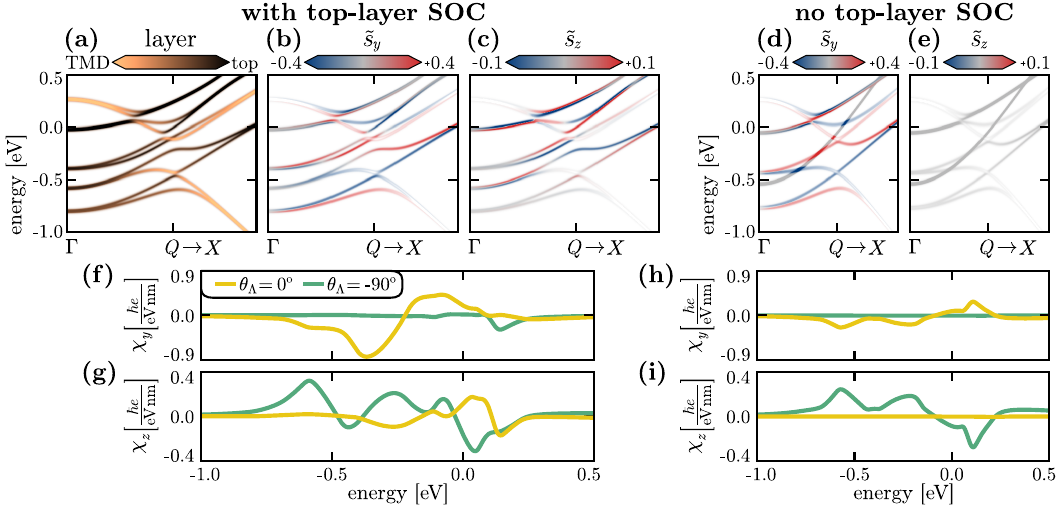}
    \caption{Bilayer of 1T\textsubscript{d} TMD and non-magnetic top layer. (a) Layer polarisation, (b) top-layer projected $\tilde{s}_y$ texture and (c) top-layer-projected $\tilde{s}_z$ texture of the bands; with top-layer SOC. (d, e) Same as (b,c) with no top-layer SOC. $\theta_\Lambda \!=\! 0^\circ$ in panels (a--e). (f, g) $\chi_y^{}$ and $\chi_{z}^{}$ spin density response, respectively, for $\theta_\Lambda \!=\! 0^\circ$ (yellow) and $\theta_\Lambda \!=\! -90^\circ$ (green); with top-layer SOC. (h, i) Same as (f, g) with no top-layer SOC.}
    \label{fig:orbSOT_TMDtop}
\end{figure}

On its own, the top layer is highly symmetric, of point group $D_{2h}$. The OAM is fully quenched, and the spin texture also vanishes as the states come in up-down degenerate pairs. SCI in the bare top layer is therefore suppressed. At the interface, however, a finite spin texture emerges in the top layer due to the coupling to the low-symmetry TMD. The bands of the system with its layer projections is shown in Fig. \ref{fig:orbSOT_TMDtop}-(a), while panels (b) and (c) show the top-layer-projected $\tilde{s}_y$ and $\tilde{s}_z$ textures. We identify two mechanisms generating a finite spin texture in the top layer: (i) A direct inheritance mechanism; where at the crossings between the spin-degenerate top-layer bands and the spin-polarised TMD bands, the degeneracy is lifted generating a finite spin-polarisation in the top layer, parallel to the spin polarisation of the involved TMD state. And (ii), an orbital-driven mechanism; where a finite OAM polarisation emerges in the top layer due to the hybridisation with the TMD orbitals at the low-symmetry interface, and a finite spin polarisation is then generated by SOC in the top layer.

To discern between these two contributions to the spin texture we consider the case where the TMD SOC field $\bm{\Lambda}$ vanishes along the out-of-plane direction, $\theta_\Lambda \!=\! 0^\circ$. With this, the TMD states near the $Q$ point are spin-polarised along $\pm \hat{\bm{y}}$. The isolated top-layer bands form degenerate pairs with no net spin nor OAM textures. However, the finite spin polarisation of the TMD state imposes selection rules on the inter-layer band crossings, thereby splitting the spin channels of the top layer along the same local quantisation axis than the TMD state. Consequently, a non-zero spin texture appears in the top layer, inherited from the TMD band structure. This mechanism does not require SOC on the top layer nor a low-symmetry coupling interface, since the spin texture is directly inherited from the TMD. 
This mechanism is shown in panels (b) and (d) of Fig. \ref{fig:orbSOT_TMDtop}, demonstrating the emergence of a spin texture in the top layer parallel to $\bm{\Lambda}_{yz}$, even in absence of SOC in the top layer; with $\hat{\bm{\Lambda}}_{yz} \!=\! \hat{\bm{y}}$ for $\theta_\Lambda \!=\! 0^\circ$.

Beyond the inheritance mechanism, the low-symmetry orbital hybridisation at the interface can induce an out-of-plane spin texture even in the case it is absent in both isolated layers. The local SOC in the top layer hybridises the $p_x$ and $p_y$ orbitals forming two pairs of degenerate bands with opposite $L_z$ and $\tilde{s}_z$ character. One pair is composed by the states $| L_z \!=\! +1, \tilde{s}_z \!=\! + \rangle$ and $|\!-\!1, \!- \rangle$; and the other pair is formed by $|\!+\!1, \!- \rangle$ and $|\!-\!1, \!+ \rangle$. Breaking $\mathcal{M}_{xz}$ symmetry at the interface lifts the degeneracy between the $\langle L_z \rangle \!=\! \pm 1$ channels, as now argued: In the $\mathcal{M}_{xz}$-symmetric case, only the $p_y$ top-layer orbital hybridises with the TMD at the $Q$ point, preserving the OAM degeneracy. However, introducing an interfacial symmetry-breaking coupling enables the top-layer $p_x$ orbital to hybridise with the TMD as well. The degeneracy is thus lifted, allowing a different hybridisation for the different $\langle L_z \rangle \!=\! \pm 1$ channels, generating coupled out-of-plane OAM and spin textures. Consequently, even for the case fo $\theta_\Lambda \!=\! 0^\circ$, where the TMD does not present an $\tilde{s}_z$ texture on its own, the out-of-plane spin texture characteristic of low-symmetry $C_s$ systems is restored through the orbital hybridisations at the interface. 
This mechanism is illustrated in panel (c) of Fig. \ref{fig:orbSOT_TMDtop}, where an $\tilde{s}_z$ texture emerges in the top layer even if the TMD spin texture is fully in-plane, as occurs for $\theta_\Lambda \!=\! 0^\circ$ there shown. The key role of SOC in the top layer is evinced in panel (e), where the out-of-plane spin texture vanishes in absence of top-layer SOC. A similar analysis considering the hybridisation of the $p_x$ and $p_z$ orbitals reveals the emergence of an orbital-driven spin texture along $\hat{\bm{y}}$ as well.

We compute the non-equilibrium spin density in the bilayer system under an electric field applied along $\hat{\bm{x}}$. The spin operator is projected onto the top layer to determine the spin density therein generated by proximity with the TMD. 
Fig. \ref{fig:orbSOT_TMDtop} shows the linear response spin-density coefficients, with and without the SOC term in the top layer, in panels (f, g) and (h, i) respectively. 
In absence of top-layer SOC only the inheritance mechanism for inducing a spin response in the top layer is active. This is demonstrated by the vanishing $\chi_y^{}$ for $\theta_\Lambda \!=\! -90^\circ$, and the vanishing $\chi_z^{}$ for $\theta_\Lambda \!=\! 0^\circ$; as shown in panels (h) and (i), respectively. The non-equilibrium spin density parallel to $\bm{\Lambda}_{yz}$ remains finite even in absence of top-layer SOC. 
Including SOC in the top layer, on the other hand, the orbital-driven mechanism is activated. A finite non-equilibrium spin density in the direction perpendicular to $\bm{\Lambda}_{yz}$ is restored, while in the parallel direction both mechanisms coexists, as demonstrated in Fig. \ref{fig:orbSOT_TMDtop}-(f, g).
We conclude that the OAM in the top layer drives a robust SCI response in both the in-plane and out-of-plane spin directions. By this mechanism, the non-equilibrium spin density is not generated in the TMD and passively absorbed by the top-layer, but rather it is generated at the interface due to the low-symmetry of the TMD lattice and orbital-to-spin conversion in the top layer.

\section{Magnetisation switching in low-symmetry system}
\label{sec:orbSOT_switching}

Having established the mechanisms inducing low-symmetry spin properties in the top layer, we now ponder a magnetic heterostructure to study the SOT mechanism and perpendicular magnetisation switching. We begin studying the magnetisation dynamics under the low-symmetry SOT driving, identifying the mechanisms that enable field-free PMA switching and developing an analytic expression to estimate the critical switching current. With this, we return to the bilayer structure considering a ferromagnetic top layer to compute the SOT response and critical switching current therein.

\subsection{Low-symmetry SOT response and field-free PMA switching}

We begin deriving the symmetry-constrained form of the SOT response. The 1T\textsubscript{d} TMD/top layer heterostructure is of point group $C_s$, presenting only a mirror symmetry with respect to the $y$-$z$ plane. We start from a higher symmetry group and progressively reduce the symmetry down to $C_s$, tracking the additional terms that emerge at each step. To analyse the resulting magnetisation dynamics and critical switching current, it is more convenient to focus on the effective SOT field $\bm{B}_\text{SOT}$, and its linear response with respect to the current $\bm{j}$; namely, the linear response tensor $\beta$ such that $\bm{B}_\text{SOT} \!=\! \beta \bm{j}$. As shown in section \ref{sec:2DEG_SOT}, the SOT field for the high-symmetry group $C_{\infty v}$ is constrained to the form
\begin{equation}
    \bm{B}_\text{SOT}[C_{\infty v}] = \beta_\text{FL}^{} \hat{\bm{z}} \!\times\! \bm{j} + \beta_\text{DL}^{} \hat{\bm{m}} \!\times\! \big( \hat{\bm{z}} \!\times\! \bm{j} \big) + \tilde{\beta}_\text{DL} \big( \hat{\bm{m}} \!\cdot\! \bm{j} \big) \hat{\bm{z}} \text{ ,}
\end{equation}
where we expanded up to first order with respect to the magnetisation direction $\hat{\bm{m}}$. Removing the continuous rotational symmetry with respect to the $\hat{\bm{z}}$ axis, while preserving the $x$-$z$ and $y$-$z$ vertical mirror planes the symmetry group is reduced to $C_{2v}$. Now, the responses for the current applied along $\hat{\bm{x}}$ and $\hat{\bm{y}}$ become independent. We decompose the previously isotropic FL response into two independent components according to the direction of the applied current, $\beta_\text{FL} \hat{\bm{z}} \!\times\! \bm{j} \!\rightarrow\! \beta_\text{FL}^y j_x \hat{\bm{y}} \!-\! \beta_\text{FL}^x j_y \hat{\bm{x}}$. An equivalent decomposition can be performed for $\beta_\text{DL}$ and $\tilde{\beta}_\text{DL}$. With this, the symmetry-constrained SOT field is
\begin{equation}
    \bm{B}_\text{SOT} [C_{2 v}] = j_x \big[ \beta_\text{FL}^y \hat{\bm{y}} + \beta_\text{DL}^y \hat{\bm{m}} \!\times\! \hat{\bm{y}} + \tilde{\beta}_\text{DL}^{y} \hat{m}_x \hat{\bm{z}} \big] + j_y \big[ -\beta_\text{FL}^x \hat{\bm{x}} - \beta_\text{DL}^x \hat{\bm{m}} \!\times\! \hat{\bm{x}} - \tilde{\beta}_\text{DL}^{x} \hat{m}_y \hat{\bm{z}} \big] \text{ .}
\end{equation}
We observe that, aside from the independence between the $j_x$ and $j_y$ responses, no additional components have been enabled in the SOT field yet. The true emergence of low-symmetry SOT components occurs upon breaking one of the orthogonal mirror planes. Removing the mirror symmetry with respect to the $x$-$z$ plane the symmetry group is reduced to $C_s$, where the only symmetry operation is the $y$-$z$ plane reflection. The symmetry-constrained SOT field is
\begin{equation}
\begin{split}
    \bm{B}_\text{SOT} [C_s] =&\, j_x \big[ \beta_\text{FL}^y \hat{\bm{y}} + \beta_\text{DL}^y \hat{\bm{m}} \!\times\! \hat{\bm{y}} + \tilde{\beta}_\text{DL}^{y} \hat{m}_x \hat{\bm{z}} + \beta_\text{FL}^z \hat{\bm{z}} + \beta_\text{DL}^z \hat{\bm{m}} \!\times\! \hat{\bm{z}} + \tilde{\beta}_\text{DL}^z \big( \hat{m}_y \hat{\bm{x}} + \hat{m}_x \hat{\bm{y}} \big) \big]
    \\ &\, + j_y \big[ -\beta_\text{FL}^x \hat{\bm{x}} - \beta_\text{DL}^x \hat{\bm{m}} \!\times\! \hat{\bm{x}} - \tilde{\beta}_\text{DL}^{x} \hat{m}_y \hat{\bm{z}} + \beta_{m,x} \hat{m}_x \hat{\bm{x}} + \beta_{m,y} \hat{m}_y \hat{\bm{y}} + \beta_{m,z} \hat{m}_z \hat{\bm{z}} \big] \text{ .}
\end{split}
\end{equation}
We observe that broken $\mathcal{M}_{xz}$ symmetry enables the out-of-plane FL and DL responses, as represented by the terms proportional to $\beta_\text{FL}^z$ and $\beta_\text{DL}^z$, respectively. These field components cause the magnetisation to precess about, and converge to a position parallel to the $z$ axis, thereby rendering a mechanism to control an out-of-plane magnetic state by SOT driving. Additionally, an anisotropy in the damping is allowed, as represented by $\tilde{\beta}_\text{DL}^z$, which generates an elliptic precession. These out-of-plane SOT responses are only activated when the current traverses the only remaining symmetry plane of the system. For the current parallel to the mirror plane, on the other hand, an SOT response parallel to $\hat{\bm{m}}$ is allowed, with anisotropies described by the three $\beta_{m,i}$ terms ($i \!=\! x,y,z$),  which do not induce relevant dynamics on a PMA state.

In most general situations, the relevant magnetisation dynamics can be captured by the leading FL and DL components. Thus, the SOT field is expressed in simplified form as
\begin{equation}
    \bm{B}_\text{SOT} = \beta_\text{FL}^\text{ip} \hat{\bm{z}} \!\times\! \bm{j} + \beta_\text{DL}^\text{ip} \hat{\bm{m}} \!\times\! \big( \hat{\bm{z}} \!\times\! \bm{j} \big) + \beta_\text{FL}^z \hat{\bm{y}} \!\times\! \bm{j} + \beta_\text{DL}^z \hat{\bm{m}} \!\times\! \big( \hat{\bm{y}} \!\times\! \bm{j} \big) \text{ ,}
\label{eq:orbSOT_Bsymm}
\end{equation}
which considers both broken symmetry with respect to the $x$-$y$ at the interface, as well as with respect to the $x$-$z$ plane due to the low-symmetry crystal structure of the TMD.

We now analyse the magnetisation reversal process driven by the low-symmetry SOT response. We consider a perpendicular magnetic state described by the effective field $\bm{B}_\text{PMA} \!=\! B_\text{PMA} \hat{m}_z \hat{\bm{z}}$ subject to the SOT field shown in Eq. \eqref{eq:orbSOT_Bsymm} with current applied along $\hat{\bm{x}}$. In absence of an applied current, both $\hat{\bm{m}} \!=\! \pm \hat{\bm{z}}$ are stable equilibrium configurations of the system. By employing the LLG equilibrium analysis method, as presented in section \ref{sec:LLG_equilibrium}, we determine the mechanisms driving the magnetisation to systematically orient along a preferred hemisphere by SOT driving. We identify two PMA switching mechanisms determined by the relative strength of the different torque components, as exposed in the following.

\begin{figure}[t!]
    \centering
    \includegraphics[width=\textwidth]{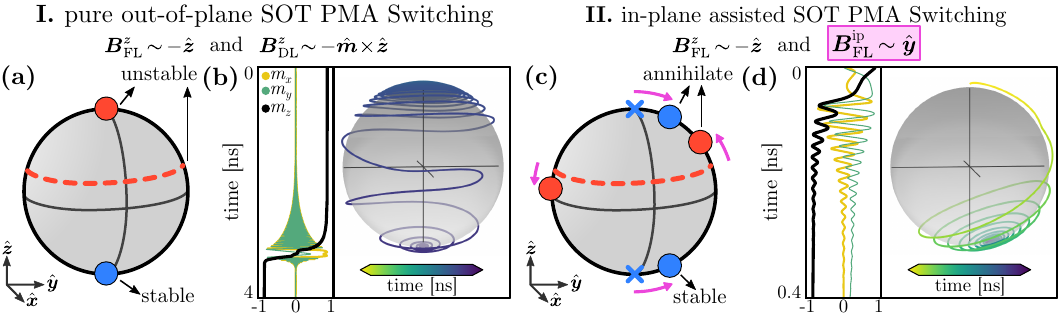}
    \caption{PMA switching mechanisms. Mechanism I is shown in panels (a) and (b). (a) Depiction of mechanism I. The stable and unstable equilibriums are shown in blue and red (b) Magnetisation dynamics for mechanism I, with $B_\text{FL}^z \!=\! B_\text{DL}^z \!=\! 0.05 B_\text{PMA}$. (c) Depiction of mechanism II. The blue crosses and dashed red line indicate the equilibriums only under $B_\text{FL}^z$. The blue and red circles show the equilibriums also under $B_\text{FL}^\text{ip}$, where the magenta arrows indicate their movement with increasing $B_\text{FL}^\text{ip}$. (d) Magnetisation dynamics for mechanism II, with $B_\text{FL}^z \!=\! B_\text{FL}^\text{ip} \!=\! 2^{-3/2} B_\text{PMA}$. [For the $\hat{\bm{m}}(t)$ simulations we use $\alpha \!=\! 0.05$, and a current of 1.25 times the critical switching current.]}
    \label{fig:orbSOT_PMAswitching}
\end{figure}

Let us first consider the SOT field solely consists of the out-of-plane FL and  DL components, such that $\bm{B}_\text{SOT} \!=\! -B_\text{FL}^z \hat{\bm{z}} \!-\! B_\text{DL}^{z} \hat{\bm{m}} \!\times\! \hat{\bm{z}}$. 
Both poles $\hat{m}_z \!=\! \pm 1$ remain steady states of the LLG dynamics. Their stability is given by $\zeta \!=\! \alpha (B_\text{PMA} - \hat{m}_z B_\text{FL}^z) - \hat{m}_z B_\text{DL}^z$, where $\zeta \!\gtrless\! 0$ indicates a stable or unstable equilibrium respectively, as described in section \ref{sec:LLG_equilibrium}. $B_\text{FL}^z$ competes directly with the PMA, whereas $B_\text{DL}^z$ competes with the Gilbert damping $\alpha$ to determine the stability of the equilibriums. Because typically $\alpha \!\ll\! 1$, $B_\text{DL}^z$ is the dominant SOT contribution in this mechanism. The critical switching current is
\begin{equation}
    j_\text{c} = \bigg| \frac{B_\text{PMA}}{\beta_\text{FL}^z + \alpha^{-1} \beta_\text{DL}^z} \bigg| \text{ ,}
\label{eq:orbSOT_jcI}
\end{equation}
where the FL and DL torques compete or collaborate according to their relative sign. At this threshold, the pole with $\hat{m}_z \!=\! - \text{sign}\, (\beta_\text{FL}^z + \alpha^{-1} \beta_\text{DL}^z) j$ becomes unstable, and the magnetisation relaxes to the opposite pole. Therefore, the phenomenology that dominates the PMA switching is the destabilisation of one of the poles. 
This case corresponds to mechanism I, and is illustrated in Fig. \ref{fig:orbSOT_PMAswitching}-(a, b).

Now we inquire into the interplay between the in-plane and out-of-plane FL torques, such that $\bm{B}_\text{SOT} \!=\! -B_\text{FL}^z \hat{\bm{z}} + B_\text{FL}^\text{ip} \hat{\bm{y}}$. 
We will refer to this switching mechanism as mechanism II.
When $B_\text{FL}^\text{ip} \!=\! 0$, both poles remain stable equilibriums for $|B_\text{FL}^z| \!<\! B_\text{PMA}$, while the unstable equilibrium originally at the equator shifts to a parallel in the northern hemisphere; as illustrated by the blue crosses and dashed red line in Fig. \ref{fig:orbSOT_PMAswitching}-(c). Increasing $B_\text{FL}^\text{ip}$ tilts the stable equilibrium positions towards $\hat{\bm{y}}$, while the unstable parallel splits into two unstable positions at the intersections with the $y$ axis, where the unstable position at $\hat{m}_y \!>\! 0$ ($\hat{m}_y \!<\! 0$) displaces further north (south). 
This is illustrated in Fig. \ref{fig:orbSOT_PMAswitching}-(c), where the blue and red circles indicate the stable and unstable equilibrium positions with finite $B_\text{FL}^\text{ip}$, respectively, while the magneta arrows indicate their displacement upon increasing $B_\text{FL}^\text{ip}$. 
When further increasing the SOT field, the pair of stable and unstable equilibrium positions in the $\hat{m}_z \!>\! 0$ and $\hat{m}_y \!>\! 0$ quadrant merge and annihilate, leaving a single stable equilibrium position in the system, located in the southern hemisphere. PMA switching is thus achieved. The critical switching current is
\begin{equation}
    j_\text{c} = \frac{B_\text{PMA}}{\big( (\beta_\text{FL}^{z})^{2/3} + (\beta_\text{FL}^\text{ip})^{2/3} \big)^{3/2}} \text{ .}
\label{eq:orbSOT_jcII}
\end{equation}
In this case, rather than generating unstable equilibriums, the PMA switching is driven by the elimination of the equilibrium positions in one hemisphere. The switching mechanism is actually analogous to that presented in section \ref{sec:Emag_astroid}, where the field-based switching in the astroid MRAM was discussed. 

So far we have presented two mechanisms for switching the PMA state enabled by the low-symmetry torques. These are illustrated in Fig. \ref{fig:orbSOT_PMAswitching}; where Eqs. \eqref{eq:orbSOT_jcI} and \eqref{eq:orbSOT_jcII} determine the critical switching current in the limiting cases where only a subset of the SOT field components are active. Concretely, in mechanism I, PMA switching is achieved by destabilising the equilibrium position at one of the poles; a process that is driven by Gilbert damping and the out-of-plane DL torque. On the other hand, damping does not play a role in mechanism II, as PMA switching is achieved by the annihilation of the equilibrium positions in one hemisphere. This latter mechanism yields a faster switching speed, as the incubation time is strongy reduced due to the role of the in-plane SOT component, as shown in Fig. \ref{fig:orbSOT_PMAswitching}-(b, d).

Beyond the simplified situations previously discussed, we now show that in the general scenario comprising all SOT components in Eq. \eqref{eq:orbSOT_Bsymm}, field-free PMA switching is still attainable by the described mechanisms. We start from the case of $B_\text{FL}^z , B_\text{FL}^\text{ip} \!\neq\! 0$, with the SOT field remaining below the critical switching value. A stable equilibrium position exists in each hemisphere, located between the respective pole, and the $\hat{\bm{y}}$ direction. Including $B_\text{DL}^z \!>\! 0$ stability in the southern hemisphere is favoured. Thus, PMA switching is eventually achieved by destabilising the equilibrium position in the northern hemisphere, remounting to mechanism I. Nevertheless, this mechanism may be hindered by the interplay between both DL torques. Indeed, let us now also consider $B_\text{DL}^\text{ip} \!>\! 0$, which favours stability in the $\hat{m}_y \!>\! 0$ hemisphere, and does not distinguish between the out-of-plane directions. This ensures stability in both north and south equilibrium positions equally, as they are both tilted towards $\hat{m}_y \!>\! 0$. If the effect of $B_\text{DL}^\text{ip}$ surpasses that of $B_\text{DL}^z$, both equilibrium positions remain stable, hindering PMA switching by the destabilisation of one hemisphere. However, even in this scenario, further increase of the SOT field leads to the merging and annihilation of a pair of stable and unstable equilibriums in one hemisphere. This leaves a single stable equilibrium position in the system, and therefore achieves PMA switching by mechanism II. Considering the effect of all four SOT fields, the approximate expression for the critical switching current reads
\begin{equation}
    j_\text{c} = \begin{cases}
    2 B_\text{PMA} \bigg( \big| \beta_\text{FL}^z + \frac{1}{\alpha} \beta_\text{DL}^z \big| \!+\! \sqrt{\big( \beta_\text{FL}^z + \frac{1}{\alpha} \beta_\text{DL}^z \big)^2 \!-\! 4 \beta_\text{FL}^\text{ip} \beta_\text{DL}^\text{ip}} \bigg)^{-1} 
    & \text{if } \big( \beta_\text{FL}^z + \frac{1}{\alpha} \beta_\text{DL}^z \big)^2 \!\geq\! 4 \beta_\text{FL}^\text{ip} \beta_\text{DL}^\text{ip} \\
    B_\text{PMA} \bigg( \sqrt{2} \big| \beta_\text{FL}^z \big| + 2\frac{(\beta_\text{FL}^\text{ip})^2 + (\beta_\text{DL}^\text{ip})^2}{\sqrt{2(\beta_\text{FL}^\text{ip})^2 + (\beta_\text{DL}^\text{ip})^2}} \bigg)^{-1} 
    & \text{if } \sim
    \end{cases} \text{ ,}
\label{eq:orbSOT_jc}
\end{equation}
where the first and second expressions within the cases correspond to the generalisation of mechanisms I and II, respectively. The complete calculations on the critical switching currents presented in this section are shown in appendix \ref{app:orbSOT_calculations}.

\subsection{SOT response and magnetisation switching in a magnetic bilayer}

We now compute the SOT response and simulate field-free PMA switching in the magnetic TMD/top bilayer. We introduce a ferromagnetic exchange splitting in the top-layer hamiltonian as $-\frac{1}{2}J_\text{ex} (\hat{\bm{m}} \!\cdot\! \tilde{\bm{s}} - \tilde{s}_0)$, with $J_\text{ex}$ te exchange splitting, $\hat{\bm{m}}$ and the magnetisation unit vector, and where the second term, proportional to the identity in the spin subspace, is included so only the spin minority bands are shifted in energy with respect to the non-magnetic case previously analysed.

In the non-magnetic systems the REE already gives rise to a non-equilibrium spin density of FL symmetry, along both in-plane and out-of-plane directions. The spin density couples to the magnetisation to produce the FL and DL effective fields, $\bm{B}_\text{FL}^{\text{ip}(z)}$ and $\bm{B}_\text{DL}^{\text{ip}(z)}$, for the in-plane (out-of-plane) spin density components. The SOT effective field is $\bm{B}_\text{SOT} = J_\text{ex} (\hbar M_\text{s} t_\text{FM})^{-1} \Delta\langle \bm{s} \rangle$, with $\Delta \langle \bm{s} \rangle$ the non-equilibrium spin density in the ferromagnet, $M_\text{s}$ the saturation magnetisation and $t_\text{FM}$ the thickness of the ferromagnet. We consider the hamiltonian only models the interface of the system, while the ferromagnetic material ---with no SCI properties--- may extend in the stacking direction for a given thickness. Thus, $M_\text{s}$ and $t_\text{FM}$ are not determined by the hamiltonian model, but rather we assume reasonable values for the calculations, namely, $M_\text{s} \!=\! 1.42 \!\times\! 10^6 \,\text{A} \,\text{m}^{-1}$, and $t_\text{FM} \!=\! 1\,\text{nm}$ \cite{dumas-bouchiat_cobalt_2006}.

\begin{figure}[b!]
    \centering
    \includegraphics[width=\textwidth]{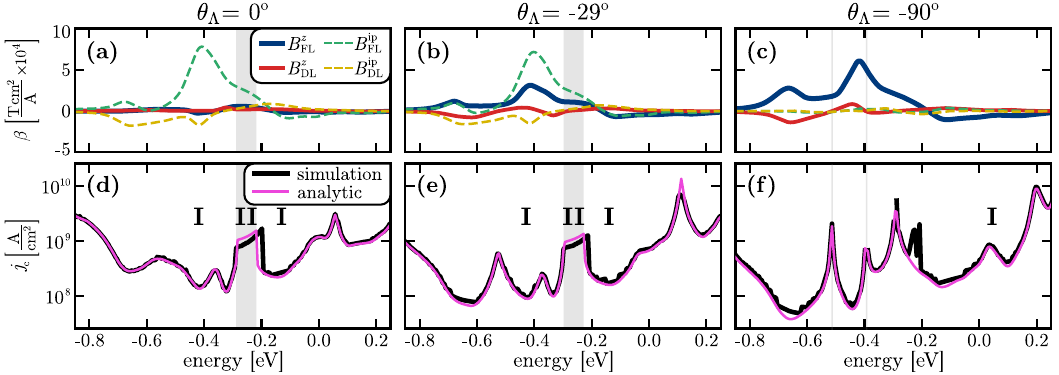}
    \caption{SOT in magnetic 1T\textsubscript{d}-TMD/ferromagnet bilayer. (a--c) SOT effective field for the in-plane and-out-of-plane  FL and DL torques, for the TMD SOC field angle of (a) $\theta_\Lambda \!=\! 0^\circ$, (b) $\theta_\Lambda \!=\! -29^\circ$, and (c) $\theta_\Lambda \!=\! -90^\circ$. (d--f) Critical switching current computed by numerical simulation (black curves), and analytic formula in Eq. \eqref{eq:orbSOT_jc} (magenta curves), for the respective $\theta_\Lambda$ values. The white and gray background regions indicate the PMA switching mechanism I or II, respectively.}
    \label{fig:orbSOT_SOT}
\end{figure}

We compute the non-equilibrium spin density projected onto the top layer by the same method as in section \ref{sec:orbSOT_nonmag}. We additionally compute the conductivity to determine the linear response of the SOT field with respect to the driving current. The results for the SOT effective field are shown in panels (a--c) of Fig. \ref{fig:orbSOT_SOT}, where the $\beta$ coefficients are such that $\bm{B}_\text{SOT} = \beta \bm{j}$. 
To discern between the interfacial mechanisms originating the SOT response, we analyse the cases of the TMD SOC field as for 1T\textsubscript{d}-MoTe\textsubscript{2} ($\theta_\Lambda \!=\! -29^\circ$), and the limiting cases of $\bm{\Lambda}_{yz}$ fully within the plane ($\theta_\Lambda \!=\! 0^\circ$), and fully out-of-plane ($\theta_\Lambda \!=\! -90^\circ$). We observe that the SOT components parallel to the TMD SOC field dominate, as evinced in panels (a) and (c), where respectively the in-plane and out-of-plane SOT field components are larger in magnitude than the perpendicular ones. 
We trace this back to the mechanisms originating a spin texture in the top layer, as discussed in section \ref{sec:orbSOT_nonmag}, where the component directly inherited from the TMD bands is stronger. 
However, in all cases the multiple in-plane and out-of-plane SOT responses coexist; as granted by the low-symmetry orbital hybridisation at the interface, which generates non-trivial spin textures both in- and out-of-plane. 

The SOT responses jointly enable field-free PMA switching, as demonstrated in Fig. \ref{fig:orbSOT_SOT}-(d--f). The critical switching current is determined by numerical simulation of the magnetisation dynamics for 50 ns under a direct current applied along $\hat{\bm{x}}$. We consider the magnetisation switches upon achieving a steady state that systematically prefers one hemisphere of the unit sphere, such that upon turning off the current it relaxes to the corresponding out-of-plane direction. The parameters used for these simulations are $B_\text{PMA} \!=\! 0.5 \,\text{T}$ and $\alpha \!=\! 0.01$, reasonable for Co-based systems \cite{dumas-bouchiat_cobalt_2006}. Additionally, we compare the numerically-obtained values with the analytical result in Eq. \eqref{eq:orbSOT_jc}, where the black and magenta lines correspond to the simulation and analytic results, respectively. The two methods show excellent agreement throughout all explored systems, validating our formula for the critical current estimation.

The white and gray background regions labelled as I and II in Fig. \ref{fig:orbSOT_SOT} correspond to the two analytical regimes in Eq. \eqref{eq:orbSOT_jc}, representing the different switching mechanisms. The switching mechanism II operates when the in-plane torques are of equal sign und surpass the out-of-plane ones, generally requiring higher currents. The lower switching currents are observed for the $\theta \!=\! -90^\circ$ system, where switching only occurs through mechanism I, as determined by the prevailing role of the out-of-plane SOT components; shown in panel (f). The switching mechanism here is strongly determined by the DL torque, due to the small value of $\alpha$ limiting the influence of the FL component. As a result, we observe sharp peaks at the energy levels where $B_\text{DL}^z$ changes sign. Contrasting with the $\theta \!=\! -29^\circ$ system, these peaks are reduced by the action of the in-plane torques, demonstrating the cooperative interplay between the components. For $\theta \!=\! 0^\circ$ the out-of-plane torque components are weaker than the in-plane ones, as determined by their respective origin in the orbital-driven spin texture and TMD-inherited spin texture mechanisms, discussed in section \ref{sec:orbSOT_nonmag}. Nevertheless, their cooperative interplay still enables field-free PMA switching with critical currents comparable to the $\theta \!=\! -90^\circ$ system of stronger out-of-plane torques. Namely, the lowest switching currents for the $\theta \!=\! 0^\circ$ and $\theta \!=\! -90^\circ$ systems are of $10^8 \,\text{A} \,\text{cm}^{-2}$ and $5 \!\times 10^7 \,\text{A} \,\text{cm}^{-2}$, respectively. These results reflect the relevance of the low-symmetry orbital hybridisation at the interface, which instates a robust low-symmetry SOT response enabling field-free PMA switching.

Overall, our simulations predict critical switching currents on the order of $10^8 \,\text{A} \,\text{cm}^{-2}$, and demonstrate that PMA switching is favoured by the interplay between the conventional in-plane torques and the low-symmetry out-of-plane torques. We finally note that the critical current calculated within the macrospin approximation overestimates those obtained in experimental conditions, driven by domain wall nucleation and propagation.

\section{Conclusions}

In summary, we have developed a microscopic theory for orbital-enabled field-free switching of a PMA state in low-symmetry van der Waals heterostructures. Using a minimal tight-binding model for a 1T\textsubscript{d} or 1T' TMD coupled to a high-symmetry ferromagnet, we showed that interfacial orbital hybridisation transfers the broken symmetries of the TMD and enables out-of-plane torques originating from the orbital REE. By combining linear response calculations with LLG magnetisation dynamics we demonstrated PMA switching with critical currents on the range of $5 \!\times\! 10^7$--$5 \!\times\! 10^9 \,\text{A}\,\text{cm}^{-2}$, without external magnetic fields. By analysing the combined action of the low-symmetry out-of-plane torques along with the conventional in-plane ones, we identified two distinct switching mechanisms, for which we derived analytical formulas for the critical currents showing excellent agreement with the numerical simulations. 

%% file: chap6.tex
\chapter{Conclusions and outlook}
\label{sec:conclusions}

In this thesis we have studied the microscopic mechanisms generating the spin-orbit torque response in a variety of two-dimensional systems; namely, proximitised graphene systems, magnetic transition metal dichalcogenide monolayers, and low-symmetry non-magnet/ferromagnet interfaces. We have combined electronic modelling and transport methods; including first principles calculations, tight-binding models, and semiclassical and quantum transport formalisms; by which not only did we quantify the spin-orbit torque response, but also discerned its subjacent physical origin. By coupling the transport calculations with the magnetisation's dynamic equation we analysed the potential of the torques for performing field-free switching of an out-of-plane magnetic state, which represents a longstanding technology-oriented goal of the field.

In proximitised graphene systems our work was oriented to the fundamental physics at the origin of the spin-orbit torque mechanism in Dirac materials. Along these lines, we focused on the spin-charge interconversion and spin-orbit torque mechanisms emerging from the interplay between the spin and pseudospin degrees of freedom; where the latter accounts for the Dirac character of the system. We began studying non-magnetic systems, where our main results are the proposal of an optimal regime for spin-charge interconversion via the Rashba-Edelstein effect achieving an unprecedented efficiency of 100\%, and the reinstatement of a finite spin Hall effect robust to disorder. These results are obtained by tuning the interplay between Rashba and Kane-Mele spin-orbit coupling; where the latter interaction in particular is challenging to induce and control in experimental conditions. Our findings could provide both a motivation for research efforts dedicated to inducing Kane-Mele spin-orbit coupling in graphene, as well as providing landmarks for the presence of these interactions in terms of spin transport phenomena. When including a magnetisation we demonstrated that the coupled spin-pseudospin dynamics under a driving electric field accounts for a spin-orbit torque mechanism distinct to that determined by the isolated spin dynamics occurring in non-Dirac systems. By these means, strong torques can be generated at band inversions where the spin-pseudospin coupling is more relevant. We observed these torques to emerge within topologically non-trivial band gaps, for which we demonstrated their connection with the involved topological invariants. From a fundamental physics perspective, these findings reveal novel spin-orbit torque mechanisms occurring by the spin-pseudospin interplay; while they could also imply newfound depths to already known topological phases, pointing towards the possibility of a topological spin-orbit torque. 

Oriented towards attaining field-free switching of an out-of-plane magnetic state, we studied the spin-orbit torque mechanism in low-symmetry systems. Along these lines, we considered monolayers of CrSTe and CrSeTe, which correspond to low-symmetry Janus forms of the room-temperature van der Waals ferromagnet CrTe\textsubscript{2}. Starting from first principles calculations we predicted these systems to be dynamically stable in the conducting 1T phase, exhibiting strong spin-orbit coupling and an out-of-plane magnetocrystalline anisotropy, thereby gathering all the necessary ingredients to perform field-free magnetisation switching. We calculated the transport response of the systems using tight-binding models constructed form maximally localised Wannier functions, from which we predict switching currents of $\sim\! 10^7 \,\text{A} \,\text{cm}^{-2}$, competitive amongst other reports in the literature. Our results propose Janus monolayers of van der Waals ferromagnets as relevant platforms for the development of magnetic-memory technologies, and highlight a pathway towards ultimate device miniaturisation.

We additionally considered low-symmetry heterostructures based on a non-magnetic transition metal dichalcogenide in the low-symmetry 1T\textsubscript{d} phase, interfaced with a high-symmetry ferromagnet. By comparing the spin-charge interconversion mechanisms occurring in the isolated layers with those in the interface, we observed that orbital angular momentum plays a decisive role to generate robust low-symmetry spin-charge interconversion in the heterostructure. By these means, we demonstrate orbitally-driven spin-orbit torques leading to field-free perpendicular magnetisation switching. Our work highlights the decisive role played by orbital angular momentum for the generation of spin-orbit torques, as well as that of spin-orbit coupling within the ferromagnet; two factors which are many times not taken into account, and we prove to be relevant for device optimisation.

Altogether, this thesis covers several theoretical topics on the spin-orbit torque mechanism in two-dimensional systems, including the origin of spin-orbit torque in Dirac materials and the realisation of field-free switching in low-symmetry systems. We expect the research here presented to raise interest from a fundamental perspective regarding the novel physical mechanisms here proposed; as well as from a device perspective motivated by the predicted performance of the systems studied.

%% file: app.tex
\chapter*{Appendices}
\addcontentsline{toc}{chapter}{Appendices}
\setcounter{section}{0}
\renewcommand{\thesection}{\Alph{section}}
\renewcommand\thefigure{\thesection.\arabic{figure}}
\renewcommand\theequation{\thesection.\arabic{equation}}

\section{REE in non-magnetic graphene with SOC: complete results in disordered systems}
\label{app:gr-R-KM_KPMresults}
\setcounter{figure}{0}

\begin{figure}[h!]
    \centering
    \includegraphics[width=\textwidth]{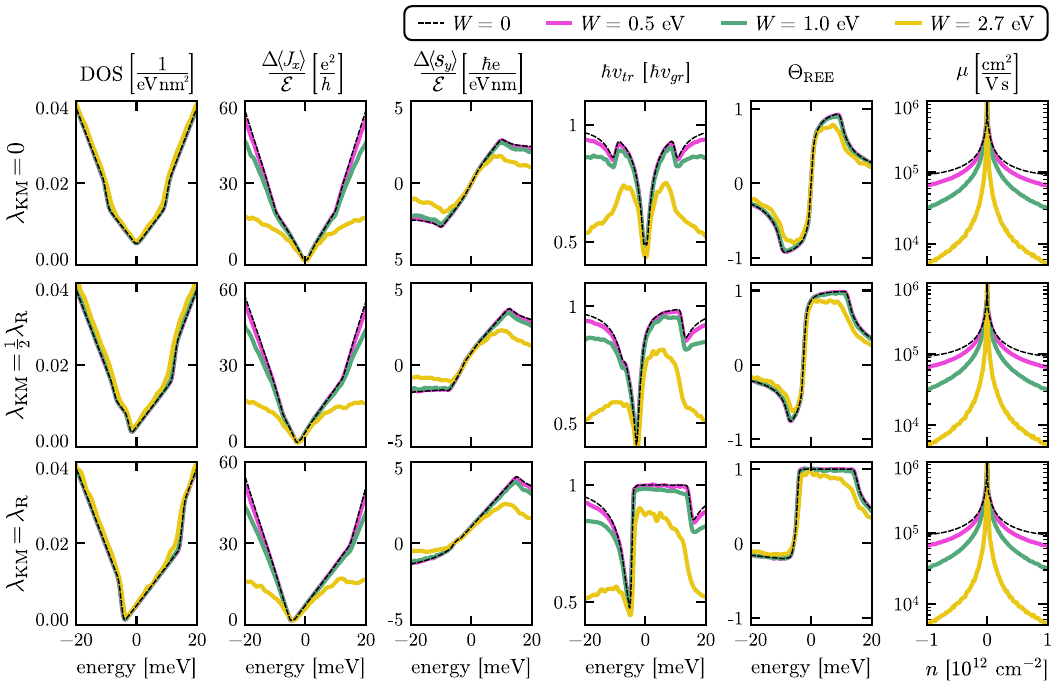}
    \caption{KPM calculations in disordered non-magnetic graphene system, with Anderson disorder parameter $W$ as indicated in the legend. [$\lambda_\text{R} \!=\! 10 \,\text{meV}$]}
    \label{fig:gr-R-KM_disorder-all}
\end{figure}

Fig. \ref{fig:gr-R-KM_disorder-all} shows the complete results for the REE in non-magnetic graphene, presented in section \ref{sec:REEgraphene}. Fig. \ref{fig:gr-R-KM_disorder-all} shows the results for the density of states, longitudinal conductivity $\Delta \langle J_x \rangle / \mathcal{E}$, and REE spin density linear response coefficient $\Delta \langle s_y \rangle / \mathcal{E}$, directly computed from the KPM calculations, for Kane-Mele SOC of $\lambda_\text{KM} = 0$, $\frac{1}{2} \lambda_\text{R}$ and $\lambda_\text{R}$, with $\lambda_\text{R} = 10 \,\text{meV}$, and Anderson disorder parameter of $W = 0$, $0.5$, $1.0$ and $2.7$ eV. Additionally, we present the transport velocity $v_\text{gr}$, the REE efficiency $\Theta_\text{REE}$, and the mobility $\mu$ as a function of the charge density $n$ in all systems. A charge density of $n \!=\! \pm 1 \!\times\! 10^{12} \,\text{cm}^{-2}$ is achieved at an energy of approximately $\pm 100 \,\text{meV}$ from the charge neutrality point.

\newpage
\section{SCI in non-magnetic graphene: other proximity-induced interactions.}
\setcounter{figure}{0}
\setcounter{equation}{0}
\label{sec:grSCI_others}

In this appendix we analyse the effects on SCI in non-magnetic graphene systems of other proximity-induced interactions not considered in sections \ref{sec:REEgraphene} and \ref{sec:SHEgraphene}.
We consider the case of a staggered onsite potential and valley Zeeman SOC, which are relevant in graphene/TMD interfaces due to the breaking of sublattice symmetry \cite{gmitra_graphene_2015}; as well as the case of a Kekulé-O distortion which is relevant in graphene/topological insulator interfaces \cite{song_spin_2018}. These interactions are represented in the Hamiltonian by respectively including the terms $\mathcal{H}_\text{st}$, $\mathcal{H}_\text{VZ}$ and $\mathcal{H}_\text{Kek}$, defined in section \ref{sec:graphene_model}. We now consider the effects of these interactions for charge-to-spin conversion, calculated by the Kubo-Bastin equation in the constant broadening approximation.

\begin{figure}[b!]
    \centering
    \includegraphics[width=\linewidth]{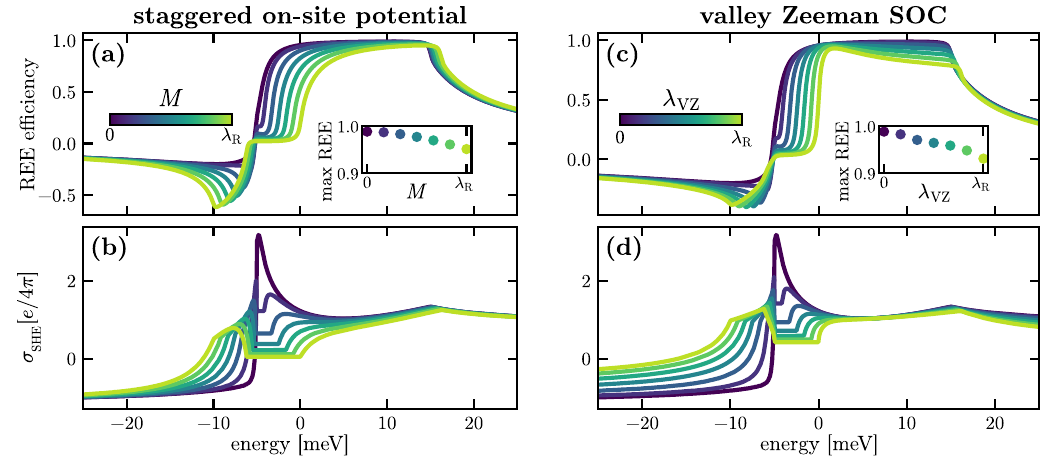}
    \caption{REE efficiency and spin Hall conductivity ($\sigma_\text{SHE}$), including a staggered on-site potential $\mathcal{H}_\text{st}$ and valley Zeeman SOC $\mathcal{H}_\text{VZ}$. [$\lambda_\text{KM} \!=\! \lambda_\text{R} \!=\! 10 \,\text{meV}$]}
    \label{fig:SM_CSC}
\end{figure}

The staggered potential introduces a hybridisation between the states $| \xi, - \rangle$ and $| \xi, + \rangle$ (for $\xi=\pm$), of opposite sign in each valley. At $k \!=\! 0$ a gap of magnitude $|M|$ opens between bands $E_{-+}$ and $E_{++}$ which brings both the pseudospin and spin textures out of the plane; while for larger momentum the interaction is suppressed due to the increasing spectral distance between the bands, and the textures approach the $M \!=\! 0$ case. Fig. \ref{fig:SM_CSC}-(a, b) shows charge to spin conversion for different $M$ values, with $\lambda_\text{KM} \!=\! \lambda_\text{R}$. We observe that the REE is more strongly suppressed at the negative-energy end of the pseudogap, where the Fermi momentum is near $k\!=\!0$, while at the positive-energy end it is closer to the $M \!=\! 0$ case because the Fermi momentum is larger. The peak REE value is 0.952 for $M \!=\! \lambda_\text{R}$, showing that the REE remains largely robust against a staggered on-site potential. In the SHE, shown in panel (b), the gap opening regularises the diverging peak at $k=0$, where a finite SHE appears within the gap and tends to zero for increasing $M$, as the gap is dominated by the topologically trivial staggered potential.

Valley Zeeman SOC, on the other hand, introduces a hybridisation between states of the same pseudospin and opposite spin polarisations, $|+,\mu\rangle$ and $|-,\mu\rangle$ (for $\mu=\pm$). The spectral distance between these states remains fairly constant throughout the spectrum, and thus the interaction is not suppressed at large momentum. The eigenstates acquire a finite out-of-plane spin texture component which suppresses Rashba-related effects, as can be seen by the reduction of the asymptotic SHE value, and the REE at the positive-energy end of the pseudogap, shown in Fig. \ref{fig:SM_CSC}-(d) and (c), respectively. At $k \!=\! 0$ the gap opening regularises the diverging peak in the SHE, similar to the case of the staggered potential. The REE, on the contrary, reaches its peak value near the negative-energy end of the pseudogap, where the out-of-plane component of the spin texture is zero. For $\lambda_\text{VZ} \!=\! \lambda_\text{R}$ the peak REE value is of 0.932, also showing robustness against valley Zeeman SOC.

For the Kekulé-O distortion we note that under a $\pi/2$ rotation about $\tau_y$, $\mathcal{H}_\text{Kek}$ takes the same form as $\mathcal{H}_\text{st}$, while the rest of the Hamiltonian terms remain unaffected. The Kekulé-O distortion thus presents the same effects as the staggered on-site potential, where the eigenstates are valley-polarised along $\tau_x$ rather than $\tau_z$.

\newpage
\section{Coupled spin-pseudospin dynamics: general problem and solution}
\label{sec:SpSdynamicsAPP}
\setcounter{figure}{0}
\setcounter{equation}{0}

Let us consider a general hamiltonian with spin and pseudospin degrees of freedom, respectively represented by the Pauli vectors $\bm{s}$ and $\bm{\sigma}$. We express the continuum hamiltonian as
\begin{equation}
    \mathcal{H}_{\bm{k}} = \mathcal{H}_{0, k} - \frac{1}{2} B_{i} s_i - \frac{1}{2} \beta_{i} \sigma_i - \frac{1}{2} \Lambda_{ij} s_i \sigma_j \text{ .}
\end{equation}
$\bm{B}$ and $\bm{\beta}$ are the effective magnetic and pseudomagnetic fields, which are vectors that couple to the spin and pseudospin respectively. Spin-pseudospin coupling is represented by the matrix $\Lambda$. $\mathcal{H}_{0, k}$ is the part of the hamiltonian that does not act neither on spin nor pseudospin. The quantities $\mathcal{H}_0$, $\bm{B}$, $\bm{\beta}$ and $\Lambda$ are in general a function of the momentum $\bm{k}$. The internal structure of the system is represented by 15 operators; the spin $\bm{s}$, the pseudospin $\bm{\sigma}$, and the coupled spin-pseudospin operators $\rho_{ij} \equiv s_i \sigma_j$. Using the Ehrenfest theorem we obtain the equation of motion for these operators, yielding
\begin{subequations}
\begin{equation}
    \text{d}_t \langle s_i \rangle = - \hbar^{-1} \epsilon_{ijk} \big( B_j \langle s_k \rangle + \Lambda_{jl} \langle \rho_{kl} \rangle \big) \text{ ,}
\end{equation}
\begin{equation}
    \text{d}_t \langle \sigma_i \rangle = - \hbar^{-1} \epsilon_{ijk} \big( \beta_j \langle \sigma_k \rangle + \Lambda_{lj} \langle \rho_{lk} \rangle \big) \text{ ,}
\end{equation}
\begin{equation}
    \text{d}_t \langle \rho_{ij} \rangle = - \hbar^{-1} \epsilon_{ikl} \big( \Lambda_{kj} \langle s_l \rangle + B_k \langle \rho_{lj} \rangle \big) + \hbar^{-1} \epsilon_{jkl} \big( \Lambda_{ik} \langle \sigma_l \rangle + \beta_k \langle \rho_{il} \rangle \big) \text{ ,}
\end{equation}
\label{eq:grSOT_SpSdynamics_app}
\end{subequations}
with $\epsilon_{ijk}$ the Levi-Civita symbol. The expectation values are to be taken for a particular Bloch state of momentum $\bm{k}$ and band index $n$, where we omit the subindexes for simplicity in the notation. Similar to the 2DEG case, we may propose the ansatz $\langle \bm{s} \rangle_{n, \bm{k}} = \bm{s}_{n, \bm{k}} + \delta \bm{s}_{n, \bm{k}}$, with $\bm{s}_{n, \bm{k}}$ the spin texture obtained from the band structure, and $\delta \bm{s}_{n, \bm{k}}$ the non-equilibrium spin texture to be solved ---and equivalently for $\bm{\sigma}$ and $\rho$. While the idea is indeed valid, the large amount of coupled equations demands for a more elaborate procedure in order to obtain the non-equilibrium textures, which we develop in the following.

We first rephrase the set of coupled equations into a single matrix equation. We define the spin-pseudospin vector $\vec{x} = (\dots \langle s_i \rangle \dots \langle \sigma_i \rangle, \dots \langle \rho_{ij} \rangle \dots)$, and the Ehrenfest matrix $E$ such that Eq. \eqref{eq:grSOT_SpSdynamics_app} is recast as $\text{d}_t \vec{x} = \hbar^{-1} E \vec{x}$. In absence of a driving field $\vec{x}$ must satisfy $\text{d}_t \vec{x}_\text{eq} = 0$, and therefore $E \vec{x}_\text{eq} = 0$, with $\vec{x}_\text{eq}$ containing the equilibrium spin and pseudospin textures. For the case of a 2DEG, this conclusion is equivalent to stating that the spin texture is parallel to the effective field, as $\text{d}_t \bm{s} = - \hbar^{-1} \bm{B} \!\times\! \bm{s} = 0$. Under a driving field, we separate $\vec{x}$ into an equilibrium component plus a field-driven non-equilibrium component, $\vec{x} = \vec{x}_\text{eq} + \delta \vec{x}$. The spin pseudospin dynamic equation now reads 
\begin{equation}
    \text{d}_t \vec{x}_\text{eq} = \hbar^{-1}\, E \delta \vec{x} \text{ .}
\label{eq:grSOT_ehrenfest}
\end{equation}

At this point we must consider that the Ehrenfest matrix $E$ cannot be directly inverted to obtain $\delta \vec{x}$. Indeed, if $E$ were invertible the equilibrium condition $E \vec{x}_\text{eq} = 0$ could be inverted to obtain vanishing spin-pseudospin textures $\vec{x}_\text{eq} = 0$, which is unphysical. This issue also occurs in the 2DEG, where the Ehrenfest matrix is represented by the cross product with $\bm{B}$, which is also a non-invertible linear system. In that case, we additionally considered that the spin is conserved along the axis parallel to $\bm{B}$, and therefore $\delta \bm{s} \perp \bm{s}_\text{eq}$, allowing to solve for the non-equilibrium spin texture. Returning to the coupled spin-pseudospin problem, because $E$ is not invertible, the system of equations represented by $E$ is linearly dependent. A set of variables $q_i = Q_{ij} x_j$ must exist such that $\text{d}_t q_i = 0$, which correspond to conserved quantities. We impose the additional constraint that the conserved quantities are not modified by non-equilibrium driving, therefore $\delta q_i = 0$. The equations represented in the matrix $Q$ are linearly independent with respect to those in $E$. Therefore, the system of equations composed by Eq. \eqref{eq:grSOT_ehrenfest} along with $Q \delta \vec{x} \!=\! 0$ is invertible.

The previous method is implemented in the following manner: We begin defining the augmented matrix $[E | \mathbb{1}]$ containing the Ehrenfest matrix on the left hand side, and a $15 \!\times\! 15$ identity matrix on the right. $E$ is then reduced to row echelon form by elementary row operations. The identity matrix on the right hand side keeps tracks of the operations. Let $\tilde{E}$ be the Ehrenfest matrix in row echelon form, and $\tilde{\mathbb{1}}$ be the transformed identity matrix. Because $E$ is not invertible, the last $N_q$ rows of $\tilde{E}$ are null. Therefore the last $N_q$ rows of $\tilde{\mathbb{1}}$ correspond to the matrix $Q$, of dimensions $N_q \!\times\! 15$, such that the conserved quantities are $\vec{q} = Q \vec{x}$. We replace the last $N_q$ rows of $\tilde{E}$ by $Q$, and the last $N_q$ rows of $\tilde{\mathbb{1}}$ by zeros, representing the constraint $\delta \vec{q} = 0$. The resulting $\tilde{E}$ matrix is invertible. The solution for $\delta \vec{x}$ is now given by $\delta \vec{x} = \tilde{E}^{-1} \tilde{\mathbb{1}} \,\text{d}_t \vec{x}_\text{eq}$.

\newpage
\section{Decimation method}
\label{app:SOTtopo_decimation}
\setcounter{figure}{0}
\setcounter{equation}{0}

The decimation method allows to obtain an effective description of a subspace of interest within a broader physical system \cite{pastawski_tight_2001,levstein_tuning_1990}. The method is based on renormalisation and the use of Green functions. We now derive the decimation method, obtaining the equations to effectively describe the reduced system. 

Consider a bipartite system composed by two subspaces, A and B. The system is described by a single-particle hamiltonian $H$, wihch we separate as
\begin{equation}
    H = \begin{pmatrix} H_\text{AA} & H_\text{AB} \\ H_\text{BA} & H_\text{BB} \end{pmatrix} \text{ ,}
\label{eq:decimation_Hblocks}
\end{equation}
where $H_\text{AA}$ represents the isolated hamiltonian within subspace A, $H_\text{BB}$ does the same for subspace B, and $H_\text{AB} = H_\text{BA}^\dagger$ represents the interaction between both subspaces. We aim to describe the physics of subspace A while effectively ---not explicitly--- capturing its interaction with subspace B. Consider the eigenvalue problem for $H$, 
\begin{equation}
\begin{split}
    \begin{pmatrix} H_\text{AA} & H_\text{AB} \\ H_\text{BA} & H_\text{BB} \end{pmatrix}
    \begin{pmatrix} | \psi_\text{A} \rangle \\ | \psi_\text{B} \rangle \end{pmatrix}
    =&\, E
    \begin{pmatrix} | \psi_\text{A} \rangle \\ | \psi_\text{B} \rangle \end{pmatrix} 
    \text{ ,}
\end{split}
\label{eq:decimation_eigenproblem}
\end{equation}
with $E$ and $| \psi \rangle$ the energy and eigenstate to be obtained, and where we decompose $| \psi \rangle$ into its component within subspaces A and B as $| \psi \rangle = [| \psi_\text{A} \rangle ,\, | \psi_\text{B} \rangle]^\text{t}$. From the second component of Eq. \eqref{eq:decimation_eigenproblem} we obtain $| \psi_\text{B} \rangle = - (H_\text{BB} - E)^{-1} H_\text{BA} | \psi_\text{A} \rangle$. We may replace in the first component to obtain
\begin{equation}
    \big[H_\text{AA} - H_\text{AB} (H_\text{BB} - E)^{-1} H_\text{BA} \big] | \psi_\text{A} \rangle = E | \psi_\text{A} \rangle \text{ .}
\label{eq:decimation_eigenproblem_NL}
\end{equation}
We have simplified the problem in the sense that the dimension of the system is reduced to that of subspace A; however introducing the complexity of a non-linear dependency with respect to the energy $E$. The second term in the left side of Eq. \eqref{eq:decimation_eigenproblem_NL} represents an effective potential emerging within subspace A from its interaction with subspace B, which corrects the energies that would be obtained in the isolated A subsystem. We label it as $H_\text{AA}^{(1)}(E) = - H_\text{AB} (H_\text{BB} - E)^{-1} H_\text{BA}$

Eq. \eqref{eq:decimation_eigenproblem_NL} is exact. However, solving it may be very complicated due to the non-linear dependency with respect to $E$. Now enter the approximations. We consider the spectral separation between the bare A and B subsystems is large with respect to the interaction between them, i.e. $|E_{\text{A}, n} \!-\! E_{\text{B}, m}| \gg |\langle E_{\text{A}, n} | H_\text{AB} | E_{\text{B}, m} \rangle|$ for all $n$ and $m$, with $\{ E_{\text{A}, n} \}$ and $\{ E_{\text{B}, m} \}$ the energies of the bare A and B subsystems, and their respective eigenstates denoted with kets. With this, the effective potential $H_\text{AA}^{(1)}(E)$ is small, and so are the corrections to the bare energies of $H_\text{AA}$. A first order approximation can be obtained by evaluating $H_\text{AA}^{(1)}$ at the bare energies $E_{\text{A}, n}$. However, this would require a different effective potential to obtain the corrections to each energy, which is not very practical. Instead, we consider $\varepsilon$ to be an energy level representative of the energies of subspace A, such that $|E_{\text{A}, n} - \varepsilon| \ll |E_{\text{A, n}} - E_{\text{B}, m}|$. We can then evaluate the effective potential at $\varepsilon$, which is valid for obtaining the corrections to all energies of subspace A. With this, we obtain the effective hamiltonian describing subspace A dressed with the interaction of subspace B, 
\begin{equation}
    H_\text{AA}^\text{eff} = H_\text{AA} - H_\text{AB} \big( H_\text{BB} - \varepsilon \big)^{-1} H_\text{BA} \text{ .}
\label{eq:decimation_H}
\end{equation}

The interaction between subsystems A and B not only generates an effective description of the hamiltonian describing subspace A, but also any other operator $\mathcal{O}$. Let $\{ | \psi_n \rangle = (| \psi_{n, \text{A}} \rangle ,\, | \psi_{n, \text{B}} \rangle )^\text{t} \}$ be the set of eigenstates of the full system indexed by $n$, with $| \psi_{n, \text{A(B)}} \rangle$ its component projected on subspace A (B). The matrix elements of $\mathcal{O}$ are given by
\begin{equation}
    \langle \psi_{n} | \mathcal{O} | \psi_{m} \rangle = \langle \psi_{n, \text{A}} | \mathcal{O}_\text{AA} | \psi_{m, \text{A}} \rangle + \langle \psi_{n, \text{A}} | \mathcal{O}_\text{AB} | \psi_{m, \text{B}} \rangle + \langle \psi_{n, \text{B}} | \mathcal{O}_\text{BA} | \psi_{m, \text{A}} \rangle + \langle \psi_{n, \text{B}} | \mathcal{O}_\text{BB} | \psi_{m, \text{B}} \rangle \text{ ,}
\end{equation}
with $\mathcal{O}_\text{AA}$ the projection of $\mathcal{O}$ in subspace A, $\mathcal{O}_\text{BB}$ the same for subspace B, and $\mathcal{O}_\text{AB} = \mathcal{O}_\text{BA}^\dagger$ the off-diagonal components which emerge from the coherent superposition of the A and B components. We now use $| \psi_{n, \text{B}} \rangle = -(H_\text{BB} - E_n)^{-1} H_\text{BA} | \psi_{n, \text{A}} \rangle$, as derived from Eq. \eqref{eq:decimation_eigenproblem} to reduce the dimensionality of the problem. The matrix elements of $\mathcal{O}$ are now given by
\begin{equation}
\begin{split}
    \langle \psi_{n} | \mathcal{O} | \psi_{m} \rangle = \langle \psi_{n, \text{A}} | \big[ &\, \mathcal{O}_\text{AA} - \mathcal{O}_\text{AB} \big( H_\text{BB} - E_m \big)^{-1} H_\text{BA} - H_\text{AB} \big( H_\text{BB} - E_n \big)^{-1} \mathcal{O}_\text{BA} \\ &\, + H_\text{AB} \big( H_\text{BB} - E_n \big)^{-1} \mathcal{O}_\text{BB} \big( H_\text{BB} - E_m \big)^{-1} H_\text{BA} \big] | \psi_{m, \text{A}} \rangle \text{ .}
\end{split}
\end{equation}
We now set $E_n \!=\! E_m \!=\! \varepsilon$ in the right side of the equation to obtain the effective form of operator $\mathcal{O}$ in the decimated system, 
\begin{equation}
    \mathcal{O}_\text{AA}^\text{eff} = \mathcal{O}_\text{AA} - \big[ \mathcal{O}_\text{AB} \big( H_\text{BB} - \varepsilon \big)^{-1} H_\text{BA} + \text{h.c.} \big] + H_\text{AB} \big( H_\text{BB} - \varepsilon \big)^{-1} \mathcal{O}_\text{BB} \big( H_\text{BB} - \varepsilon \big)^{-1} H_\text{BA} \text{ .}
\label{eq:decimation_O}
\end{equation}

The decimation method provides for an effective description of subspace A dressed by its interaction with subspace B, for the hamiltonian as well as any other operator of interest. The effective description is valid if the coupling between both subspaces is small in comparison to the spectral difference between them. Eqs. \eqref{eq:decimation_H} and \eqref{eq:decimation_O} describe the effective system to first order with respect to the perturbative parameter.

\newpage
\section{Effective model for the QAHE gap in magnetic Rashba graphene}
\label{app:SOTtopo_QAHEgap}
\setcounter{figure}{0}
\setcounter{equation}{0}

In this appendix we derive an effective 2 band model describing the QAHE band gap in magnetic Rashba graphene, used in section \ref{sec:SOTtopo_QAHE}. For this, we solve the eigenvalue problem of the bare spin split Dirac cones. With this, we identify the 2 band subspace forming the band gap. We then decimate out the other 2 bands, effectively capturing their effects for the relevant subspace. We obtain a 2 band model describing the gap, which we solve to obtain the QAHE and SOT responses.

The bare $\langle s_z \rangle \!=\! \mu$ Dirac cone is described by Eq. \eqref{eq:SOTtopo_Hmu}. Its energy bands and eigenstates are given by
\begin{subequations}
\begin{equation}
    E_{\mu\nu} = -\mu\frac{J_\text{ex}}{2} + \nu E \text{ ,}
\end{equation}
\begin{equation}
    | E_{\mu\nu} \rangle = \frac{1}{\sqrt{2 E}} \begin{pmatrix} 
    \sqrt{E + \nu \Delta_\mu / 2} \\ -\nu \text{e}^{\text{i} \varphi} \sqrt{E - \nu \Delta_\mu / 2}
    \end{pmatrix} \text{ ,}
\end{equation}
\end{subequations}
with $E = \hbar v_\text{gr} k$, $\Delta_\mu \!=\! -\mu \lambda_\text{KM} + \tau M$, and we approximate to first order in $\Delta_\mu / J_\text{ex}$.

We now transform the entire system ---hamiltonian, spin and pseudospin operators--- to the basis \{$| E_{++} \rangle$, $| E_{--} \rangle$, $| E_{+-} \rangle$, $| E_{-+} \rangle$\}. The first pair of bands form the gap ($E_{++} ,\, E_{--}$), while we will decimate out the second pair of bands ($E_{+-} ,\, E_{-+}$). We label these two 2-band subspaces as A and B, respectively, in the language of appendix \ref{app:SOTtopo_decimation}. The hamiltonian expressed in this basis is
\begin{subequations}
\begin{equation}
    \mathcal{H}_\text{AA} = \begin{pmatrix}
    -\frac{J_\text{ex}}{2} + E & -\text{i} \text{e}^{-\text{i} \varphi} \frac{\lambda_\text{R}}{2} (1 - \frac{\tilde{\Delta}_+}{2E}) \\
    \text{i} \text{e}^{\text{i} \varphi} \frac{\lambda_\text{R}}{2} (1 - \frac{\tilde{\Delta}_+}{2E}) & \frac{J_\text{ex}}{2} - E
    \end{pmatrix} \text{ ,}
\end{equation}
\begin{equation}
    \mathcal{H}_\text{BB} = \begin{pmatrix}
    -\frac{J_\text{ex}}{2} - E & \text{i} \text{e}^{-\text{i} \varphi} \frac{\lambda_\text{R}}{2} (1 + \frac{\tilde{\Delta}_+}{2E}) \\
    -\text{i} \text{e}^{\text{i} \varphi} \frac{\lambda_\text{R}}{2} (1 + \frac{\tilde{\Delta}_+}{2E}) & \frac{J_\text{ex}}{2} + E
    \end{pmatrix} \text{ ,}
\end{equation}
\begin{equation}
    \mathcal{H}_\text{AB} = \frac{\lambda_\text{R}}{2} \begin{pmatrix}
    0 & -\text{i} \text{e}^{-\text{i} \varphi} (1 - \frac{\tilde{\Delta}_-}{2E}) \\
    -\text{i} \text{e}^{\text{i} \varphi} (1 + \frac{\tilde{\Delta}_-}{2E}) & 0
    \end{pmatrix} \text{ ,}
\end{equation}
\end{subequations}
with $\tilde{\Delta}_\pm = (\Delta_+ \pm \Delta_-) / 2$. The spin operator is
\begin{subequations}
\begin{equation}
    \tilde{\bm{s}}_\text{AA} = \begin{pmatrix}
    \hat{\bm{z}} & \text{e}^{-\text{i} \varphi} (\hat{\bm{k}} - \text{i} \hat{\bm{\varphi}}) \frac{\tilde{\Delta}_-}{2E} \\
    \text{e}^{\text{i} \varphi} (\hat{\bm{k}} + \text{i} \hat{\bm{\varphi}}) \frac{\tilde{\Delta}_-}{2E} & -\hat{\bm{z}} 
    \end{pmatrix} \text{ ,}
\end{equation}
\begin{equation}
    \tilde{\bm{s}}_\text{BB} = \begin{pmatrix}
    \hat{\bm{z}} & -\text{e}^{-\text{i} \varphi} (\hat{\bm{k}} - \text{i} \hat{\bm{\varphi}}) \frac{\tilde{\Delta}_-}{2E} \\
    -\text{e}^{\text{i} \varphi} (\hat{\bm{k}} + \text{i} \hat{\bm{\varphi}}) \frac{\tilde{\Delta}_-}{2E} & -\hat{\bm{z}} 
    \end{pmatrix} \text{ ,}
\end{equation}
\begin{equation}
    \tilde{\bm{s}}_\text{AB} = \begin{pmatrix}
    0 & \text{e}^{-\text{i} \varphi} (\hat{\bm{k}} - \text{i} \hat{\bm{\varphi}}) \\
    \text{e}^{\text{i} \varphi} (\hat{\bm{k}} + \text{i} \hat{\bm{\varphi}}) & 0 
    \end{pmatrix} \text{ ,}
\end{equation}
\end{subequations}
and the pseudospin operator is 
\begin{subequations}
\begin{equation}
    \bm{\tilde{\sigma}}_\text{AA} = \frac{1}{E}\begin{pmatrix}
    \frac{\tilde{\Delta}_+}{2} \hat{\bm{z}} + \hbar v_\text{gr} k \hat{\bm{k}} & 0 \\
    0 & -\frac{\tilde{\Delta}_-}{2} \hat{\bm{z}} - \hbar v_\text{gr} k \hat{\bm{k}}
    \end{pmatrix} \text{ ,}
\end{equation}
\begin{equation}
    \bm{\tilde{\sigma}}_\text{BB} = \frac{1}{E}\begin{pmatrix}
    -\frac{\tilde{\Delta}_+}{2} \hat{\bm{z}} - \hbar v_\text{gr} k \hat{\bm{k}} & 0 \\
    0 & \frac{\tilde{\Delta}_-}{2} \hat{\bm{z}} + \hbar v_\text{gr} k \hat{\bm{k}}
    \end{pmatrix} \text{ ,}
\end{equation}
\begin{equation}
    \bm{\tilde{\sigma}}_\text{AB} = \frac{1}{E}\begin{pmatrix}
    \hbar v_\text{gr} k \hat{\bm{z}} - \frac{\tilde{\Delta}_+}{2} \hat{\bm{k}} + \text{i} E \hat{\bm{\varphi}} & 0 \\
    0 & \hbar v_\text{gr} k \hat{\bm{z}} - \frac{\tilde{\Delta}_+}{2} \hat{\bm{k}} - \text{i} E \hat{\bm{\varphi}}
    \end{pmatrix} \text{ .}
\end{equation}
\end{subequations}

We now decimate out subspace B to obtain the effective description of subspace A, describing the band inversion forming the QAHE gap. We set the decimation energy reference $\varepsilon \!=\! 0$, corresponding to the centre of the band gap. Using Eqs. \eqref{eq:decimation_H} and \eqref{eq:decimation_O} we obtain the effective form of the hamiltonian, spin and pseudospin operators. The results are respectively shown un Eqs. \eqref{eq:SOTtopo_QAHEhamiltonian}, \eqref{eq:SOTtopo_QAHEspin} and \eqref{eq:SOTtopo_QAHEpseudospin}, in section \ref{sec:SOTtopo_QAHE}.

We now solve the 2 band model describing the gap. The energy bands and eigenstates are given by
\begin{subequations}
\begin{equation}
    E_\nu^\text{eff} = \nu E^\text{eff} \text{ ,}
\end{equation}
\begin{equation}
    | E_\nu^\text{eff} \rangle = \frac{1}{\sqrt{2E^\text{eff}}} \begin{pmatrix}
    \sqrt{E^\text{eff} + \nu \hbar v_\text{gr} q} \\ \text{i} \nu \text{e}^{\text{i} \varphi} \text{sign}(\lambda_\text{R}) \sqrt{E^\text{eff} - \nu \hbar v_\text{gr} q}
    \end{pmatrix} \text{ ,}
\end{equation}
\end{subequations}
with $E^\text{eff} = ((\hbar v_\text{gr} q)^2 + \tilde{\lambda}_\text{R}^2 / 4)^{1/2}$, $q \!=\! k \!-\! J_\text{ex} / 2 \hbar v_\text{gr}$, and $\tilde{\lambda}_\text{R} \!=\! \lambda_\text{R} (1 \!-\! \tau M / J_\text{ex})$. $E_\pm^\text{eff}$ represents the conduction and valence bands forming the gap. The $\bm{\varsigma}$ vector, defined as the Pauli vector in the effective $2 \!\times\! 2$ system, in the eigenbasis \{$| E_-^\text{eff} \rangle$, $| E_+^\text{eff} \rangle$\} is
\begin{equation}
    \bm{\varsigma} = \frac{1}{E^\text{eff}} \begin{pmatrix} 
    -\hbar v_\text{gr} q \hat{\bm{z}} - \frac{1}{2} \tilde{\lambda_\text{R}} \hat{\bm{\varphi}} & \text{sign}(\lambda_\text{R}) (\frac{1}{2} \tilde{\lambda_\text{R}} \hat{\bm{z}} - \hbar v_\text{gr} q \hat{\bm{\varphi}} + \text{i} E^\text{eff} \hat{\bm{k}} ) \\
    \text{sign}(\lambda_\text{R}) (\frac{1}{2} \tilde{\lambda_\text{R}} \hat{\bm{z}} - \hbar v_\text{gr} q \hat{\bm{\varphi}} - \text{i} E^\text{eff} \hat{\bm{k}} ) & \hbar v_\text{gr} q \hat{\bm{z}} + \frac{1}{2} \tilde{\lambda_\text{R}} \hat{\bm{\varphi}}
    \end{pmatrix} \text{ .}
\end{equation}
With this, we may solve the explicit calculation for the Hall conductivity. Starting from Eq. \eqref{eq:SOTtopo_QAHE_HE}, and using the eigenbasis matrix representation of $\bm{\varsigma}$, the Hall effect conductivity is
\begin{equation}
    \sigma_\text{HE} = -\frac{\hbar e^2 v_\text{gr}^2}{\pi} \sum_{\tau=\pm} \frac{\lambda_\text{R}}{J_\text{ex}} \int_{-k_\text{g}}^\infty \text{d}q\, \frac{\tilde{\lambda}_\text{R} (k_\text{g} + q)}{8 ((\hbar v_\text{gr} q)^2 + \tilde{\lambda}_\text{R}^2 / 4)^{3/2}} \text{ ,}
\end{equation}
where we changed the integration variable to $q = k - k_\text{g}$, with $k_\text{g} = J_\text{ex} / 2 \hbar v_\text{gr}$ the reference momentum for the gap. We note that the denominator of the integrand is an even function of $q$, and it is sharply centred about $q \!=\! 0$, with a spread of the order $\lambda_\text{R} / \hbar v_\text{gr}$. We may then extend the integration limits to $\int_{-\infty}^{+\infty} \text{d}q$ and only keep the contribution proportional to $k_\text{g}$. With this, we can finally perform the integral, obtaining
\begin{equation}
\begin{split}
    \sigma_\text{HE} =&\, -\frac{e^2 v_\text{gr}}{16 \pi} \lambda_\text{R} \sum_{\tau=\pm} \tilde{\lambda}_\text{R} \int_{-k_\text{g}}^\infty \text{d}q\, \frac{1}{((\hbar v_\text{gr} q)^2 + \tilde{\lambda}_\text{R}^2 / 4)^{3/2}} \\
    =&\, -2 \times \frac{e^2}{2\pi \hbar}
    \text{ .}
\end{split}
\end{equation}
Throughout the calculation we have assumed $J_\text{ex} \!>\! 0$, such that the gap is formed between the bands $E_{++}$ and $E_{--}$ stemming from the bare spin split Dirac cones. To analyse the $J_\text{ex} \!<\! 0$ case we need not to reformulate the entire problem, but we may take $k \rightarrow -k$, such that the gap is still formed by bands $E_{++}$ and $E_{--}$. As a result, the Hall conductivity calculation aquires a negative sign. With this, our effective model for the band gap confirm the existence of the QAHE with Chern number $\mathcal{C} = -2\, \text{sign}(J_\text{ex})$. 

\newpage
\section{Additional information on the CrXTe transport calculations}
\label{app:CrXTe}
\setcounter{figure}{0}
\setcounter{equation}{0}

To compute the non-equilibrium spin density we expand the response up to second order with respect to the magnetisation direction. The zero-th and first order terms are shown in Eq. \eqref{eq:CrXTe_Bsymm}. The additional second order terms are
\begin{equation}
\begin{split}
    \Delta \langle \bm{s} \rangle^{(2)} =&\, -\chi_\text{FL}^{(2)} (\hat{m}_x^2 \!+\! \hat{m}_y^2) \hat{\bm{z}} \!\times\! \bm{\mathcal{E}} - \chi_\parallel^{} [\hat{\bm{m}} \!\cdot\! (\hat{\bm{z}} \!\times\! \bm{\mathcal{E}})] \hat{\bm{m}} - \tilde{\chi}_\parallel^{} [\hat{\bm{m}} \!\cdot\! (\hat{\bm{z}} \!\times\! \bm{\mathcal{E}})] \hat{m}_z \hat{\bm{z}} 
    \\ &\, - \chi_\text{3m}^{(2)} [(-\mathcal{E}_x \hat{m}_x + \mathcal{E}_y \hat{m}_y) \hat{\bm{x}} + (\mathcal{E}_x \hat{m}_y + \mathcal{E}_y \hat{m}_x) \hat{\bm{y}}] + \chi_\text{3m}^{z} [\mathcal{E}_x (\hat{m}_x^2 - \hat{m}_y^2) - 2 \mathcal{E}_y \hat{m}_x \hat{m}_y] \hat{\bm{z}} \text{ .}
\end{split}
\end{equation}
The symmetry-constrained linear response coefficients $\vec{\chi}_\text{sym}^{}$ is composed by all terms up to second order. The cartesian-indexed linear response coefficients computed by the Kubo-Bastin equation, $\vec{\chi}_\text{cart}^{}$, corresponds to the matrix elements of the linear response tensor expanded to second order with respect to $\hat{\bm{m}}$, such that $\Delta \langle s_i^{} \rangle = (\chi_{ij}^{} + \chi_{ij}^{k} \hat{m}_k + \chi_{ij}^{kl} \hat{m}_k \hat{m}_l) \mathcal{E}_j$.

\begin{figure}[h!]
    \includegraphics[width=\textwidth]{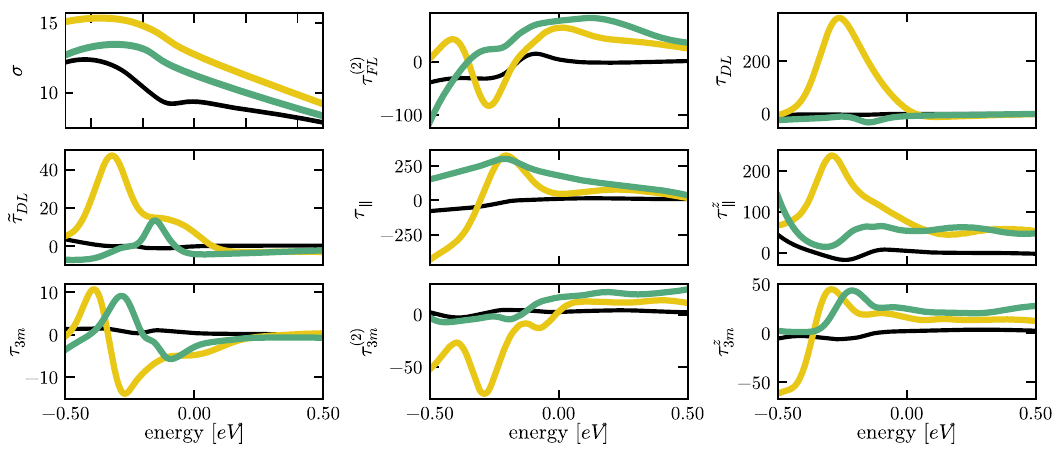}
    \caption{Longitudinal conductivity $\sigma$, in units of $10^6 (\Omega \,\text{m})^{-1}$, and all spin-torque conductivities (except $\tau_\text{FL}^{}$ shown in Fig. \ref{fig:CrXTe_FL}), in units of $10^3 \frac{\hbar}{2e} (\Omega \,\text{m})^{-1}$ for CrSTe (yellow), CrSeTe (green) and CrTe\textsubscript{2} with $\mathcal{E}_z^\text{ext} \!=\! 2 \,\text{V} \,\text{nm}^{-1}$ (black).}
    \label{fig:CrXTe_SOTall}
\end{figure}

Fig. \ref{fig:CrXTe_SOTall} shows all the symmetry-constrained spin-torque conductivity components, for the unstrained CrSTe, CrSeTe and CrTe\textsubscript{2}. We observe that the SOT response in the Janus systems are tranversally much larger than in the field-assisted CrTe\textsubscript{2}.Additionally, the longitudinal conductivity is shown in the top left panel.

To estimate the critical current we use values for $t_\text{FM}$ and $M_\text{s}$ from ab initio calculations. We obtain the thickness from the out-of-plane atomic positions of the relaxed structure and add the atomic radius of the corresponding chalcogen atoms. We obtain 0.364 nm, 0.317 nm, and 0.326 nm for CrTe\textsubscript{2}, CrSTe and CrSeTe, respectively. We obtain roughly the same saturation magnetisation for all systems, of $M_\text{s} = 0.5 \!\times\! 10^6 A \,\text{m}^{-1}$.  

\newpage
\section{Critical switching current in low-symmetry SOT: calculations}
\label{app:orbSOT_calculations}
\setcounter{figure}{0}
\setcounter{equation}{0}

We present the complete calculations for the critical switching current formula presented in Eq. \eqref{eq:orbSOT_jc}, in section \ref{sec:orbSOT_switching}.

The system is composed by a PMA state under the SOT field given by Eq. \eqref{eq:orbSOT_Bsymm}, with the current applied along $\hat{\bm{x}}$. We project the effective field to the $\hat{\bm{\theta}}$ and $\hat{\bm{\varphi}}$ directions of the magnetisation unit sphere, yielding 
\begin{subequations}
\begin{equation}
    B_\theta = -B_\text{PMA} \,\text{sin}\,\theta \,\text{cos}\, \theta + B_\text{FL}^z \,\text{sin}\, \theta - B_\text{FL}^\text{ip} \,\text{cos}\, \theta \,\text{sin}\, \varphi + B_\text{DL}^\text{ip} \,\text{cos}\, \varphi \text{ ,}
\end{equation}
\begin{equation}
    B_\varphi = B_\text{DL}^z \,\text{sin}\, \theta - B_\text{FL}^\text{ip} \,\text{cos}\, \varphi - B_\text{DL}^\text{ip} \,\text{cos}\, \theta \,\text{sin}\, \varphi \text{ .}
\end{equation}
\end{subequations}

We begin analysing the $\bm{B}_\text{SOT} \!=\! 0$ case. The only equilibrium condition is $-B_\text{PMA} \,\text{sin}\,\theta \,\text{cos}\,\theta \!=\! 0$, while the stability condition reads $\zeta \!=\! \alpha B_\text{PMA} \,\text{cos}^2\theta$. We conclude that the north and south poles $\theta \!=\! 0,\,\pi$ correspond to stable equilibrium positions, while the entire equator $\theta \!=\! \pi/2$ corresponds to an unstable equilibrium position.

When including the out-of-plane FL torque $B_\text{FL}^z$ (with $B_\text{FL}^z > 0$) the poles remain equilibrium positions, while the unstable parallel shifts to $\text{cos}\,\theta \!=\! B_\text{FL}^z / B_\text{PMA}$. Increasing $B_\text{FL}^z$ shifs the unstable parallel further north until it reaches the north pole at $B_\text{FL}^z \!=\! B_\text{PMA}$. At this point the north pole becomes an unstable equilibrium position while the south pole remains stable. We consider the existence of stable equilibrium positions only in one hemisphere the landmark for deterministic PMA magnetisation switching. Thus, for only $B_\text{FL}^z$, the critical switching current is $j_\text{c} \!=\! | B_\text{PMA} / \beta_\text{FL}^z |$.

We now consider both FL and DL out-of-plane torques. We first note that the unstable parallel seizes to be an equilibrium position, as the magnetisation precesses indefinitely around the parallel. The stability condition for the north and south poles reads $\zeta \!=\! \alpha (B_\text{PMA} - B_\text{FL}^z \,\text{cos}\,\theta) - B_\text{DL}^z \,\text{cos}\,\theta$. By solving for the critical point where the stability condition equals to zero, we obtain the critical switching current $j_\text{c} = |B_\text{PMA} / (\beta_\text{FL}^z + \alpha^{-1} \beta_\text{DL}^z)|$, corresponding to Eq. \eqref{eq:orbSOT_jcI} of the main text. 

We now consider the case for $B_\text{FL}^z ,\, B_\text{FL}^\text{ip} \!\neq\! 0$. The equilibrium condition along $\hat{\bm{\varphi}}$ yields $\text{sin}\,\varphi \!=\! 1$. Replacing into the $\hat{\bm{\theta}}$ equation, and imposing equilibrium yields $B_\theta \!=\! -B_\text{PMA} \,\text{sin}\,\theta \,\text{cos}\,\theta + B_\text{FL}^z \,\text{sin}\,\theta + B_\text{FL}^\text{ip} \,\text{cos}\,\theta \!=\! 0$. For a vanishing SOT field we obtain three solutions, at $\theta \!=\! 0, \pi/2, \pi$. Including $B_\text{FL}^z \,\text{sin}\,\theta$ does not modify the equilibrium positions at the poles, but shifts the equilibrium at $\pi/2$ towards the northern hemisphere (for $B_\text{FL}^z \!>\! 0$). On the other hand, $B_\text{FL}^\text{ip}$ only modifies the equilibrium positions at the poles, tilting them towards the equator (for $B_\text{FL}^\text{ip} \!>\! 0$). As the SOT fields increases $B_\theta$ becomes more positive within the $0 \!<\! \theta \!<\! \pi/2$ quadrant, until no solution to $B_\theta \!=\! 0$ remains, and equilibrium is only achieved in the southern hemisphere. This point occurs when simultaneously $B_\theta \!=\! 0$ and $\partial_\theta B_\theta \!=\! 0$. Such system of equations is solved for $\text{cos}\,\theta \!=\! (B_\text{FL}^z / B_\text{PMA})^{1/3}$ and $\text{sin}\,\theta = (B_\text{FL}^\text{ip} / B_\text{PMA})^{1/3}$. Finally, the critical switching current is $j_\text{c} = ((\beta_\text{FL}^z)^{2/3} + (\beta_\text{FL}^\text{ip})^{2/3})^{-3/2}$, corresponding to Eq. \eqref{eq:orbSOT_jcII} of the main text.

We now consider the general case where all the SOT field components coexist, leading to Eq. \eqref{eq:orbSOT_jc} of the main text. For this we approximate $B_\text{PMA} \!\gg\! B_\alpha$, with $B_\alpha$ the individual SOT field components, while also allowing for the net SOT field to be comparable to $B_\text{PMA}$ in order to achieve PMA switching. For simplicity, we consider all SOT components $B_\alpha \!>\! 0$. We approximate near the poles where $\text{cos}\,\theta \!=\! \pm 1$. The equilibrium condition in $\hat{\bm{\varphi}}$ yields $\text{tan}\,\varphi \!=\! \mp B_\text{FL}^\text{ip} / B_\text{DL}^\text{ip}$. Replacing in the $\hat{\bm{\theta}}$ equation and imposing equilibrium yields $\text{sin}\,\theta \!=\! ((B_\text{FL}^\text{ip})^2 + (B_\text{DL}^\text{ip})^2)^{1/2}/B_\text{PMA}$. The stability condition at the equilibrium positions, considering only the $(\delta \theta)^2$ term and approximating to second order, reads $\zeta \!=\! \alpha B_\text{PMA} + B_\text{FL}^\text{ip} B_\text{DL}^\text{ip} \mp (\alpha B_\text{FL}^z + \alpha B_\text{DL}^z)$. We observe that the out-of-plane torques distinguish between the north and south poles, promoting stability on the south pole and destabilising the north pole. On the other hand, the in-plane torques promote stability equally on both poles. Considering the torques proportional to the applied current, we obtain a quadratic equation for the critical switching current, with solution
\begin{equation}
    j_\text{c} =  2 B_\text{PMA} \bigg( \Big| \beta_\text{FL}^z + \frac{1}{\alpha} \beta_\text{DL}^z \Big| \!+\! \sqrt{\Big( \beta_\text{FL}^z + \frac{1}{\alpha} \beta_\text{DL}^z \Big)^2 \!-\! 4 \beta_\text{FL}^\text{ip} \beta_\text{DL}^\text{ip}} \,\bigg)^{-1} \text{ .}
\end{equation}
This solution is only physical if $\Delta = (\beta_\text{FL}^z + \alpha^{-1} \beta_\text{DL}^z)^2 - 4 \beta_\text{FL}^\text{ip} \beta_\text{DL}^\text{ip} > 0$, which signifies that the stability differentiation of the poles by the out-of-plane torques must be stronger than their assimilation by the in-plane ones. Granted this condition, at the critical switching current $j_\text{c}$ the north pole becomes unstable, and PMA switching is achieved by mechanism I. If, on the other hand, the stabilisation of both poles by the in-plane torques is stronger, this PMA switching mechanism is suppressed. However, in this case PMA switching may be achieved by the merging and annihilation of stable and unstable equilibrium positions in one hemisphere, referred to as mechanism II. Because $\alpha \!\ll\! 1$ typically, $\Delta \!<\! 0$ implies that $B_\text{DL}^z$ is much smaller than all other SOT contributions. We return to the $B_\varphi$ equation and impose equilibrium condition to obtain $\text{cos}\,\varphi \!=\! B_\text{DL}^\text{ip} \,\text{cos}\,\theta / ((B_\text{FL}^\text{ip})^2 + (B_\text{DL}^\text{ip} \,\text{cos}\,\theta)^2)^{1/2}$. Replacing in $B_\theta$, we may now impose the critical condition of merging and annihilation of equilibrium positions, $B_\theta \!=\! 0 \land \partial_\theta B_\theta \!=\! 0$. From the latter equation we obtain to lowest order $\theta \approx \pi/4$, which replacing in the former equation results in the critical switching current
\begin{equation}
    j_\text{c} = B_\text{PMA} \Bigg( \sqrt{2} \big| \beta_\text{FL}^z \big| + 2\frac{(\beta_\text{FL}^\text{ip})^2 + (\beta_\text{DL}^\text{ip})^2}{\sqrt{2(\beta_\text{FL}^\text{ip})^2 + (\beta_\text{DL}^\text{ip})^2}} \Bigg)^{-1} \text{ .}
\end{equation}
Putting these both mechanisms together yields Eq. \eqref{eq:orbSOT_jc} of the main text.